\documentclass[11pt]{article}
\usepackage[T1]{fontenc}
\usepackage{lmodern,amsmath,amssymb,amsthm,geometry,setspace,microtype}
\usepackage{float,graphicx,tikz}
\usepackage[parfill]{parskip}
\usepackage[round,authoryear]{natbib}
\usepackage[colorlinks=true,linkcolor=blue,citecolor=blue,urlcolor=blue]{hyperref}
\newtheorem{assumption}{Assumption}[section]
\newtheorem{definition}{Definition}
\newtheorem{proposition}{Proposition}
\newtheorem{theorem}{Theorem}
\newtheorem{corollary}{Corollary}
\newtheorem{lemma}{Lemma}

\newcommand{\vvec}{\mathbf v}
\DeclareMathOperator*{\argmax}{argmax}
\newcommand{\workingtitle}{Coarse Learning in Markov Decision Problems}
\newcommand{\titleacknowledgment}{I thank Evan Friedman, Philippe Jehiel, Paul-Henri Moisson, and Jean-Marc Tallon for valuable comments. The AI tools, Refine.ink and GPT 6.2 Astra, helped review the paper for consistency and accuracy as well as improve the clarity of the exposition. All remaining errors are my own. This work has benefited from the support of the Agence Nationale de la Recherche in France through the program Investissements d’Avenir ANR-17-EURE-0001.}
\newcommand{\paperauthor}{Aviman Satpathy}
\hypersetup{pdftitle={\workingtitle},pdfauthor={\paperauthor}}

\begin{document}
\begin{titlepage}
\pagenumbering{roman}
\vspace*{0.12\textheight}
\begin{center}
{\LARGE\bfseries \workingtitle\footnote{\normalfont\titleacknowledgment}\par}
\vspace{1em}
{\large
\renewcommand{\thefootnote}{\fnsymbol{footnote}}
\paperauthor\footnote[1]{Paris School of Economics; \href{mailto:aviman.satpathy@psemail.eu}{aviman.satpathy@psemail.eu}}\par}
{\normalsize December 24, 2026 \par}
\end{center}
\vspace{2em}
\begin{abstract}
We study coarse Q-learning in finite communicating Markov decision processes. A decision maker partitions state-action pairs into similarity classes and updates the chosen class’s valuation using its realized reward and the discounted continuation value she assigns to the next menu. Her stochastic choices shape both the observations she pools today and the states she learns from tomorrow. We derive continuous-time dynamics for valuations and class visit frequencies. Their steady states are precisely the smooth Markov valuation equilibria, which exist at every finite sensitivity. In equilibrium, valuations guide choices, and each valuation equals the expected dynamic payoff conditional on choosing its class under the stationary state distribution those choices induce. As exploration vanishes, a rarely chosen class is assessed where the combined rarity of reaching a state and choosing the class is lowest. This can sustain both adoption and non-adoption of a profitable technology, since infrequent trials primarily reveal what the technology pays a novice. Under self-correcting feedback, as when overtime improves the performance of subsequent regular shifts, learning converges almost surely to a unique equilibrium. In a three-state economy, learning can instead approach a cycle almost surely despite a unique equilibrium. Greater patience can lower long-run reward and, in a two-state job market, destabilize a unique equilibrium and give rise to an attracting cycle. Even when the coarse representation admits the optimal policy, learning with a more informative diagnostic can worsen patient outcomes by concentrating home visits on patients already in a flare, and a public benchmark can become less informative about the skills LLMs bring to training as an AI lab learns to fine-tune to it.
\end{abstract}
\begin{quote}
\small
\textbf{Keywords:} Coarse inference, Misspecified learning, Reinforcement learning, Markov decision processes, Endogenous experience\\
\textbf{JEL codes:} D83, D91, C62, C73
\end{quote}
\end{titlepage}
\pagenumbering{arabic}

\section{Introduction}
\label{sec:introduction}

Consider a farmer, Alice, who decides each season whether to use a familiar technology or a modern one that takes practice to use well. Alice tries the modern technology, earns less than she usually does, and returns to traditional farming. A few seasons later she tries again. By then, much of the complementary know-how she acquired on her first trial has faded. Her second harvest gives her another observation of what the technology pays a beginner. A neighbor who persisted after an equally disappointing first harvest now uses the same technology profitably. Can the two farmers continue to disagree even as both accumulate experience? During India's Green Revolution, experience with high-yielding varieties raised their profitability, and limited knowledge of how to manage them impeded adoption \citep{FosterRosenzweig1995}. Now suppose a policymaker can subsidize a given number of trials. Does it matter whether Alice receives the support in consecutive seasons or whether the trials are spread over several years?

We assume Alice knows the traditional technology well enough to assess it separately at different levels of know-how, but keeps a single pooled valuation for the less familiar modern technology. Her records may eventually tell her quite accurately what she earns when she uses it occasionally. However, what would she earn if she used it regularly? Regular use would change the very circumstances in which she learns what the modern technology pays. In the bandit setting of \citet{JehielSatpathy2026}, choices already affect which observations enter a coarse valuation. A consumer who favors a certain category of wine samples it in a different mix of restaurants. Nonetheless, her order today has no bearing on which restaurant she visits tomorrow. For Alice, however, using the modern technology today makes her more likely to be skilled tomorrow. Moreover, the value of acquiring that skill depends on what she expects to do with it in the future. An isolated modern trial followed by a return to traditional farming can genuinely fail to pay for itself, even when immediate and sustained adoption is optimal for a sufficiently patient farmer. Therefore, the two patient farmers can draw different conclusions from records that accurately reflect their own experience.

We study this feedback in a finite Markov decision process. Alice partitions state-action pairs into exogenously specified \emph{similarity classes} and keeps one valuation per class. She favors classes with higher valuations, occasionally explores others, and updates the chosen class using its \emph{continuation-adjusted payoff} - the payoff she receives today plus the discounted value she currently assigns to tomorrow's menu. She gives each observation a weight inversely proportional to the number of times she has sampled that class, accounting for her prior. We call this procedure \emph{coarse Q-learning}. With a separate valuation for every state-action pair, valuations asymptotically approach the Bellman optimal values as exploration vanishes \citep[see][]{WatkinsDayan1992,SuttonBarto2018}.

As in \citet{EspondaPouzo2021}, Alice's behavior determines the evidence she learns from. There, experience disciplines beliefs about transition laws. Here the analyst specifies which experiences Alice pools without attributing to her a particular misspecified theory of production (rewards) or skill acquisition (transitions). We ask what does Alice learn about actions she rarely tries? When do her assessments settle down? How much better could she do with the same categories? A disappointing harvest matters more after two trials than after twenty. This motivates our use of stochastic approximation to derive joint continuous-time dynamics for valuations and historical choice frequencies. We hold choice sensitivity fixed throughout learning. Over any fixed horizon in learning time, the approximation error vanishes almost surely as experience accumulates.

The steady states of these dynamics are precisely the \emph{smooth Markov valuation equilibria} (SMVE). In equilibrium, Alice's valuations determine her logit choice probabilities in each menu, the state distribution is stationary under those choices, and each valuation equals the expected continuation-adjusted payoff conditional on choosing its class, with tomorrow's menu evaluated using the same valuations. Thus, acting on her assessments gives Alice no reason, on average, to revise them. 

In every finite communicating Markov decision process, we show the set of SMVE is nonempty and finite at each sensitivity. From every prior, learning can converge to any locally asymptotically stable SMVE with positive probability and almost surely avoids convergence to any linearly unstable one. These cases exhaust the equilibria outside finitely many exceptional sensitivities. We then ask which valuations survive as sensitivity rises and exploration vanishes. We call each such limit a \emph{limiting smooth Markov valuation equilibrium} (LSMVE). Using o-minimal geometry, we show that finitely many real-analytic branches describe all equilibria at high sensitivity, each with a limit.\footnote{Relatedly, in a Markov valuation equilibrium (MVE), Alice chooses a highest-valued class in each menu, the induced state distribution is stationary, and valuation consistency applies only to classes chosen with positive stationary frequency. A continuum of valuations can support the same choices. Only finitely many survive as LSMVE.}

What disciplines the valuation of a technology Alice almost never uses? An isolated trial with the modern fertilizer may leave Alice skilled the following season. Yet she consults the same valuation of the modern fertilizer as she did when she was a novice. As long as she continues to favor the traditional fertilizer, she is unlikely to experiment again before her newly acquired know-how fades. Thus, even after many trials, her records tell her almost exclusively what the modern fertilizer pays a novice. We call this general refinement principle \emph{least-rarity consistency}. What matters is the combined rarity cost of reaching a state and choosing the class there. If one state minimizes this sum, its expected continuation-adjusted payoff pins down the valuation. For strict choices with a unique stationary distribution, we give conditions covering ties in rarity under which this test characterizes limiting equilibria and establishes local stability of the unique nearby SMVE.

A farmer who persists through sustained modern experimentation sees enough skilled harvests to start again after a setback. At sufficiently high finite sensitivity, learning converges almost surely to one of two attracting equilibria, with one rejecting adoption and the other favoring it. Either can arise from every prior even when sustained adoption is uniquely Bellman-optimal. 

In western Kenya, \citet*{DufloKremerRobinson2011} find that a temporary fertilizer subsidy substantially increased adoption, with little evidence of a lasting effect. Could the persistence of adoption depend on how the subsidized trials are spaced? Returning to Alice, we compare two programs that subsidize the same number of trials and differ only in their timing. In our illustration, each program subsidizes twice as many trials as Alice has modern harvests on record, counting her prior. She chooses freely between subsidized trials and records profits excluding transfers. We fix a sufficiently high sensitivity. As her pre-program history grows and her valuations and visit frequencies approach the non-adoption equilibrium, the probability of convergence to the adoption equilibrium after support ends tends to one with consecutive trials and to zero with a trial every third season. A fixed number of trials eventually carries too little weight. Why does the second consecutive trial matter? It lets Alice put her newly acquired skill to use. The profit from the second modern trial enters the same coarse valuation she will consult the next time she is a novice.

What if the benefit of an action enters the record of a different action? Inspired by the dynamic effort example of \citet{EspondaPouzo2021}, we consider a regional manager, Bob, choosing between regular hours and overtime each week. He maintains one valuation for each. A costly overtime shift clears a backlog. Suppose the team then works the cheaper regular shift the following week and meets its deadline. That success improves the manager's coarse assessment of regular hours, even if last week’s overtime helped make it possible. More overtime thus makes regular hours look better. Less overtime lets work accumulate and makes overtime attractive again. The manager eventually learns a unique mixture in equilibrium. More generally, we call feedback \emph{self-correcting} if, as a rival becomes more attractive, the observations with relatively low payoffs for the class tend to lose proportionally more weight. The remaining observations improve the class's assessment, counteracting the initial shift. A covariance condition capturing this comparison, including the change in the states Alice visits, ensures almost-sure convergence to a unique equilibrium from every prior. As exploration vanishes, our manager schedules overtime one week in three. Both kinds of shifts earn the same average profit. Should he schedule more overtime or less? An informed manager who can target backlogged weeks needs overtime only about \(13\%\) of the time. One who, like Bob, must use the same probability every Monday would schedule it about \(61\%\) of the time.

We call the second manager the \emph{informed coarse oracle}. The oracle knows the underlying MDP (both rewards and transitions) but is restricted to the same similarity classes as the learner. Subject to this restriction, the oracle freely chooses one valuation per class to maximize stationary average reward. We include limits of the resulting state-action frequencies, so the oracle can also implement strict rankings. The cost of being unable to target backlogged weeks is a \emph{representation loss}. The additional cost of scheduling overtime one week in three is a \emph{learning loss}. The oracle's optimal stationary state-action frequencies are generically unique. Can the oracle do as well as a decision-maker who can choose a class separately in every state? Yes, precisely when some vector of distinct valuations puts a Bellman-optimal class first in every state retaining positive stationary weight as sensitivity rises. The valuations themselves help determine which states these are. 

Now why would extra overtime pay when the firm's records say it breaks even? More regular weeks would begin with a clear queue and hence be more profitable. Bob, however, overlooks this benefit even if he is patient. Whether or not he clears the backlog today, he faces the same choice between regular hours and overtime next Monday. With a single valuation for each shift, he therefore assigns the same continuation value to starting the week with a backlog as to starting it without one.

When do comparisons like Bob's tell us which choices would be worth making more often? Our \emph{stationary-payoff envelope} condition asks that, starting from the stationary distribution, today's choices lead to states of equal expected value for every interior choice mixture. Experienced mean payoff differences then measure the marginal gains from changing the mixture. With a common class menu across states, this condition yields a potential function and almost-sure convergence of learning, even with multiple equilibria. Moreover, along one branch of attracting equilibria, welfare approaches the oracle's as exploration vanishes. At each sufficiently high finite sensitivity, learning converges to the corresponding equilibrium with positive probability from every prior.

Can learning fail to converge with a constant menu? With the same two classes in every state, learning converges almost surely at every finite sensitivity, however many states there are. With three classes and three states, valuations and even choice frequencies computed over Alice's entire history can keep fluctuating. We construct such an economy with a seller who offers one of three products each day. Demand favors one product at a time. A shift toward one option changes the demand distribution in favor of the next. Starting with equal shares, a small shift toward the first product at the equal expense of the others prolongs demand for it, and prolongs demand for the second even more. An offer of the first product is more likely to find a buyer than before. Yet an offer of the second now does even better. As the second gains ground, the third benefits most, and the advantage eventually returns to the first.
At every sensitivity, the unique equilibrium has equal shares. For any given discount factor and sufficiently high finite sensitivity, valuations and historical choice shares almost surely approach the same periodic orbit from every prior. Small changes in rewards and transitions at that sensitivity preserve this conclusion. This can happen even for a myopic seller who simply averages the realized profits earned by each product.

Can Alice outperform the oracle by continually revising her valuations? We characterize the entire interval of limiting average rewards even when learning fails to converge. With harmonic learning rates, the last half of a long record covers about as much learning time as the preceding quarter. Each limiting average weights past stationary rewards by the share of observations they represent. These weights decline exponentially in elapsed learning time.
Every stationary policy entering these weighted averages is available to the oracle. Even Alice's highest limiting average cannot exceed the oracle's payoff. On a cycle, one suboptimal phase makes the inequality strict. Yet cycling can improve on equilibrium. At sufficiently high sensitivity, the seller's realized average profit \(\widehat R_N\) almost surely satisfies
\[
 \underbrace{0}_{\text{unique SMVE}}
 < \liminf_{N\to\infty}\widehat R_N
 < \limsup_{N\to\infty}\widehat R_N
 < \underbrace{R^{\rm or}}_{\text{coarse oracle}} .
\]
The seller tends to offer each product more often when it is more likely to sell. Yet she could do better still by offering just two products with equal probability. %

Can Alice do worse precisely because she looks ahead? In a five-menu economy, each action pays the same amount whenever it is taken. Think of a textile manager who can pay to inspect a batch early and later stop the loom to repair a fault. Early inspection lets her mend and sell the current defective batch sooner. Repairing the loom would additionally prevent the defect in future batches. A patient manager who understands both consequences takes the two complementary investments. A manager who keeps one valuation for running the loom sees the production shift she would give up to make the repair, but overlooks how much more valuable production would be once the fault is fixed. She pays for early inspection and then passes up the repair. With the fault still in place, she repeatedly pays to catch a defect that the usual end-of-line check would have caught anyway. In our calibration, moving from myopia to a discount factor of \(0.95\) raises the optimal policy's stationary average reward from \(19/3\) to \(7\) and lowers Alice's limiting average reward from \(19/3\) to \(6\). Learning converges almost surely to a unique equilibrium in both cases at high sensitivity. At \(0.95\), committing to forgo early inspection strictly raises even her discounted payoff.
 
Patience can also determine whether learning settles down. In \citet{FudenbergRomanyukStrack2017}, patience destabilizes a Berk-Nash equilibrium by affecting the incentive to experiment. In our two-state job market, a worker in the narrow market can continue earning a good wage or accept a substantial pay cut for one week to regain access to the broad market where she can earn a little more than she would by staying, every week thereafter. For a myopic worker, the immediate wage advantage of staying is so large that small changes in her valuations hardly affect her choices. As she becomes more patient, however, the prospect of these recurring gains comes closer to justifying today's sacrifice. Starting from the equilibrium, suppose she becomes a little more optimistic about the job that takes her back to the broad market. She takes it more often, and a larger share of her observations of that job comes from the broad market, where it pays more. With a single valuation for the job across both markets, these higher wages reinforce her optimism. What eventually reverses the swing? The job she gives up also pays slightly more in the broad market. As these better wages enter its valuation, staying in the narrow market regains its appeal. She returns to the broad market less often, and the favorable observations that initially encouraged her to return become scarce.

At sufficiently high finite sensitivity, the equilibrium is unique for every discount factor. As patience crosses a single threshold, small swings in valuations that previously died out begin to grow. The equilibrium loses stability and valuations almost surely fail to converge. Just above the threshold, an attracting cycle emerges and learning approaches it with positive probability from every prior.

Better information can hurt a coarse learner even when her categories admit the optimal policy for the coarse oracle.  Consider a clinic deciding whom to visit at home. The clinic pools home visit assessments across patients and evaluates routine care separately for each diagnostic report. With an uninformative diagnostic, the clinic learns to visit every patient every week, as is optimal. A perfect diagnostic would allow it to spare low-risk patients a visit while still reaching vulnerable patients whose flares it can prevent. Yet the clinic learns to visit only patients already in a flare. 

To see why, follow a vulnerable patient whom the clinic passes over. She is more likely to return next week in a flare. The cost of her illness then enters the very assessment that discouraged the earlier visit, further reinforcing the bias. At high sensitivity, learning converges to a unique equilibrium under either diagnostic. As exploration vanishes, patients spend about \(43\%\) of weeks in a flare under perfect diagnosis, up from \(18\%\) under an uninformative diagnostic. The clinic makes fewer visits yet incurs higher average costs. This \emph{prevention paradox} appears as the clinic learns to wait for the very flares its pre-emptive visits could have prevented. Strikingly, there is no representation loss under either diagnostic, since the clinic's categories allow it to implement the Bellman-optimal policy in both cases. With uninformative reports, there is also no learning loss. With perfect diagnosis, the learning loss more than offsets the savings from sparing low-risk patients a visit. The clinic would therefore be better off committing in advance to forgo the perfect diagnostic.

At the clinic, a better signal changes what is learned. In an AI lab, what is learned changes the quality of the signal. Consider a lab that cares only about how often its models pass a public benchmark. Before each release, it can train the model broadly on a variety of problems requiring the same underlying skill or tune it specifically to the format of the benchmark. Tuning gives a weak model a better chance of passing today. However, each model also helps train its successor through its worked solutions, and a broadly trained model makes a better teacher.
Suppose the lab routinely trains its models broadly and occasionally experiments with tuning. A tuning experiment may inherit a capable model and earn credit for a pass that broad training would have secured anyway. It also leaves the lab more likely to face a weak successor. If the lab resumes broad training and that successor fails, the failure enters broad training's record. With one valuation per training recipe, the lab overlooks how today's recipe affects the capabilities of tomorrow's model.

In our illustration, on the mix of incoming models produced by sustained broad training, the lab expects 76 passes per 96 releases from broad training and 77 from tuning. That one extra pass is enough to lead the lab away from broad training. As tuning becomes more frequent, the lab inherits more weak models, precisely those for which tuning has the greatest immediate advantage. On the mix eventually produced by sustained tuning, the lab expects 47 passes from tuning and only 36 from broad training. Thus, tuning's advantage in the lab's records grows from one pass to eleven, even as the lab's own performance deteriorates.
In keeping with Goodhart's law \citep{Strathern1997}, tuning makes the benchmark strictly less informative about incoming capabilities in the sense of \citet{Blackwell1953}. Weak models pass more often and capable models sometimes fail. The irony goes further. Even a lab that cares only about its public benchmark score learns to tune and ends up scoring worse on that very benchmark. In the limit as exploration vanishes, the lab tunes every release and has no \emph{internal regret}. Had it trained broadly on the very models it tuned, it would have earned 11 fewer passes per 96 releases on average. Nonetheless, had it trained broadly all along, it would have inherited more capable models and earned 29 more passes. This example shows that under coarse learning, internal regret can vanish asymptotically while a strictly positive welfare loss persists, even when the coarse oracle can implement the Bellman optimal policy.\footnote{Section~\ref{sec:Model} presents the learning model. Section~\ref{sec:results} studies equilibrium, dynamics, and welfare. Section~\ref{sec:applications} develops the applications, including monopolist pricing and job search. Section~\ref{sec:discussion} discusses Bayesian foundations, equilibrium verification, and regret. Section~\ref{sec:related-literature} reviews the literature and Section~\ref{sec:conclusion} concludes. The proofs are in the appendix.}

\section{Model}
\label{sec:Model}

\subsection{Primitives}
\label{sec:primitives}

Let \(X\) be a finite nonempty set of objective states and \(A\) a finite set of
actions. For each state \(x\in X\), let \(A(x)\subseteq A\) be the
nonempty set of feasible actions, and write
\(
E:=\{(x,a):x\in X,\ a\in A(x)\}
\)
for the set of feasible state-action pairs. Time is discrete,
\(k\in\mathbb N_0\). In period \(k\), the objective state is \(x_k\),
and Alice chooses an action \(a_k\in A(x_k)\). She receives a reward
\(r_{k+1}\in\mathbb R\), and the next state \(x_{k+1}\) is realized.
Alice is risk-neutral and discounts future rewards by \(\gamma\in[0,1)\).

\subsubsection{Objective environment}
For each \((x,a)\in E\), let
\(
\mathsf K(\mathrm dr,y\mid x,a),
\ r\in\mathbb R,\ y\in X,
\)
denote the joint distribution of the next reward and state. We impose the
controlled Markov property: conditional on the current state-action pair, this
distribution does not depend on earlier history. Write
\[
P_a(y\mid x):=\mathsf K(\mathbb R,y\mid x,a),
\qquad
\pi_a(x):=\sum_{y\in X}\int_{\mathbb R}r\,\mathsf K(\mathrm dr,y\mid x,a)
\]
for the transition probabilities and expected instantaneous rewards. The reward
and next state may be correlated conditional on the current pair. For example, a productivity shock may affect both the return to investment and the conditions faced in the next period.
The kernel \(\mathsf K\) is unknown to Alice. She learns from realized rewards
and subsequent choice opportunities without estimating the reward distributions
or transition probabilities. Her actions can affect both current rewards and the
future states in which learning takes place.

\begin{assumption}[Reward moments]
\label{ass:reward-moments}
The reward distributions have bounded second moments:
\[
\max_{(x,a)\in E}
\sum_{y\in X}\int_{\mathbb R}r^2\,\mathsf K(\mathrm dr,y\mid x,a)
<\infty.
\]
\end{assumption}

Since \(E\) is finite, this condition requires a finite second moment for
each primitive reward distribution. Rewards may be negative or unbounded, and
their distributions may differ across states and actions.
We also impose a communication condition. Define the transition graph
on \(X\) by
\[
x\longrightarrow y
\quad\Longleftrightarrow\quad
P_a(y\mid x)>0
\text{ for some }a\in A(x).
\]

\begin{assumption}[Communication]
\label{ass:communication}
The transition graph is strongly connected.
\end{assumption}

Thus, every state can be reached from every other through a sequence of feasible
actions and transitions with positive probability, with some transitions possibly being deterministic. Under any
stationary policy assigning positive probability to every feasible action, this
condition guarantees a unique invariant state distribution with positive weight
on every state.

\subsubsection{Subjective similarity representation}
Alice represents feasible state-action pairs through an exogenously fixed
partition \(\mathcal S\) of \(E\) into nonempty \emph{similarity classes}. Let
\(
\rho:E\rightarrow\mathcal S
\) be the surjective map 
assigning each pair to its equivalence class. At the start of period \(k\), Alice maintains
a valuation \(v_k(s)\in\mathbb R\) for each class \(s\in\mathcal S\).
We denote
\(
\vvec_k:=(v_k(s))_{s\in\mathcal S}\in\mathbb R^{\mathcal S},\) and define 
\(
Q_k(x,a):=v_k(\rho(x,a)),\ (x,a)\in E.
\)
The value \(Q_k(x,a)\) is Alice's current assessment of action \(a\) in state
\(x\), incorporating immediate rewards and continuation opportunities. The
initial vector \(\vvec_0\) specifies her initial assessments. Pairs in the same
class share a valuation with experience obtained from one member changing Alice's
assessment of every member. The learning rule below specifies how these shared
valuations respond to observed rewards and subsequent choice opportunities.

This representation economizes on both memory and data. Maintaining a separate
assessment for every action in every state can require many estimates, some
supported by little data. Pooling related decisions reduces the number of
estimates Alice retains and allows data in one situation to inform her
choices in another. Such pooling can be useful for generalization even when the situations are not
identical. Its consequences depend on which distinctions the representation
preserves. Several interpretations motivate the classes as we explain below.

\textbf{Subjectively bandit representation:}
Alice may represent each action as a bandit arm, pooling experience across all
objective states into a single valuation:
\(
\rho(x,a)=a,
\ (x,a)\in E.
\)
This representation has two natural interpretations. First, Alice may not
observe the state or may regard it as irrelevant for assessing rewards and
future opportunities. For example, a consumer may evaluate exercise and
sedentary leisure without conditioning on her evolving fitness, overlooking
both how fitness affects enjoyment and how today's activity changes future
fitness.

Alternatively, Alice may recognize state dependence but evaluate actions using long-run averages, treating the observed state distribution as unaffected by her choices. For example, a retailer may assess each price by its average profitability in the observed mix of new and loyal customers. She regards this mix as an enduring market characteristic, overlooking how lower prices build loyalty and higher prices can erode it. The neglected feedback is from her choices to the composition of future experience.\footnote{Stationarity under a
fixed policy does not imply that the invariant distribution is unchanged when
the policy changes. This interpretation concerns that perceived invariance, without requiring independence of successive states.}
In both interpretations, Alice learns one valuation per action from experiences
whose state composition her behavior may change. A constant action set
gives a fixed menu of arms; varying feasible sets give changing menus while
retaining the same state-independent valuations.

\textbf{Asymmetric coarse representation:}
Alice may maintain state-contingent assessments for some actions while pooling
experience across states for others. Differences in salience or familiarity can
make the same objective distinction relevant for one action and neglected for
another. Limited experience with unfamiliar actions provides a further reason
for pooling: dividing a small sample across states leaves each estimate supported
by few observations. Pooling allows more observations to inform a common estimate,
at the cost of combining potentially heterogeneous states. To illustrate,
partition \(A\) into familiar actions \(A_F\) and coarse actions \(A_C\), and set
\[
\rho(x,a)=
\begin{cases}
(x,a),&a\in A_F,\\
a,&a\in A_C,
\end{cases}
\qquad (x,a)\in E,
\]
where the class labels in the two cases are distinct. Alice maintains separate
state-contingent valuations for familiar actions and pools experience across
states for coarse actions. 

For example, a farmer may know that the yield and
soil consequences of a familiar cultivation method depend on current soil
quality, but assess an unfamiliar technology using a single valuation across
plots and seasons. The unfamiliar technology may itself change soil quality,
with effects that also depend on its initial condition. An asymmetric
representation allows the farmer to retain these distinctions for the familiar
method while pooling limited experience with the unfamiliar one. More generally,
\(\rho(x,a)=(a,h_a(x))\) allows the state distinctions retained by \(h_a\) to
differ across actions.

These interpretations motivate restrictions on shared valuations. The learning
model does not require Alice to estimate a subjective transition kernel. A
partition specifies which experiences enter a common assessment, and the
updating rule specifies how that assessment evolves.
For each state \(x\), define the perceived class menu and the feasible
representatives of a class, respectively by
\[
\mathcal S(x):=\{\rho(x,a):a\in A(x)\},
\qquad
A_s(x):=\{a\in A(x):\rho(x,a)=s\}.
\]
Alice chooses among the classes in \(\mathcal S(x)\). If the selected class
contains several feasible actions, an action is drawn uniformly from
\(A_s(x)\).\footnote{More generally, we may use any fixed exogenous selection
kernel \(\Upsilon(\cdot\mid x,s)\in\Delta(A_s(x))\), independent of valuations,
history, and sensitivity. Class rewards and transitions are then the
corresponding \(\Upsilon\)-weighted averages. We assume strict positivity on \(A_s(x)\)
to preserve Assumption~\ref{ass:communication}.}
Thus, class choice determines which valuation guides the decision,
while within-class selection determines its objective implementation. When
every class has at most one representative in a state, choosing a class uniquely
determines the action. Alice observes the available class menu, the selected
class, the realized reward, and the class menu available next period. This
information suffices to implement the learning rule.

The partition is otherwise unrestricted. It may pool different actions as well
as different states. The \emph{finest partition},
\(\rho(x,a)=(x,a)\), maintains a separate valuation for every feasible
state-action pair. The \emph{subjectively-bandit representation} pools states within each action while keeping distinct actions separate. We use \emph{asymmetric coarse
representation} for representations that retain different state distinctions
for different actions.
The partition imposes no equality on the objective rewards or transition
probabilities of pairs in the same class. Subjectively similar pairs may differ both in their
immediate payoffs and in the future opportunities they generate. The next
subsection specifies how Alice updates their shared valuation from experience.

\subsection{Discrete-time Learning Model}
\label{sec:discrete-learning}

At the beginning of period \(k\), Alice has valuation vector \(\vvec_k\) and
faces the perceived class menu
\(
\omega_k:=\mathcal S(x_k).
\)
Her initial assessments and the history of observed class menus, chosen classes,
and realized rewards determine her current valuations. Given \(\vvec_k\) and
\(\omega_k\), she chooses among the available classes according to the
multinomial logit rule:
\begin{equation}
\sigma^\beta(s\mid\omega_k;\vvec_k)
=
\frac{\exp(\beta v_k(s))}
{\displaystyle\sum_{j\in\omega_k}\exp(\beta v_k(j))},
\qquad s\in\omega_k,
\label{eq:class-logit}
\end{equation}
with zero probability assigned to unavailable classes. The parameter
\(\beta\in[0,\infty)\) measures Alice's sensitivity to valuation differences
and remains fixed throughout learning. At \(\beta=0\), she chooses uniformly
among the available classes. Higher sensitivity places greater weight on
classes with higher valuations, while every available class retains positive
probability at any finite \(\beta\). Holding valuations fixed, choice
concentrates on the highest-valued classes as \(\beta\to\infty\).
Conditional on the selected class \(s_k\), an action \(a_k\) is drawn uniformly
from \(A_{s_k}(x_k)\). The resulting probability of choosing a feasible action
\(a\) in state \(x\) is
\begin{equation}
\nu^\beta(a\mid x;\vvec)
=
\frac{\sigma^\beta(\rho(x,a)\mid\mathcal S(x);\vvec)}
{|A_{\rho(x,a)}(x)|}.
\label{eq:action-choice}
\end{equation}
Thus, valuations determine the probability assigned to each available class,
which is then divided equally among its feasible representatives.\footnote{More generally, with the fixed selection kernel introduced above, replace
\(1/|A_{\rho(x,a)}(x)|\) by
\(\Upsilon(a\mid x,\rho(x,a))\) in \eqref{eq:action-choice}. The learning
rule below is unchanged.}
After the choice, Alice observes the reward \(r_{k+1}\) and the next class
menu \(\omega_{k+1}=\mathcal S(x_{k+1})\). She receives no counterfactual
feedback about unchosen actions. 
To evaluate the continuation opportunities in
a menu \(\omega\), we use the centered LogSumExp operator (a smooth approximation to the $\max$ operator at sufficiently large sensitivity),
\begin{equation}
W_\beta(\omega;\vvec)
:=
\frac{1}{\beta}
\log\!\left(
\frac{1}{|\omega|}
\sum_{j\in\omega}\exp(\beta v(j))
\right),
\qquad \beta>0,
\label{eq:smooth-continuation}
\end{equation}
with its continuous extension at zero,
\begin{equation*}
W_0(\omega;\vvec)
:=
\frac{1}{|\omega|}\sum_{j\in\omega}v(j).
\end{equation*}
This smooth continuation assessment lies between the lowest and highest
valuations in the menu. If every available class has valuation \(c\), its
value is \(c\). As sensitivity increases, \(W_\beta(\omega;\vvec)\)
approaches \(\max_{j\in\omega}v(j)\), the exactly optimal continuation value used in
conventional Q-learning.

Alice combines the realized reward \(r_{k+1}\) together with her assessment of the next period's
opportunities to form the \emph{continuation-adjusted payoff}, which we call
the \emph{dynamic payoff}:
\begin{equation}
Y_{k+1}
:=
r_{k+1}+\gamma W_\beta(\omega_{k+1};\vvec_k).
\label{eq:td-target}
\end{equation}
She updates only the valuation of the selected class using the temporal-difference recursion:
\begin{equation}
v_{k+1}(s)
=v_k(s)+\mathbf1\{s_k=s\}\alpha_k(s)
\bigl[Y_{k+1}-v_k(s)\bigr],
\qquad s\in\mathcal S.
\label{eq:td-update}
\end{equation}
The prediction error \(Y_{k+1}-v_k(s_k)\) compares the dynamic payoff
with Alice's current valuation. A positive error raises the valuation, while a
negative error lowers it. The valuations of unchosen classes remain unchanged.
When \(\gamma=0\), the dynamic payoff reduces to the realized reward. With
positive discounting, experience also revises valuations through the
opportunities encountered next period.
We use harmonic learning rates indexed by class visit counts. Let
\begin{equation}
N_k(s):=\sum_{t=0}^{k-1}\mathbf1\{s_t=s\},
\qquad
\alpha_k(s):=\frac{1}{\kappa_s+N_k(s)+1},
\qquad \kappa_s>0.
\label{eq:harmonic-rates}
\end{equation}
Here \(N_k(s)\) counts the observations of class \(s\) collected before period
\(k\), and \(\kappa_s\) determines the weight attached to Alice's initial
assessment. The learning rate declines as observations of that class accumulate.
Periods in which the class is not selected leave the weight on its next
observation unchanged.
Harmonic learning gives valuations a direct averaging interpretation. Iterating
the update yields
\begin{equation}
v_k(s)
=
\frac{
\kappa_s v_0(s)
+\displaystyle\sum_{t=0}^{k-1}\mathbf1\{s_t=s\}
\left[r_{t+1}+\gamma W_\beta(\omega_{t+1};\vvec_t)\right]
}{\kappa_s+N_k(s)}.
\label{eq:historical-target-average}
\end{equation}
Every past dynamic payoff observed for class \(s\) receives equal weight,
while the initial assessment carries the weight of \(\kappa_s\) observations.
The continuation component of each dynamic payoff is evaluated using the
valuations held when that observation arrived. Consequently, learning averages
past assessments of continuation opportunities alongside realized rewards.

The composition of these observations is shaped by Alice's behavior. Her
choices affect which states she visits and which classes she selects within
those states. They therefore influence both the rewards assigned to a class and
the subsequent opportunities entering its dynamic payoffs. Current
valuations guide choices, choices shape experience, and experience revises
valuations. Pooling state-action pairs within a class makes this endogenous feedback central to the learning process.

Under Assumptions~\ref{ass:reward-moments} and~\ref{ass:communication}, for every
fixed finite sensitivity, finite initial valuation vector, and positive initial
weights, valuations remain bounded almost surely and every class is sampled
with a positive lower asymptotic frequency (Lemma~\ref{lem:harmonic-stability}
in Appendix~\ref{app:approximation}). Harmonic averaging and discounting
establish boundedness; communication and persistent logit exploration ensure
repeated sampling. In particular, the effective learning rates satisfy the usual Robbins-Monro conditions
\[
\sum_{k=0}^{\infty}\mathbf1\{s_k=s\}\alpha_k(s)=\infty \quad \text{and} \quad \sum_{k=0}^{\infty}\mathbf1\{s_k=s\}\alpha_k(s)^2<\infty,
\]
almost surely for every class \(s\).
Together, the choice and updating rules, the objective kernel, an initial
distribution of \(x_0\), the initial valuations, and the weights
\((\kappa_s)_{s\in\mathcal S}\) specify the learning process. Its
continuous-time asymptotic approximation must keep track of accumulated sampling as well
as valuations. Write
\begin{equation}
\chi:=\sum_{s\in\mathcal S}\kappa_s,
\qquad
p_{k,s}:=\frac{\kappa_s+N_k(s)}{\chi+k}.
\label{eq:empirical-frequencies}
\end{equation}
The vector \(\mathbf p_k\) records empirical class-choice frequencies,
including the initial observation weights. Its coordinates are strictly positive
and sum to one, and it evolves according to
\begin{equation}
p_{k+1,s}
=p_{k,s}+\frac{1}{\chi+k+1}
\bigl[\mathbf1\{s_k=s\}-p_{k,s}\bigr].
\label{eq:frequency-update}
\end{equation}
These frequencies describe accumulated experience. Their evolution, together
with the valuation update, determines how quickly Alice responds when her
current sampling behavior changes. The next subsection develops the resulting
joint mean-field dynamics.

\subsection{Continuous-time Asymptotic Approximation}
\label{sec:continuous-approximation}

To describe the expected motion of the learning process, fix a sensitivity
\(\beta<\infty\) and a valuation vector \(\vvec\). If valuations were fixed,
Alice's choices would induce the objective transition matrix
\begin{equation*}
P^\beta(\vvec)(y\mid x)
:=\sum_{a\in A(x)}\nu^\beta(a\mid x;\vvec)P_a(y\mid x).
\end{equation*}
Every feasible action has positive probability at finite sensitivity. The
communication assumption therefore makes this matrix irreducible, so it admits
a unique invariant distribution
\[
\mu^\beta(\vvec)\in\Delta(X),
\qquad
\mu^\beta(\vvec)P^\beta(\vvec)=\mu^\beta(\vvec),
\]
with positive weight on every state. Its coordinate \(\mu_x^\beta(\vvec)\)
is the long-run fraction of time spent in state \(x\) under the policy induced
by \(\vvec\). This distribution generally changes with valuations because
Alice's choices affect the evolution of the objective state.
The corresponding stationary frequency of selecting class \(s\) is
\begin{equation}
D_s^\beta(\vvec)
:=\sum_{x\in X}\mu_x^\beta(\vvec)
\sum_{\substack{a\in A(x):\rho(x,a)=s}}
\nu^\beta(a\mid x;\vvec).
\label{eq:stationary-class-frequency}
\end{equation}
Thus, \(D_s^\beta(\vvec)\) combines how frequently Alice encounters each
state with how frequently she selects class \(s\) there under $\vvec$. Every class contains
at least one feasible pair, so \(D_s^\beta(\vvec)>0\) for every \(s\).
For a feasible state-action pair, define its \emph{expected dynamic payoff} by
\begin{equation}
H_a^\beta(x;\vvec)
:=\pi_a(x)+\gamma\sum_{y\in X}
P_a(y\mid x)W_\beta(\mathcal S(y);\vvec).
\label{eq:expected-pair-target}
\end{equation}
Averaging these expected dynamic payoffs over the stationary observations
of class \(s\) gives
\begin{equation}
G_s^\beta(\vvec)
:=
\frac{
\displaystyle\sum_{x\in X}\mu_x^\beta(\vvec)
\sum_{\substack{a\in A(x):\rho(x,a)=s}}
\nu^\beta(a\mid x;\vvec)H_a^\beta(x;\vvec)
}{
\displaystyle\sum_{x\in X}\mu_x^\beta(\vvec)
\sum_{\substack{a\in A(x):\rho(x,a)=s}}
\nu^\beta(a\mid x;\vvec)
}.
\label{eq:conditional-class-target}
\end{equation}
The quantity \(G_s^\beta(\vvec)\) is the expected dynamic payoff conditional on
selecting class \(s\), when valuations and the resulting choice policy are held
fixed. Hence \(G_s^\beta(\vvec)-v(s)\) is the expected temporal-difference prediction
error for that class. The weights in this conditional average are endogenous. Alice's valuations affect both the distribution of states she encounters and her probability of selecting a
class in each state. Moreover, with positive discounting, valuations enter the continuation component of the dynamic payoff itself.

To develop the approximation, consider a sufficiently late interval during
which declining learning rates make valuations change slowly. Over many
observations, the objective state process can be averaged using the invariant
distribution associated with the nearly fixed policy. The empirical class
frequencies \(\mathbf p\), however, record accumulated experience and evolve
along with valuations. They need not equal the stationary frequencies
\(D^\beta(\vvec)\) generated by current behavior.
After rescaling time to account for the diminishing learning rates, the joint
mean-field dynamics are
\begin{equation}
\begin{aligned}
\dot v(s)
&=\frac{D_s^\beta(\vvec)}{p_s}
\bigl[G_s^\beta(\vvec)-v(s)\bigr],\\
\dot p_s&=D_s^\beta(\vvec)-p_s,
\end{aligned}
\qquad s\in\mathcal S,
\label{eq:joint-mean-field}
\end{equation}
where \(\mathbf p\) is a strictly positive probability vector. Derivatives
are taken with respect to learning time.\footnote{The step from discrete date
\(k\) to \(k+1\) advances learning time by \(1/(\chi+k+1)\).
Starting from \(\tau_0=0\), the accumulated clock satisfies
\(\tau_k\sim\log k\); see \eqref{eq:learning-clock}.}
The valuation equation combines the frequency of new observations with the
weight assigned to each observation. At date \(k\), class \(s\) has
accumulated \((\chi+k)p_{k,s}\) observations, including its initial weight.
At sufficiently late dates, a new observation therefore receives weight
approximately \(1/[(\chi+k)p_s]\). Combining this weight with the stationary
selection frequency \(D_s^\beta(\vvec)\), and rescaling by the common learning
clock, yields the factor \(D_s^\beta(\vvec)/p_s\).
For a given expected prediction error, a valuation adjusts faster when its
class is currently sampled more often than its historical frequency would
suggest. The frequency equation describes how accumulated experience responds:
\(p_s\) rises when current sampling exceeds its historical share and falls
when the inequality is reversed.

The connection between the stochastic recursion and the joint ODE can be stated
precisely. Define the learning clock by
\begin{equation}
\tau_0=0,
\qquad
\tau_k=\sum_{j=0}^{k-1}\frac{1}{\chi+j+1}.
\label{eq:learning-clock}
\end{equation}
Since \(\tau_k\sim\log k\), a fixed interval of learning time contains
progressively more observations.

\begin{proposition}[Continuous-time approximation]
\label{prop:continuous-approximation}
Under Assumptions~\ref{ass:reward-moments} and~\ref{ass:communication}, fix
\(\beta\in[0,\infty)\), \(\gamma\in[0,1)\), a finite initial valuation
vector, and positive initial weights \((\kappa_s)_{s\in\mathcal S}\). Let \(Z(t)\) be the
piecewise-linear interpolation of \((\vvec_k,\mathbf p_k)\) at times
\(\tau_k\), and let \(\Phi_h\) denote the flow of
\eqref{eq:joint-mean-field}. Then \(Z\) is almost surely an asymptotic
pseudo-trajectory of this flow: for every \(T>0\),
\begin{equation}
\lim_{t\to\infty}\sup_{0\le h\le T}
\left\|Z(t+h)-\Phi_h(Z(t))\right\|=0
\qquad\text{almost surely}.
\label{eq:apt-property}
\end{equation}
Consequently, the set of subsequential limits of
\((\vvec_k,\mathbf p_k)\) is almost surely nonempty, compact, connected,
and internally chain transitive for the joint ODE.
\end{proposition}

The proposition says that, starting sufficiently late, the interpolated
learning process follows the ODE from its current position arbitrarily closely
over any fixed interval of learning time. Its proof in
Appendix~\ref{app:approximation} combines boundedness and continued sampling
with an averaging argument for the controlled Markov process. The limit-set
conclusion follows from the theory of asymptotic pseudo-trajectories
\citep[Theorem~5.7]{Benaim1999}.
The approximation constrains long-run learning through the recurrent behavior
of the joint ODE. In particular, if the joint ODE has a
globally asymptotically stable equilibrium, the stochastic learning process
converges to it almost surely.

At an equilibrium, the frequency equation requires
\(p_s^*=D_s^\beta(\vvec^*),
\)
and the valuation equation then requires
\(
v^*(s)=G_s^\beta(\vvec^*),\ s\in\mathcal S.
\)
Thus, each equilibrium valuation equals the expected dynamic payoff conditional
on selecting that class in the stationary stream of observations generated by
those same valuations.
Choices, state composition, and assessments must be mutually consistent. We
call these steady states \emph{smooth Markov valuation equilibria} (SMVE).
Before studying their structure under coarse representations, we relate them
to the standard objective MDP benchmark.

\textbf{Correct representation benchmark:}
Under the finest partition, \(\rho(x,a)=(x,a)\), Alice maintains a separate
valuation \(Q(x,a)\) for every feasible state-action pair. Conditional on
selecting class \((x,a)\), both the state and the action are determined, so
the stationary sampling weights cancel from
\eqref{eq:conditional-class-target}. For \(\beta>0\), equilibrium consistency
therefore reduces to the smoothed Bellman equation
\begin{equation*}
Q^\beta(x,a)
=\pi_a(x)+\frac{\gamma}{\beta}\sum_{y\in X}P_a(y\mid x)
\log\!\left(
\frac{1}{|A(y)|}\sum_{b\in A(y)}\exp(\beta Q^\beta(y,b))
\right),
\end{equation*}
for every \((x,a)\in E\), with the arithmetic-mean continuation at
\(\beta=0\). The map on the right is a \(\gamma\)-contraction in the sup
norm, so the equilibrium valuation \(Q^\beta\) is unique and globally asymptotically stable at every finite
sensitivity.
As \(\beta\to\infty\), these valuations converge uniformly to the usual
optimal state-action value function \(Q^*\), characterized by the Bellman
optimality equation
\begin{equation*}
Q^*(x,a)
=\pi_a(x)+\gamma\sum_{y\in X}P_a(y\mid x)
\max_{b\in A(y)}Q^*(y,b).
\end{equation*}
Indeed, writing \(M:=\max_{y\in X}|A(y)|\), the difference between centered
LogSumExp and the maximum is at most \(\log M/\beta\). The contraction
property consequently gives
\[
\|Q^\beta-Q^*\|_\infty
\le\frac{\gamma\log M}{\beta(1-\gamma)}.
\]
Every limit point of the corresponding logit policies therefore places all probability on optimal actions in every state. Thus the high-sensitivity equilibrium limit recovers standard Bellman optimality when the representation preserves every
state-action distinction. We next examine how pooling these pairs changes
equilibrium consistency and the behavior of learning.

\section{Results}
\label{sec:results}

We begin by studying equilibrium at finite sensitivity and its limits as choices
become increasingly responsive to valuation differences. We then examine the
refinement and local stability of strict limiting equilibria, before turning to
convergence, cycling, and welfare.

\subsection{Equilibrium Structure}
\label{sec:equilibrium-structure}

For equilibrium and local stability analysis, it is convenient to introduce the
\emph{frequency-normalized mean-field dynamics}
\begin{equation}
\dot v(s)=G_s^\beta(\vvec)-v(s),\qquad s\in\mathcal S.
\label{eq:normalized-mean-field}
\end{equation}
Under these dynamics, each valuation adjusts at unit rate toward the expected
dynamic payoff generated by Alice's current valuations and choice policy. The
map \(G^\beta\) retains the endogenous composition of observations and the
assessment of continuation opportunities.

The steady states of this system correspond one-to-one to those of the harmonic
joint dynamics~\eqref{eq:joint-mean-field}. A valuation vector \(\vvec^*\)
is stationary precisely when
\(\vvec^*=G^\beta(\vvec^*),
\)
and its associated empirical frequencies are uniquely determined by
\(
\mathbf p^*=D^\beta(\vvec^*).
\)
The two systems also agree on hyperbolicity and on the local asymptotic stability
of corresponding hyperbolic steady states. To see this, the Jacobian of the
harmonic joint dynamics at a steady state has the block form
\begin{equation}
J_{\mathrm{harm}}
=\begin{pmatrix}
\mathrm D_{\vvec}G^\beta(\vvec^*)-I & 0\\
\mathrm D_{\vvec}D^\beta(\vvec^*) & -I
\end{pmatrix}.
\label{eq:equilibrium-jacobian}
\end{equation}
Restricting frequency perturbations to the probability simplex, its eigenvalues
are those of the normalized valuation dynamics together with
\(|\mathcal S|-1\) additional eigenvalues equal to \(-1\). An equilibrium
is hyperbolic when its Jacobian has no eigenvalue with zero real part; a
hyperbolic equilibrium is locally asymptotically stable precisely when all its
eigenvalues have negative real parts. We therefore use the normalized dynamics
to study equilibrium and hyperbolic local stability. Global convergence and
cycling require direct analysis of the harmonic joint system.

At equilibrium, Alice's valuation of each class equals the expected dynamic
payoff conditional on selecting it. Her choices determine both the state
distribution and the observations entering each class's valuation, while those
valuations guide her choices and continuation assessments. Smooth Markov
Valuation Equilibrium (SMVE) requires these elements to be mutually consistent.

\begin{definition}[Smooth Markov Valuation Equilibrium]
\label{def:SMVE}
Fix a sensitivity \(\beta\in[0,\infty)\). A triple \((\vvec,\sigma,\mu)\)
is a \emph{smooth Markov valuation equilibrium} (SMVE) if:
\begin{enumerate}
\item[(i)] \emph{Logit-optimality:} For every feasible class menu \(\omega\),
\[
\sigma(s\mid\omega)
=\frac{\exp(\beta v(s))}{\sum_{j\in\omega}\exp(\beta v(j))},
\qquad s\in\omega.
\]
\item[(ii)] \emph{Invariance:} The induced state distribution is stationary satisfying
\[
\mu=\mu P^\beta(\vvec).
\]
\item[(iii)] \emph{Valuation consistency:} For every class \(s\in\mathcal S\),
\[
v(s)=\frac{
\displaystyle\sum_{x\in X}\mu_x
\sum_{\substack{a\in A(x):\rho(x,a)=s}}
\nu^\beta(a\mid x;\vvec)H_a^\beta(x;\vvec)
}{
\displaystyle\sum_{x\in X}\mu_x
\sum_{\substack{a\in A(x):\rho(x,a)=s}}
\nu^\beta(a\mid x;\vvec)
}.
\]
\end{enumerate}
\end{definition}

The first condition specifies choice given valuations. The second requires the
state distribution to be stationary under the resulting policy. Communication
guarantees a unique invariant distribution for each fixed finite sensitivity
and valuation vector. The third
requires each valuation to match the expected dynamic payoff in the sample
generated by that policy. 

At every finite sensitivity, each feasible state-action
pair is observed with positive stationary frequency. Consequently, consistency
applies to every class, including those selected infrequently. 
Both the choice profile and the invariant distribution are uniquely determined
by \(\vvec\). We can thus identify an SMVE by its valuation vector.
Let
\[
\underline r:=\min_{(x,a)\in E}\pi_a(x),\qquad
\overline r:=\max_{(x,a)\in E}\pi_a(x),\qquad
K:=\left[\frac{\underline r}{1-\gamma},
          \frac{\overline r}{1-\gamma}\right]^{\mathcal S}.
\]
Because centered LogSumExp lies between the smallest and largest available
valuations, every SMVE valuation belongs to \(K\). 
We write
\[
\mathcal V(\beta)
:=\{\vvec\in K:\vvec=G^\beta(\vvec)\}
\]
for the equilibrium valuation set at sensitivity \(\beta<\infty\).
To understand equilibrium behavior when choices respond strongly to valuation
differences, we study these sets as \(\beta\to\infty\), holding the objective
environment, similarity partition, discount factor, and within-class selection
rule fixed.

\begin{definition}[Limiting Smooth Markov Valuation Equilibrium]
\label{def:LSMVE}
A valuation vector \(\vvec^\infty\) is a \emph{limiting smooth Markov
valuation equilibrium} (LSMVE) if there exist sensitivities
\(\beta_n\to\infty\) and valuations \(\vvec^n\in\mathcal V(\beta_n)\)
such that
\(
\vvec^n\rightarrow\vvec^\infty.
\)
We denote the set of these limiting valuations by \(\mathcal V(\infty)\).
\end{definition}

This limit compares equilibria across sensitivities. Within each learning
environment, sensitivity remains fixed throughout the learning process.
The natural benchmark is the $\arg\max$ counterpart of SMVE. In the high-sensitivity
limit, the expected dynamic payoff associated with a feasible state-action pair is
\begin{equation*}
H_a^\infty(x;\vvec)
:=\pi_a(x)+\gamma\sum_{y\in X}P_a(y\mid x)
\max_{j\in\mathcal S(y)}v(j).
\end{equation*}
Let \(\sigma(\cdot\mid\omega)\) be a class-choice distribution for each
feasible class menu. Combining \(\sigma\) with the fixed within-class
selection rule gives an objective action policy \(\nu^\sigma(a\mid x)\)
and an induced transition matrix \(P^\sigma\). For an invariant distribution
\(\mu\), write
\begin{equation*}
D_s(\sigma,\mu)
:=\sum_{x\in X}\mu_x
\sum_{\substack{a\in A(x):\rho(x,a)=s}}\nu^\sigma(a\mid x)
\end{equation*}
for the stationary selection frequency of class \(s\).

\begin{definition}[]
\label{def:MVE}
A triple \((\vvec,\sigma,\mu)\) is a \emph{Markov valuation equilibrium}
(MVE) if:
\begin{enumerate}
\item \emph{Optimality:} For every feasible class menu \(\omega\),
\[
\operatorname{supp}\sigma(\cdot\mid\omega)
\subseteq\argmax_{s\in\omega}v(s).
\]
\item \emph{Invariance:} The induced state distribution satisfies
\[
\mu=\mu P^\sigma.
\]
\item \emph{Valuation consistency:} For every class \(s\) with
\(D_s(\sigma,\mu)>0\),
\[
v(s)=\frac{
\displaystyle\sum_{x\in X}\mu_x
\sum_{\substack{a\in A(x):\rho(x,a)=s}}
\nu^\sigma(a\mid x)H_a^\infty(x;\vvec)
}{
\displaystyle\sum_{x\in X}\mu_x
\sum_{\substack{a\in A(x):\rho(x,a)=s}}
\nu^\sigma(a\mid x)
}.
\]
\end{enumerate}
\end{definition}

Optimality permits mixing among tied classes. Because the choice profile is
indexed by the perceived class menu, states presenting the same menu induce the
same class-choice probabilities. Invariance does not require the induced
transition matrix to have a unique invariant distribution; the equilibrium tuple
records the distribution supporting the consistency conditions.
For classes with zero stationary selection frequency, valuation consistency
imposes no additional restriction, although their valuations remain subject to
optimality. Such classes include those selected only in transient states. We
write \(\mathcal V_{\mathrm{MVE}}\) for the set of valuation vectors that can
be supported in an MVE.

The distinction between MVE and LSMVE concerns the discipline imposed by
exploration. At every finite sensitivity, even an infrequently selected class
continues to generate observations. Its equilibrium valuation must match their
expected dynamic payoff. As sensitivity increases, the frequency of these
observations may vanish while their conditional composition continues to
restrict the class's valuation.
For each class, \emph{total rarity} combines the rarity of reaching a state
with the rarity of selecting that class there. Conditional on observing the
class, observations outside the states minimizing total rarity receive
vanishing weight as sensitivity increases. We call the resulting restriction
on valuations \emph{least-rarity consistency} and develop it as a separate
refinement below.

The following theorem establishes existence and describes the structure of the
SMVE correspondence, including its relationship to MVE in the high-sensitivity
limit. Fix the state and action sets, the similarity
partition, the discount factor, and the strictly positive within-class selection
rule. For each feasible pair \((x,a)\), fix a nonempty transition support
\(Y_{x,a}\subseteq X\), with strongly connected union graph, and let
\begin{equation*}
\Theta:=\mathcal P\times\mathbb R^E,
\qquad
\mathcal P:=\prod_{(x,a)\in E}
\operatorname{relint}\Delta(Y_{x,a}).
\end{equation*}
A parameter \(\theta=(P,\pi)\) specifies transition probabilities on these
supports and an unrestricted array of expected instantaneous rewards. Only these
features of the reward-state kernels enter the equilibrium equations.
A set of primitives $\Theta^*\subseteq\Theta$ is \emph{generic} here if it is comeager and of full Lebesgue measure in the relative coordinates of \(\Theta\), and its reward section at each fixed \(P\in\mathcal P\) has both properties in \(\mathbb R^E\).
Write \(K_\theta\) for the corresponding compact convex valuation box and
\(
\mathcal G_\theta
:=\{(\vvec,\beta):\beta\ge0,\ 
\vvec\in\mathcal V_\theta(\beta)\}
\)
for the graph of the SMVE correspondence.
An SMVE \(\vvec^*\) is \emph{regular} if
\(I-\mathrm D_{\vvec}G_\theta^\beta(\vvec^*)\) is invertible and
\emph{singular} otherwise. A sensitivity is regular if all its SMVE are
regular. An SMVE is \emph{essential} if every neighborhood of its valuation
vector contains an SMVE for all sufficiently small perturbations of
\((P,\pi,\beta)\) that preserve the transition supports.

\begin{theorem}[]
\label{thm:equilibrium-structure}
Under Assumption~\ref{ass:communication}, parts~(i)--(iii) hold for every
fixed \(\theta\in\Theta\).
\begin{enumerate}
\item[(i)] \emph{Existence and Finiteness of SMVE:}
The correspondence \(\beta\mapsto\mathcal V_\theta(\beta)\) is upper
hemicontinuous on \([0,\infty)\) with nonempty finite values. Outside a
finite set \(C_\theta\subset(0,\infty)\), every SMVE is hyperbolic.
Each regular SMVE has a locally unique real-analytic continuation in \(\beta\).
At every regular sensitivity the number of SMVE is odd and locally constant.

\item[(ii)] \emph{Continuation from zero sensitivity:}
The graph \(\mathcal G_\theta\) has o-minimal dimension one and finitely many
connected components, each path-connected. The unique SMVE at \(\beta=0\)
is hyperbolic and asymptotically stable. The principal component
through this SMVE contains an essential SMVE at every finite sensitivity and is the unique component that projects onto \([0,\infty)\).

\item[(iii)] \emph{Analytic branches and high-sensitivity limits:}
On each component \(I\) of \((0,\infty)\setminus C_\theta\), the
correspondence is continuous, with finitely many disjoint real-analytic
branches \(I\to K_\theta\). On the unbounded interval their limits at
infinity exist and form the nonempty finite LSMVE set \(\mathcal V_\theta(\infty)\subseteq
\mathcal V_{\mathrm{MVE}}\), and \(\sup_{\vvec\in\mathcal V_\theta(\beta)}
\operatorname{dist}(\vvec,\mathcal V_\theta(\infty))\to0\) as \(\beta\to\infty\).

\item[(iv)] \emph{Equilibrium graph for generic primitives:}
For generic \(\theta\), \(\mathcal G_\theta\) is an embedded real-analytic
manifold with its sole boundary point at \(\beta=0\). Its principal component
has a single branch at sufficiently high sensitivity and hence a unique
limit as \(\beta\to\infty\). At each singular SMVE,
the graph has a nondegenerate fold at which two nearby SMVE appear or
disappear as sensitivity increases. An SMVE is essential if and only if
it is regular.
\end{enumerate}
\end{theorem}

For part~(i), the continuous assessment map \(G^\beta\) sends the Bellman
box \(K_\theta\) into itself, giving existence by Brouwer's theorem.
Changing valuations affects both continuation payoffs and the composition of each
class's observations. If we hold that composition fixed, the derivative of
the valuation drift is \(\gamma C-I\), where \(C\) is a stochastic matrix
of next-period class choices. Every eigenvalue of \(\gamma C-I\) has
negative real part. The equilibrium equations relate the logit weights to their logarithms. Using a functional transcendence theorem of \citet{Ax1971} on these relations, Appendix~\ref{app:equilibrium-structure} shows that a curve of
nonhyperbolic equilibria would require two eigenvalues of this
fixed-composition derivative to sum to zero. The same argument rules out a nonconstant curve of equilibria at a fixed positive sensitivity. O-minimal definability then gives finitely many exceptional sensitivities and finitely many SMVE at each sensitivity.
The Bellman bounds also give the fixed-point equations degree one. At a
regular sensitivity each SMVE contributes an index \(+1\) or \(-1\) to this
total, so their number is odd.

At zero sensitivity Alice chooses uniformly in each menu, fixing the
composition of each class's observations. Then \(G^0\) is a \(\gamma\)-contraction.
The principal component retains degree one at every sensitivity, so at
least one of its equilibria has nonzero index and persists under small
perturbations.

Part~(iii) explains why only finitely many valuations survive as LSMVE
even when MVE support a continuum. In an MVE, a class with zero stationary
frequency faces no valuation-consistency requirement. Even when every class
is sampled, different ways of breaking ties across menus can change the payoff Alice earns conditional on selecting a class and hence the valuations that
sustain those ties.\footnote{Suppose the next menu is drawn uniformly and
independently from \(\{A,B\},\{B,C\},\{C,A\}\). The first class
pays one and the second pays zero. Choosing the first with probability
\(q\in(0,1)\) in each menu gives every class frequency \(1/3\) and mean
reward \(q\), so equal valuations \(q/(1-\gamma)\) support an MVE. The
logit odds of \(A\) over \(B\), \(B\) over \(C\), and \(C\) over \(A\)
multiply to one. In this family their product is \([q/(1-q)]^3\), so
only the profile with \(q=1/2\) can be an LSMVE.}
At finite sensitivity a single valuation vector fixes the choice odds
across menus and, through the induced policy, the stationary mixture of
observations. Each class's valuation must match its expected dynamic
payoff in those observations, however rarely Alice selects it.

At sufficiently high sensitivity, the equilibria lie on finitely many
disjoint analytic branches. On each branch every valuation coordinate is
bounded and definable, hence eventually monotone or constant
\citep{Dries1998}. Each branch therefore approaches a single valuation
vector, and these limits exhaust the LSMVE valuation set. Equilibrium
choice probabilities, stationary state frequencies, and conditional
observation weights are also bounded and definable along each branch, so
each has a limit. Thus there are finitely many LSMVE profiles as well as
valuations.

Part~(iv) uses two kinds of reward variation at fixed transitions.
At given valuations, raising all rewards in one class by the same amount
shifts only that class's consistency equation. These independent shifts
give a smooth equilibrium curve for generic rewards. Redistributing
rewards within a class can preserve its current assessment while changing
how it responds to choice. The proof uses this variation to rule out
degenerate turning points.%

\begin{theorem}[Stochastic selection of SMVE]
\label{thm:smve-selection}
Under Assumptions~\ref{ass:reward-moments} and~\ref{ass:communication},
fix \(\beta\in[0,\infty)\) and \(\gamma\in[0,1)\). From every initial
state, finite initial valuations, and positive prior counts,
\begin{enumerate}
\item[(i)] If the joint steady state \((\vvec^*,D^\beta(\vvec^*))\)
associated with an SMVE is locally asymptotically stable, the discrete
recursion converges to this pair with positive probability.
\item[(ii)] The probability that the valuations converge to any
linearly unstable SMVE is zero.\footnote{An SMVE \(\vvec^*\) is linearly
unstable if \(\mathrm D_{\vvec}G^\beta(\vvec^*)-I\) has an eigenvalue
with strictly positive real part.}
\end{enumerate}
\end{theorem}

Whenever valuations converge, their limit is almost surely an SMVE and
historical class frequencies converge to those induced by its policy.
Thus, among hyperbolic SMVE, precisely the locally attracting ones can be
selected with positive probability.\footnote{A locally asymptotically stable SMVE has fixed-point index \(+1\), even if it is singular. Hence every neighborhood of its valuation vector contains at least one SMVE for all sufficiently small perturbations of the primitives or sensitivity.} If the distribution of observations entering each class's assessment were held fixed, the marginal change in its expected dynamic payoff would be a discounted average of valuation changes in successor menus. An expanding response must therefore also come from how Alice's choices change her sample. The proof of part~(ii) shows that, once the effect on future observations is included, two classes in some state give different expected updates in an expanding direction, even when rewards are deterministic
(Appendix~\ref{app:smve-selection}).

\subsection{Strict Equilibria: Least-rarity Consistency and Local Stability}
\label{sec:least-rarity}

Theorem~\ref{thm:equilibrium-structure} establishes that high-sensitivity
limits of smooth equilibrium refine MVE. We now identify the additional
consistency restriction imposed by vanishing exploration and characterize
the strict equilibria that survive it. The restriction concerns classes
with zero stationary selection frequency under the limiting policy. Such
classes continue to generate observations at every finite sensitivity,
and their valuations must remain consistent with the dynamic payoffs in
those observations.
In the bandit setting, a rarely selected class is observed predominantly
in menus where its valuation disadvantage is smallest
\citep{JehielSatpathy2026}. In an MDP, the
frequency with which Alice encounters those menus also responds to her
choices. An observation of class \(s\) in state \(x\) requires both
reaching \(x\) and selecting \(s\) there. The relevant comparison combines two sources of rarity.

For \(s\in\mathcal S(x)\), define the \emph{valuation loss}
\begin{equation*}
\Delta_s(x;\vvec)
:=\max_{j\in\mathcal S(x)}v(j)-v(s).
\end{equation*}
Under logit choice, as $\beta\to\infty$,
\(
-\dfrac{1}{\beta}\log\sigma^\beta(s\mid\mathcal S(x);\vvec)
\longrightarrow\Delta_s(x;\vvec).
\)
Thus, valuation losses determine the exponential rate at which conditional
choice probabilities vanish.
The stationary distribution has a corresponding exponential rate. Define
the \emph{state-rarity cost} by
\begin{equation*}
I(x;\vvec)
:=\lim_{\beta\to\infty}
-\frac{1}{\beta}\log\mu_x^\beta(\vvec).
\end{equation*}
This limit exists under communication. It measures how rapidly the
stationary frequency of state \(x\) vanishes as exploration declines.
Because it concerns stationary experience, it reflects both entry into
and persistence within different parts of the state space. The
Markov-chain tree formula expresses stationary probabilities through
sums of transition-probability products. Taking exponential rates gives
a formula for \(I(x;\vvec)\) in terms of minimum spanning-tree costs, which
we derive in Appendix~\ref{app:least-rarity}.
For \(X_s:=\{x\in X:s\in\mathcal S(x)\}\), define the
\emph{total rarity} of observing class \(s\) in state \(x\) and its
minimizing states by
\begin{equation}
\mathcal R_s(x;\vvec):=I(x;\vvec)+\Delta_s(x;\vvec),
\qquad
T_s(\vvec):=\operatorname*{arg\,min}_{x\in X_s}
\mathcal R_s(x;\vvec).
\label{eq:total-rarity}
\end{equation}
The addition follows from the stationary observation frequency
\(
\mu_x^\beta(\vvec)\,
\sigma^\beta(s\mid\mathcal S(x);\vvec).
\)
Reaching the state and selecting the class contribute multiplicatively
to this frequency and additively to its exponential rate.
The following two-state example illustrates this restriction on valuations.

Suppose, in state \(x\), Alice can choose among classes \(A,B,C\), each containing one available action. Classes \(A\) and \(B\) keep the process in \(x\), while \(C\)
moves it to \(y\). In \(y\), only \(B\) is available, and it
returns the process to \(x\). Let \(\gamma=1/2\), with deterministic rewards
\(
r_A(x)=1,\ r_B(x)=r_C(x)=-1,\ \text{and} \  r_B(y)=1.
\)
Think of \(B\) as a fallback option that is costly in the regular state \(x\)
but useful in the exceptional state \(y\).
Ordinary MVE permits Alice to rely on this fallback even in the regular
state. For example, the valuations
\(
v(A)=-3,\ v(B)=-2,\ \text{and} \ v(C)=-3
\)
form a strict MVE. Alice chooses \(B\) in both states, the invariant
distribution puts all mass on \(x\), and the only required consistency
equation is
\(
v(B)=-1+\tfrac12v(B)=-2.
\)
Classes \(A\) and \(C\) have zero stationary frequency, so ordinary
MVE consistency leaves Alice's pessimism about these alternatives
unrestricted.\footnote{The same inefficient policy is supported by
\((-2,-2,-2)\), with Alice choosing \(B\) among tied classes,
even when valuations are restricted to \([-2,2]^3\).}
Least-rarity consistency rules out this MVE. Class \(A\) is available
only in \(x\), so its rare observations require
\(
v(A)=1+\tfrac12v(B)=0>v(B).
\)
Alice's pessimism about \(A\) cannot be sustained by what she observes
when she occasionally chooses it.

The unique LSMVE instead has valuations
\(
v(A)=2,\ v(B)=0,\ \text{and} \ v(C)=-1.
\)
Alice chooses \(A\) in \(x\), the invariant distribution is concentrated
on \(x\), and \(v(A)=1+\tfrac12v(A)=2\).
Although classes \(B\) and \(C\) have zero stationary frequency,
their rare observations discipline their valuations.
Entering \(y\) requires choosing \(C\) with valuation loss three,
so \(I(x;\vvec)=0\) and \(I(y;\vvec)=3\). Class \(B\) has
loss two in \(x\) and zero in \(y\), but
\(\mathcal R_B(x;\vvec)=2<3=\mathcal R_B(y;\vvec).
\)
Conditional on observing \(B\), Alice's experience therefore
concentrates on \(x\). Least-rarity consistency requires
\(
v(B)=r_B(x)+\gamma v(A)=-1+\tfrac12(2)=0.
\)
The dynamic payoff \(r_B(y)+\gamma v(A)=2\) in \(y\) receives vanishing
conditional weight, even though \(B\) is chosen with certainty there.
Occasionally choosing the fallback in the regular state generates more frequent
observations than always choosing it in the exceptional state. Since class
\(C\) is available only in \(x\), its valuation must satisfy
\(
v(C)=r_C(x)+\gamma v(B)=-1+\tfrac12(0)=-1.
\)
This LSMVE implements the Bellman-optimal policy, which chooses \(A\)
in \(x\) and \(B\) in \(y\), earning a discounted payoff of two
from either state. Its valuations nevertheless remain misspecified. The refinement eliminates the
inefficient MVE and recovers optimal behavior even though Alice continues
to undervalue the opportunity to visit \(y\).
Appendix~\ref{app:fallback-example} verifies uniqueness of the LSMVE
and the Bellman comparison.

More generally, the conditional state distribution when class \(s\)
is selected is
\begin{equation*}
\zeta_s^\beta(x;\vvec)
:=\frac{\mu_x^\beta(\vvec)
\,\sigma^\beta(s\mid\mathcal S(x);\vvec)}
{D_s^\beta(\vvec)},\qquad x\in X_s.
\end{equation*}
Only states minimizing total rarity can retain positive conditional
weight as sensitivity increases. When state-rarity costs are zero
throughout \(X_s\), these minimizing states are precisely the
closest-loss states.
To express the resulting valuation restriction, average the expected
dynamic payoff over the fixed implementation of a class:
\begin{equation*}
H_s^\infty(x;\vvec)
:=\sum_{a\in A_s(x)}\Upsilon(a\mid x,s)H_a^\infty(x;\vvec),
\qquad x\in X_s.
\end{equation*}
Here \(\Upsilon(a\mid x,s)=1/|A_s(x)|\) under uniform within-class
selection, with the same expression applying to the general fixed
implementation rule described in the model.

\begin{definition}[Least-rarity consistency]
\label{def:least-rarity-consistency}
An MVE \((\vvec,\sigma,\mu)\) satisfies least-rarity
consistency if, for every class \(s\) with \(D_s(\sigma,\mu)=0\),
\begin{equation}
v(s)\in\operatorname{co}
\{H_s^\infty(x;\vvec):x\in T_s(\vvec)\}.
\label{eq:least-rarity-consistency}
\end{equation}
\end{definition}

Thus, the valuation of a zero-stationary-frequency class must be a convex
combination of its expected dynamic payoffs in the states where observing
it has the smallest total rarity. If \(T_s(\vvec)=\{x_s\}\), the
restriction becomes \(v(s)=H_s^\infty(x_s;\vvec)\). With several
minimizing states, their common exponential rate identifies the
observations that can matter, while their relative weights depend on
finer features of the sampling process.

\begin{lemma}[Least-rarity refinement]
\label{lem:least-rarity-refinement}
Under Assumption~\ref{ass:communication}, for any
\(\beta_n\to\infty\) and \(\vvec^n\to\vvec\),
\[
-\frac{1}{\beta_n}\log\mu_x^{\beta_n}(\vvec^n)
\longrightarrow I(x;\vvec),\qquad x\in X,
\]
and, for every class \(s\),
\[
\sum_{x\in X_s\setminus T_s(\vvec)}
\zeta_s^{\beta_n}(x;\vvec^n)\longrightarrow0.
\]
Every LSMVE can be supported by an MVE satisfying least-rarity consistency.\footnote{The converse can fail even when every similarity class has positive stationary frequency in an MVE if the latter admits multiple invariant distributions. Least-rarity consistency then holds automatically, but the MVE valuation may require a mixture of recurrent classes that rare transitions never select as exploration vanishes.}
\end{lemma}

The proof is in Appendix~\ref{app:least-rarity}. We next give conditions
under which the least-rare observations determine whether a strict MVE
is an LSMVE.

\begin{definition}[Strict MVE]
\label{def:strict-mve}
An MVE valuation \(\vvec^*\) is strict if every feasible
class menu has a unique valuation-maximizing class.
\end{definition}

We write
\(
\varphi(x):=\argmax_{s\in\mathcal S(x)}v^*(s)
\)
for the resulting pure class choice in state \(x\). Together with the within-class selection rule, \(\varphi\) induces
the transition matrix
\begin{equation*}
P^\varphi(y\mid x)
:=\sum_{a\in A_{\varphi(x)}(x)}
\Upsilon(a\mid x,\varphi(x))P_a(y\mid x).
\end{equation*}
When this matrix has a unique invariant distribution \(\mu^\varphi\), let
\begin{equation*}
\begin{gathered}
C:=\{x:\mu_x^\varphi>0\},\qquad
D_s^\varphi:=\sum_{x:\varphi(x)=s}\mu_x^\varphi,\\
\mathcal S^+:=\{s:D_s^\varphi>0\},\qquad
\mathcal S^0:=\{s:D_s^\varphi=0\}.
\end{gathered}
\end{equation*}
The set \(C\) is the recurrent class of the greedy chain. A class belongs to \(\mathcal S^0\) if it is never selected in recurrent
states; it may still be selected in transient states, as class \(B\)
is in the example above.
The following condition makes the limiting assessment of each
zero-frequency class well determined.

\begin{assumption}[Least-rare observations]
\label{ass:least-rare-observations}
Fix a strict MVE valuation vector \(\vvec^*\). For every zero-frequency class \(s\in\mathcal S^0\), the set \(T_s^*:=T_s(\vvec^*)\)
satisfies at least one of the following conditions.
\begin{enumerate}
\item[(i)] \(T_s^*\) contains a single state.
\item[(ii)] The states in \(T_s^*\) are all in the recurrent class \(C\). Across these states, either \(s\) gives the same expected dynamic payoff at \(\vvec^*\), or the same class \(w_s\in\mathcal S^+\) uniquely maximizes valuation.
\end{enumerate}
\end{assumption}

With a single least-rare state, Alice's trials of \(s\) concentrate
there, even if the state is transient. With several recurrent least-rare
states, the proportions in which Alice samples them are immaterial if
\(s\) gives the same expected dynamic payoff in each. Immediate rewards
can differ if continuation opportunities offset the difference.
When the same class ranks first in all these recurrent states, the
expected dynamic payoffs can differ. The logit odds of
trying \(s\) in place of the common winner are identical across these
states, even if the other options differ. As exploration vanishes,
Alice's trials of \(s\) therefore sample these states in proportion to
how often her usual choices take her to each.

\begin{theorem}[Characterization and local stability of strict LSMVE]
\label{thm:strict-lsmve}
Let \((\vvec^*,\varphi,\mu^\varphi)\) be a strict MVE whose
induced transition matrix has a unique invariant distribution. Suppose
Assumption~\ref{ass:least-rare-observations} holds.
\begin{enumerate}
\item[(i)] \(\vvec^*\) is an LSMVE if and only if it satisfies
least-rarity consistency and, for every \(s\in\mathcal S^0\) whose
least-rare states are all recurrent and share a winning class \(w_s\in\mathcal S^+\),
\begin{equation}
v^*(s)=
\frac{\sum_{x\in T_s^*}\mu_x^\varphi H_s^\infty(x;\vvec^*)}
     {\sum_{x\in T_s^*}\mu_x^\varphi}.
\label{eq:common-winner-valuation}
\end{equation}
\item[(ii)] Whenever these conditions hold, there exist a neighborhood
\(U\) of \(\vvec^*\) and \(\widehat\beta<\infty\) such that,
for every finite \(\beta\ge\widehat\beta\), \(U\) contains
exactly one SMVE valuation \(\vvec^\beta\) with
\(
\|\vvec^\beta-\vvec^*\|_\infty=O(\beta^{-1}).
\)
The corresponding equilibrium
\(\bigl(\vvec^\beta,D^\beta(\vvec^\beta)\bigr)\) is locally
exponentially stable under~\eqref{eq:joint-mean-field}.
\end{enumerate}
\end{theorem}

Appendix~\ref{app:strict-lsmve} provides the proof. Additionally, when all menus contain the same number of classes, Appendix~\ref{app:equal-menu-size} shows the equal-dynamic-payoff alternative in Assumption~\ref{ass:least-rare-observations}(ii) also allows transient least-rare states.
Several states, including transient ones, can minimize the total rarity of observing a class.
Even when the class yields different expected dynamic payoffs across them, Appendix~\ref{app:proportional-leading-coefficients} shows that Theorem~\ref{thm:strict-lsmve} still applies if small changes in Alice's valuations leave each state's limiting share of those observations unchanged.
Ordinary MVE consistency determines valuations for classes selected with positive stationary frequency. For a zero-frequency class, the theorem identifies its valuation with either the expected dynamic payoff of a least-rare observation or the stationary weights with which Alice averages several such dynamic payoffs. The proof combines concentration of experience with discounted continuation. Near a strict valuation, the maximizing class in each state remains unchanged. Positive-frequency classes therefore sample approximately the same recurrent states with approximately fixed relative frequencies. For a zero-frequency class with a unique minimizing state, conditional experience concentrates on that state. When several recurrent states minimize total rarity, their expected dynamic payoffs either agree at the candidate or enter with limiting weights fixed by the common winner. These observations yield
\begin{equation*}
\|G^\beta(\vvec)-\vvec^*\|_\infty
\le\gamma\|\vvec-\vvec^*\|_\infty+\frac{K_0}{\beta}
\end{equation*}
on a fixed neighborhood, for a constant \(K_0\). The
\(O(\beta^{-1})\) term accounts for the difference between centered
LogSumExp and the maximizing continuation valuation. Since \(\gamma<1\),
the inequality places nearby fixed points in a ball of radius
\(O(\beta^{-1})\) and supplies existence.

For uniqueness and stability, the proof separates positive-frequency
and zero-frequency valuations. On recurrent states, the greedy winners
belong to the first group. Perturbations to the second group consequently
have vanishing effects on recurrent choices at high sensitivity.
Recurrence of tied minimizing states also controls how their conditional
weights respond to these perturbations. The resulting derivative has
contracting diagonal blocks, with the remaining feedback controlled by
a weighted norm. This gives local contraction of the consistency map
and local exponential stability of its fixed point. The harmonic
dynamics inherit that stability through the equilibrium Jacobian
established above.
As a useful special case, if every class has positive stationary
selection frequency under the strict greedy policy, the additional
consistency and minimizing-observation conditions are vacuous. Every
such strict MVE with a unique invariant distribution is therefore
approached by a locally unique, locally exponentially stable family
of SMVE. %

\subsection{Global Convergence under the Stationary-Payoff Envelope}
\label{sec:common-menu-convergence}

We next identify a benchmark in which learning converges despite endogenous
feedback between choice and experience. Suppose that every objective state
offers the same class menu: \(\mathcal S(x)=\mathcal S \) for every \(x\in X. \)
Alice then assigns the same choice probability to a class wherever she
encounters it. Her choices can nevertheless change the distribution of
objective states and, consequently, the rewards entering each class's
valuation. With a common menu, write
\(\sigma_s:=\sigma(s\mid\mathcal S)\) and
\(\sigma=(\sigma_s)_{s\in\mathcal S}\) for the class-choice vector.
For a fixed \(\sigma\in\operatorname{ri}\Delta(\mathcal S)\), let
\(\mu(\sigma)\) denote the invariant distribution induced by selecting class
\(s\) with probability \(\sigma_s\) in every state, using the fixed within-class
selection rule. Write \(\bar\pi_s(x)\) for the expected instantaneous reward
conditional on selecting class \(s\) in state \(x\), and define
\begin{equation*}
g_s(\sigma):=\sum_{x\in X}\mu_x(\sigma)\bar\pi_s(x),
\qquad
R(\sigma):=\sum_{s\in\mathcal S}\sigma_sg_s(\sigma).
\end{equation*}
Thus, \(g_s(\sigma)\) is the stationary expected instantaneous reward from class
\(s\), and \(R(\sigma)\) is the stationary average reward generated by the choice
vector \(\sigma\), with both incorporating the effect of choices on the invariant distribution of states. Since class choice probabilities are independent of the state,
\(
D_s^\beta(\vvec)= \sigma_s^\beta(\vvec).
\)
The common menu also makes the
continuation assessment identical across states, giving
\begin{equation}
G_s^\beta(\vvec)
=g_s\!\left(\sigma^\beta(\vvec)\right)
+\gamma W_\beta(\mathcal S;\vvec).
\label{eq:common-menu-dynamic-payoff}
\end{equation}

The condition below aligns mean payoff differences with changes
in stationary average reward.

\begin{assumption}[Stationary-payoff envelope]
\label{ass:stationary-payoff-envelope}
For every \(\sigma\in\operatorname{ri}\Delta(\mathcal S)\) and every reallocation
\(h\in\mathbb R^{\mathcal S}\) satisfying \(\sum_s h_s=0\),
\begin{equation}
\mathrm DR(\sigma)[h]=\sum_s h_s g_s(\sigma).
\label{eq:stationary-payoff-envelope}
\end{equation}
\end{assumption}

Under this condition, a marginal reallocation of choice probability from
class \(j\) to class \(s\) changes stationary average reward by
\(g_s(\sigma)-g_j(\sigma)\). In general, such a reallocation also changes the invariant state
distribution and hence the experienced payoff of every class. The envelope
condition requires these additional indirect effects to cancel in the aggregate:
\(
\sum_s \sigma_s\,\mathrm Dg_s(\sigma)[h]=0.
\)
Individual class payoffs can still respond substantially to changes in choice behavior. The restriction concerns their combined contribution to the change in stationary reward. It ensures experienced mean payoff differences give the correct marginal comparison for changing long-run average reward.

\begin{theorem}[]
\label{thm:common-menu-convergence}
Suppose each class is available in every state and
Assumption~\ref{ass:stationary-payoff-envelope} holds. Under
Assumptions~\ref{ass:reward-moments} and~\ref{ass:communication}, fix
\(\beta\in[0,\infty)\) and \(\gamma\in[0,1)\). Every solution of the
harmonic joint dynamics~\eqref{eq:joint-mean-field}, starting from
\(
\vvec(0)\in\mathbb R^{\mathcal S},\
\mathbf p(0)\in\operatorname{ri}\Delta(\mathcal S),
\)
converges to \(\bigl(\vvec^*,\sigma^\beta(\vvec^*)\bigr)\) for some SMVE valuation \(\vvec^*\in\mathcal V(\beta)\). From every initial state and admissible prior, discrete-time learning converges almost surely to one such joint equilibrium.
\end{theorem}

The proof uses a potential defined on valuations. For \(\beta>0\), the envelope condition yields a function
\(\Phi_\beta\) satisfying
\begin{equation}
\frac{\partial\Phi_\beta(\vvec)}{\partial v(s)}
=\beta e^{\beta v(s)}\bigl[G_s^\beta(\vvec)-v(s)\bigr].
\label{eq:common-menu-potential-gradient}
\end{equation}
Consequently, along the harmonic dynamics,
\begin{equation*}
\frac{\mathrm d}{\mathrm dt}\Phi_\beta(\vvec(t))
=\beta\sum_s e^{\beta v(s)}
\frac{\sigma_s^\beta(\vvec)}{p_s}
\bigl[G_s^\beta(\vvec)-v(s)\bigr]^2\ge0.
\end{equation*}
Historical frequencies affect the speed of adjustment. The potential rises
whenever a class valuation differs from its expected dynamic payoff. Once
all these errors vanish, valuations stay fixed and any gap between
historical and current choice frequencies shrinks exponentially. At such a
point in an invariant limit set the gap must already be zero, since its
magnitude would otherwise exceed one far enough back along a trajectory
in the set. Appendix~\ref{app:common-menu-convergence} shows that the
potential confines the connected limit set of each ODE trajectory to the
finitely many joint equilibria of Theorem~\ref{thm:equilibrium-structure}(i).
The continuous-time approximation gives the same restriction almost surely
for discrete learning. In both cases the limit set consists of one equilibrium.
Initial assessments and experience can select different stable equilibria,
as the following example illustrates. Its calculations are in
Appendix~\ref{app:common-example}.

\textbf{Example: Continuity benefits and maintenance.}
Alice repeatedly chooses between two production methods, \(A\) and \(B\).
The objective state \((i,j)\in\{A,B\}^2\) records the methods used in the
preceding two periods. Choosing \(s\) moves the state to \((j,s)\) deterministically and yields an expected reward
\begin{equation}
r_s(i,j)=\lambda\mathbf1\{s=j\}
-\frac{\lambda}{2}\mathbf1\{i=j\}
+\varepsilon\mathbf1\{s=A\},\qquad 0<\varepsilon<\lambda.
\label{eq:continuity-maintenance-reward}
\end{equation}
Repeating yesterday's method provides a continuity benefit \(\lambda\). If
the preceding two choices used the same method, a deferred maintenance
charge \(\lambda/2\) comes due, whichever method Alice chooses today. Alice
earns an additional \(\varepsilon\) whenever she uses \(A\).
With the correct representation, Alice keeps using \(A\) after \(A\).
After \(B\), switching permanently to \(A\) sacrifices today's continuity
benefit but saves next period's maintenance charge. Its net cost is
\(\lambda(1-\gamma/2)\), while the permanent stream of bonuses is worth
\(\varepsilon/(1-\gamma)\). Thus the unique Bellman-optimal policy repeats
yesterday's method when \(\gamma<\gamma^\star:=(3-\sqrt{1+8\varepsilon/\lambda})/2\) and chooses \(A\) in every state when \(\gamma>\gamma^\star\). At equality, Alice is indifferent about when to switch from \(B\) to permanent use of \(A\).
Now suppose Alice pools all experiences with a method into one valuation, so both classes are
available in every state.
Under a fixed choice vector \(\sigma=(\sigma_A,\sigma_B)\), the invariant distribution of
the two preceding choices is \(\mu_{ij}(\sigma)=\sigma_i\sigma_j\). Hence, 
\begin{equation}
\begin{aligned}
g_s(\sigma)&=\lambda \sigma_s-\frac{\lambda}{2}(\sigma_A^2+\sigma_B^2)
+\varepsilon\mathbf1\{s=A\},\\
R(\sigma)&=\frac{\lambda}{2}(\sigma_A^2+\sigma_B^2)+\varepsilon\sigma_A.
\end{aligned}
\label{eq:continuity-maintenance-payoffs}
\end{equation}
For every tangent direction \(h\),
\(
\mathrm DR(\sigma)[h]=\lambda\sum_s \sigma_sh_s+\varepsilon h_A
=\sum_s g_s(\sigma)h_s,
\)
so the envelope condition holds.
At an SMVE, the common continuation term cancels from the valuation
difference. Writing \(d=v(A)-v(B)\), equilibrium therefore requires
\(
d=\varepsilon+\lambda\tanh\!\left(\dfrac{\beta d}{2}\right).
\)

\begin{figure}[htbp]
\centering
\includegraphics[width=\textwidth]{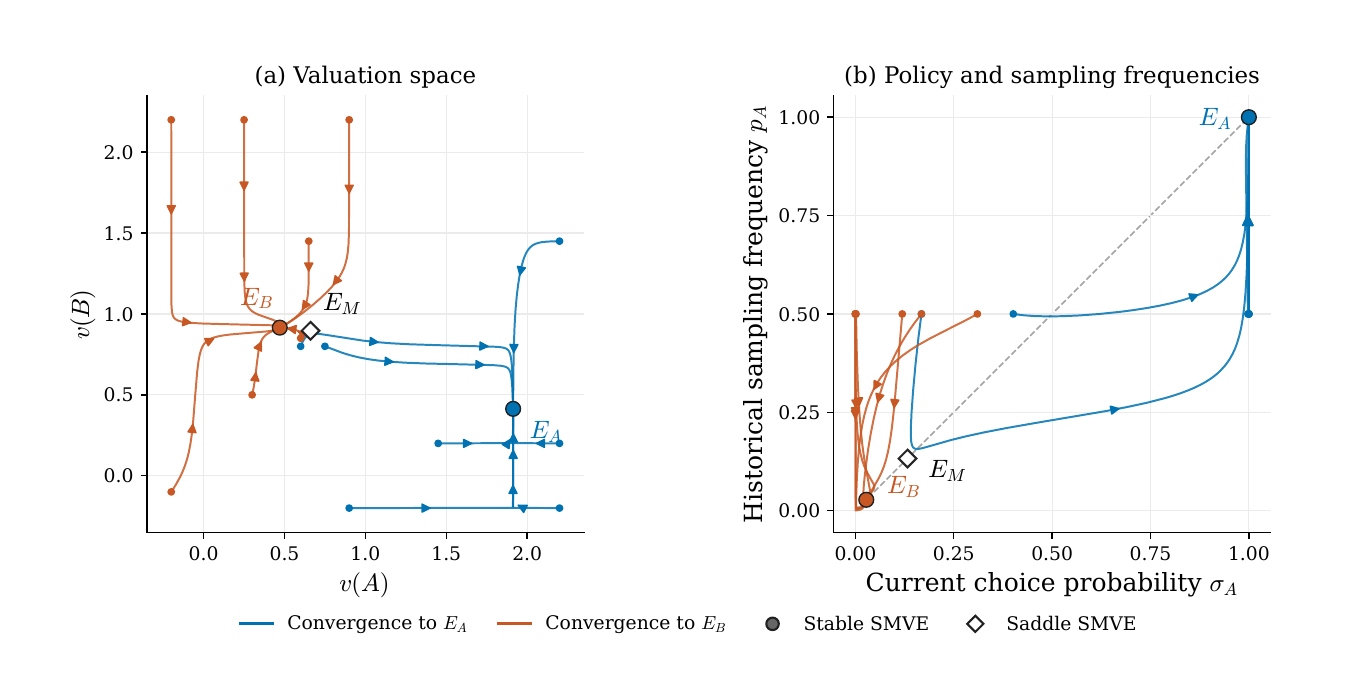}
\caption{Projected harmonic trajectories for \(\lambda=1\),
\(\varepsilon=\gamma=1/2\), and \(\beta=8\), with \(p_A(0)=1/2\).
Large circles mark stable SMVE and the diamond marks the saddle.
Small dots mark initial conditions and arrows show learning time.
The dashed diagonal in panel (b) is \(p_A=\sigma_A\).}
\label{fig:continuity-maintenance-phase}
\end{figure}

At sufficiently high finite sensitivity there are exactly three SMVE.
The two outer equilibria favor opposite methods and are locally exponentially
stable under harmonic learning, while the intervening equilibrium is a saddle.
As \(\beta\to\infty\), the valuation gap tends to
\(\lambda+\varepsilon\) on the branch favoring \(A\) and to
\(\varepsilon-\lambda\) on the branch favoring \(B\).
This gives two strict LSMVE for every \(\gamma<1\), one in which Alice
always uses \(A\) and one in which she always uses \(B\).
The intervening branch approaches a mixed LSMVE with
\(\sigma_A=(1-\varepsilon/\lambda)/2\).
A preference for a method increases how often it was used yesterday, making
its continuity benefit more likely to be realized. This reinforces the
preference and can sustain either of two long-run patterns of behavior.
When Alice usually uses \(B\), her occasional trials of \(A\) give up a
continuity benefit larger than its bonus. Those trials can keep her
assessment of \(A\) low even when she is patient enough that a permanent
switch would pay. At every finite sensitivity, Theorem~\ref{thm:common-menu-convergence}
gives convergence of every harmonic trajectory and almost-sure convergence
of discrete learning. When the three equilibria coexist, learning selects
one of the two outer equilibria almost surely, and each is selected
with positive probability from every prior
(Theorem~\ref{thm:smve-selection}). Figure~\ref{fig:continuity-maintenance-phase} illustrates these
dynamics at \(\lambda=1\), \(\varepsilon=1/2\), \(\gamma=1/2\), and
\(\beta=8\). Here \(\gamma^\star\approx0.382\), so the Bellman policy
chooses \(A\) everywhere, while either method can be favored at an
attracting equilibrium.

Appendix~\ref{app:varying-menu-convergence} extends the theorem to varying
class menus, including asymmetric coarse representations, under an additional
balance condition on conditional menu exposure. That condition fixes the mix of current and
subsequent menus associated with each selected class while allowing the
composition of objective states within those menus to respond to behavior.

\subsection{Self-Correcting Feedback and Global Convergence}
\label{sec:self-correcting-feedback}

We next identify a condition under which the feedback between choice and
experience leads to a unique long-run outcome. When a competing class becomes
more attractive, it changes the observations entering a class's assessment.
If the observations displaced are relatively unfavorable, the remaining
observations improve that class's valuation. This response counteracts its
initial loss of relative attractiveness. In an MDP, such changes in experience
arise both from competition within menus and from changes in the invariant distribution of objective states.
Fix a sensitivity \(\beta\in[0,\infty)\). Let
\begin{equation*}
\eta_s^{\vvec}(x,a)
:=\frac{\mu_x^\beta(\vvec)\nu^\beta(a\mid x;\vvec)}
{D_s^\beta(\vvec)},
\qquad \rho(x,a)=s,
\end{equation*}
denote the distribution of stationary observations conditional on selecting
class \(s\). Averaging the expected
dynamic payoffs \(H_a^\beta(x;\vvec)\) under \(\eta_s^{\vvec}\)
gives \(G_s^\beta(\vvec)\). We write
\(
\sigma_s(x;\vvec):=\sigma^\beta(s\mid\mathcal S(x);\vvec),
\)
with \(\sigma_s(x;\vvec)=0\) when \(s\notin\mathcal S(x)\).
For another class \(j\ne s\), define the displacement measure
\begin{equation*}
\psi_j(x;\vvec)
:=
\beta\sigma_j(x;\vvec)
-\frac{\partial\log\mu_x^\beta(\vvec)}{\partial v(j)}.
\end{equation*}
This quantity measures the marginal proportional reduction in the stationary
frequency of an observation assigned to \(s\) when \(v(j)\) increases.
Its first term captures crowding within the current menu: stronger competition
from \(j\) reduces selection of \(s\) more sharply in menus where \(j\) already has a high choice probability. Its second term accounts for the accompanying marginal change in state visitation. Increased visitation can offset crowding, while reduced
visitation reinforces it.

Differentiating the conditional expected dynamic payoff gives
\begin{equation}
\begin{aligned}
\frac{\partial G_s^\beta(\vvec)}{\partial v(j)}
={}&\gamma\,\mathbb E_{\eta_s^{\vvec}}
\left[\sum_yP_a(y\mid x)\sigma_j(y;\vvec)\right]
-\operatorname{Cov}_{\eta_s^{\vvec}}
\left(H_a^\beta(x;\vvec),\psi_j(x;\vvec)\right).
\end{aligned}
\label{eq:dynamic-payoff-covariance}
\end{equation}
The first term is the direct effect on continuation assessments. Raising
\(v(j)\) increases the assessed value of subsequent menus containing \(j\).
The covariance term records how the composition of observations changes.
A nonpositive covariance means that observations whose stationary frequency
falls more sharply have weakly lower dynamic payoffs on average. Their reduced
representation improves the assessment of class \(s\). We call this restriction \emph{self-correcting feedback}. With no continuation payoff and a stationary state distribution independent of valuations, this reduces to the bandit payoff–crowding covariance condition of \citet{JehielSatpathy2026}.

\begin{theorem}[Global convergence under self-correcting feedback]
\label{thm:self-correcting-convergence}
Under Assumptions~\ref{ass:reward-moments} and~\ref{ass:communication},
fix \(\beta\in[0,\infty)\) and \(\gamma\in[0,1)\). Suppose that, for every
valuation vector \(\vvec\) in the payoff box \(K\) and every pair of
distinct classes \(s,j\),
\begin{equation}
\operatorname{Cov}_{\eta_s^{\vvec}}
\left(H_a^\beta(x;\vvec),\psi_j(x;\vvec)\right)\le0.
\label{eq:self-correcting-covariance}
\end{equation}
Then there is a unique SMVE valuation \(\vvec^\beta\). Its joint equilibrium
\(
\left(\vvec^\beta,D^\beta(\vvec^\beta)\right)
\)
is globally asymptotically stable under the harmonic
dynamics~\eqref{eq:joint-mean-field}, from arbitrary finite initial valuations
and positive initial sampling frequencies. The stochastic recursion converges almost surely to this equilibrium.
\end{theorem}

The covariance condition makes a rise in a rival's valuation weakly improve
a class's expected dynamic payoff. Equation~\eqref{eq:dynamic-payoff-covariance}
shows that both the change in observation composition and the direct
continuation effect contribute to this response. Discounting then supplies
the restoring force needed for convergence.
To see this, adding the same constant to every valuation preserves choices
and the invariant state distribution, while increasing every continuation
assessment by that constant. Hence,
\(
G^\beta(\vvec+c\mathbf1)=G^\beta(\vvec)+\gamma c\mathbf1.
\)
For the normalized prediction-error drift \(F(\vvec)=G^\beta(\vvec)-\vvec\),
it follows that
\begin{equation*}
\frac{\partial F_s}{\partial v(s)}
=-(1-\gamma)
-\sum_{j\ne s}\frac{\partial G_s^\beta}{\partial v(j)}.
\end{equation*}
Under~\eqref{eq:self-correcting-covariance}, the cross partial derivatives are
nonnegative on \(K\). The restoring own-valuation effect exceeds their
combined strength by \(1-\gamma\). Whenever valuations lie in \(K\)
and differ from equilibrium, a class with the largest absolute valuation
error therefore moves toward equilibrium. The harmonic adjustment factors
\(D_s^\beta(\vvec)/p_s\) preserve this direction. Even from an initial
valuation outside \(K\), all limiting valuations lie in the box. If the
largest error on a limit set were positive, the class attaining it would
have been farther from equilibrium a moment earlier on the ODE trajectory
through that point. Thus valuations converge to the unique SMVE, and the
frequency equation makes historical frequencies converge to those of its
policy. Appendix~\ref{app:self-correcting-convergence} applies this
argument to the joint ODE and, by the continuous-time approximation,
almost surely to discrete learning.

Moreover, if~\eqref{eq:self-correcting-covariance} holds for every sufficiently large
\(\beta\), vanishing exploration selects a unique LSMVE even when the MVE set contains a continuum. There is then a single branch at high
sensitivity in Theorem~\ref{thm:equilibrium-structure}(iii), and its limit
is the unique LSMVE.

\textbf{Example: Repetition fatigue under an asymmetric representation.}
Alice chooses between a standard method and a method adapted to the current
task. Tasks have two contexts, each drawn independently with probability
\(1/2\). She pools the standard method across contexts into class \(A\),
while keeping separate valuations \(B\) and \(C\) for the adapted method in
contexts 1 and 2. The class menus are therefore
\(
\omega_1=\{A,B\},\) and \( \omega_2=\{A,C\}.
\)
The objective state \((c,i)\in\{1,2\}\times\{A,B,C\}\) records the current
context \(c\) and the routine \(i\) used in the preceding period. Selecting
routine \(s\in\omega_c\) yields
\begin{equation}
r_s(c,i)=b-\lambda\mathbf1\{i=s\},
\qquad b\in\mathbb R,\quad\lambda>0,
\label{eq:fatigue-reward}
\end{equation}
and moves the state to \((c',s)\), where the next context is independently
drawn. Repeating a routine incurs a temporary fatigue cost. The standard
routine is the same across contexts, whereas the adapted method uses a
different routine in each context. Alice's representation pools observations
across fatigue states, and additionally pools the standard method across
contexts.

\begin{figure}[htbp]
\centering
\includegraphics[width=0.9\textwidth]{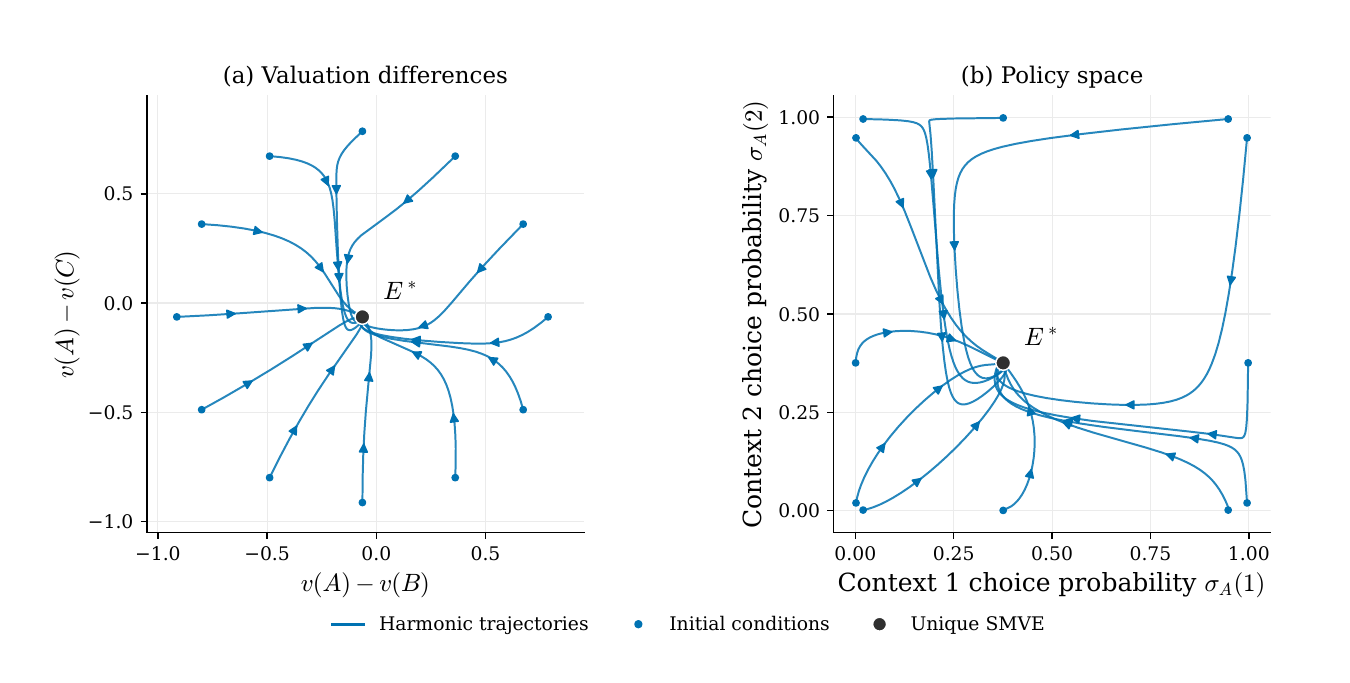}
\caption{Harmonic convergence to the unique SMVE for \(b=\lambda=1\),
\(\gamma=1/2\), and \(\beta=8\), with \(p_s(0)=1/3\).
Both panels project the same trajectories onto valuation differences and
context-specific choice probabilities; arrows indicate learning time.
At equilibrium, \(\sigma_A(1)=\sigma_A(2)\simeq0.376\).}
\label{fig:asymmetric-fatigue-phase}
\end{figure}

For frozen valuations, write \(\sigma_s(c)\) for the probability of choosing
\(s\) in context \(c\), taking it to be zero when unavailable.
Suppressing sensitivity superscripts, the stationary frequencies and state
distribution are
\begin{equation}
D_s(\vvec)=\frac12\sum_{c=1}^2\sigma_s(c),
\qquad
\mu(c,i;\vvec)=\frac12D_i(\vvec).
\label{eq:fatigue-stationary-law}
\end{equation}
Thus, Alice's choices determine how frequently each routine was used
yesterday and how often its fatigue cost is encountered. Conditional on
selecting \(s\), the previous routine has distribution \(D(\vvec)\).
Consequently,
\begin{equation}
\begin{aligned}
G_s^\beta(\vvec)
&=b-\lambda D_s(\vvec)+\gamma\overline W_\beta(\vvec),\\
\overline W_\beta(\vvec)
&:=\frac12\sum_{c=1}^2W_\beta(\omega_c;\vvec).
\end{aligned}
\label{eq:fatigue-dynamic-payoff}
\end{equation}
Greater use of a routine lowers its experienced payoff by making repetition
more likely.
In this example, the covariance condition has the explicit form
\begin{equation}
\begin{aligned}
\operatorname{Cov}_{\eta_s^{\vvec}}(H^\beta,\psi_j)
&=\lambda\frac{\partial D_s(\vvec)}{\partial v(j)}\\
&=-\frac{\lambda\beta}{2}
\sum_{c=1}^2\sigma_s(c)\sigma_j(c)\le0,
\qquad j\ne s.
\end{aligned}
\label{eq:fatigue-covariance}
\end{equation}
Theorem~\ref{thm:self-correcting-convergence} therefore gives convergence
to a unique SMVE at every finite sensitivity and every discount factor
below one. Figure~\ref{fig:asymmetric-fatigue-phase} illustrates this
convergence at \(\beta=8\).
The equilibrium also illustrates how corrective feedback can sustain limiting
indifference. Symmetry and uniqueness imply \(v(B)=v(C)\).
Let \(d=v(A)-v(B)\), and write \(\sigma_A\) for the probability of choosing
\(A\) in either context. Equilibrium requires
\(
D_A=\sigma_A,\) and \( D_B=D_C=\dfrac{1-\sigma_A}{2},
\)
and
\begin{equation}
d=\frac{\lambda}{2}(1-3\sigma_A),
\qquad
\sigma_A=\frac{1}{1+\exp(-\beta d)}.
\label{eq:fatigue-equilibrium-gap}
\end{equation}
For every \(\beta>0\), the unique solution satisfies
\(1/3<\sigma_A<1/2\). The standard routine has a lower valuation than
either adapted routine, but its availability in both contexts makes its
unconditional use more frequent. It consequently experiences more fatigue.
As \(\beta\to\infty\),
\begin{equation}
\begin{aligned}
D_A,D_B,D_C&\longrightarrow\frac13,\\
v(A),v(B),v(C)&\longrightarrow\frac{b-\lambda/3}{1-\gamma}.
\end{aligned}
\label{eq:fatigue-high-sensitivity-limit}
\end{equation}
Alice becomes indifferent among the three classes, while continuing to choose
\(A\) with probability \(1/3\) and the available adapted routine with
probability \(2/3\) in each context. This mixing balances the frequency of
repetition across routines and equalizes their experienced payoffs. Learning
thus has a unique long-run outcome at each finite sensitivity, and its
high-sensitivity limit combines indifference with persistent, asymmetric
mixing. Appendix~\ref{app:asymmetric-fatigue} verifies the example's
assumptions and derives these equilibrium and limiting claims.

\subsubsection{Indifference and Mixing at High Sensitivity}
\label{sec:high-sensitivity-mixing}

In the fatigue example, a routine that Alice uses infrequently earns a
higher reward because it is seldom repeated. More generally, if Alice
almost stopped choosing her lowest-ranked class when other classes were
available, how would its reward compare with her overall average? To make this comparison, take any vector of positive class weights \(w\)
and let \(\sigma^w(s\mid\omega)=w_s/\sum_{j\in\omega}w_j\) for \(s\in\omega\).
Under the stationary law induced by this policy and the fixed within-class
selection rule, write \(g_s(w):=\mathbb E_w[r_{k+1}\mid s_k=s]\) for the
mean instantaneous reward from class \(s\), and \(R(w):=\mathbb E_w[r_{k+1}]\)
for Alice's overall mean reward. The stationary frequencies
\[
D_s(w):=\Pr_w(s_k=s),\qquad
C_s(w):=\Pr_w(s_k=s,\ |\omega_k|\ge2)
\]
give the probability of choosing \(s\) and the probability of choosing
it in a \emph{competitive menu}, one offering at least two classes. Recall that along every high-sensitivity SMVE branch of Theorem~\ref{thm:equilibrium-structure}(iii), the valuations, policy, and stationary state distribution converge as \(\beta\to\infty\).

\begin{proposition}[Full support in a competitive menu]
\label{prop:high-sensitivity-mixing}
Under Assumptions~\ref{ass:reward-moments} and~\ref{ass:communication},
fix \(\gamma\in[0,1)\). Suppose there is an \(\varepsilon>0\) such that, for every
\(w>0\) and every class \(i\) with \(w_i=\min_s w_s\),
\begin{equation}
C_i(w)<\varepsilon \quad\Longrightarrow\quad g_i(w)>R(w).
\label{eq:competitive-mixing-condition}
\end{equation}
In the limiting profile on each high-sensitivity SMVE branch, at least one
competitive menu occurs with positive stationary frequency and offers only
classes tied for the lowest valuation in \(\mathcal S\). Whenever Alice
faces that menu, she chooses each of its classes with probability at
least \(\varepsilon>0\).
\end{proposition}

To see why, fix \(\beta>0\) and take a lowest-valued class \(i\) at any
SMVE. With \(w_s=\exp(\beta v^\beta(s))\), valuation consistency gives
\begin{equation}
g_i(w)\le (1-\gamma)v^\beta(i)
\le (1-\gamma)\sum_s D_s(w)v^\beta(s)\le R(w).
\label{eq:lowest-class-reward-bound}
\end{equation}
The first inequality follows because every continuation menu is worth at
least \(v^\beta(i)\). For the last inequality, average valuation consistency
over all classes. Tomorrow's menu has the same stationary distribution as
today's, and the centered LogSumExp in each menu is at most the expected
valuation of Alice's choice there. Thus a lowest-valued class
earns at most the overall average in equilibrium. By
\eqref{eq:competitive-mixing-condition}, Alice must choose it in competitive
menus with frequency at least \(\varepsilon\). To sustain that frequency
as exploration vanishes, a lowest-valued class must still be chosen with
probability at least \(\varepsilon>0\) in some competitive menu that Alice
continues to visit. Every class in that menu is at least as likely
to be chosen. In the fatigue example every menu is competitive, so \(C_i(w)=D_i(w)\). A routine used with frequency below \(1/3\) earns more than the overall average, since \(g_i(w)=b-\lambda D_i(w)\) and \(R(w)=b-\lambda\sum_s D_s(w)^2\le b-\lambda/3\). Thus~\eqref{eq:competitive-mixing-condition} holds with \(\varepsilon=1/3\).

If self-correcting feedback~\eqref{eq:self-correcting-covariance} also
holds at every sufficiently large \(\beta<\infty\), there is a single
high-sensitivity SMVE branch. At each such fixed \(\beta\), every joint harmonic
trajectory converges to the unique SMVE, and discrete learning does so
almost surely from every initial state and admissible prior
(Theorem~\ref{thm:self-correcting-convergence}).
Appendix~\ref{app:high-sensitivity-mixing} proves the mixing result and
shows the following stronger observation: under self-correcting feedback, positive weights that equalize stationary mean rewards across classes suffice for full support in every feasible menu (Proposition~\ref{prop:high-sensitivity-full-support}).

\subsection{Instability and Cycling}
\label{sec:instability-cycling}

In the fatigue example, a routine that Alice uses more often becomes less
rewarding, drawing her back toward the equilibrium mix. We now consider a
market in which offering a product more often improves its profitability
but improves a rival's profitability even more. As the payoff advantage
passes from one product to the next, learning can cycle even though the
equilibrium is unique.

\textbf{Matching a changing market:}
Alice offers one of three products, \(0,1,2\), at each date. Market
state \(i\) means that demand currently favors product \(i\). Offering the
favored product earns \(2\), while offering either unfavored product earns \(-1\).
All three products are always available to offer. Alice keeps one valuation per
product, pooling its profits across market states. Demand persists until there is a fresh draw of the market's favored product,
uniform over all three products. The probability of a fresh draw depends
on what Alice offers. Take \(0<\delta<1/6\) and read indices modulo three.
\[
\begin{array}{lccc}
\text{Product offered in market }i & i & i+1 & i-1\\
\hline
\text{Probability of a fresh draw}
 & \tfrac12-\delta & \tfrac34+\tfrac{\delta}{2} & \tfrac14+\tfrac{\delta}{2}
\end{array}
\]
For a fixed choice vector \(\sigma\), let \(h_i(\sigma)\) denote this
probability of a fresh draw in market \(i\). Each market is equally likely to be drawn, but a market with a lower \(h_i(\sigma)\) lasts longer. Its stationary
share and the mean reward from offering product \(i\) are therefore
\begin{equation}
\mu_i(\sigma)=\frac{1/h_i(\sigma)}{\sum_j 1/h_j(\sigma)},\qquad
g_i(\sigma)=3\mu_i(\sigma)-1.
\label{eq:cycling-market-payoffs}
\end{equation}

Under uniform choice, the probability of a fresh draw is \(1/2\) in
every market. Suppose a small valuation lead makes Alice offer product
\(0\) more often, with \(1\) and \(2\) still offered equally often.
The extra offers of \(0\) make a fresh draw a little less likely when
demand favors \(0\), even less likely when demand favors \(1\), and
more likely when demand favors \(2\). Each product is still equally
likely to be favored at the next fresh draw. What changes is how long
demand lasts between draws. The share of dates on which buyers want
\(0\) rises, and the share on which they want \(1\) rises even more.

\begin{figure}[htbp]
\centering
\includegraphics[width=0.9\textwidth]{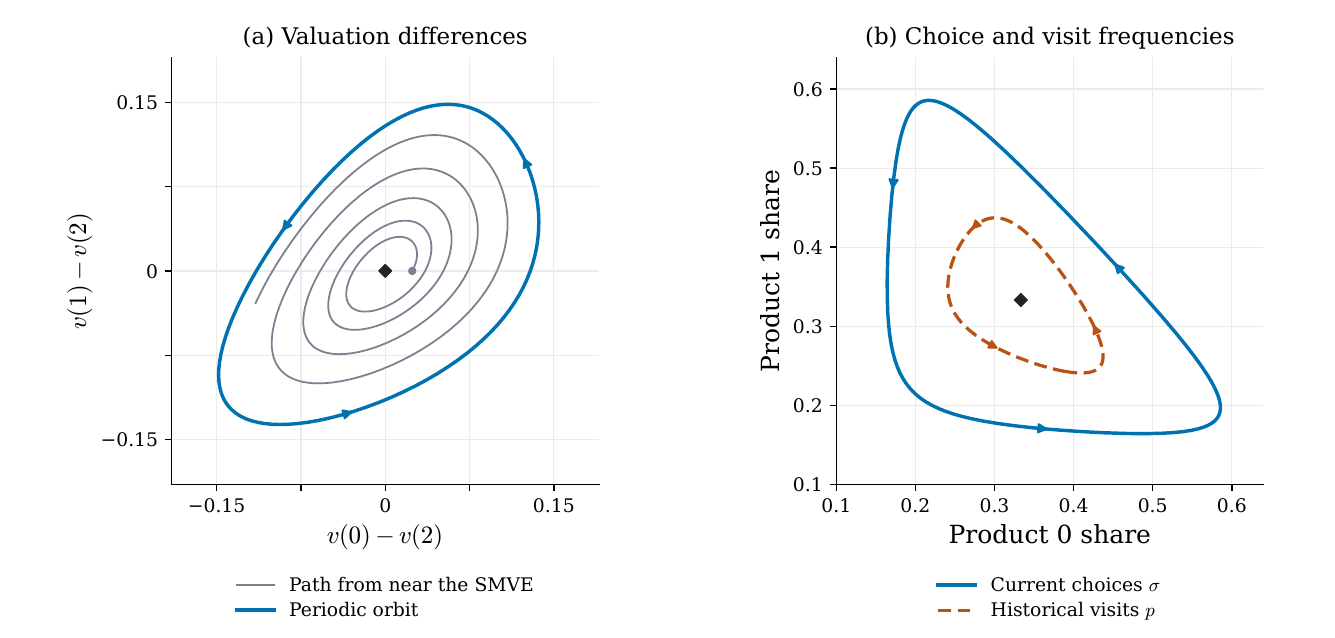}
\caption{Numerical trajectories of the joint harmonic dynamics at \(\delta=1/7\),
\(\beta=8\), and \(\gamma=1/2\). Diamonds mark the symmetric SMVE.}
\label{fig:market-cycling-phase}
\end{figure}

Since Alice uses the same choice probabilities in every market, her
occasional trials of \(1\) sample the same mix of demand as her more
frequent offers of \(0\). Product \(0\) now matches demand more often
than before, reinforcing her initial preference. Yet a trial of \(1\)
is now even more likely to match demand than an offer of \(0\), so its
valuation can overtake that of \(0\). As Alice shifts toward \(1\), its
offers shorten spells of demand for \(0\) and prolong spells of demand
for \(2\). This time it is \(2\) that stands to gain the most. When the
lead passes to \(2\), its offers in turn prolong demand for \(0\),
bringing the payoff advantage back to the first product. Figure~\ref{fig:market-cycling-phase}
illustrates how the valuation lead successively passes from one product to the next. The following result captures this formally.

\begin{theorem}[Impossibility of universal convergence under coarse Q-learning in finite MDPs]
\label{thm:instability-cycling}
There exists \(\delta_0\in(0,1/6]\) such that, for every
\(0<\delta<\delta_0\) and every discount factor \(\gamma\in[0,1)\),
the market described above has the following properties.
\begin{enumerate}
\item[(i)] At every finite sensitivity there is a unique SMVE. All three
valuations are zero, each product is offered with probability \(1/3\),
and each market has stationary probability \(1/3\). Hence the unique
LSMVE is \(\mathbf 0\), and the limiting choice policy is uniform.
\item[(ii)] For every \(\beta>1/\delta\), the unique equilibrium is linearly
unstable and the joint harmonic dynamics~\eqref{eq:joint-mean-field}
admit a nonconstant periodic orbit along which valuations, choice
probabilities, and historical visit frequencies all oscillate.
\item[(iii)] For every \(\beta>1/\delta\), from any initial market state, finite initial valuations, and
positive prior counts, the discrete recursion~\eqref{eq:td-update} almost
surely has no limit in valuations, choice probabilities, or historical
visit frequencies.
At every such finite sensitivity, the orbit in part~(ii) is the set of
subsequential limits of \((\vvec_k,\mathbf p_k)\) with strictly positive probability.
\item[(iv)] For each fixed \((\delta,\gamma)\), there is a finite  
\(\beta_{\mathrm{cyc}}(\delta,\gamma)\ge 1/\delta\) such that, for every
finite \(\beta>\beta_{\mathrm{cyc}}(\delta,\gamma)\), the orbit in part~(ii)
is the unique attracting nonconstant periodic orbit of the joint ODE and is almost
surely the set of subsequential limits of \((\vvec_k,\mathbf p_k)\).
\end{enumerate}
\end{theorem}

The theorem gives an impossibility result for convergence of coarse
Q-learning with harmonic visit counts across finite communicating MDPs with at least three classes. Even with bounded rewards and continued sampling of every product, Alice's assessments and choices fail to settle at the unique SMVE once
\(\beta>1/\delta\). At sufficiently high sensitivity, almost every
learning history follows the same cycle. The realized history determines
where Alice is on that cycle at a given learning time. The same market
gives these conclusions for every discount factor below one. If reward
units can vary across MDPs, the impossibility of convergence
holds at any prescribed positive sensitivity.\footnote{Fix \(\beta>0\)
and multiply all rewards and initial valuations by \(c>0\). Logit choice
at \(c\vvec\) then agrees with choice at \(\vvec\) under sensitivity
\(c\beta\), and \(W_\beta(\omega;c\vvec)=cW_{c\beta}(\omega;\vvec)\).
Thus dividing the scaled valuation recursion by \(c\) recovers the
original recursion at \(c\beta\). Choose \(c\beta>1/\delta\).}

At a positive-sensitivity SMVE, a more profitable product must be chosen
more often, since every product has the same continuation value. Only
uniform choice satisfies all these comparisons. Near that tie, averaging
in new observations erodes past valuation differences at rate one in
learning time. The improvement in a product's own profitability when
Alice favors it reinforces those differences at rate \(\beta\delta\),
while the larger gain to its successor shifts the lead toward that
product. Thus when \(\beta\delta>1\), a small departure from the tie
grows as it rotates. The proof in Appendix~\ref{app:instability-cycling} compares swings of different sizes over one third of a turn. It chooses the initial mean
valuation and historical frequencies so that the mean returns to its
starting value and each product inherits its predecessor's frequency.
A sufficiently small swing in valuations widens over that interval,
while a larger one narrows. At an intermediate size, each product also
inherits its predecessor's valuation. Three such intervals return the
full joint state to its starting point.

Random draws of demand continue to disturb valuation differences even at
the symmetric SMVE. Above the instability threshold these disturbances
keep discrete learning from settling there. Almost surely, some pair
of products reverses its ranking infinitely often, both in Alice's
valuations and in her choice probabilities
(Corollary~\ref{cor:market-ranking-reversals}). From every prior, a finite
history of offers and demand draws can bring learning near the rotating
orbit. By then, enough observations can have accumulated that subsequent
draws carry little weight and learning approaches the orbit with strictly positive probability. To obtain probability one, we must also rule out other long-run patterns. 

For each sufficiently large \(\beta\), the proof shows that on every possible long-run set, valuation gaps are \(O(1/\beta)\) and each product’s historical share of offers stays bounded away from zero. Multiplying these gaps by \(\beta\) gives the log odds of offering one product over another. On this faster time scale of the log odds, historical shares change little. Bounds on average offer probabilities keep the products’ historical shares within a fixed factor of one another. With those shares held fixed, uniform choice attracts the limiting dynamics at \(\delta=0\). The proof uses this attraction along complete trajectories to show that, for small \(\delta>0\) and sufficiently high sensitivity, each product’s offer probability stays close to \(1/3\) throughout every turn on a long-run set. Comparing successive turns then leaves only the equilibrium and the rotating orbit, and discrete learning almost surely avoids the equilibrium.

We now show that symmetry is not necessary for cycling in this economy. Suppose product \(0\) earns a little more when it matches demand. Starting from uniform choice, a small shift toward \(0\) at the equal expense of \(1\) and \(2\) still raises the profitability of \(1\) more than that of \(0\).

\begin{corollary}[Robustness of cycling]
Fix \(0<\delta<\delta_0\), \(\gamma\in[0,1)\), and a finite
\(\beta>1/\delta\) in Theorem~\ref{thm:instability-cycling}.\label{cor:market-robustness} There is an
open neighborhood of the market's transition probabilities and expected
rewards in which the following hold. Under Assumption~\ref{ass:reward-moments},
the conclusions about learning apply from every initial state and
admissible prior.
\begin{enumerate}
\item[(i)] The SMVE is unique and linearly unstable. Almost surely,
valuations, choice probabilities, and historical visit frequencies all
fail to converge.
\item[(ii)] The joint harmonic dynamics admit an attracting periodic orbit
that, with positive probability, is the entire set of subsequential
limits of \((\vvec_k,\mathbf p_k)\).
\item[(iii)] If \(\beta>\beta_{\mathrm{cyc}}(\delta,\gamma)\), the
neighborhood can be chosen so that this is the only nonconstant periodic
orbit and the event in part~(ii) has probability one.
\end{enumerate}
\end{corollary}

Thus the lead can keep passing from one product to the next even when
profits and the effects of offers on future demand differ across
products (see Appendix~\ref{app:market-high-beta}).

With at most two classes, a unique SMVE is locally asymptotically stable under the joint dynamics. More generally, with two classes, a locally asymptotically stable SMVE always exists at every finite sensitivity. At zero discount the same holds with at most two objective states, however many classes Alice uses. Thus the example
uses the fewest classes and states compatible with a unique unstable SMVE throughout the discount range (Appendix~\ref{app:market-minimality}). With two classes, learning converges under either of the following conditions
(Appendices~\ref{app:two-state-two-class-convergence} and~\ref{app:two-class-common-menu-extensions}).

\begin{proposition}[Convergence with two classes]
\label{prop:two-state-two-class-convergence}
Suppose Assumptions~\ref{ass:reward-moments} and~\ref{ass:communication}
hold, with at most two similarity classes. Fix \(\gamma\in[0,1)\) and
suppose either
\begin{enumerate}
\item[(i)] there are at most two objective states, or
\item[(ii)] there are finitely many states with both classes available in every state.
\end{enumerate}
At every finite \(\beta\ge0\), each trajectory of the joint harmonic dynamics
converges to an SMVE. From every initial state and prior,
harmonic learning does so almost surely and selects each locally
asymptotically stable SMVE with positive probability. Except at finitely
many sensitivities, the limiting SMVE is locally asymptotically stable
almost surely.
\end{proposition}

Under~(ii), the exceptional set can be chosen independently
of \(\gamma\). Under either condition, a unique SMVE at a given sensitivity is globally asymptotically stable, by the proposition and local stability
(Appendix~\ref{app:market-minimality}), and learning converges to it
almost surely from every initial state and prior.

\subsection{Welfare Costs of Coarse Learning}
\label{sec:coarse-welfare}

\subsubsection{The informed coarse oracle benchmark}

Even when learning converges, Alice can earn less than her coarse representation
permits under complete information. To measure this cost, consider a patient DM called the \emph{oracle} who knows the MDP, uses Alice's similarity classes and within-class choice rule, and can choose his valuations freely. He maximizes stationary average reward. Since logit choice depends only on the products \(\beta v(s)\), and valuations are unrestricted, we may normalize w.l.o.g. sensitivity to one. We include limits of the resulting stationary state-action frequencies, so the benchmark admits strict rankings.

\begin{proposition}[]
\label{prop:welb-oracle}
Fix the transitions, similarity partition, and within-class choice rule.
For almost every vector of expected instantaneous rewards, the fully-informed coarse oracle has a unique optimal vector of stationary state-action frequencies.
All policies attaining this maximum agree on every menu visited with positive
stationary probability.
\end{proposition}

The intuition is simple: raising the reward of a state-action pair benefits each policy in proportion to how often it uses that pair, so two distinct optimal frequency vectors would create a kink in the oracle's optimal payoff, which is differentiable
almost everywhere. As a consequence, when two LSMVE generate different stationary state-action frequencies, generically at most one attains the oracle benchmark. Mixing can itself be optimal. In the repetition-fatigue example, a DM who remembers yesterday's routine can always avoid repetition and earn \(b\). With one valuation per routine, mixing minimizes repetition by using all three routines equally often. This earns \(b-\lambda/3\), compared with at most \(b-\lambda/2\) under a strict
ranking. The mixed LSMVE attains the coarse oracle benchmark, so the entire loss
of \(\lambda/3\) comes from the representation (see Appendix~\ref{app:welb-oracle}).

In the continuity-and-maintenance example, the informed coarse oracle
always chooses \(A\), earning \(\lambda/2+\varepsilon\) per period.
The strict LSMVE that always uses \(B\) instead earns \(\lambda/2\).
At every sufficiently high finite sensitivity, learning converges to the
equilibrium favoring \(B\) with positive probability from every prior.
Along this branch, the loss in stationary average reward relative to
the oracle tends to \(\varepsilon\) as sensitivity rises.
The representation admits the oracle policy, while the
experience generated by repeated use of \(B\) can sustain the inferior
outcome (see Figure~\ref{fig:continuity-maintenance-phase}).

The oracle chooses a single vector of valuations. Could Alice earn more by
continually revising hers? We write \(R^{\rm or}\) for the oracle's optimal
average reward, \(R^\beta(\vvec)\) for the stationary average reward if
Alice holds her valuations fixed at \(\vvec\), and
\(\widehat R_N=N^{-1}\sum_{k=0}^{N-1}r_{k+1}\) for her realized average
reward over the first \(N\) dates.
Every date counts equally in \(\widehat R_N\), but equal intervals of
learning time contain ever more observations. By~\eqref{eq:learning-clock},
going back \(u\) units of learning time from a sufficiently late date \(N\) takes us to approximately date \(Ne^{-u}\). The most recent unit alone thus
accounts for a fraction approaching \(1-e^{-1}\) of all observations.
For each realized history of learning, let \(\Lambda\) denote the set of
subsequential limits of
\((\vvec_k,\mathbf p_k)\). By Proposition~\ref{prop:continuous-approximation},
almost surely each \(z\in\Lambda\) lies on a unique complete trajectory
of the joint ODE in \(\Lambda\). We write \(\vvec_z(t)\) for its valuations
at time \(t\), starting from \(z\) at time zero. Weighting past stationary
rewards by the share of observations they represent gives
\[
 B_\beta(z):=\int_0^\infty e^{-u}R^\beta(\vvec_z(-u))\,du .
\]
The oracle can implement every policy entering this average. %

\begin{theorem}[Welfare without convergence]
\label{thm:welb-learning}
Under Assumptions~\ref{ass:reward-moments} and~\ref{ass:communication},
fix \(\beta\in[0,\infty)\) and \(\gamma\in[0,1)\). From every initial
state and admissible prior, the following hold almost surely.
\begin{enumerate}
\item[(i)] The subsequential limits of \(\widehat R_N\) form the interval
\[
 \left[\min_{z\in\Lambda}B_\beta(z),\ \max_{z\in\Lambda}B_\beta(z)\right].
\]
In particular, \(\widehat R_N\) converges if and only if
\(R^\beta(\vvec)\) is the same at every \((\vvec,\mathbf p)\in\Lambda\).

\item[(ii)] \(\limsup_{N\to\infty}\widehat R_N\le R^{\rm or}\).
If only finitely many stationary state-action frequency vectors are
optimal, equality holds if and only if \(\Lambda\) contains the steady
state of an oracle-optimal SMVE.

\item[(iii)] If \(\Lambda\) is a periodic orbit \(\Gamma\) of period \(T\)
in learning time, let \(\overline R_\Gamma\) be the mean of
\(R^\beta(\vvec)\) over one turn. Then
\[
 R^{\rm or}-\limsup_{N\to\infty}\widehat R_N
 \ \ge\ \frac{T}{e^T-1}\bigl(R^{\rm or}-\overline R_\Gamma\bigr).
\]
\end{enumerate}
\end{theorem}

As Alice cycles, the weights shift across phases, so her average
fluctuates whenever stationary reward does. Yet every stretch retains
positive weight. Even one suboptimal phase keeps her highest limiting
average below the oracle. For short cycles, every limiting loss is close to the mean loss over a turn (Appendix~\ref{app:welb-oracle}).
Can cycling nevertheless improve on equilibrium?
In the three-product
market, uniform choice at the unique SMVE earns $0$. The oracle can
earn a positive profit \(R_{01}\) by offering only products
\(0\) and \(1\), each with probability \(1/2\). The longer spells of
demand for \(1\) more than offset the shorter spells for \(0\). Together
the two products are favored on more than two thirds of dates. Matching
demand on half of those dates beats the \(1/3\) match rate at the SMVE.

\begin{corollary}[Welfare along the market cycle]
\label{cor:welb-cycling}
In the three-product market, fix \(0<\delta<1/6\) and \(\gamma\in[0,1)\).
At each finite sensitivity, from every initial market and admissible
prior, almost surely \(\limsup_N\widehat R_N<R^{\rm or}\).
For sufficiently small \(\delta>0\) and every finite \(\beta>1/\delta\),
on the event that learning approaches the orbit in
Theorem~\ref{thm:instability-cycling}(ii), almost surely
\[
 0<\liminf_{N\to\infty}\widehat R_N
   <\limsup_{N\to\infty}\widehat R_N<R_{01}\le R^{\rm or}.
\]
\end{corollary}

Alice uses the same product mix in every market. Yet over a turn she
tends to offer each product more often when demand is more likely to
favor it. Her gain over the SMVE vanishes as sensitivity rises, while the
oracle's advantage persists. By Theorem~\ref{thm:instability-cycling}(iii)--(iv),
from every prior Alice approaches the cycle with positive probability
for \(\beta>1/\delta\) and almost surely for sufficiently large \(\beta<\infty\).

How much more could the oracle earn if he could choose a class separately in each state? Our full-information benchmark gives him this
freedom and retains the same rule \(\Upsilon(\cdot\mid x,s)\) for choosing
an action within class \(s\). The coarse oracle is \emph{efficient} if he
attains this benchmark's optimal average reward. We call a class \emph{Bellman-optimal} in a state if it maximizes the expected sum of the current reward and the relative value of the next state under the shared within-class rule.\footnote{Fix a solution of the average-reward Bellman equation \(g^*+h(x)=\max_{s\in\mathcal S(x)}
\{\bar\pi_s(x)+\sum_y\bar P_s(y\mid x)h(y)\}\), where \(g^*\) is optimal
average reward, \(h\) is a relative value function, and \(\bar\pi_s,\bar P_s\)
are the class averages under \(\Upsilon\) in \eqref{eq:least-rarity-class-averages}.}

\begin{proposition}[Efficiency and attainability of the coarse oracle benchmark]
\label{prop:welb-efficiency}
\leavevmode
\begin{enumerate}
\item[(i)] The informed coarse oracle is efficient if and only if there exists a
valuation vector \(\vvec\) with distinct entries such that the highest-valued
class in \(\mathcal S(x)\) is Bellman-optimal at every state \(x\) with
state-rarity cost \(I(x;\vvec)=0\).
\item[(ii)] Fix \(\gamma\in[0,1)\). Under the common-menu and stationary-payoff envelope conditions of Theorem~\ref{thm:common-menu-convergence}, there exists a high-sensitivity branch of asymptotically stable SMVE along which valuations converge to an LSMVE, and the limiting policy and stationary distribution attain the coarse oracle's optimal average payoff. At every sufficiently large \(\beta<\infty\), harmonic learning converges to the SMVE on this branch with positive probability from every prior.
\end{enumerate}
\end{proposition}

In the bandit model of \citet{JehielSatpathy2026}, the exogenous menu
distribution fixes the comparisons a ranking must get right. Here the scores also determine which states retain positive stationary frequency as their differences are scaled up. A candidate ranking must put a Bellman-optimal class first in each state that retains positive frequency along that ray. If every state retains positive frequency under every strict score vector,
this recovers their acyclicity test. The general intuition is that one must be able to select a Bellman-optimal class in every state retaining positive stationary frequency along the candidate score ray, with the resulting ranking requirements containing no cycle. Appendix~\ref{app:welb-oracle} gives the proof and a two-state illustration.

Together, Propositions~\ref{prop:welb-oracle} and~\ref{prop:welb-efficiency}(i) also give a simple implication for mixing. If the oracle's unique optimal frequency vector mixes between classes in a positively visited menu, the representation entails a strictly positive welfare loss. Efficiency would require a strict ranking to attain that same frequency vector, yet a strict ranking chooses just one class in that menu.

Why does the envelope condition in part~(ii) matter for welfare? Recall
the manager scheduling overtime in the introduction. An overtime week can earn just as much as a regular week and still leave the team more likely to start next Monday with a clear queue. What is a clear start worth under the same staffing rule? It is the expected profit earned until the backlog returns, minus the long-run average profit for each week that passes.
More generally, suppose every state offers the same class menu and fix
an interior choice vector \(\sigma\). The relative value
\(b_\sigma(x)-b_\sigma(y)\) is the expected reward in excess of
\(R(\sigma)\) accumulated from state \(x\) until the first visit to
\(y\). Separating today's excess reward from tomorrow's relative value
gives the Poisson equation
\[
 b_\sigma(x)=\sum_s\sigma_s\left[\bar\pi_s(x)
 +\sum_y\bar P_s(y\mid x)b_\sigma(y)\right]-R(\sigma),
 \qquad \mu(\sigma)b_\sigma=0,
\]
where the last equality normalizes the average relative value to zero.
A marginal shift of choice probability from \(j\) to \(s\) in every
state changes stationary average reward at the rate
\[
 \mathrm DR(\sigma)[e_s-e_j]
 =\underbrace{g_s(\sigma)-g_j(\sigma)}_{\text{Current reward difference}}
 +\underbrace{\mu(\sigma)(\bar P_s-\bar P_j)b_\sigma}_{\text{Difference in future value}}.
\]
At an SMVE, Alice's valuation difference equals the first term because
tomorrow's menu is the same whichever class she chooses today.
The second term compares the values of tomorrow's states after choosing
\(s\) or \(j\) once, starting from \(\mu(\sigma)\) and resuming
\(\sigma\) thereafter. Assumption~\ref{ass:stationary-payoff-envelope}
holds precisely when these values agree in expectation for every pair
of classes and every interior \(\sigma\).

To account for logit choice, give the oracle an entropy bonus for mixing,
so his objective becomes \(J_\beta(\sigma)=R(\sigma)
-\beta^{-1}\sum_s\sigma_s\log\sigma_s\). At any SMVE with
\(0<\beta<\infty\), the log odds \(\log(\sigma_s/\sigma_j)\) equal
\(\beta[g_s(\sigma)-g_j(\sigma)]\). The marginal change in the bonus
therefore cancels the first term, leaving
\[
 \mathrm DJ_\beta(\sigma)[e_s-e_j]
 =\mu(\sigma)(\bar P_s-\bar P_j)b_\sigma.
\]
Under the envelope, the first-order conditions for \(J_\beta\) reproduce
Alice's logit rule. Every SMVE policy is then a stationary point.
The proof of part~(ii) in Appendix~\ref{app:welb-oracle} selects a branch
of global maximizers whose equilibrium valuations also maximize the
learning potential. As the bonus vanishes, average reward along this
branch approaches the oracle benchmark.
In the continuity-and-maintenance example, using \(s\) today yields an
expected continuity benefit of \(\lambda\sigma_s\) tomorrow. A repetition
today triggers a charge tomorrow, and a repetition tomorrow triggers one
the day after. Each costs \(\lambda\sigma_s/2\) in expectation. The
effects cancel, yet learning can select the inferior equilibrium favoring
\(B\).

\subsubsection{When patience lowers welfare in the long run}
\label{welg:main}

Can Alice earn less by becoming more patient? In the bandit setting of
\citet{JehielSatpathy2026}, pooling feedback can distort what Alice learns about a class's instantaneous payoff, giving a static misspecification loss channel. Here we
hold that payoff fixed across menus. An action always pays the same amount
today, but the opportunities it opens tomorrow depend on the menu where Alice takes
it. Any welfare loss relative to the Bellman-optimal policy at the same discount factor must therefore come from how Alice learns the value of those future opportunities as $\beta\to\infty$.

\begin{figure}[H]
\centering
\begin{tikzpicture}[x=1cm,y=1cm,>=stealth,
  menu/.style={draw,rounded corners=2pt,minimum width=1.45cm,
    minimum height=.70cm,inner sep=3pt,fill=white},
  opt/.style={->,line width=.85pt},
  optb/.style={->,densely dotted,line width=1pt},
  act/.style={font=\small,inner sep=1.5pt,fill=white}]
\node[menu] (one)   at (-3.55,.75) {\(\{a,b\}\)};
\node[menu] (two)   at (0,2.2)    {\(\{b,c\}\)};
\node[menu] (five)  at (3.55,.75)  {\(\{b,d\}\)};
\node[menu] (three) at (2.1,-1.35) {\(\{b\}\)};
\node[menu] (four)  at (-2.1,-1.35){\(\{c\}\)};
\draw[opt] (one) -- node[act,below right] {\(a\)} (two);
\draw[opt] (two) -- node[act,above right] {\(c\)} (five);
\draw[opt] (five) -- node[act,right] {\(d\)} (three);
\draw[opt] ([yshift=1.5pt]three.west) -- ([yshift=1.5pt]four.east);
\draw[densely dotted,line width=1pt] ([yshift=-1.5pt]three.west) --
  node[act,below=2pt] {\(b\)} ([yshift=-1.5pt]four.east);
\draw[opt] (four) -- node[act,left] {\(c\)} (one);
\draw[optb] (one) -- node[act,pos=.53,below] {\(b\)} (three);
\draw[optb] (two) to[bend right=31] node[act,above left] {\(b\)} (one);
\draw[optb] (five) -- node[act,above] {\(b\)} (one);
\end{tikzpicture}
\caption{Solid arrows trace the patient Bellman policy. Dotted arrows mark transitions following choices of \(b\), including the compulsory choice on the Bellman cycle.}
\label{welg:graph}
\end{figure}
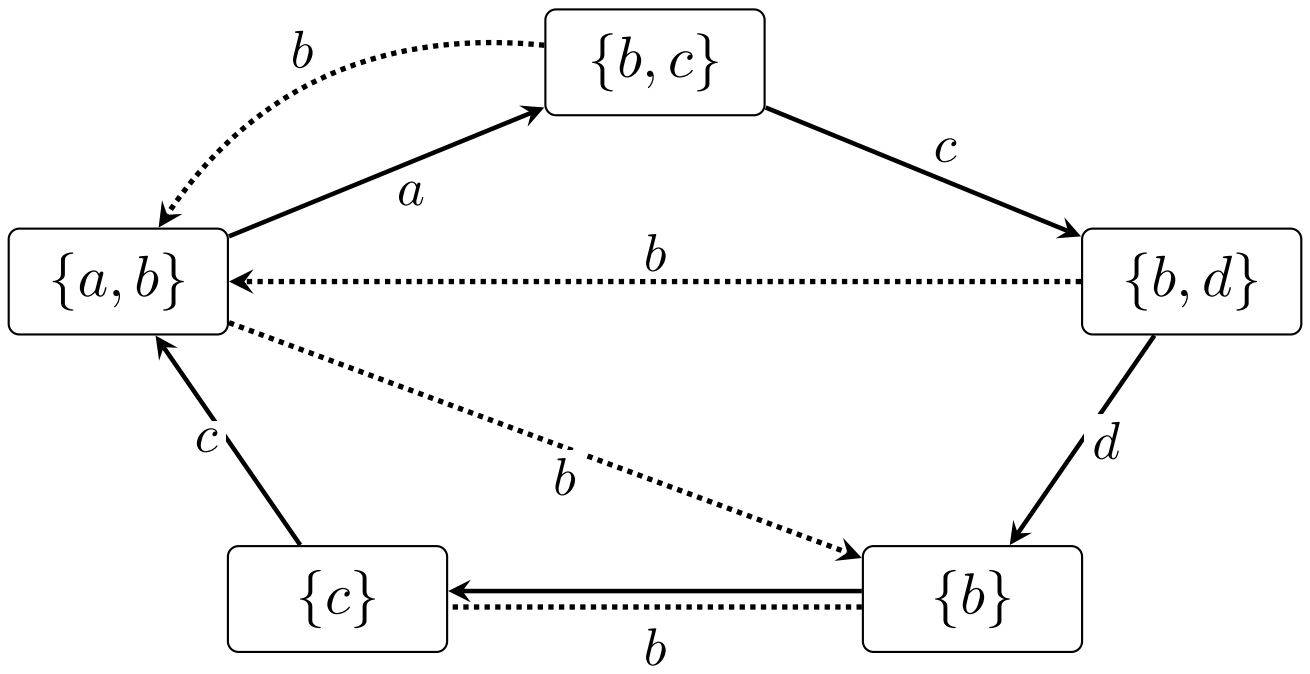

Consider the five-menu MDP in Figure~\ref{welg:graph}. Alice maintains one valuation
per action. The investments \(a\) and \(d\) each pay \(0\), \(b\) pays \(1\), and \(c\) pays \(17\). Each menu offering a binary choice pairs \(b\) with a different alternative. The informed coarse oracle can therefore implement any deterministic stationary policy by ranking each alternative above or below \(b\) independently.

\begin{lemma}[Investment in the five-menu economy]
\label{welg:lemma}
\leavevmode
\begin{enumerate}
\item[(i)] \emph{The Bellman benchmark:}
The Bellman-optimal policy chooses \(c\) whenever it is available. Let
\(\alpha=(2-\sqrt{3})/4\). Away from the two cutoffs, the Bellman-optimal policy
is unique and takes the following investments. At \(\gamma=\alpha\), only the choice between \(a\) and \(b\) is tied.
At \(\gamma=1/2\), only the choice between \(d\) and \(b\) is tied.
\begin{center}
\normalfont
\begin{tabular}{@{}lccc@{}}
\hline
Discount factor & Investments taken & \shortstack{Recurrent rewards\\from \(\{a,b\}\)} & \shortstack{Average\\reward}\\
\hline
\(0\le\gamma<\alpha\) & Neither & \(1,1,17\) & \(19/3\)\\
\(\alpha<\gamma<1/2\) & Only \(a\) & \(0,17,1\) & \(6\)\\
\(1/2<\gamma<1\) & Both \(a\) and \(d\) & \(0,17,0,1,17\) & \(7\)\\
\hline
\end{tabular}
\end{center}

\item[(ii)] \emph{Myopic coarse learning:}
At \(\gamma=0\), the unique LSMVE has valuations \((0,1,17,0)\) in
action order \((a,b,c,d)\). These are also the unique SMVE valuations at
every finite sensitivity. In the limiting policy Alice takes neither
investment and chooses \(c\) over \(b\). Her recurrent rewards are
\(1,1,17\), with average \(19/3\).
The myopic policy is the unique LSMVE policy exactly for
\(0\le\gamma\le1/16\).
Throughout \(0\le\gamma\le1/16\) its valuations satisfy
\[
 v(b)=\frac{2+17\gamma}{(1-\gamma)(2+\gamma)},\qquad
 v(c)=17+\gamma v(b),\qquad v(a)=\gamma v(c),\qquad v(d)=\gamma v(b).
\]
At \(\gamma=0\) the unique SMVE is globally asymptotically stable under
the joint harmonic ODE at every finite sensitivity. On \(0<\gamma\le1/16\)
the same conclusion holds at all finite sensitivities above a common
threshold. In each case harmonic learning converges to the SMVE almost
surely from every prior and initial menu. Realized average reward
converges almost surely to its stationary level, which tends to \(19/3\)
uniformly over \(0\le\gamma\le1/16\) as \(\beta\to\infty\).

\item[(iii)] \emph{Patient learning:}
For \(1/2<\gamma<1\), the unique LSMVE takes \(a\), chooses \(c\) over
\(b\), and declines \(d\). Its valuation of \(b\) is
\(v(b)=(1+17\gamma^2)/(1-\gamma^3)\), and its other three valuations
satisfy the continuation equations in part~(ii). Its recurrent rewards
are \(0,17,1\), with average \(6\).
There is a finite \(\bar\beta\) such that for every \(1/2<\gamma<1\)
and every finite \(\beta\ge\bar\beta\), the unique SMVE is globally
asymptotically stable under the joint harmonic ODE. Harmonic learning
converges to it almost surely from every prior and initial menu.
Realized average reward converges almost surely to its stationary level,
which tends to \(6\) uniformly over \(1/2<\gamma<1\) as
\(\beta\to\infty\).
\end{enumerate}
\end{lemma}

Why does Alice undertake only the first investment even when she is sufficiently patient? Taking \(a\) opens a menu where she can earn $17$ on the next date. The return to \(d\) is less immediate. In \(\{b,d\}\), taking \(b\) sends Alice back to her starting menu \(\{a,b\}\). Taking \(d\) first leads to a compulsory choice of \(b\), which in turn opens the singleton menu \(\{c\}\). With one valuation for \(b\), Alice assesses \(d\) as giving up $1$ today merely to obtain the same $1$ from \(b\) tomorrow. Indeed, for all \(\gamma\in[0,1)\), \(v(d)=\gamma v(b)<v(b)\). She thus fails to take into account the second opportunity to earn $17$.

\begin{theorem}[Greater patience can lower welfare]
\label{welg:thm}
In the five-menu economy, increasing patience from any
\(\gamma_L\in[0,1/16]\) to any \(\gamma_H\in(1/2,1)\) raises the
Bellman-optimal policy's stationary average reward from \(19/3\) to \(7\)
and lowers the unique coarse LSMVE policy's stationary average reward
from \(19/3\) to \(6\). There is a single finite threshold \(\bar\beta\) such that, for every such pair and every common finite sensitivity \(\beta\ge\bar\beta\),
the learner with discount factor \(\gamma_H\) earns a strictly lower
long-run average reward than the learner with discount factor \(\gamma_L\)
almost surely, from every prior and initial menu.
\end{theorem}

Take any \(\gamma_H\in(1/2,1)\) and any \(\gamma_L\in[0,1/16]\). The patient
Bellman policy takes both investments and collects seventeen twice in
five dates. In the high-sensitivity limit, the less patient learner
collects seventeen once every three dates. Taking only \(a\) brings that reward forward by one date, but the patient coarse learner still collects it only once every three dates. She gives up one unit on each return to \(\{a,b\}\), lowering her average reward by \(1/3\). At sufficiently large finite sensitivity, harmonic learning selects the lower-paying equilibrium almost surely from every prior and initial menu. \hyperref[welg:discount]{Appendix~\ref*{welg:app}} shows that the less patient learner's selected policy also earns more from every initial menu when both policies are evaluated at the same discount factor of \(0.95\).

The two investments are complementary in stationary average reward.
Suppose Alice starts in \(\{a,b\}\). If she commits to forgoing \(a\),
she earns \(1,1,17\) every three dates, an average of \(19/3\).
Taking \(a\) opens the opportunity to take \(d\) after collecting \(17\)
from \(c\). For \(1/2<\gamma<1\), the Bellman policy follows through
with \(d\) and reaches \(c\) a second time. Its average reward is \(7\),
a gain of \(2/3\) per date over forgoing \(a\). The patient coarse
learner declines \(d\) in the limiting
policy. Taking \(a\) then brings the payoff of \(17\) forward by one
date but costs one unit on every three-date cycle. She therefore raises
her average reward from \(6\) to \(19/3\) by committing to forgo \(a\).
At \(\gamma=0.95\), forgoing \(a\) also raises her discounted payoff, so the commitment value extends beyond the average reward criterion.

In a textile plant, for example, an early inspection is worth more if the
manager will stop the loom to repair a fault it reveals.
\citet[pp.~14--15, 24--26]{BloomEtAl2013} report that before their
intervention in India, 93 \% of the textile plants assigned to
treatment recorded quality defects, yet none had a standard procedure for
acting on those records. Workers could mend the cloth while the loom
responsible kept producing the same flaw for weeks.
In our example, think of \(a\) as an extra inspection during weaving and
\(d\) as stopping the loom to repair the fault. A patient manager pays
for the inspection because catching the defect early lets her mend and
sell the current batch sooner. Why does she then pass up the repair? If
she keeps the loom running, she gets a shift of production today. If she
stops to repair it, production resumes tomorrow. A manager who assigns
one value to running the loom sees the shift she gives up but overlooks
the defects the repair would prevent. With the fault left in place, the
extra inspection merely brings forward a correction the usual end-of-line
check would have made anyway. Committing to the usual check then saves
the extra inspection cost on each batch and raises average profit.

\subsubsection{When patience destabilizes learning in the long run}
\label{sec:welh-market}

Patience can alter whether Alice's assessments settle down. Suppose each week she takes a job in either a broad or a narrow market. Job \(A\)
pays a little bit more in the broad market, but taking it leaves her in the narrow market next week. Taking \(B\) or \(D\) in the narrow market lets her regain access to the broad market next week at a cost. If the market is already broad, either job keeps her there. She can also stay in the broad market by taking the best job \(C\) and earning 160.

\begin{center}
\begin{tabular}{c@{\qquad}cc@{\qquad}c}
\hline
 & \multicolumn{2}{c}{Current wage} & \\
Job & Broad market & Narrow market & Next week's market\\
\hline
\(A\) & 160 & 159 & Narrow\\
\(B\) & 80 & 60 & Broad\\
\(D\) & 0 & 60 & Broad\\
\(C\) & 160 & Unavailable & Broad\\
\hline
\end{tabular}
\end{center}

With the correct representation, Alice takes \(C\) whenever the market
is broad. It pays the highest wage forever. At zero discount, \(A\) also
attains the maximum there. In the narrow market she can stay
and earn 159 every week, or accept 60 once on either \(B\) or \(D\) and
earn 160 every week thereafter. Staying is optimal for \(\gamma<0.99\),
returning to the broad market is optimal for \(\gamma>0.99\), and at equality all three jobs are optimal. Similarly, a sufficiently patient coarse oracle can earn 160 per week in the long run. With \(C\) ranked first and \(B\) second, the oracle takes \(B\) in the narrow market to regain access to the broad market, then stays there by taking \(C\).
What happens when Alice learns one valuation per job by pooling her experience across the two markets?

\begin{theorem}[Greater patience can destabilize a unique SMVE]
\label{thm:welh-patience}
There is a finite \(\beta_0\) such that, for every finite
\(\beta\ge\beta_0\), the job market has a unique SMVE at every
\(\gamma\in[0,1)\).
\begin{enumerate}
\item[(i)] There is a single patience threshold \(\gamma_H(\beta)\in(0,1)\).
The SMVE is locally exponentially stable under the joint harmonic ODE
below the threshold and unstable at every higher discount. At the
threshold it undergoes a supercritical Hopf bifurcation, giving rise
to a locally attracting periodic orbit for \(\gamma\) sufficiently
close to \(\gamma_H(\beta)\) from above. As \(\beta\to\infty\),
\(\gamma_H(\beta)\to 0.99\).

\item[(ii)] From every initial market and prior, Alice's
valuations almost surely fail to converge whenever \(\gamma>\gamma_H(\beta)\).
For \(\gamma\) sufficiently close to the threshold from above, her
valuations and visit frequencies approach the periodic
orbit with positive probability from every initial condition.
\end{enumerate}
\end{theorem}

On a narrow date, \(B\) pays 60 and gives Alice access to the broad
market the following week. On a broad date, the same job pays 80.
How much weight does each wage get in her record?
Let \(s\) be the probability that she takes \(B\) or \(D\) on a narrow
date. In the stationary record, a fraction \(s\) of the observations of
\emph{each} shared job come from broad dates. To see why, every choice
of \(A\) produces one narrow week, so choices of \(A\) and narrow weeks
are equally frequent. Alice takes \(A\) in a fraction \(1-s\) of narrow
weeks. Those choices therefore account for a fraction \(1-s\) of all her
observations of \(A\). The same proportions hold for \(B\) and \(D\)
because their logit odds relative to \(A\) are the same in both markets.
Thus the wage Alice records on \(B\) averages \(60(1-s)+80s=60+20s\).
She also credits \(B\) with the value of the broad menu it gives her
next week. Writing \(W_{\mathrm n}\) and \(W_{\mathrm b}\) for the narrow
and broad menu values, the equilibrium valuations are
\[
\begin{aligned}
v(A)&=159+s+\gamma W_{\mathrm n},&
v(B)&=60+20s+\gamma W_{\mathrm b},\\
v(D)&=60-60s+\gamma W_{\mathrm b},&
v(C)&=160+\gamma W_{\mathrm b}.
\end{aligned}
\]
The choices these valuations induce must generate the same \(s\) that
enters the wage records.

For a myopic Alice, \(A\)'s recorded wage is always at least 159, while
\(B\) and \(D\) pay at most 80 and 60 respectively. As sensitivity grows, she almost always
takes \(A\) in the narrow market, so \(s\) tends to \(0\). The valuations
of \(A,B,D,C\) approach \((159,60,60,160)\). Giving up the broad market
then costs her just one unit in pooled valuation, whereas regaining
access costs 99. A narrow spell therefore lasts much longer than a broad
one. The myopic SMVE puts almost all stationary weight on narrow weeks,
and its average wage tends to 159.%
\footnote{In the myopic Bellman logit limit, Alice mixes equally between
\(A\) and \(C\) on broad dates since both pay 160. Taking \(A\) moves her
to the narrow market, where she always chooses \(A\), so all stationary
mass again lies there.}

Now fix \(0.99<\gamma<1\). If Alice almost always stayed with \(A\) in
the narrow market as sensitivity grew, \(s\) would again approach zero.
Her own records would then offer her 159 every week on \(A\), or 60 once
on \(B\) followed by 160 on \(C\). At this discount factor she would
prefer to return to the broad market. If instead she almost always
returned to the broad market, \(s\) would approach one. Nearly all her observations of \(A\) would come from broad weeks paying 160. With one valuation for \(A\), she would credit it with 160 on a narrow date too. Staying with \(A\) would appear to earn her the top wage every week without first taking a lower-paid job to regain access to \(C\).

The limiting equilibrium therefore mixes between staying and returning
on narrow dates. A positive fraction \(s\) of broad observations gives
\(B\) a wage advantage of \(80s\) over \(D\), and both jobs lead to the same menu.
The logit odds \(e^{80\beta s}\) then favor \(B\), so all returns in
the limit are through \(B\). Write \(s_\gamma\) for the limiting
probability of taking \(B\) on a narrow date. At her pooled wages,
staying with \(A\) and taking \(B\) once before choosing \(C\) forever
must be equally valuable. Thus
\[
\frac{159+s_\gamma}{1-\gamma}
=60+20s_\gamma+\frac{160\gamma}{1-\gamma} \
\implies \
s_\gamma=\frac{100\gamma-99}{20\gamma-19}\in(0,1).
\]
At \(\gamma=0.995\), for example, the limiting policy takes \(A\) with
probability \(4/9\) and \(B\) with probability \(5/9\) on a narrow date. Yet
narrow dates themselves become vanishingly rare. Only \(A\) takes Alice
out of the broad market, where \(C\) has a strict valuation advantage.
The probability \(t\) of taking \(A\) there tends to zero, while a narrow
spell ends each week with probability approaching \(s_\gamma>0\).
Flow balance then gives the narrow market a stationary share of
\(t/(s+t)\), which tends to zero,
and the wage at the sufficiently patient SMVE approaches the oracle's 160 from below.

Why does learning move away from these equilibrium valuations as patience grows? Hold sensitivity fixed at a high finite value. A myopic worker sees a large wage advantage to staying with \(A\), so a small change in valuations
barely affects her choices on narrow dates. For a more patient worker,
access to \(C\) makes \(B\) a more attractive alternative. Suppose she becomes a little more optimistic about \(B\). She takes it more often on narrow dates, so broad weeks account for a larger share of her new observations of each shared job. On \(B\), those weeks pay 80 in place of 60. On \(D\) they pay zero in place of 60. Although the two jobs offer identical terms on a narrow date, her records now favor \(B\) even more. At the patience threshold and high sensitivity, about 99\% of returns to the broad market are through \(B\), so its improving record initially reinforces the move away from \(A\).

The reversal begins with the extra dollar \(A\) pays on a broad date.
As those better wages enter \(A\)'s valuation, staying in the narrow
market looks more attractive. Near the patience threshold Alice usually takes
\(A\) again the following week if she stays. A rise in its valuation
therefore raises the continuation she credits to taking it today, and
greater patience makes that rise more persistent. As \(A\) gains ground,
Alice returns to the broad market less often. The high wages that once made
\(B\) attractive become scarce. Fewer zeros enter \(D\)'s record too,
so some choices can shift from \(B\) to \(D\) while still giving her
access to \(C\). As narrow weeks gradually bring \(A\)'s recorded wage
back toward 159, \(B\) can gain ground again leading to her recurrent behavior.

At the patience threshold, Alice almost always stays with \(A\) in the narrow market. What matters is how quickly returns to the broad market become rare. The appendix shows their probability \(s\) falls like a positive constant times \(1/\beta\). Since \(B\) accounts for most returns, its valuation must approach \(A\)'s. A fixed valuation lead for \(A\) would make \(B\) exponentially rare under logit choice. In Alice's limiting wage records, staying with \(A\) pays 159 every week. Taking \(B\) pays 60 once and gives her access to 160 on \(C\) every week thereafter. Giving up 99 today for one more in each future week breaks even at \(\gamma=0.99\), explaining why the stability threshold approaches the Bellman cutoff.

\begin{figure}[htbp]
\centering
\includegraphics[width=0.9\textwidth]{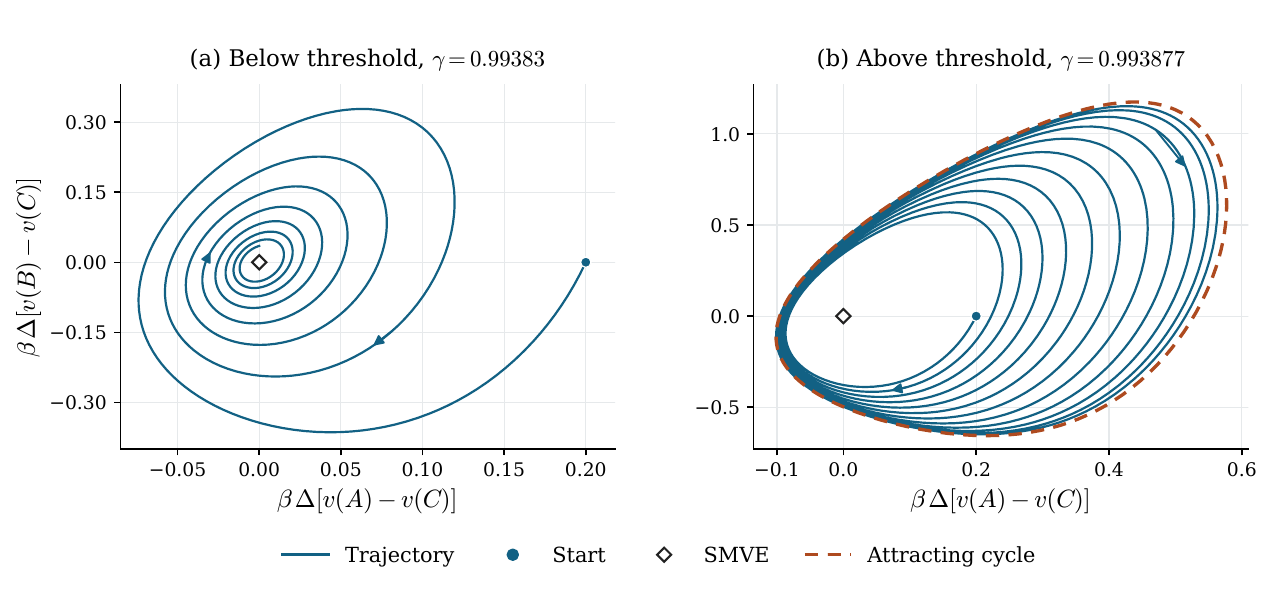}
\caption{Valuation gaps relative to the SMVE along the harmonic ODE
at \(\beta=1\), with threshold \(\gamma_H\simeq0.99386\).
Both paths start with equilibrium visit frequencies and \(v(A)\) raised
by 0.2.}
\label{fig:job-market-patience-phase}
\end{figure}

Figure~\ref{fig:job-market-patience-phase} follows the same small
increase in Alice's initial valuation of \(A\) at two discount factors.
Below the threshold each swing is smaller than the last. Just above
it the initial reinforcement through \(B\) and the slower reversal
through \(A\) make small swings grow toward the attracting cycle.
In discrete time, random job choices perturb valuations in a direction
that these dynamics amplify, so learning almost surely avoids the
unique unstable SMVE. Just above the threshold, learning can enter the
cycle's basin from any prior and then approach it with positive
probability. With max continuation there is
again a single Hopf threshold and a positive probability of approaching
the emerging cycle. Appendix~\ref{app:welh-market} proves this observation as well as the theorem.

\section{Applications}
\label{sec:applications}

\subsection{Technology underadoption}
\label{sec:technology-adoption}

Each season, a farmer chooses between a traditional technology and a modern
one that takes practice to use well. Switching costs her some profit while
she is inexperienced, but using the modern technology today helps her acquire
skills that make it more profitable tomorrow. When the return to sustained
use is high enough, the Bellman-optimal policy for a sufficiently patient
farmer is to adopt immediately and continue using the modern technology.
Even a farmer starting with little know-how gains more from beginning to
learn today than from waiting another season.

High returns can nevertheless coexist with limited adoption. In western Kenya,
\citet*{DufloKremerRobinson2008} find that applying half a teaspoon of
fertilizer per planting hole earned an average seasonal return of 36\%,
whereas applying a full teaspoon was unprofitable. Yet only 40\% of farmers
surveyed reported ever having used fertilizer \citep*{DufloKremerRobinson2011}.
Knowing how to use the technology matters. Indeed,
\citet{ChandrasekharEtAl2022} find that providing farmers with a simple
measuring spoon and information about the appropriate quantity increased both
their knowledge and subsequent fertilizer use. Evidence from India's Green
Revolution also points to the importance of acquiring such knowledge through
experience. High-yielding varieties became more profitable as farmers gained
experience with them \citep{FosterRosenzweig1995}. We show how a
farmer’s own trials can sustain low adoption in equilibrium even if sustained use
would pay.

The farmer observes if her know-how is low (\(L\)) or high (\(H\)).
She knows the traditional technology well enough to assess it separately in
each state. She treats the less familiar modern technology as a bandit arm.
Whether she uses it for the first time or after years of practice, the
profit she earns and the continuation opportunities she experiences update
the same valuation. This pooling overlooks a connection between her past
choices and her present return. Using the modern technology helps her
acquire and retain the know-how that makes it more profitable. Yet when
she gains that know-how, she still consults a valuation shaped by the
harvests she obtained as a beginner.

\begin{center}
\begin{tabular}{l@{\qquad}cc@{\qquad}cc}
\hline
 & \multicolumn{2}{c}{Expected current profit} & \multicolumn{2}{c}{Transition probability}\\
Technology & \(L\) & \(H\) & Gain know-how, \(L\to H\) & Lose know-how, \(H\to L\)\\
\hline
Traditional & \(t_L\) & \(t_H\) & \(0\) & \(\delta_T\)\\
Modern      & \(m_L\) & \(m_H\) & \(\alpha\) & \(\delta_M\)\\
\hline \\
\end{tabular}
\end{center}

The traditional technology earns more on average in \(L\) (\(t_L>m_L\)),
and the modern technology in \(H\) (\(m_H>t_H\)). Only the use of the modern technology builds know-how in \(L\), with probability \(\alpha\in(0,1]\). In \(H\), know-how
can depreciate under either technology, with much lower risk under modern
use \mbox{(\(0<\delta_M<\delta_T\leq1\))}. Given today's state and
technology, realized profit may be correlated with next season's know-how.
Consider first the equilibrium in which the farmer ranks the traditional
technology first in both states. Which harvests teach her what the modern
technology pays? A single trial in \(L\) gives her a modern harvest there.
To record one in \(H\), she must gain know-how from an earlier trial and
choose the modern technology again while that know-how lasts. She may be
more willing to experiment once skilled, but even then the probability of
a trial tends to zero as sensitivity rises. This additional trial is why
\(L\) uniquely minimizes total rarity for modern use.

For example, take deterministic profits of 2 in \(L\) and 3 in \(H\)
under traditional use, and 1 and 6, respectively, under modern use.
A modern trial gives an inexperienced farmer
a 40 \% chance of gaining know-how. She loses it with probability
60 \% under traditional use and 10 \% under modern use. At a
discount factor of $1/2$, a first trial costs one unit of current
profit. If she returns to traditional farming afterward, the extra chance
of gaining know-how is worth only $1/4$ in discounted
future profit. If she keeps using the modern technology, that same chance
is worth \(4/3\) units. The farmer who usually returns to traditional
farming learns from trials that genuinely do not pay for themselves,
even if a sustained spell of adoption would pay.

Now consider a farmer who regularly adopts. Under sustained use she has
high know-how in four out of five seasons. The harvests in which she
earns 6 enter the same valuation she consults when her know-how is low.
They make her willing to use the modern technology again after a setback.
Her long-run average profit is 5, compared with 2 under continued
traditional farming. Both learning outcomes
coexist with uniquely Bellman-optimal full adoption for every \(\gamma\in(2/5,1)\).

\begin{proposition}[Persistent underadoption]
\label{prop:technology-adoption}
Let \(V_x^T\) be the discounted profit from always using the traditional
technology starting in state \(x\), let \(J_L\) be the discounted profit
from one modern trial in \(L\) followed by traditional use, and let
\(\bar m\) be average profit under sustained modern use.
\begin{enumerate}
\item[(i)] Non-adoption in both states is the policy of a strict LSMVE
if and only if \(J_L<\min\{V_L^T,V_H^T\}\).
\item[(ii)] Adoption in both states is the policy of a strict LSMVE if
and only if \(\bar m>\max\{t_L,t_H\}\). Under this condition, full adoption
is also uniquely Bellman-optimal for every sufficiently patient farmer using the finest (correct) representation.
\item[(iii)] Fix a discount factor at which both strict conditions hold.
For every sufficiently large \(\beta<\infty\), the joint harmonic dynamics
have exactly two attracting SMVE. As \(\beta\to\infty\), their policies
approach non-adoption in both states and adoption in both states, respectively.
From every initial state and every admissible prior with finite valuations, discrete learning converges almost surely to one of these
two equilibria. Each has positive probability of being the limit.
\end{enumerate}
\end{proposition}

What features of a technology allow both outcomes to persist? Suppose that
know-how also benefits traditional farming, so that \(t_H\geq t_L\), as
in the illustration. The two strict conditions hold at every
\(\gamma\in[0,1)\) whenever
\[
 \alpha\,\frac{t_H-t_L}{\delta_T}<t_L-m_L,
 \qquad
 \frac{m_H-t_H}{\delta_M}>\frac{t_H-m_L}{\alpha}.
\]
The first comparison concerns a farmer who goes back to traditional use.
A trial succeeds in building know-how with probability \(\alpha\). If it
succeeds, traditional profit rises by \(t_H-t_L\) per season until the
skill fades, after \(1/\delta_T\) seasons on average. Even giving full
weight to every future harvest, the expected gain falls short of the
profit the farmer gives up to try the technology.
The second comparison concerns a farmer who continues with the modern technology. It takes \(1/\alpha\) seasons on average to gain know-how,
and she keeps it for \(1/\delta_M\) seasons on average. Measure profits
against \(t_H\), the best seasonal profit the traditional technology
offers. The surplus in a skilled spell, \((m_H-t_H)/\delta_M\), then
more than covers the shortfall while learning, \((t_H-m_L)/\alpha\).
Those skilled harvests are frequent enough to keep her pooled assessment
of the modern technology above either traditional alternative. If know-how instead lowers traditional profit, a low-state trial looks
even worse to a farmer who expects to go back to traditional use. The
question is whether she still wants to go back once she has gained
know-how. In the illustration, lowering \(t_H\) from 3 to \(1.5\)
preserves both equilibria. On the non-adoption branch, she now experiments
more readily when skilled than as a novice, but as exploration declines she
rarely tries again before her know-how fades, so almost all her modern
harvests come from novice seasons. Appendix~\ref{app:technology-adoption} proves the proposition.

With the original traditional profits of 2 and 3, the same pooling can also sustain overadoption. For \(\gamma<2/5\), a farmer using the correct representation adopts while skilled but switches permanently to traditional farming once her know-how is low. Starting again costs one unit of profit today, and the discounted gain from rebuilding her skill falls short of that cost. A farmer in the full-adoption LSMVE assesses modern use after a setback using a history in which four out of five modern harvests earned 6. Those skilled harvests keep her using the modern technology even in the low-know-how seasons when switching would give her higher discounted profit.

\textbf{Policy intervention:} Return to the farmer at \(\gamma=1/2\), for whom it pays to adopt even as a novice. If she has learned to favor the traditional technology at the non-adoption equilibrium,
can a temporary program induce her to keep using the modern one after
support ends?

Under the Savings and Fertilizer Initiative, farmers in
western Kenya were offered the opportunity to purchase fertilizer at
the regular price immediately after harvest, with free delivery on a
date of their choosing. \citet*{DufloKremerRobinson2011} find that the
intervention substantially increased fertilizer use in the season in
which it was offered, but the effect did not persist into subsequent
seasons. As the authors point out, learning by doing would ordinarily
suggest that inducing farmers to use fertilizer today should improve
their knowledge and thereby encourage future use.
Our model suggests why this need not follow. Suppose a farmer tries the modern technology and succeeds in acquiring know-how. The harvest she has just recorded is still a novice harvest. To learn what the technology pays a skilled farmer, she must try it again before her newly acquired know-how fades. Even if becoming skilled makes her more willing to experiment, she may remain very unlikely to do so.\footnote{In our original illustration, the farmer actually becomes less willing to experiment despite revising her assessment of the modern technology upward. At the limiting non-adoption valuations, a trial that takes her from \(L\) to \(H\) yields a dynamic payoff of \(29/8\), exceeding her modern valuation of \(13/4\). Yet the traditional valuation she consults rises by even more, from \(4\) to \(21/4\), since know-how also improves traditional farming. The opposite occurs when \(t_H=1.5\).} What if the policymaker subsidized another trial while she is still skilled?

Let \(K_n=\kappa_M+N_n(M)\) count her observations of
the modern technology \(M\) after \(n\) seasons, including the weight
of her prior. Compare two programs that each subsidize
\(B_n=\lceil C K_n\rceil\) trials starting next season. The first
arranges consecutive trials and the second a trial every \(d>1\) seasons.
The farmer uses the modern technology on the designated dates and
chooses freely on all others. She learns from farm profits excluding
any transfer and continues to assess both technologies as usual.

\begin{corollary}[Timing of experimentation]
\label{cor:adoption-timing}
Fix \(\gamma<1\) satisfying both strict conditions in
Proposition~\ref{prop:technology-adoption}. Take \(C\) and \(d\)
sufficiently large and fix a sufficiently large \(\beta<\infty\).
Consider any sequence of histories along which the farmer's valuations
and visit frequencies approach the non-adoption SMVE.
As \(n\to\infty\), the probability of convergence to the adoption
SMVE after support ends, conditional on the first \(n\) seasons,
tends to \(1\) under consecutive trials, and to \(0\) under spaced trials.
\end{corollary}

In the illustration at \(\gamma=1/2\), \(C=2\) and \(d=3\) suffice. If a trial leaves the farmer skilled, a second trial the very next
season lets her put that skill to use. The profit from that harvest
enters the same valuation she will consult the next time she is a novice.
Enough skilled harvests make her willing to start again after a setback,
so her own choices sustain adoption. With widely spaced trials, she
usually returns to traditional farming in between. By the next trial,
the know-how she acquired is likely to have faded. It is useful to note that the policymaker must scale the number of trials with \(K_n\). Under harmonic learning, each new harvest carries less weight the more often the farmer has tried the technology. With a fixed number of supported trials, the probability of convergence to the adoption equilibrium tends to zero under either schedule (see Appendix~\ref{app:technology-adoption} for the proof).

\subsection{When benchmark tuning lowers benchmark scores}
\label{sec:benchmark-tuning}

Before each model release, an AI lab allocates a fixed compute budget to one of two reinforcement-learning recipes for post-training. \emph{Broad training} gives
the model diverse problems that draw on the same underlying skill.
\emph{Benchmark tuning} concentrates on problems in the format of a highly cited public benchmark. An incoming model checkpoint is \emph{capable} if it can
already apply the skill to problems outside its training sample. Broad
training lets a weak checkpoint learn enough to pass the public benchmark
with probability \(r\). Tuning gives it a higher chance \(q\) of passing
today. A capable checkpoint passes for sure under broad training. Under
tuning, it may apply a rehearsed answer to a problem it would otherwise
solve. Let \(\varepsilon\geq0\) be the probability of such a miss, with
\(0\leq r<q\leq1-\varepsilon\).
After evaluation, the lab uses the trained model as a teacher, drawing on
its worked solutions to train the next checkpoint. A broadly trained teacher
supplies useful solutions to a wider range of problems. From either starting
checkpoint, the next one therefore enters post-training capable with probability
\(h\) after broad training and \(\ell\) after tuning, with \(0<\ell<h<1\).
The distillation of
DeepSeek-R1 into smaller models illustrates how one model's post-training
can enter another model's training data \citep{DeepSeekAI2025}.

\begin{center}
\begin{tabular}{l@{\qquad}cc@{\qquad}c}
\hline
& \multicolumn{2}{c}{Probability of a public pass}
& Probability of a\\
Recipe & Weak checkpoint & Capable checkpoint & capable successor\\
\hline
Broad training & \(r\) & \(1\) & \(h\)\\
Benchmark tuning & \(q\) & \(1-\varepsilon\) & \(\ell\)\\
\hline
\end{tabular}
\end{center}

\paragraph{The Bellman benchmark:}
Each success on the public benchmark, called a \emph{public pass}, earns one.
The lab discounts future passes by \(\gamma\in[0,1)\).
Suppose it plans to train broadly on every release and considers tuning
just this once. On a weak checkpoint, tuning raises today's chance of a
pass by \(q-r\). On a capable checkpoint, it lowers that chance by
\(\varepsilon\). In either state, tuning also lowers the chance of a capable successor
by \(h-\ell\). Since broad training resumes from the next release, a capable successor
passes for sure and a weak one with probability \(r\), a difference of
\(1-r\) expected passes. One release later, both paths have used broad
training and again face the same distribution of checkpoints.
Even on a weak checkpoint, the lab strictly prefers broad training when
its discounted gain on the next release exceeds today's loss,
\begin{equation}
\gamma(h-\ell)(1-r)>q-r.
\label{eq:benchmark-bellman}
\end{equation}

\paragraph{What the coarse lab learns:}
Now suppose the lab keeps one valuation for broad training and one for
benchmark tuning. Fix its valuations and let \(\sigma\) be the resulting
probability of tuning. The lab uses this same probability whatever checkpoint
arrives. The \emph{previous} release determines the mix of checkpoints
it receives. A fraction \(1-\sigma\) of predecessors were trained broadly
and a fraction \(\sigma\) were tuned, so the stationary share of capable
checkpoints is \(m=(1-\sigma)h+\sigma\ell\). Since today's recipe choice
does not condition on the checkpoint, both recipes are tried on this same
mixture.

Consider what enters each recipe's valuation. A fraction \(m\) of its
releases start capable. They pass for sure under broad training and with
probability \(1-\varepsilon\) under tuning. On the remaining fraction
\(1-m\), the respective pass probabilities are \(r\) and \(q\).
The lab also gives each recipe credit for the next
release. Whether the successor is capable or weak, the lab faces the same
two recipes and assigns that menu the same expected continuation value \(W\).
Thus its equilibrium valuations satisfy
\[
\begin{aligned}
v_{\mathrm{broad}} &= m+(1-m)r+\gamma W,\\
v_{\mathrm{tune}}  &= m(1-\varepsilon)+(1-m)q+\gamma W.
\end{aligned}
\]
The common continuation value cancels, so tuning's valuation advantage over broad is
\(v_{\mathrm{tune}}-v_{\mathrm{broad}}=(1-m)(q-r)-m\varepsilon\).
The first term counts the extra passes tuning earns on weak checkpoints.
The second counts the passes it gives up on capable ones.

Could the patient Bellman policy sustain itself under learning? Suppose
the lab trains broadly on almost every release. The share of capable
checkpoints then approaches \(h\), the highest either recipe can sustain.
If \((1-h)(q-r)>h\varepsilon\), even on this history a rare tuning trial
gains more passes on weak checkpoints than it loses on capable ones.
At equality the recipes would tie on the mix produced by sustained broad
training. Any positive frequency of tuning brings more weak checkpoints
into both records and tips the comparison toward tuning. As the lab tunes
more often, tuning's advantage in its records grows with the stationary share of capable checkpoints falling toward $\ell$.

\begin{proposition}[]
\label{prop:benchmark-tuning}
\begin{enumerate}
\item[(i)] Broad training at every release is uniquely Bellman-optimal
in both states if and only if~\eqref{eq:benchmark-bellman} holds. Under this
condition, sustained broad training also earns strictly more public passes
on average than any stationary policy that tunes with positive frequency.
\item[(ii)] Suppose \((1-h)(q-r)\geq h\varepsilon\).
For every \(\gamma\in[0,1)\) and finite \(\beta\geq0\), every
joint harmonic trajectory converges to the unique SMVE. Discrete learning
does so almost surely from every initial checkpoint and admissible prior.
The SMVE favors tuning for \(\beta>0\). The unique LSMVE strictly favors
tuning in both states and has public pass rate \(\ell(1-\varepsilon)+(1-\ell)q\).
\end{enumerate}
\end{proposition}

Follow one of those occasional tuning trials when broad training is routine.
It inherits a checkpoint produced by the lab's history of broad training.
If the checkpoint arrives capable and passes, tuning gets credit for a
pass that broad training would have earned for sure. The trial also makes
the \emph{next} checkpoint less likely to be capable. If that successor
fails on a broad release, the failure goes into broad training's record.
For example, take \(r=1/6,\ q=1/3,\ h=3/4,\ \ell=1/4\), and
\(\varepsilon=1/24\). Broad training is uniquely Bellman-optimal whenever
\(\gamma>2/5\). The table gives expected counts per 96 releases.
Each row compares the two recipes
on the same mixture of incoming checkpoints.

\begin{center}
\begin{tabular}{l@{\qquad}c@{\qquad}cc}
\hline
& Capable & \multicolumn{2}{c}{Public passes from today's recipe}\\
Previous releases & checkpoints & Broad training & Benchmark tuning\\
\hline
Sustained broad training   & 72 & 76 & \textbf{77}\\
Sustained benchmark tuning & 24 & 36 & \textbf{47}\\
\hline \\
\end{tabular}
\end{center}

When broad training supplies the checkpoints, tuning gains four passes on
weak checkpoints and loses three on capable ones. That one extra pass is
enough to lead the lab away from broad training. Once tuning becomes
routine, it gains twelve passes on weak checkpoints and loses only one
on capable ones.
A lab choosing a recipe for \emph{every} release also chooses which row it
will face. The informed coarse oracle can rank broad training above
benchmark tuning and thereby implement the patient Bellman policy. It earns
the full-information optimum of 76 passes per 96 releases, so the
representation loss is zero. The limiting learning policy earns 47. The
entire gap of \(29/96\) public passes per release is a loss from learning
(Appendix~\ref{app:benchmark-tuning}).

Goodhart's law raises a further question about what the targeted score
reveals \citep{Strathern1997}. As a test of the \emph{incoming} checkpoint's
capability, the benchmark in this example makes both kinds of error more
often under tuning. A weak checkpoint passes with probability \(1/3\), up
from \(1/6\) (Type~I error). A capable checkpoint fails with probability
\(1/24\), up from zero (Type~II error). The tuned score is also strictly
less informative in the sense of \citet{Blackwell1953}. To reproduce it,
keep the broad score three quarters of the time; otherwise draw an
independent score that passes with probability \(5/6\). This gives the
tuned pass rate for either incoming checkpoint. A rule running in reverse
would have to report a pass after either tuned outcome to reproduce a
capable checkpoint's sure broad pass. It would then pass every weak
checkpoint as well.

If the \emph{released} model passes the public benchmark, will it also solve
a fresh problem testing the same skill? Suppose a pass from a capable
checkpoint transfers under either recipe. On a weak checkpoint, suppose a
broad-training pass reflects mastery while a tuned pass is specific to the
public format. All 76 public passes under sustained broad training then
transfer. Under sustained tuning, only the 23 passes earned on capable
checkpoints transfer, out of 47 public passes.

Incoming capability is determined before training, but the recipe can
change whether the released model solves the fresh problem. Suppose, in
addition, that a broadly trained model that fails the public benchmark
also fails the fresh problem. The broad score then reveals its model's
fresh outcome exactly. Under tuning, a public pass occurs both among
models that solve the fresh problem and among those that fail. The
broad score is therefore strictly more informative in Blackwell's sense
when we compare what each score reveals about fresh performance under
its own recipe.

\subsection{The prevention paradox in healthcare diagnostics}
\label{hp:sec:healthcare}

A clinic hoping to prevent hospital admissions needs to know who is at
risk. It also needs to know whose admission a timely intervention could
avert \citep{Lewis2010}. The distinction matters in practice. In a
randomized rollout across 32 general practices in Wales, clinicians
received a tool for predicting emergency admissions while the health
service offered incentives to focus care on patients at highest risk.
Introducing the tool increased emergency admission rates by about
1 \% \citep{SnooksEtAl2019}. We study one reason why better
information can disappoint. Changing which patients receive care also
changes what the clinic learns about the value of providing it.

Each week, a clinic decides whether to send a doctor to visit a patient
with a chronic condition or to continue routine care. A green patient is
stable and at low risk. An amber patient is stable today but vulnerable
to a flare-up. A red patient is already experiencing one. The old diagnostic
issues one of these three reports at random, each with probability \(1/3\)
independently of the patient's condition and history. The new diagnostic
identifies her condition exactly. Under either diagnostic, the cost of
the care provided reveals the patient's condition after the decision.
The perfect diagnostic strictly Blackwell dominates the uninformative
one \citep{Blackwell1953}. The clinic could reproduce the old system by
discarding each diagnosis, drawing a fresh label uniformly at random,
and using that label both to choose care and to evaluate the outcome.
Table~\ref{hp:tab:primitives} gives the current costs, including illness
and the doctor's time, and the probability of a flare-up next week. The
probability of green next week is \(0.10\) under every state-action
pair, with the remaining probability on amber after accounting for
flares. The clinic discounts next week's cost by \(\gamma=0.9\).

\begin{table}[H]
\centering
\begin{tabular}{l@{\qquad}cc@{\qquad}cc}
\hline
 & \multicolumn{2}{c}{Current cost} & \multicolumn{2}{c}{Probability of a flare next week}\\
Current condition & Routine care & Doctor visit & Routine care & Doctor visit\\
\hline
Amber & 0    & 1    & 0.72 & 0.18\\
Red   & 10   & 4    & 0.81 & 0.18\\
Green & 0.10 & 1.10 & 0.18 & 0.18\\
\hline
\end{tabular}
\caption{Current costs and transitions under routine care and a home visit.}
\label{hp:tab:primitives}
\end{table}

How should the clinic use the new information? During follow-up under
the old diagnostic, even the most favorable history leaves an 18 \%
chance that the patient is already in a flare, and the Bellman-optimal
policy sends a doctor every week. With the new diagnostic, the doctor
can spare a green patient a visit that costs time and leaves her health
prospects unchanged. She should still visit a red patient, for whom
treatment reduces current cost from 10 to 4. She should also visit an
amber patient. Although the patient is stable when the doctor arrives,
a visit reduces her risk of a flare-up the following week from 72 to
18 \%. That benefit more than covers the one-unit cost of the visit.
The better diagnostic saves one visit in ten while preserving preventive
care.

Now suppose the clinic evaluates routine care separately for each report
but keeps a single valuation for its home-visit program. Every visit
updates that valuation using the cost incurred and the patient's
subsequent prospects. These four valuations, if unrestricted, can implement the Bellman policy. The clinic need only rank a doctor's visit above routine care for amber and red patients and below it for green patients. The difficulty is
what the clinic's experience teaches it to rank.

With uninformative reports, the patients receiving visits are
representative of the clinic's patients. With perfect reports, the
clinic can direct the doctor to patients already in a flare. Even a
four-unit visit is worth making in red, where routine care costs ten.
One of those four units pays for the doctor's time, and three are the
burden of illness that remains despite treatment. In amber, routine care
costs nothing today. A visit costs only the doctor's time and leaves the
patient with exactly the same prospects for next week as a red visit.
As visits concentrate in red, the clinic carries the cost of an existing
flare into its assessment of preventing one. In the high-sensitivity
limit, that overstates the cost of an amber visit by exactly three
units. Visiting once and resuming the clinic's usual care the following
week would save about \(0.31\) units in discounted cost. The clinic
assesses an extra cost of about \(2.69\). Now follow the amber patient into the next week. 

If the clinic leaves her on routine care, she is four times as likely to return in a flare as she would have been with a visit today. If she does, the clinic
usually sends the doctor then. Her four-unit visit enters the same
valuation that discouraged visiting her in amber. An occasional
one-unit preventive visit enters that valuation too. What makes the
assessment self-reinforcing is that waiting gives the clinic fewer
of these cheaper visits to learn from and makes the costly red visits
more frequent.

\begin{proposition}[Diagnostic targeting and preventive care]
\label{hp:prop:targeting}
Fix \(\gamma=0.9\) and any finite \(\beta\geq40\). Under each diagnostic,
there is a unique SMVE. It is globally asymptotically stable under the
joint harmonic visit-count dynamics, and discrete learning converges to
it almost surely from every initial state and every admissible prior. Switching to perfect diagnosis reduces the equilibrium visit rate and raises stationary average cost. As \(\beta\to\infty\), the clinic visits after every uninformative report
and only after a red report under perfect diagnosis. In this limit,
perfect diagnosis also raises discounted cost from every common initial
distribution of patient conditions before the first report.
\end{proposition}

\begin{table}[H]
\centering
\begin{tabular}{llrrr}
\hline
Diagnostic & Decision rule & Visit rate & Weeks in a flare & Mean weekly cost\\
\hline
Uninformative & Bellman or coarse & \(100\%\) & \(18\%\) & 1.550\\
Perfect & Bellman & \(90\%\) & \(18\%\) & 1.450\\
Perfect & Coarse & \(43.25\%\) & \(43.25\%\) & 1.740\\
\hline
\end{tabular}
\caption{Stationary care, patient condition, and cost. Learning
outcomes are $\beta\to\infty$ limits.}
\label{hp:tab:welfare}
\end{table}

Judged by the patients who receive a visit, targeting appears to improve
dramatically. Previously, 18 of every 100 visits went to patients in a
flare. With perfect diagnosis, every visit does. Yet patients spend more
than twice as many weeks in a flare (Table~\ref{hp:tab:welfare}).
The missing preventive visits are the ones that could have reached an
amber patient before she became red. In equilibrium, the coarse clinic
and its patients would both have fared better with the original
diagnostic. At every finite \(\beta\geq40\), the reduction in patients'
illness costs under uninformative reports more than pays for the extra
visits, leaving the clinic with a lower average weekly cost.
Appendix~\ref{hp:app:healthcare} proves the proposition and the cost
comparisons.

\subsection{Overtime and backlogs}
\label{sec:overtime-backlogs}

The U.S. Internal Revenue Service began the 2021 filing season with roughly
eight million returns still to process from the previous year. From February
through August, it required processing staff to work ten hours of overtime
per week as they handled both inherited and incoming returns
\citep[pp.~3--4]{GAO2022TaxFiling}. An extra shift in such a setting has
a return that can be easy to miss. It gets work done today and leaves the
next shift with less unfinished work. How much of that return would a
manager see by comparing weeks with and without overtime?

Consider a firm that earns one unit whenever its service team clears all
outstanding work by Friday. Each Monday, the manager chooses regular hours
or authorizes enough overtime to clear the queue. Overtime costs \(c\), so
an overtime week earns \(h=1-c\). Under regular hours, the probability of
clearing the queue is \(q_0\) if the team inherits a backlog and \(q_1\)
if it starts the week clear. Suppose \(0<q_0<h<q_1<1\). Regular staffing
is good at keeping up with incoming work but less effective at catching up
once the team has fallen behind. The Bellman-optimal policy is to authorize overtime when the team inherits
a backlog and to use regular hours when it starts clear. This holds for
every discount factor \(\gamma\in[0,1)\). With a backlog, overtime both
pays for itself this week and gives the team a fresh start next week.
With a clear queue, regular hours earn more this week. If the team does
fall behind, the manager can authorize overtime the following week and
clear the backlog then.

Now suppose the manager keeps one valuation for each staffing plan. Her
weekly report records whether she authorized overtime and whether the team
met its deadline. She pools regular weeks that began with unfinished work and regular weeks that began clear. Follow the week after an overtime shift. The team starts Monday with no outstanding work, stays on regular
hours, and meets Friday's deadline. That success improves the manager's
assessment of regular staffing. The overtime shift that helped make it
possible has already entered the records under the previous week.
This neglect of correlation between consecutive weeks is the source of self-correcting feedback. When the manager authorizes
overtime more often, regular weeks more often begin with a clear queue,
and regular staffing looks more profitable. When she cuts back on overtime, unfinished
work carries over and regular staffing looks less profitable. Suppose that
permanently using regular hours would clear the queue in a fraction of
weeks below \(h\). Frequent overtime then makes regular hours attractive,
while weeks of accumulated backlog make overtime attractive again.

\begin{proposition}[Overtime and backlogs]
\label{prop:overtime-backlogs}
Suppose \(q_0/(1-q_1+q_0)<h<q_1\). For every \(\gamma\in[0,1)\) and
every finite \(\beta\geq0\), harmonic learning converges almost surely to
the unique SMVE from every initial state and admissible prior. As
\(\beta\to\infty\), its overtime probability tends to
\(\sigma^\ast\in(0,1)\). At this limit, overtime and regular weeks earn
the same average net profit. Every policy that independently schedules
overtime each week with probability \(\sigma\in(\sigma^\ast,1)\) earns
strictly higher stationary average profit than the limiting learning policy.
\end{proposition}

To see why, consider an extra overtime week scheduled at random. Judged
against the regular week it replaces, the extra shift breaks even on
average at the limiting policy. But a sustained increase in overtime
also changes what happens in the weeks that remain on regular hours.
More of them start clear. Overtime weeks still earn \(h\), and regular
weeks now earn more.

For example, suppose regular hours clear an inherited backlog with
probability \(0.10\) and keep a clear queue on track with probability
\(0.85\). Let an overtime shift cost \(0.30\). In the limiting learning
equilibrium the manager schedules overtime in one week out of three.
Both kinds of weeks earn \(0.70\) on average.
The informed coarse oracle uniquely maximizes average profit by scheduling
overtime independently in about \(61\%\) of weeks, earning \(0.734\)
per week. Like Alice, he uses the same staffing probability regardless of
Monday's backlog. A manager who conditions staffing on the backlog instead
authorizes overtime in only about \(13\%\) of weeks and earns \(0.830\).

These comparisons separate two welfare losses. The gap of about \(0.096\)
between full-information profit and the coarse-oracle benchmark is a
representation loss: a common staffing probability cannot target overtime
at backlogged weeks. The further gap of about \(0.034\) between the
oracle and the limiting learning outcome is a learning loss. The oracle
accounts for how overtime improves subsequent regular weeks, whereas
Alice's comparison of the two kinds of weeks overlooks this benefit.
Convergence to a unique equilibrium therefore leaves an additional loss
beyond the restriction imposed by the representation.
Appendix~\ref{app:overtime-backlogs} proves the proposition and the Bellman
benchmark, derives the exact coarse-oracle optimum, and gives the welfare
decomposition.

\subsection{Monopolist pricing and the composition of demand}
\label{sec:monopolist-pricing}

A monopolist facing an elastic market earns more today by charging a low
price. The extra sales make up for the lower margin. In an inelastic
market, it earns more by charging a high price. A monopolist that
understands its market also takes into account who will come back. A
price cut that induces bargain shoppers to return changes the clientele
the monopolist faces next week. In the Bellman benchmark, the retailer
weighs today's profit against the value of that change in clientele.
Using data from a U.S. retail chain, \citet{PacielloPozziTrachter2019}
find that households were more likely to leave the chain when the price
of their usual basket rose in the past week.

There are two prices, low \(L\) and high \(H\), and two market states. In the
elastic market \(E\), a large share of customers are price-sensitive.
In the inelastic market \(I\), that share is small. Write \(\Pi_s(x)\)
for current expected profit at price \(s\) in state \(x\). We assume
\(\Pi_L(E)>\Pi_H(E)\) and \(\Pi_H(I)>\Pi_L(I)\). The table gives the
probability that next week's market is elastic. All four probabilities
are strictly between zero and one.

\begin{center}
\begin{tabular}{l@{\qquad}cc}
\hline
Current market & After a low price & After a high price\\
\hline
Elastic   & \(a_L\) & \(a_H\)\\
Inelastic & \(b_L\) & \(b_H\)\\
\hline \\
\end{tabular}
\end{center}

We assume \(a_L\geq a_H\) and \(b_L\geq b_H\). To see why, consider a
bargain shopper who visits the store. At the low price she buys and is
likely to come back. At the high price she leaves empty-handed and shops
elsewhere the following week. When many such shoppers visit, a low price
helps the retailer keep an elastic clientele. Even when few visit,
retaining them can matter. Together with new arrivals, the returning
customers may be enough to make next week's market \emph{elastic}. If there are
no bargain shoppers to retain in \(I\) and fresh arrivals are independent
of price, then \(b_L=b_H\).

Now suppose the retailer keeps one valuation per price, pooling its
experience across the two market elasticities. Consider first a retailer that
usually charges the high price. Bargain shoppers who leave without buying
seldom return. In the resulting mixture of customers, the extra profit from
cutting the price in elastic weeks can be outweighed by the margin the
retailer gives up in inelastic weeks. Even when a cut persuades some
shoppers to come back, the retailer typically charges them the high price
on their next visit and they leave without buying. Its records can
therefore confirm that cutting the price sacrifices profit. A retailer that usually charges the low price runs the opposite
experiment. Its past discounts have given bargain shoppers a reason to
return. When it tries a markup, many of the customers in the store walk
away. The lost sales can outweigh the higher margin on those who remain.
Both retailers learn from price experiments. They reach different
conclusions because they try the alternative price on different customers.

\begin{proposition}[Self-confirming prices]
\label{prop:monopolist-pricing}
Let \(m_H\) and \(m_L\) be the stationary shares of elastic weeks under
sustained high and low pricing, respectively. Let
\(g_E=\Pi_L(E)-\Pi_H(E)>0\) be the gain from a price cut in an
elastic week and \(g_I=\Pi_H(I)-\Pi_L(I)>0\) its cost in an inelastic
week. Fix \(\gamma\in[0,1)\). Sustained high pricing and sustained low
pricing are both supported by strict LSMVE if and only if
\[
 m_H<\frac{g_I}{g_E+g_I}<m_L .
\]
Under these inequalities, for all sufficiently large finite \(\beta\),
harmonic learning converges almost surely from every initial state and
admissible prior to one of two locally asymptotically stable SMVE, each
with positive probability. Their policies approach the two strict
pricing regimes as \(\beta\to\infty\).
\end{proposition}

The cutoff is the fraction of elastic weeks a retailer needs for a price
cut to pay. Both prices lead to the same menu next week, so the coarse
retailer assigns them the same continuation value. As exploration
vanishes, its trials of the other price sample elastic and inelastic
weeks in the stationary proportions generated by its usual price,
as in Theorem~\ref{thm:strict-lsmve}(i).
For example, let the prices be \(1\) and \(2\), with
zero marginal cost. Regulars buy one unit at either price. In \(E\),
bargain shoppers visit and buy two additional units at the low price.
In \(I\), only regulars visit. A fresh group arrives next week with
probability \(0.20\). When bargain shoppers buy this week, repeat visits
raise the probability of having bargain shoppers next week to \(0.95\).
The high price earns \(2\) in either market. The low price earns \(3\)
in \(E\) and \(1\) in \(I\), so it pays whenever more than half of the
weeks are elastic. Under sustained high pricing, bargain shoppers visit one week in five.
Under sustained low pricing, they visit four weeks in five. A high-price
retailer therefore expects to earn just \(1.40\) in the week it tries a cut,
although keeping the low price would earn it \(2.60\) per week in the
long run. The informed retailer charges low when there are bargain
shoppers to retain and high when only regulars visit. It earns \(2.80\)
per week in the long run, and this policy is Bellman-optimal at every
discount factor. Appendix~\ref{app:monopolist-pricing} proves the
proposition and these comparisons.

\subsection{Job search after a layoff}
\label{sec:job-search}

A worker on the market following the Bellman-optimal policy accepts a job when its wage is high enough to justify giving up another week of search. Two prospects
enter that comparison. If she turns down the offer today, how easily
can she find another one? If she takes the job and is later laid off,
how easily can she replace it? When layoffs occur in weak labor markets,
the first prospect is better than the second. This gives the worker a
reason to be selective about the jobs she takes.

Each week, a worker with a regular job opportunity at wage \(w\) can
work or search. Working pays \(w\). With probability \(1-g\) the job
survives and she stays at the same wage next week. Otherwise she
begins next week newly laid off. If she turns down the job, she spends
the week searching and receives a new offer next week with probability
\(\lambda_V\). A worker without an offer can take a casual shift paying
\(b\geq0\) or spend the week searching. In the first week after a layoff,
search produces an offer with probability \(\lambda_I<\lambda_V\).
In ordinary unemployment, the probability is \(\lambda_V\).
An unsuccessful search or a casual shift leaves the worker in ordinary
unemployment the following week. Search pays zero that week. Whenever
an offer arrives, its wage is drawn from the same distribution on a
finite set of regular wages above \(b\).

Now suppose the worker keeps a separate valuation for each paid work
option in each state, but a single valuation for spending a week
searching. Consider a worker who searches immediately after a layoff and
comes up empty. That week enters the same record she consults when she
next decides whether to turn down a job. Her record accurately reflects
how hard it has been to find work. Some of it comes from precisely the
weeks in which jobs were hardest to find.

If she turns down an offer, she searches when new offers arrive more
often than her pooled record suggests. If she takes the job and later
loses it, she assigns that first week of search the same value as
ordinary search. She therefore understates the advantage of searching
now over searching after a layoff, making her more willing to accept a
given wage. Her reservation wage can fall even when pooling lowers the
value she assigns to taking the job, because it can lower the value she
assigns to turning it down by more.

\begin{proposition}[Job search after a layoff]
\label{prop:job-search}
Suppose \(\gamma,g\in(0,1)\) and \(0<\lambda_I<\lambda_V<1\). At every
finite sensitivity \(\beta>0\), every coarse SMVE accepts each regular
wage with strictly higher probability than the correctly represented
worker at the same sensitivity. As $\beta\to\infty$, in every LSMVE the coarse reservation wage is weakly below the Bellman reservation wage. The inequality is
strict if the Bellman worker strictly prefers searching to the casual
shift in ordinary unemployment.
\end{proposition}

For illustration, suppose regular jobs pay \(4\) or \(9\) with equal
probability. A job ends with probability \(1/4\) each week. Search
yields an offer with probability \(3/4\) in ordinary circumstances and
\(1/4\) immediately after a layoff. A casual shift pays \(1/2\), and
the discount factor is \(4/5\). The Bellman reservation wage is
\(153/37\), about \(4.14\). The worker searches when unemployed, turns
down \(4\), and accepts \(9\).
The coarse worker learns to accept both wages. To see what her records
look like under this policy, follow a search spell from the week she
loses her job. That first week produces an offer with probability
\(1/4\). With probability \(3/4\) she gets no offer and enters ordinary
unemployment, where it takes another \(4/3\) weeks on average to find
work. Per spell she therefore spends one week searching immediately
after a layoff and, on average, one week searching in ordinary
unemployment. Her records show one offer per two search weeks. Using
that experience to value search gives her a reservation wage of
\(13/4=3.25\). She accepts \(4\), even though turning it down would
give her a three-in-four chance of another offer next week.

In this example, for every sufficiently large finite \(\beta\), harmonic
learning converges almost surely from every initial state and admissible
prior to the unique SMVE. As sensitivity rises, its probability of
accepting \(4\) tends to one. Even a worker who starts out willing to
wait for \(9\) eventually learns to take the lower wage with high
probability. Distinguishing just the first search week after a layoff
would restore the Bellman policy in the high-sensitivity limit. She
could still pool search after turning down \(4\) with search after
turning down \(9\), since those decisions give her the same prospects.
Appendix~\ref{app:job-search} proves the proposition, derives both
cutoffs in the illustration, and establishes convergence.

\section{Discussion}
\label{sec:discussion}

\subsection{Bayesian updating and dynamic logit choice}
\label{sec:bayesian-updating-dynamic-logit}

What does Alice learn from experimenting with a class? In the bandit setting, she can
treat each reward as a signal of the class's mean payoff
\citep{JehielSatpathy2026}. In an MDP, she also observes the opportunities
her choice opens up. The Bayesian interpretation extends if Alice treats
the reward and the value she assigns to those opportunities as a single
observation.

Suppose Alice believes each class \(s\) has a fixed mean dynamic payoff
\(\theta_s\), with independent priors
\(\theta_s\sim N(v_0(s),\tau_s^2/\kappa_s)\). In her subjective model, the next menu carries no separate information about these means. Given her history, the
chosen class \(s\), and the next menu \(\omega'\), she treats
\(Y_{k+1}=r_{k+1}+\gamma W_\beta(\omega';\vvec_k)\) as a Gaussian signal
with mean \(\theta_s\) and known variance \(\tau_s^2>0\). Writing
\(\mathcal H_k^A\) for Alice's observed history before her period-\(k\)
choice, her posterior mean and variance are
\[
\mathbb E_A[\theta_s\mid\mathcal H_k^A]
=\frac{\kappa_s v_0(s)+\sum_{t<k:\,s_t=s}Y_{t+1}}{\kappa_s+N_k(s)}
=v_k(s),\qquad
\operatorname{Var}_A(\theta_s\mid\mathcal H_k^A)
=\frac{\tau_s^2}{\kappa_s+N_k(s)}.
\]
At every fixed finite sensitivity, Alice samples each class infinitely often
almost surely (Lemma~\ref{lem:harmonic-stability}), so her uncertainty about
each class's mean dynamic payoff vanishes. In the three-product market at
sufficiently high sensitivity, her posteriors concentrate around means that
continue to cycle almost surely (Theorem~\ref{thm:instability-cycling}(iv)).
With positive discounting, the timing matters. If Alice revises her
assessment of a menu today, that revision enters the next observation
involving the menu. Earlier observations retain the continuation value
she assigned to it at the time. Now consider how Alice chooses given these assessments. Let \(q_\omega\)
be a default distribution over the classes in menu \(\omega\). If choosing
probabilities \(\sigma\) costs \(\beta^{-1}D_{\mathrm{KL}}(\sigma\|q_\omega)\),
where \(D_{\mathrm{KL}}\) denotes relative entropy, the optimal probabilities
are proportional to \(q_\omega(s)e^{\beta v(s)}\), and the value of the menu
net of this cost is
\[
\frac{1}{\beta}\log\sum_{s\in\omega}q_\omega(s)e^{\beta v(s)},
\qquad \beta>0.
\]
Our specification takes the default to be \emph{uniform over the available
classes}. The common weight \(1/|\omega|\) cancels from the choice
probabilities, giving ordinary logit, and remains inside the logarithm,
giving precisely \(W_\beta\). Thus a menu whose classes are all worth
\(c\) is worth \(c\), whatever its size.
In the dynamic rational-inattention model of
\citet*{SteinerStewartMatejka2017}, the default is itself chosen optimally
given what the decision maker knows for free. One way uniformity can
arise here is if the classes appear in a fresh, uniformly random order
and identifying their positions takes attention. Before looking, every
position is equally likely to contain Alice's preferred class. Choosing a
position blindly gives uniform class frequencies for free. Favoring a
class requires information about where it appears. At an SMVE, if Alice
takes the reward and next-menu distributions she experiences within each
class as given, her valuations solve the corresponding dynamic choice
problem. The value she can obtain when she reaches tomorrow's menu is
exactly the continuation value she uses to assess today's choice.

\subsection{Verifying a strict LSMVE policy}
\label{sec:policy-verification}

Suppose an analyst begins by guessing which unique class Alice chooses in each feasible menu. Write \(\varphi(x)\) for the prescribed class in state \(x\), and
suppose the policy induces a unique invariant distribution \(\mu^\varphi\).
To verify the policy, the analyst asks how Alice would value taking each alternative
available class once and then resuming \(\varphi\), akin to the one-shot deviation principle.
For a class \(s\) chosen with positive stationary frequency, let
\(\zeta_s\) be \(\mu^\varphi\) conditional on \(\varphi(x)=s\).
For a zero-frequency class, the analyst also guesses the set of
least-rare states for observing \(s\). With a single state or a proposed
tie in dynamic payoffs, she can put all the weight on one of the
guessed states. With a proposed tie among recurrent states sharing a
winning class, she takes \(\zeta_s\) to be \(\mu^\varphi\) conditional
on the guessed set. Let \(\bar\pi_s(x)\) and \(\bar P_s(y\mid x)\)
denote the expected reward and transition probability under the
within-class choice rule. The analyst solves
\[
v(s)=\sum_{x\in X_s}\zeta_s(x)
\left[\bar\pi_s(x)+\gamma\sum_{y\in X}\bar P_s(y\mid x)\,v(\varphi(y))\right],
\qquad s\in\mathcal S.
\]
Discounting gives a unique valuation vector for these guesses. The
analyst checks that \(\varphi(x)\) strictly outranks every alternative
in every feasible menu and that the guessed set for each zero-frequency
\(s\) contains exactly the minimizers of
\(I(x;\vvec)+v(\varphi(x))-v(s)\) over the states offering \(s\).
For each tie she verifies the alternative in
Assumption~\ref{ass:least-rare-observations}(ii) used to choose the
weights, evaluating payoffs at the computed valuations. With equally
sized menus, the equal-payoff alternative also permits transient states. By
Theorem~\ref{thm:strict-lsmve} and its equal-menu extension, a candidate
that passes these checks is a strict LSMVE.
Least rarity thus enters the evaluation of a one-shot deviation. The
comparison applies in every menu, even if two co-occurring classes may draw their valuations from different states.

With the finest representation, each class identifies a single
state-action pair \((x,a)\). Even an action that the candidate policy
never takes is therefore evaluated at \(x\). Writing \(V^\varphi(x)\)
for the discounted value of following the policy from \(x\), the
comparison reduces to the usual Bellman test
\[
V^\varphi(x)\geq\pi_a(x)+\gamma\sum_{y\in X}P_a(y\mid x)V^\varphi(y)
\qquad\text{for every \(x\in X\) and \(a\in A(x)\).}
\]
The prescribed action gives equality. If every alternative gives
strictly less, the candidate is the unique optimal policy.
Consider the farmer in the numerical illustration of
Section~\ref{sec:technology-adoption} at \(\gamma=1/2\). Suppose she
uses the traditional technology in both states. In \(L\), a
one-season trial of the modern technology costs one unit of current
profit. If she returns to traditional farming afterward, the chance of
acquiring know-how adds only \(1/4\) to discounted future profit, so
the trial loses \(3/4\). In \(H\), the same one-season trial raises
current profit from \(3\) to \(6\) and makes her more likely to retain
know-how, which remains valuable when she returns to traditional
farming. Thus non-adoption passes the objective one-shot deviation test
in \(L\) and fails it in \(H\). At this discount factor, a sustained
switch to the modern technology is Bellman-optimal from either state.

Why does non-adoption pass the coarse farmer's test? Under traditional
farming, \(H\) is transient. Know-how eventually fades, and once the
farmer reaches \(L\) she stays there. A single experiment in \(L\)
produces a modern harvest there. To observe a modern harvest in \(H\),
she must first experiment in \(L\), acquire know-how, and try the modern
technology again before that know-how fades. Thus \(L\) uniquely
minimizes total rarity for modern use. The farmer's pooled modern
valuation equals the value of the low-state trial, \(J_L=13/4\).
Her traditional valuations are \(V_L^T=4\) and \(V_H^T=21/4\). Even
when skilled, she compares the return to traditional farming in \(H\)
with what she has learned about modern farming as a beginner.
Non-adoption is therefore subjectively optimal in both states.

\subsection{External and internal regret}
\label{sec:external-internal-regret}

Looking back at the states she visited, could Alice have earned more by choosing a
different class? Suppose the same \(m\) actions are available in every state and
Alice uses the subjectively-bandit representation, keeping one valuation per
action. \emph{External regret} asks how much she would have gained by choosing
one fixed class on every date. \emph{Internal regret} asks a more selective
question: on the dates she chose class \(i\), how much would she have gained
by choosing \(j\) instead? Both comparisons hold fixed the states Alice
actually visited \citep{BlumMansour2007}.

Write \(\bar\pi_i(x)\) for the expected current reward from class \(i\) in
state \(x\). If Alice chose \(s_k\) in state \(x_k\) on date \(k\), the gain
from replacing \(i\) by \(j\), averaged over all \(N\) dates, is
\[
 \Delta_N(i,j)=\frac1N\sum_{k=0}^{N-1}\mathbf1\{s_k=i\}
           [\bar\pi_j(x_k)-\bar\pi_i(x_k)] .
\]
With \([z]_+=\max\{z,0\}\), external and internal regret are respectively
\[
 R_N^{\rm ext}=\max_j\Big[\sum_i\Delta_N(i,j)\Big]_+,
 \qquad
 R_N^{\rm int}=\max_{i,j}[\Delta_N(i,j)]_+ .
\]
Omitting the subscript \(N\) replaces the empirical average by a stationary
expectation. Alice need only observe the reward from the class she chose.

\begin{corollary}[Regret at equilibrium]
\label{cor:regret-equilibrium}
Fix \(\gamma\in[0,1)\) and \(0<\beta<\infty\). Let \(\sigma\) be the choice
vector at an SMVE and \(g_j(\sigma)\) the mean reward from \(j\) under
the induced stationary state distribution. Then
\[
 0\le R^{\rm int}\le R^{\rm ext}
 =\max_j g_j(\sigma)-\sum_i\sigma_i g_i(\sigma)
 \le \frac{\log m}{\beta}.
\]
On the event that learning converges to an SMVE, both empirical regrets
converge almost surely to their values at that equilibrium and vanish
along every high-sensitivity SMVE branch.
\end{corollary}

At equilibrium Alice samples every class against the same mix of states.
She also faces the same menu tomorrow whichever class she chooses today,
so her valuation differences equal the differences in current mean rewards.
Whichever class Alice reconsiders, the best replacement maximizes
\(g_j(\sigma)\). Logit choice gives little weight to classes far below it. Both regrets vanish
along every high-sensitivity equilibrium branch
(Appendix~\ref{app:regret-equilibrium}).

The benchmark-tuning example in Section~\ref{sec:benchmark-tuning} shows
how much the choice of comparison matters. In the unique limiting equilibrium, the
lab tunes every release. On the mix of checkpoints that tuning produces,
it earns 47 public passes per 96 releases, and switching to broad training
on those checkpoints would earn only 36. Yet sustained broad training
supplies more capable checkpoints and earns 76 passes. The informed coarse
oracle can implement that policy with one valuation per recipe. Both regrets
vanish even though learning costs the lab 29 public passes per 96 releases.

When valuations cycle, the class Alice chooses can reveal \emph{when} she
chose it. This separates the two regret comparisons in the three-product
market of Theorem~\ref{thm:instability-cycling}.

\begin{corollary}[Regret along the market cycle]
\label{cor:regret-cycling}
For every sufficiently small fixed \(\delta>0\) and every fixed
\(\gamma\in[0,1)\), there are constants \(c>0\), \(0<C<\infty\), and a
finite \(\bar\beta\) such that, for every finite \(\beta>\bar\beta\),
from every initial market and admissible prior, almost surely
\[
 \limsup_{N\to\infty}R_N^{\rm ext}\le\frac{C}{\beta},
 \qquad
 \min_{i\in\{0,1,2\}}\liminf_{N\to\infty}\Delta_N(i,i+1)\ge c ,
\]
where \(i+1\) is read modulo three.
\end{corollary}

Near uniform choice, shifting offers from the other two products equally
toward \(0\) prolongs demand for \(1\) even more than demand for \(0\).
Over the dates on which Alice offers \(0\), she would therefore earn more
on average by offering \(1\). The same is true
of replacing \(1\) by \(2\) and \(2\) by \(0\). A fixed product, however,
must be offered through all three phases. Over a full turn of the orbit
each fixed product has zero mean profit, and Alice's own mean profit is within
\(O(1/\beta)\) of zero. At high sensitivity a turn takes only
\(O(1/\beta)\) units of learning time. Appendix~\ref{app:regret-cycling}
shows why the gains from these three switches persist when each calendar
date is given equal weight.
External regret vanishes as sensitivity rises even though the welfare
loss in Corollary~\ref{cor:welb-cycling} persists.

\section{Related literature}
\label{sec:related-literature}

Our closest point of contact in the economics of misspecified learning is \citet{EspondaPouzo2021}. In their Markov decision problem, an agent learns which of the transition laws she considers possible best fits her experience. Her policy determines how often she sees each state and action, and these frequencies weight the Kullback--Leibler criterion that selects the best-fitting laws. We share the feedback between behavior and experience. Our misspecification concerns which experiences the decision maker treats as similar or comparable. A farmer, for example, may keep separate assessments of a familiar technology at different levels of know-how, yet use every trial of a new technology with relatively sparse data to revise a single assessment of it. Given this partition, each experiment updates the valuation of the chosen class with the current reward and the assessed continuation at the next menu. This is a nonparametric restriction on how experience enters choice. The analyst can specify the pooling without attributing to the farmer a particular production function, law of skill accumulation, or prior over either. The farmer's own adoption decisions then determine how many of the trials in her record occur after she has acquired the skills that make the technology profitable. This channel complements the evidence of \citet{HannaMullainathanSchwartzstein2014} that even experienced farmers can overlook a productive input dimension.

Structural omissions also appear in models of subjective causal reasoning. In \citet{Spiegler2016}, a decision maker fits the distribution implied by her subjective causal graph to data generated by her behavior. Selection also matters in \citet{Jehiel2018}, where investors assess projects from the returns of projects others chose to implement. Here a single decision maker generates her own sample through the states her choices bring about. In \citet{Jehiel2005}, a player pools observations of an opponent's behavior across situations she treats as analogous. The object pooled here is the return to the decision maker's own choices. In this respect our approach builds on the payoff assessments of \citet{SarinVahid1999} and, more directly, the valuation equilibrium of \citet{JehielSamet2007}, in which moves in the same similarity class share an assessment derived from realized terminal payoffs in extensive-form games. Relatedly, the experience-based equilibrium of \citet{FershtmanPakes2012} asks whether perceived returns to alternative actions are consistent with experience at recurrent points in a dynamic game. Our learner updates the class chosen today using its current reward and the assessed value of the next menu. Today’s choice also changes the states in which other classes will subsequently be sampled, and hence the experiences entering their valuations.

\citet{JehielSatpathy2026} study how such valuations are learned in bandit problems when menus are independently drawn and the observation is the current payoff. There, a rarely chosen class is assessed in the menus in which its valuation disadvantage is smallest. In an MDP it may also take an unlikely sequence of choices to reach one of those menus. The relevant observations minimize the sum of the cost of reaching the state and the cost of choosing the class there. A pessimistic farmer may try the modern technology occasionally
as a novice. To observe its return as an experienced user, she must first acquire know-how and then try it again before her know-how depreciates. Which of these observations survives \emph{conditional on a modern trial} is what disciplines her pessimism. We hold sensitivity fixed during learning and then take its high-sensitivity limit. We use the resistance-tree representation of stationary probabilities \citep{Young1993} to derive this least-rarity restriction. Consider a strict candidate with a unique invariant distribution. Its least-rare observations can identify either a single expected dynamic payoff for a zero-frequency class or the weights on several different payoffs. For instance, recurrent least-rare states with a common winning class enter in proportion to their stationary frequencies. Theorem~\ref{thm:strict-lsmve} uses these observations to characterize strict high-sensitivity limits and establish local stability. We combine a functional transcendence argument with o-minimal geometry to control the equilibrium set even when stationary frequencies depend on policy. For every set of primitives, finitely many real-analytic branches exhaust the equilibria at high sensitivity. Each branch has a limit, even when unchosen classes allow a continuum of MVE.

There is a close counterpart in reinforcement learning with partial observation. \citet{PerkinsPendrith2002} already show that Q-learning with continuous exploration can have self-consistent values in an ergodic partially observed environment. A policy determines the distribution of hidden states sampled at each observation. That distribution determines
the effective rewards and transitions used to evaluate the policy that generated it. Holding these sampling weights fixed yields a discounted Bellman contraction. Updating the policy as values change also moves the weights.\footnote{\citet{KaraYuksel2024} give convergence conditions for Q-learning under general environments that allow for changing behavior when
the empirical conditional rewards and transitions stabilize.} With a common menu, learning admits a potential when the difference in experienced payoffs gives the marginal change in stationary reward from shifting choice between two classes. A separate covariance condition ensures convergence to a unique smooth equilibrium almost surely from every prior. It asks whether raising a rival's valuation disproportionately removes observations with weaker dynamic payoffs, accounting for the change in state visitation. The overtime application illustrates the sign. More overtime leaves the firm with fewer backlogs, which improves what the manager subsequently observes on regular shifts.

The possibility of persistent fluctuations under misspecified learning goes back at least to \citet{Nyarko1991}. \citet{EspondaPouzoYamamoto2021} use a differential inclusion for empirical action frequencies to study Bayesian learning, including a three-action example with cycling in the mean dynamics. \citet{FudenbergLanzaniStrack2021} characterize limit points and stability under endogenous misspecified Bayesian learning. Our three-product market has the same menu every period. Offering one product prolongs spells of demand for the next, so a successful product changes the market in favor of its successor. This change in the composition of demand alone sustains a cycle. For each market in the construction and each fixed discount factor, the smooth equilibrium is unique at every finite sensitivity. At all sufficiently high finite sensitivities, a periodic orbit of the joint valuation and visit-frequency dynamics is almost surely the set of subsequential limits of discrete learning from every prior. The result holds even at zero discount, when each valuation is simply a sample average of the rewards earned by its product. It thus also gives a nonconvergence example for ordinary, fully exploratory Q-learning under a single observation.

\citet{FudenbergRomanyukStrack2017} are particularly close on patience. Their monopolist believes one of two demand curves governs her profits. An intermediate price gives the same prediction under both curves. An impatient seller eventually settles on this uninformative price, while a sufficiently patient seller continues to charge informative prices. The
true profit schedule in their example implies that each informative price also earns less. Our five-menu example isolates a different reason patience can hurt. Each action pays the same amount whenever it is taken, and a strict ranking of the available classes can implement the Bellman policy. What Alice misjudges is where an action leads. Patience induces her to undertake the first of two complementary investments, but she forgoes the second because its return follows a compulsory action whose other uses lead elsewhere. At sufficiently high finite sensitivity, learning converges almost surely from every prior and the more patient learner earns less. In the limiting policy, committing to forgo the first investment raises stationary average payoff. In the two-state job market, assigning greater weight to the continuation also amplifies changes in the composition of job experience. At the patience threshold in that example the unique smooth equilibrium loses stability and an attracting cycle emerges. The prevention application gives a separate information comparison. \citet{Galanis2015} shows how unawareness can make additional information costly. In our clinic, a perfect diagnostic changes who receives a home visit and hence what the clinic learns about visits. Passing over amber patients today produces more costly red patients to visit next week. The clinic could ignore the diagnostic and reproduce its old policy, yet learning selects a policy with higher costs for both the clinic and its patients.

Some of our applications have precedents in \citet{EspondaPouzo2021}. Their job seeker understates the return to turning down an offer and overstates the ease of replacing a job after a layoff. We obtain a wage-by-wage comparison of acceptance probabilities at every positive finite sensitivity and convergence from every prior in the two-wage example. Also, their monopolist who overlooks the effect of past sales on demand has a unique mixed pricing policy. In our market, a price cut recruits the very customers who make future cuts profitable. We give a condition on the two stationary clientele shares under which high and low prices are both self-confirming in the high-sensitivity limit, and learning almost surely selects one of the two regimes. The same learning rule explains why pooling can discipline an assessment in one market and entrench it in another.

\section{Conclusion}
\label{sec:conclusion}

An action can look less attractive to Alice precisely because it makes
her alternatives more rewarding. When she credits a good outcome to
the choice she made that day, she may overlook the earlier choice that
made it possible. Such feedback can make learning self-correcting
without making it efficient. Alice can be right about what she earns
when she takes each action and wrong about how often to take it.
Convergence alone tells us little about welfare. Even when Alice's
categories admit the optimal policy and learning converges to a unique
equilibrium from every prior, better information can leave her worse
off. Conversely, when learning cycles, even the lowest limiting average
reward can exceed the payoff at the unique equilibrium. In either case,
the informed coarse oracle tells us how much better Alice could do
without changing her categories.

One trial can change what the next teaches. A disappointing first
harvest may leave a farmer better equipped to use a technology just
when she has become less willing to try it again. For a farmer who
has learned to favor traditional farming, we show that a run of
subsidized trials can induce sustained adoption where the same number
of widely spaced trials would fail. How much experimentation is needed
also depends on how much the farmer has already experimented. As her
record of modern harvests grows, a fixed number of additional trials
eventually carries too little weight under either schedule.
We have taken participation in the subsidized trials as given. With a
limited budget, how should a policymaker design subsidies to induce
experimentation? How should their size and timing respond to what the
farmer has already tried and earned?

We have taken Alice's similarity classes as given. Drawing finer
distinctions would let her tailor her choices more closely to her
circumstances, but would also leave her with fewer observations per
valuation. How can Alice learn which distinctions are worth making
when her own choices can make the evidence for them so rare? We leave this exciting question open for future research.

\appendix
\section{Stochastic approximation and equilibrium selection}
\label{app:approximation}

Fix the parameters and initial conditions of
Proposition~\ref{prop:continuous-approximation}. All probability-one statements
below concern these fixed parameters. We allow the general fixed, strictly
positive implementation kernel \(\Upsilon\); uniform selection is the special
case \(\Upsilon(a\mid x,s)=1/|A_s(x)|\). Throughout the appendix,
\(\Delta^\circ(\mathcal S)\) denotes the relative interior of the probability
simplex, so every coordinate is positive.

Let \(\mathcal H_k\) be the objective history through state \(x_k\), before
the class and action choices in period \(k\), and let
\(\mathcal G_k:=\mathcal H_k\vee\sigma(s_k,a_k)\). In particular,
\(\mathcal H_k\subseteq\mathcal G_k\subseteq\mathcal H_{k+1}\), and
\(\vvec_k\), \(\mathbf p_k\), and \(x_k\) are
\(\mathcal H_k\)-measurable. These filtrations include objective information
for the analysis; they need not describe Alice's information. Write \(M_2\)
for the finite reward second-moment bound in
Assumption~\ref{ass:reward-moments}.

\subsection{Boundedness and continued sampling}

\begin{lemma}[Stability and sampling]
\label{lem:harmonic-stability}
Under the hypotheses of Proposition~\ref{prop:continuous-approximation},
\[
\sup_{k\ge0}\|\vvec_k\|_\infty<\infty,
\qquad
\liminf_{k\to\infty}\frac{N_k(s)}{k}>0
\quad\text{for every }s\in\mathcal S,
\qquad\text{almost surely}.
\]
Thus, almost every entire sequence
\((\vvec_k,\mathbf p_k)_{k\ge0}\) is contained in a compact subset of
\(\mathbb R^{\mathcal S}\times\Delta^\circ(\mathcal S)\).
\end{lemma}

\begin{proof}
\emph{Boundedness.}
Set \(I_{k,s}:=\mathbf1\{s_k=s\}\) and
\(\varepsilon_{k+1}:=r_{k+1}-\pi_{a_k}(x_k)\). The controlled Markov
property and the moment assumption imply
\[
\mathbb E[\varepsilon_{k+1}\mid\mathcal G_k]=0,
\qquad
\mathbb E[\varepsilon_{k+1}^2\mid\mathcal G_k]\le M_2.
\]
For each class \(s\), the series of martingale differences
\[
\sum_{k\ge0}
\frac{I_{k,s}\varepsilon_{k+1}}{\kappa_s+N_k(s)+1}
\]
has total conditional variance bounded by the deterministic constant
\[
M_2\sum_{k\ge0}\frac{I_{k,s}}{(\kappa_s+N_k(s)+1)^2}
\le M_2\sum_{j\ge1}(\kappa_s+j)^{-2}<\infty.
\]
Its partial sums form an \(L^2\)-bounded martingale with respect to the
post-choice filtration and therefore converge almost surely. On paths with
infinitely many visits to \(s\), Kronecker's lemma applied along the sequence
of visits yields
\[
\frac{\sum_{t<k}I_{t,s}\varepsilon_{t+1}}
{\kappa_s+N_k(s)}\longrightarrow0.
\]
The conditional means \(\pi_a(x)\) are uniformly bounded because \(E\) is
finite. Hence the classwise reward averages
\[
B_k(s):=
\frac{\kappa_s v_0(s)+\sum_{t<k}I_{t,s}r_{t+1}}
{\kappa_s+N_k(s)}
\]
are almost surely bounded. The same conclusion holds on paths with only
finitely many visits, since the sequence is then eventually constant. Taking
the intersection of these probability-one events over the finitely many
classes gives
\(C:=\sup_{k,s}|B_k(s)|<\infty\) almost surely.

The exact averaging identity \eqref{eq:historical-target-average} gives
\[
v_k(s)=B_k(s)+
\frac{\gamma}{\kappa_s+N_k(s)}
\sum_{t<k}I_{t,s}W_\beta(\omega_{t+1};\vvec_t).
\]
Since \(|W_\beta(\omega;\vvec)|\le\|\vvec\|_\infty\), including when
\(\beta=0\), it follows that
\[
\|\vvec_k\|_\infty
\le C+\gamma\max_{t<k}\|\vvec_t\|_\infty,
\qquad k\ge1.
\]
Induction bounds every iterate by
\[
L:=\max\{\|\vvec_0\|_\infty,C/(1-\gamma)\}<\infty.
\]
This argument controls primitive reward averages before bounding the
continuation contribution; it does not presuppose infinite visitation or
bounded temporal-difference noise.

\emph{Continued sampling.}
Let
\[
u_*:=\min_{x\in X,\ s\in\mathcal S(x),\ a\in A_s(x)}
\Upsilon(a\mid x,s)>0.
\]
For each integer \(R\ge1\), consider an auxiliary process whose choice rule
uses valuations clipped coordinatewise to \([-R,R]\). Its valuation update
still uses its actual valuations. Every feasible objective action then has
conditional selection probability at least
\[
\epsilon_R:=u_*e^{-2\beta R}/|\mathcal S|>0
\]
after every history. Let \(p_*\) be the minimum of the strictly positive
primitive transition probabilities and put \(B=|X|\). Fix a representative
pair \((x_s,a_s)\) of class \(s\). From any starting state, strong
connectivity supplies a simple path to \(x_s\) of length at most \(B-1\).
Following that path through suitable feasible actions and then choosing
\(a_s\) has probability at least
\[
\delta_R:=\epsilon_R^B p_*^{B-1}>0.
\]
Thus, conditional on the history at the start of any block of \(B\) periods,
the auxiliary process selects \(s\) somewhere in that block with probability
at least \(\delta_R\). The paths can have different lengths; no assertion
about reaching \(x_s\) at a common exact date is needed.

Let \(J_j(s)\) indicate at least one selection of \(s\) during block
\(j\), consisting of periods \(jB,\ldots,(j+1)B-1\). Then
\(\mathbb E[J_j(s)\mid\mathcal H_{jB}]\ge\delta_R\).
The martingale strong law for the bounded centered block indicators gives
\[
\liminf_{n\to\infty}\frac1n\sum_{j=0}^{n-1}J_j(s)\ge\delta_R
\quad\text{almost surely}.
\]
Indeed, convergence of the martingale series with weights \(1/(j+1)\),
followed by Kronecker's lemma, makes the average centered indicators vanish.
Since \(N_{nB}(s)\ge\sum_{j<n}J_j(s)\), monotonicity between block
endpoints implies \(\liminf_k N_k(s)/k\ge\delta_R/B\) for the auxiliary
process.

Couple this process with the original process using the same class-choice,
action-choice, and outcome randomness. On the event
\(\sup_k\|\vvec_k\|_\infty\le R\) for the original process, the paths
coincide because clipping never changes its choice probabilities. The auxiliary
conclusion holds almost surely for each integer \(R\), and the union of these
bounded-path events has probability one by the first part of the proof.
Therefore every class in the original process has a positive, possibly
path-dependent, lower asymptotic frequency. There is no conditioning of
martingale estimates on a future boundedness event.

Equation~\eqref{eq:empirical-frequencies} now gives
\(\liminf_k\min_s p_{k,s}>0\) almost surely. Every initial and finite-date
frequency is also strictly positive, so \(\inf_{k,s}p_{k,s}>0\) on each
such path. Together with bounded valuations, this proves the compactness
claim.
\end{proof}

\subsection{Proof of Proposition~\ref{prop:continuous-approximation}}

\begin{proof}
We suppress the fixed superscript \(\beta\) in the functions
\(P,\mu,\nu,H,D,G,W\). All computations retain the specified finite
sensitivity and discount factor. The proof proceeds first in coordinates that
make the common learning rate exact, then returns to valuations.

\paragraph{1. Exact common-rate recursion.}
Define
\[
m_{k,s}:=p_{k,s}v_k(s),\qquad
U_k:=(\mathbf m_k,\mathbf p_k),\qquad
\eta_k:=\frac1{\chi+k+1},\qquad
I_{k,s}:=\mathbf1\{s_k=s\}.
\]
Combining \eqref{eq:td-update} and \eqref{eq:frequency-update} gives the
exact identities
\begin{equation}
\begin{aligned}
m_{k+1,s}-m_{k,s}&=\eta_k(I_{k,s}Y_{k+1}-m_{k,s}),\\
p_{k+1,s}-p_{k,s}&=\eta_k(I_{k,s}-p_{k,s}).
\end{aligned}
\label{eq:exact-moment-recursion}
\end{equation}
For a selected class, its new frequency denominator cancels its visit-count
learning rate; for an unselected class, only the common frequency denominator
changes. Thus \eqref{eq:exact-moment-recursion} uses no approximation of a
random denominator.

For \(U=(\mathbf m,\mathbf p)\), write \(v(s)=m_s/p_s\), and define
\begin{align*}
h_s^m(U,x)
&:=\sum_{\substack{a\in A(x)\\\rho(x,a)=s}}
\nu(a\mid x;\vvec)H_a(x;\vvec)-m_s,\\
h_s^p(U,x)
&:=\sum_{\substack{a\in A(x)\\\rho(x,a)=s}}
\nu(a\mid x;\vvec)-p_s.
\end{align*}
Let \(h=(h^m,h^p)\). Conditional on \(\mathcal H_k\), the next state has
law \(P(\vvec_k)(\cdot\mid x_k)\), and the expectation of the realized
update is \(h(U_k,x_k)\). Consequently,
\begin{equation}
U_{k+1}-U_k=\eta_k\bigl[h(U_k,x_k)+M_{k+1}\bigr],
\qquad
\mathbb E[M_{k+1}\mid\mathcal H_k]=0.
\label{eq:state-conditional-recursion}
\end{equation}
The conditional second moments of \(M_{k+1}\) are uniformly bounded whenever
\(U_k\) lies in a fixed compact subset of
\(\mathcal D:=\mathbb R^{\mathcal S}\times\Delta^\circ(\mathcal S)\),
by the reward second-moment bound and
\(|W(\omega;\vvec)|\le\|\vvec\|_\infty\). Correlation between the
reward and the next state does not affect this assertion or the conditional
mean, since expectation is linear.

The stationary average of this drift is
\begin{equation*}
\bar h(U):=\sum_x\mu_x(\vvec)h(U,x)
=\bigl((D_s(\vvec)G_s(\vvec)-m_s)_s,
        (D_s(\vvec)-p_s)_s\bigr).
\end{equation*}

\paragraph{2. Localization and moment bounds.}
For integers \(R\ge1\), use the compact convex sets
\[
K_R:=\{(\mathbf m,\mathbf p)\in\mathcal D:
       p_s\ge1/R,\ |m_s|\le R p_s\text{ for every }s\},
\]
ignoring empty sets, and let
\(\theta_R:=\inf\{k\ge0:U_k\notin K_R\}\).
Lemma~\ref{lem:harmonic-stability} implies that almost every entire path is
contained in some \(K_R\). The indicators
\(\mathbf1\{k<\theta_R\}\) are \(\mathcal H_k\)-measurable.
Since \(\sum_k\eta_k^2<\infty\), the stopped martingale series
\[
\sum_k\eta_k\mathbf1\{k<\theta_R\}M_{k+1}
\]
converges almost surely and in \(L^2\) for every \(R\). On the event
\(\theta_R=\infty\), it equals the unstopped series. A countable
intersection therefore gives convergence of \(\sum_k\eta_kM_{k+1}\)
almost surely on the original process.

We also record two estimates that do not require localization. The primitive
moment assumption implies
\[
\mathbb E\!\left[\sum_k\eta_k^2r_{k+1}^2\right]
\le M_2\sum_k\eta_k^2<\infty,
\qquad
\mathbb E\!\left[\sum_k\eta_k^2|r_{k+1}|\right]
\le\sqrt{M_2}\sum_k\eta_k^2<\infty.
\]
Thus both nonnegative series are finite almost surely. On each compact
interior sample path, \eqref{eq:exact-moment-recursion} consequently gives
\begin{equation}
\begin{gathered}
\|U_{k+1}-U_k\|\le C_R\eta_k(1+|r_{k+1}|),\\
\sum_k\eta_k\|U_{k+1}-U_k\|<\infty,
\qquad
\|U_{k+1}-U_k\|\longrightarrow0.
\end{gathered}
\label{eq:increment-control}
\end{equation}
For the last conclusion, finiteness of \(\sum_k\eta_k^2r_{k+1}^2\)
implies \(\eta_k|r_{k+1}|\to0\).

\paragraph{3. Controlled Markov averaging.}
The support graph of \(P(\vvec)\) equals the primitive transition graph,
because class logit and the implementation kernel are strictly positive.
Hence \(P(\vvec)\) is irreducible at every finite valuation vector.
Its invariant distribution \(\mu(\vvec)\) is smooth: the finite invariant
distribution system has a unique normalized solution, and eigenvalue \(1\)
is simple. The choice probabilities and continuation operator are smooth at
every fixed finite sensitivity, including \(\beta=0\). It follows that
\(h\), \(\bar h\), and \(\mu\) are locally Lipschitz on
\(\mathcal D\).

Let
\[
g(U,x):=h(U,x)-\bar h(U),
\qquad
\Pi(\vvec):=\mathbf1\mu(\vvec),
\]
where \(\mathbf1\) is the column vector of ones indexed by objective states.
View \(g(U,\cdot)\) as a matrix with rows indexed by states, so that
\(\mu(\vvec)g(U,\cdot)=0\). The finite-state Poisson equation has solution
\begin{equation}
\begin{aligned}
u_U&=(I-P(\vvec)+\Pi(\vvec))^{-1}g(U,\cdot),\\
u_U-P(\vvec)u_U&=g(U,\cdot),
\qquad \mu(\vvec)u_U=0.
\end{aligned}
\label{eq:controlled-poisson}
\end{equation}
Indeed, on constant vectors the matrix being inverted is the identity, and
on the \(\mu(\vvec)\)-mean-zero subspace it is \(I-P(\vvec)\), whose
kernel is trivial by irreducibility. This argument allows other eigenvalues
on the unit circle, so it does not require aperiodicity. Smooth matrix
inversion gives boundedness and Lipschitz continuity of \(u_U\) on each
\(K_R\).

Writing \(u_k=u_{U_k}\), equation~\eqref{eq:controlled-poisson} gives
\[
g(U_k,x_k)=u_k(x_k)-u_k(x_{k+1})+\zeta_{k+1},
\qquad
\zeta_{k+1}:=u_k(x_{k+1})-(P(\vvec_k)u_k)(x_k).
\]
For each realized history, \(\zeta_{k+1}\) is centered under the transition
law \(P(\vvec_k)(\cdot\mid x_k)\). For each fixed \(R\), the indicator
\(\mathbf1_{\{k<\theta_R\}}\) is known at date \(k\), and \(u_U\) is
uniformly bounded on \(K_R\). Thus \(\mathbf1_{\{k<\theta_R\}}\zeta_{k+1}\)
is a bounded martingale difference, and its series with weights \(\eta_k\)
converges almost surely since \(\sum_k\eta_k^2<\infty\). This holds
simultaneously for all integer \(R\). By Lemma~\ref{lem:harmonic-stability},
almost every path stays in some \(K_R\) for all dates, so the original
series \(\sum_k\eta_k\zeta_{k+1}\) converges almost surely as well.

For the remaining term, summation by parts yields, for \(n\le m\),
\begin{align*}
\sum_{k=n}^m\eta_k\bigl[u_k(x_k)-u_k(x_{k+1})\bigr]
={}&\eta_nu_n(x_n)-\eta_mu_m(x_{m+1})\\
&+\sum_{k=n+1}^m
\bigl[\eta_ku_k(x_k)-\eta_{k-1}u_{k-1}(x_k)\bigr].
\end{align*}
On a path contained in \(K_R\), the variation sum is absolutely bounded by
\[
C_R\sum_{k=n+1}^m|\eta_k-\eta_{k-1}|
+L_R\sum_{k=n+1}^m\eta_{k-1}\|U_k-U_{k-1}\|.
\]
The first infinite series converges because \(\eta_k\) decreases to zero;
the second converges by \eqref{eq:increment-control}. The terminal boundary
term tends to zero. It follows that
\begin{equation}
\sum_k\eta_k g(U_k,x_k)\quad\text{converges almost surely}.
\label{eq:markov-noise-summability}
\end{equation}
Thus averaging the controlled state process is justified without treating
successive states as independent or requiring geometric mixing of the
one-step chain.

\paragraph{4. The limiting flow.}
Combining \eqref{eq:state-conditional-recursion} and
\eqref{eq:markov-noise-summability}, write
\begin{equation*}
U_{k+1}-U_k=\eta_k\bar h(U_k)+\xi_{k+1},
\qquad
\xi_{k+1}:=\eta_k\bigl[g(U_k,x_k)+M_{k+1}\bigr],
\end{equation*}
where \(\sum_k\xi_{k+1}\) converges almost surely.
The drift \(\bar h\) is locally Lipschitz. Under the smooth change of
coordinates
\[
\mathcal T(\mathbf m,\mathbf p)=(\mathbf m/\mathbf p,\mathbf p),
\]
with division coordinatewise, its ODE becomes
\[
\dot v(s)=\frac{\dot m_s-v(s)\dot p_s}{p_s}
=\frac{D_s(\vvec)}{p_s}\bigl[G_s(\vvec)-v(s)\bigr],
\qquad
\dot p_s=D_s(\vvec)-p_s.
\]
This is exactly \eqref{eq:joint-mean-field}.

This ODE has a global forward flow on the interior domain. To see this, let
\(\underline r:=\min_{(x,a)\in E}\pi_a(x)\) and
\(\overline r:=\max_{(x,a)\in E}\pi_a(x)\). For any initial valuation
vector, set
\[
\ell:=\min\{\min_s v_0(s),\underline r/(1-\gamma)\},
\qquad
b:=\max\{\max_s v_0(s),\overline r/(1-\gamma)\}.
\]
The box \([\ell,b]^{\mathcal S}\) is forward invariant: at a lower
boundary the expected dynamic payoff \(G_s(\vvec)\) is at least
\(\underline r+\gamma\ell\ge\ell\), and at an upper boundary it is at most
\(\overline r+\gamma b\le b\). Multiplication by the positive factors
\(D_s/p_s\) preserves these inward inequalities. On this valuation box,
continuity and positivity give
\(d:=\min_{\vvec,s}D_s(\vvec)>0\). The frequency equation gives
\[
p_s(t)=e^{-t}p_s(0)+\int_0^t e^{-(t-u)}D_s(\vvec(u))\,\mathrm du
\ge e^{-t}p_s(0)+(1-e^{-t})d
\ge\min\{p_s(0),d\}>0.
\]
Also \(\sum_s p_s(t)=1\). These bounds preclude finite-time escape or
approach to the frequency boundary and prove existence of a global forward
flow. Uniform versions of the same bounds hold for all initial points in a
fixed compact interior set. Let \(\Psi_h\) denote the corresponding flow
in the \(U\) coordinates; then
\(\mathcal T\circ\Psi_h=\Phi_h\circ\mathcal T\).

\paragraph{5. Tracking on finite learning-time intervals.}
Let \(\widehat U(t)\) be the piecewise-linear interpolation of \(U_k\)
at \(\tau_k\). Work on the probability-one event on which the preceding
bounds and series convergence hold. Convergence of \(\sum_k\xi_{k+1}\)
implies that the accumulated interpolated perturbation on every interval
starting after \(\tau_n\) has norm bounded by a number \(\epsilon_n\to0\).
More explicitly, full-step contributions are tail partial sums of this
convergent series, and partial steps contribute at most
\(2\sup_{k\ge n}\|\xi_{k+1}\|\to0\).

Fix \(T>0\). The interpolated path and the ODE trajectories starting from
it lie in a common compact interior set, by Lemma~\ref{lem:harmonic-stability}
and step~4. Let \(L\) be a Lipschitz constant for \(\bar h\) on a compact
convex enlargement of that set. Replacing the piecewise-constant drift
\(\bar h(U_k)\) by \(\bar h(\widehat U(t))\) over an interval of length
\(T\) incurs an error at most
\(LT\sup_{k\ge n}\|U_{k+1}-U_k\|\), which vanishes by
\eqref{eq:increment-control}. The integral equation and Gronwall's inequality
therefore give
\[
\sup_{0\le h\le T}
\|\widehat U(\tau_n+h)-\Psi_h(U_n)\|
\le e^{LT}\left(\epsilon_n+
LT\sup_{k\ge n}\|U_{k+1}-U_k\|\right)\longrightarrow0.
\]
The same estimate applies when the starting time lies inside a step: the
additional fractional-step error vanishes, and the mesh \(\eta_n\) tends
to zero. Hence \(\widehat U\) is an asymptotic pseudo-trajectory of
\(\Psi\).

The image \(\mathcal T(\widehat U(t))\) is then an asymptotic
pseudo-trajectory of \(\Phi\), since \(\mathcal T\) is Lipschitz on the
relevant compact sets and conjugates the two flows. It remains to compare this
image with the direct linear interpolation \(Z(t)\) stated in the
proposition. Both curves agree at every \(\tau_k\). For
\(t\in[\tau_k,\tau_{k+1}]\), Lipschitz continuity of \(\mathcal T\)
gives
\[
\|Z(t)-\mathcal T(\widehat U(t))\|
\le 2L_{\mathcal T}\|U_{k+1}-U_k\|\longrightarrow0.
\]
Uniform continuity of \(\Phi_h\) on compact sets, uniformly for
\(0\le h\le T\), transfers the asymptotic pseudo-trajectory property to
\(Z\). This proves \eqref{eq:apt-property} for the interpolation specified
in the main text.

\paragraph{6. The limit set.}
The path \(Z\) is relatively compact in the interior domain by
Lemma~\ref{lem:harmonic-stability}. Its limit set is therefore nonempty and
compact. It is connected because it is the intersection of the nested compact
connected closures of continuous path tails. Since the increments vanish,
this set also equals the set of subsequential limits of
\((\vvec_k,\mathbf p_k)\).

The global continuous forward flow and the relatively compact asymptotic
pseudo-trajectory satisfy the hypotheses of
\citet[Theorem~5.7(i)]{Benaim1999}. The limit set is consequently invariant
and internally chain transitive: within that set, any two points can be joined
by finitely many ODE segments of arbitrarily prescribed minimum duration,
with arbitrarily small jumps between consecutive segments. This proves the
remaining assertion. If the flow has a globally asymptotically stable
equilibrium, \citet[Theorem~6.9]{Benaim1999} further gives almost-sure
convergence to that equilibrium, as stated after the proposition.
\end{proof}

\subsection{Reaching an attractor from every prior}

\begin{lemma}[Positive probability of approaching an attractor]
\label{lem:positive-attractor-capture}
Under Assumptions~\ref{ass:reward-moments} and~\ref{ass:communication},
fix finite \(\beta\ge0\) and \(\gamma\in[0,1)\). Let \(A\) be a compact
asymptotically stable invariant set of the joint ODE~\eqref{eq:joint-mean-field}.
From every initial state, finite initial valuations, and positive prior
counts, the distance from \((\vvec_n,\mathbf p_n)\) to \(A\) tends to
zero with positive probability. If \(A\) is a periodic orbit, then on
this event it is almost surely the entire set of subsequential limits.
\end{lemma}

\begin{proof}
First suppose learning starts near \(A\) with a large total count.
In moment coordinates \(U=(\mathbf m,\mathbf p)\), choose a compact
neighborhood \(K\) of the attractor in its basin and a time \(T>0\)
such that the time-\(T\) flow sends \(K\) into its interior.
Choose a larger compact neighborhood \(K'\) in the basin whose
interior contains the flow from \(K\) over \([0,T]\).
Conditional on \(U_n\in K\) and the history at \(n\), the probability
of ever leaving \(K'\) is at most \(C/(\chi+n)\) for large total count
\(\chi+n\), uniformly in the objective state.

To obtain this bound, stop at the first exit from \(K'\) after \(n\).
In the decomposition~\eqref{eq:state-conditional-recursion}--\eqref{eq:controlled-poisson},
the update and Poisson martingale differences have bounded conditional
second moments before exit. For any fixed \(a>0\), the conditional
maximal inequality bounds the probability that their stopped partial
sums, weighted by \(\eta_j\), ever exceed \(a\) by
\(C a^{-2}\sum_{j\ge n}\eta_j^2\).
The boundary terms in the Poisson summation by parts are \(O(\eta_n)\).
The variation sum has conditional expected absolute size at most
\(C\sum_{j\ge n}(|\eta_{j+1}-\eta_j|+\eta_j^2)\), since a step
starting in \(K'\) has size at most \(C\eta_j(1+|r_{j+1}|)\).
The probability that any such step exceeds \(a\) is likewise at most
\(C a^{-2}\sum_{j\ge n}\eta_j^2\).
All these tail bounds are \(O(1/(\chi+n))\) for fixed \(a\).
Choose \(a\) small relative to the margins in the two neighborhood
inclusions. Outside an event of this order, Markov's inequality and
the finite-horizon estimate in the proof of
Proposition~\ref{prop:continuous-approximation} keep each successive
block of length \(T\) inside \(K'\) and return its endpoint to \(K\).
Taking the first mesh point at or after each block endpoint preserves
both inclusions for large \(\chi+n\). On this event the limit set
lies in \(A\) by \citet[Theorem~6.10]{Benaim1999}.

We now show how learning can reach \(K\) from any prior. Start an
auxiliary learner at a point \((\mathbf w_0,\mathbf q_0)\in A\),
in the given objective state, with prior counts
\(\kappa'_s=Lq_{0,s}\). For large \(L\) the preceding bound applies
at date zero, so this learner approaches \(A\) with positive probability.
On its realized history of states, actions, and rewards, compute also
the updates from the original prior. Both learners have the same
visit counts \(N_n(s)\), hence their frequency vectors differ by
\(O(1/n)\). Under the auxiliary law, its valuations \(\mathbf w_n\)
are almost surely bounded and every class is sampled infinitely often
by Lemma~\ref{lem:harmonic-stability}. Subtracting the two visit
averages~\eqref{eq:historical-target-average} and using the Lipschitz
constant one of \(W_\beta\) gives
\[
 |v_n(s)-w_n(s)|\le
 \frac{C+\gamma\sum_{j<n:\,s_j=s}\|\vvec_j-\mathbf w_j\|_\infty}
      {\kappa_s+N_n(s)} .
\]
Here \(C\) bounds
\(\big|\kappa_s v_0(s)-\kappa'_s w_0(s)+(\kappa'_s-\kappa_s)w_n(s)\big|\)
along the history. Induction first bounds the running maximum of the
differences by \(\max\{\|\vvec_0-\mathbf w_0\|_\infty,
C/[(1-\gamma)\min_s\kappa_s]\}\). Taking the limsup over the visit
averages then gives \(B\le\gamma B\), where
\(B=\limsup_n\|\vvec_n-\mathbf w_n\|_\infty\). Thus the two learners'
valuations also approach one another.

On the auxiliary event of approaching \(A\), the original-prior updates
eventually lie in \(\operatorname{int}K\). In particular, they lie there
with positive probability at arbitrarily late deterministic dates under
the auxiliary law. Over each finite horizon the two learners'
laws are mutually absolutely continuous because they use the same
primitive kernel and both assign positive probability to every feasible action.
Thus entry also has positive probability under the original law.
At a sufficiently late such date the conditional bound above gives
positive probability of approaching \(A\). If \(A\) is a periodic
orbit, its only nonempty compact invariant subset is the whole orbit.
Proposition~\ref{prop:continuous-approximation} gives the last assertion.
\end{proof}

\subsection{Stochastic selection of SMVE}
\label{app:smve-selection}

\begin{proof}[Proof of Theorem~\ref{thm:smve-selection}]
Part~(i) follows from Lemma~\ref{lem:positive-attractor-capture} applied
to the singleton joint steady state. For part~(ii), fix a linearly
unstable SMVE \(\vvec^*\) and suppress \(\beta\) in the notation.
Write \(d_s=D_s(\vvec^*)>0\), \(W_y(\vvec)=W_\beta(\mathcal S(y);\vvec)\),
and \(U^*=((d_sv^*(s))_s,d)\) in the moment coordinates of
\eqref{eq:exact-moment-recursion}. Use independent coordinates on the
frequency simplex throughout.

\emph{Variation in an expanding direction.}
Take a nonzero, possibly complex, left eigenvector \(\ell\) of
\(\mathrm D_{\vvec}G(\vvec^*)-I\) with eigenvalue \(\lambda\),
\(\Re\lambda>0\). By~\eqref{eq:equilibrium-jacobian}, \((\ell,0)\)
is a left eigenvector of the joint linearization. Since \(v(s)=m_s/p_s\),
the corresponding covector in moment coordinates is
\[
 L(\delta U)=\sum_s c_s\bigl(\delta m_s-v^*(s)\delta p_s\bigr),
 \qquad c_s=\ell_s/d_s .
\]
For a step from state \(x\) with selected class \(s\), reward \(r\),
and successor \(y\), let
\(b_U=(e_s[r+\gamma W_y(\vvec)]-\mathbf m,e_s-\mathbf p)\)
be the realized moment update divided by \(\eta_n=(\chi+n+1)^{-1}\).
Here \(e_s\) is the class unit vector.
The Poisson equation~\eqref{eq:controlled-poisson} makes
\[
 \xi_U=b_U-\bar h(U)+u_U(y)-u_U(x)
\]
conditionally mean zero given \(U,x\). At \(U^*\), \(\bar h(U^*)=0\),
so the projected innovation is
\[
 Z=L\xi_{U^*}
   =c_s[r+\gamma W_y(\vvec^*)-v^*(s)]+\phi(y)-\phi(x),
 \qquad \phi(x)=Lu_{U^*}(x).
\]
Let \(z(x,s)\) be its mean conditional on \(x,s\), with the quantities
in \(Z\) held fixed. This mean depends only on the within-class selection
rule and the primitive joint law of the reward and next state.

Suppose \(z(x,s)=0\) for every feasible \(x,s\). Average \(Z\) under
the stationary law induced by any frozen valuation \(\mathbf w\), and
denote this expectation by \(\mathbb E_{\mathbf w}\). The terms
\(\phi(y)-\phi(x)\) cancel by stationarity, giving
\(\mathbb E_{\mathbf w}[c_s\{r+\gamma W_y(\vvec^*)-v^*(s)\}]=0\).
Evaluating the continuation payoff at \(\mathbf w\) therefore gives
\[
 \sum_s c_sD_s(\mathbf w)\bigl[G_s(\mathbf w)-v^*(s)\bigr]
 =\gamma\,\mathbb E_{\mathbf w}
       \bigl[c_s\{W_y(\mathbf w)-W_y(\vvec^*)\}\bigr].
\]
Differentiate at \(\mathbf w=\vvec^*\). On the left each derivative of
\(D_s\) multiplies a zero equilibrium prediction error. On the right
the derivative of the sampling law multiplies a difference that vanishes
at every \(y\). The derivative of \(W_y\) is the logit vector on the
successor menu, including its uniform value at \(\beta=0\). Hence
\[
 (1+\lambda)\ell=\ell\,\mathrm D_{\vvec}G(\vvec^*)=\gamma\ell B,
 \qquad
 B_{sj}=\mathbb E_{\vvec^*}
 \bigl[\sigma^\beta(j\mid\mathcal S(y);\vvec^*)\mid s\bigr].
\]
Since \(B\) is row stochastic, this identity would give
\(|1+\lambda|\,\|\ell\|_1=\gamma\|\ell B\|_1\le\gamma\|\ell\|_1\).
This is impossible because \(\ell\ne0\) and
\(|1+\lambda|\ge1+\Re\lambda>1>\gamma\). Thus some \(z(x_0,s)\ne0\).
The logit-weighted mean of \(z(x_0,\cdot)\) is zero, so two feasible
classes give different conditional means in \(x_0\). Consequently
\(\mathbb E_{\vvec^*}[|Z|^2\mid x_0]\ge
\mathbb E_{\vvec^*}[|z(x_0,s)|^2\mid x_0]>0\).

Let \(J_*=\mathrm D\bar h(U^*)\) and let \(\Pi_+,\Pi_-\) be the
spectral projections onto its expanding and complementary real generalized
eigenspaces, respectively, along one another. Since \(LJ_*=\lambda L\),
if \((J_*-\zeta I)^kw=0\) with \(\Re\zeta\le0\), then
\((\lambda-\zeta)^kLw=0\). Thus \(L=L\Pi_+\), and
\(|L\xi_U|\le\|L\|\,\|\Pi_+\xi_U\|\). The positive second moment of
\(Z=L\xi_{U^*}\) therefore gives a positive lower bound for
\(\mathbb E[\|\Pi_+\xi_U\|^2\mid U,x_0]\) near \(U^*\). This moment
is continuous there by smoothness of the choice rule and Poisson solution
and domination by \(C(1+r^2)\) under each primitive law.

\emph{Visits to the state supplying variation.}
On \(\Gamma=\{\vvec_n\to\vvec^*\}\), the empirical state distribution
\(\widehat\mu_n=n^{-1}\sum_{k<n}\delta_{x_k}\) converges almost surely to
\(\mu(\vvec^*)\). To see this, for each \(y\) the bounded martingale
differences \(\mathbf1\{x_{k+1}=y\}-P(\vvec_k)(y\mid x_k)\) have sample
average tending to zero. Shifting the state count by one date changes
it by at most one, and \(P(\vvec_k)\to P(\vvec^*)\) on \(\Gamma\).
Hence \(\widehat\mu_n[I-P(\vvec^*)]\to0\). Every limit point is invariant
for \(P(\vvec^*)\), whose invariant law is unique by communication.
Applying the same martingale strong law to class choices minus their
conditional logit probabilities gives \(\mathbf p_n\to d\). These
strong laws hold on a common probability-one event for all states and
classes. The argument thus applies to any convergent valuation sequence,
including one with a random limit. Its joint limit is a steady state
by the invariance in Proposition~\ref{prop:continuous-approximation}.
On \(\Gamma\), \(U_n\to U^*\) and
\[
 \sum_{k=n}^{2n-1}\mathbf1\{x_k=x_0\}
 = n\mu_{x_0}(\vvec^*)+o(n),\qquad \mu_{x_0}(\vvec^*)>0.
\]

\emph{Avoidance with square-integrable rewards.}
Write \(\xi_{n+1}\) for the innovation \(\xi_{U_n}\) at date \(n\),
\(u_n=u_{U_n}\), and \(\widehat U_n=U_n+\eta_n u_n(x_n)\). The moment recursion
and Poisson equation give, on steps with both endpoints in a compact
subset of the interior and for all sufficiently large \(n\),
\begin{equation}
 \widehat U_{n+1}-\widehat U_n
   =\eta_n[\bar h(\widehat U_n)+\xi_{n+1}]+e_{n+1},
 \qquad \|e_{n+1}\|\le C\eta_n^2(1+|r_{n+1}|).
 \label{eq:poisson-corrected-update}
\end{equation}
The exact remainder is
\[
 e_{n+1}=\eta_{n+1}u_{n+1}(x_{n+1})-\eta_nu_n(x_{n+1})
          +\eta_n[\bar h(U_n)-\bar h(\widehat U_n)].
\]
The bound follows from local Lipschitz continuity of \(u_U,\bar h\),
\(\|U_{n+1}-U_n\|\le C\eta_n(1+|r_{n+1}|)\),
\(\|\widehat U_n-U_n\|=O(\eta_n)\), and
\(|\eta_{n+1}-\eta_n|\le\eta_n^2\).

We follow the local reduction in the proof of
\citet[Theorem~2.1.4(ii)]{RaimondTarres2023} and give the stopping-time
argument below. Fix a compact
neighborhood \(K\) of \(U^*\) in the interior. On the ambient coordinate
space choose a smooth compactly supported field \(f\) agreeing with
\(\bar h\) on a neighborhood of \(K\), and denote its flow by \(\Psi\).
Embed the corrected iterates at the integer dates by setting
\(\widehat U(n+s)=\Psi_{s\eta_n}(\widehat U_n)\) for \(0\le s<1\).
With \(\xi^K_{n+1}=\mathbf1\{U_n\in K\}\xi_{n+1}\), define \(M,R\)
to start at zero and be constant between integer dates, with jumps
\[
 \Delta M_{n+1}=\eta_n\xi^K_{n+1},\qquad
 \Delta R_{n+1}=\widehat U_{n+1}-\Psi_{\eta_n}(\widehat U_n)-\Delta M_{n+1}.
\]
In the completed step filtration \(\mathcal F_t=\mathcal H_{\lfloor t\rfloor}\),
\(M\) is a square-integrable martingale, \(R\) is adapted with finite
variation on every bounded interval, and the embedded process satisfies
\[
 \widehat U(t)-\widehat U(0)
 =\int_0^t\eta_{\lfloor s\rfloor} f(\widehat U(s))\,\mathrm ds+M_t+R_t .
\]
On \(\Gamma\), both \(U_n\) and \(\widehat U_n\) tend to \(U^*\), and
the within-step displacement is at most \(\eta_n\|f\|_\infty\).
Eventually \(\xi^K_{n+1}=\xi_{n+1}\) and \(f(\widehat U_n)=\bar h(\widehat U_n)\).
Since \(f\) is bounded and globally Lipschitz, its flow step differs
from its Euler step by \(O(\eta_n^2)\). Equation~\eqref{eq:poisson-corrected-update}
then gives, eventually on \(\Gamma\),
\[
 \sqrt{n+1}\sum_{k\ge n}\|\Delta R_{k+1}\|
 \le C\sum_{k\ge n}\sqrt{k+1}\,\eta_k^2(1+|r_{k+1}|)\longrightarrow0 .
\]
The series on the right has finite expectation by the reward moment bound.

Put \(\alpha(t)^2=\sum_{k\ge\lfloor t\rfloor}\eta_k^2\asymp(1+t)^{-1}\)
and \(\tau(t)=2t+2\). Write \(\langle M\rangle_{t,u}\) for the trace
of the predictable quadratic variation over \((t,u]\), and set
\(M^\pm=\Pi_\pm M\). On \(\Gamma\), the visit count in \(x_0\) and
the positive conditional variance there give the first bound below.
The localized second-moment bound gives the second. For all large \(t\),
\[
 \langle M^+\rangle_{t,\tau(t)}\ge c\alpha(t)^2,
 \qquad \langle M\rangle_{t,\infty}\le C\alpha(t)^2 .
\]
The upper tail bound also holds for \(M^+\) up to the factor
\(\|\Pi_+\|^2\). On the same window the complementary bracket satisfies
\[
 \langle M^-\rangle_{t,\tau(t)}
 \le\|\Pi_-\|^2\langle M\rangle_{t,\infty}
 \le C'\langle M^+\rangle_{t,\tau(t)} .
\]
Moreover, \(\mathbb E\sum_{k\ge0}\sqrt{k+1}\|\Delta M_{k+1}\|^2<\infty\),
so \(\sum_{s\ge t}\|\Delta M^-_s\|^2=o(\alpha(t))\) almost surely.

\emph{The stopping-time condition.}
Given the drift, bracket, and variation estimates above, the avoidance
criterion can be stated in terms of a nondecreasing function
\(\kappa:[0,1]\to[0,1]\) with \(\kappa(q)\ge q\) and
\(\kappa(0)=\lim_{q\downarrow0}\kappa(q)=0\).
It suffices that, for some constant \(C_0<\infty\), every \(t\) and
stopping time \(T>t\) satisfy
\[
 \mathbb E_t\!\left[\|\Delta M_T\|^2\mathbf1_{\{T<\infty\}}\right]
 \le C_0\alpha(t)^2\kappa(q),
 \qquad q=\Pr(T<\infty\mid\mathcal F_t),
\]
where \(\mathbb E_t\) conditions on \(\mathcal F_t\). The conclusion
is \(\Pr(\Gamma)=0\).

To verify the estimate, recall that
\(\|\xi^K_{n+1}\|\le C(1+|r_{n+1}|)\). The finitely many primitive
reward laws are square-integrable, so for every integer \(A\ge1\),
\[
 \mathbb E\!\left[\|\xi^K_{n+1}\|^2
       \mathbf1_{\{\|\xi^K_{n+1}\|>A\}}\mid\mathcal H_n\right]
 \le\omega(A),\qquad \omega(A)\longrightarrow0 .
\]
If \(T\) selects an innovation of norm at most \(A\), then
\(\|\Delta M_T\|^2\le A^2\alpha(t)^2\). For larger innovations, summing over
\emph{all} jumps after \(t\) bounds their contribution even if \(T\)
selects a jump by its realized size. The conditional expectation is
therefore at most \(\alpha(t)^2[A^2q+\omega(A)]\). The infimum \(g(q)\)
of the bracketed expressions over \(A\) is increasing and concave,
with \(1\le g(1)<\infty\) and \(g(q)\to g(0)=0\) as \(q\downarrow0\).
Thus \(\kappa(q)=g(q)/g(1)\) and \(C_0=g(1)\) give the required bound,
including on \(\{q=0\}\).

In the expanding coordinate of \citet[Sections~3.2--3.3]{RaimondTarres2023},
\(Y=X^+-\psi(X^-)\), where \(X=\widehat U-U^*\) in spectral
coordinates and \(\psi\) is the local center-stable graph, the martingale
is \(N=M^+-\int D\psi(X^-_{s-})\,\mathrm dM^-_s\). Extend \(\psi\)
by a smooth cutoff. Then \(D\psi\) is bounded, so the stopped-jump
estimate holds for \(N\) with the same \(\kappa\) and a fixed change of
constant. Since \(D\psi(0)=0\) and the complementary bracket is controlled
on each window, the lower bracket bound persists on \(\Gamma\).
The quadratic Taylor bound for \(\psi\) bounds the tail variation of
the transformed remainder by a constant times
\(\operatorname{Var}_{(t,\infty)}(R)+\sum_{s>t}\|\Delta M_s^-\|^2
=o(\alpha(t))\) there. In the equivalent norm of their Section~3.2, the
inner product of \(Y\) with its drift is nonnegative whenever
\(\widehat U\) is near \(U^*\).

Localize these eventual bounds before taking conditional expectations.
Start at an integer \(m\) and fix \(0<\epsilon\le1\). Stop on leaving this
neighborhood, when a completed window \((n,2n+2]\), \(n\ge m\), first
violates the lower bracket bound for \(N\), or at the first jump date \(j\)
when the remainder variation over \((n,j]\) would exceed \(\epsilon\alpha(n)\) for any
integer \(m\le n<j\). At the stopping time \(\sigma\), retain the
martingale jump and omit the remainder jump. The multiplier
\(\mathbf1_{\{j\le\sigma\}}\) on the original martingale jump at date \(j\)
is predictable, since \(\{\sigma<j\}\) is known just before \(j\).
Thus the retained increment has mean zero given \(\mathcal F_{j-}\) even
if it triggers the switch. After \(\sigma\), set the drift and remainder
to zero. At each integer \(j>\sigma\), use a jump of size \(\eta_{j-1}\)
in a fixed expanding direction, with the same sequence of independent
symmetric signs for all starting dates \(m\). On \(\Gamma\) the modification
never takes effect for all sufficiently large \(m\).

Write \(Y,N,V\) for the modified process, its martingale and its remainder.
Measure norms and brackets in the inner product above, in which the
modified drift is outward. Almost surely, for all \(t\ge m\),
\[
 c\alpha(t)^2\le\langle N\rangle_{t,\infty}\le C\alpha(t)^2,
 \qquad \operatorname{Var}_{(t,\infty)}(V)\le\epsilon\alpha(t),
\]
with \(c,C>0\) independent of \(m,\epsilon\). Indeed, for \(n=\lfloor t\rfloor\)
the martingale retains the lower bound on \((n,2n+2]\) if \(\sigma>2n+2\).
Otherwise its independent tail has bracket
\(\alpha(2n+2)^2\asymp\alpha(t)^2\) after \(2n+2\).
The upper bound follows from the uniform conditional second moments, and
the stopping rule bounds the variation. The truncation at \(A\) above
applies to the modified innovations, which are bounded predictable
transforms of \(\xi^K_j\) or unit signs. At a stopping time \(S>t\),
the jump of \(V\) contributes at most \(\epsilon^2\alpha(t)^2q\) in
conditional second moment, where \(q=\Pr(S<\infty\mid\mathcal F_t)\).
Since \(q\le\kappa(q)\), the full jump satisfies
\(\mathbb E_t[\|\Delta Y_S\|^2\mathbf1_{\{S<\infty\}}]
\le C_1\alpha(t)^2\kappa(q)\).

\emph{Reaching the threshold.}
Fix an integer \(t\ge m\). Let \(T\) be the first \(s\ge t\) with
\(\|Y_s\|\ge L\alpha(s)\), and let \(q_t=\Pr(T<\infty\mid\mathcal F_t)\).
If the threshold is already met, \(q_t=1\). Work on the complementary
\(\mathcal F_t\)-event, setting \(T=\infty\) on \(\{T=t\}\) when applying
the stopped-jump estimate. Up to \(H=T\wedge u\), for \(u>t\), the
left-limit norm is at most \(L\alpha(t)\). Apply the squared-norm identity
on \((t,H]\) as in \citet[Section~3.1.2]{RaimondTarres2023}.
The drift contributes nonnegatively, the martingale integral
has conditional mean zero, and \(2\int_{(t,H]}\langle Y_{s-},\mathrm dV_s\rangle\)
is bounded below by \(-2L\epsilon\alpha(t)^2\). The martingale and the
remainder can jump together. At each jump,
\(\|\Delta N+\Delta V\|^2\ge\tfrac12\|\Delta N\|^2-\|\Delta V\|^2\),
and \(\sum_{s>t}\|\Delta V_s\|^2\le\epsilon^2\alpha(t)^2\). Compensating
the stopped sum of squared martingale jumps therefore gives
\[
 \mathbb E_t\|Y_H\|^2\ge
 \tfrac12\mathbb E_t\langle N\rangle_{t,H}
 -(2L\epsilon+\epsilon^2)\alpha(t)^2 .
\]
On \(\{T=\infty\}\) the stopped bracket increases to the full tail as
\(u\to\infty\). On \(\{T>u\}\) the terminal norm is at most \(L\alpha(u)\),
and on \(\{T\le u\}\) it is at most \(L\alpha(t)+\|\Delta Y_T\|\).
The stopped-jump estimate thus gives
\[
 \tfrac c2(1-q_t)-2L\epsilon-\epsilon^2
 \le 2L^2q_t+2C_1\kappa(q_t).
\]
Choose \(L\) large enough for the maximal inequality below, then choose
\(\epsilon<L/4\) with \(2L\epsilon+\epsilon^2<c/4\). Since
\(\kappa(q)\to0\) as \(q\downarrow0\), this inequality gives \(q_t\ge p\)
for some \(p>0\) independent of \(t\).

\emph{Staying away after a hit.}
On \(\{T<\infty\}\), project subsequent martingale increments onto the
predictable direction \(e_s=Y_{s-}/\|Y_{s-}\|\), taking \(e_s=0\) at zero.
For \(u\ge T\), put \(Z_u=\int_{(T,u]}\langle e_s,\mathrm dN_s\rangle\).
Convexity of the norm at jumps and the outward drift between jumps give
\[
 \|Y_u\|\ge\|Y_T\|+Z_u-\epsilon\alpha(T).
\]
Since \(\|e_s\|\le1\) and the bracket bound holds at \(T\), conditional
isometry gives \(\mathbb E[Z_\infty^2\mid\mathcal F_T]\le C\alpha(T)^2\).
A fall below \(\|Y_T\|/2\) requires \(Z\) to fall below
\(-(L/2-\epsilon)\alpha(T)\). By the
conditional maximal inequality its probability is at most
\(C/(L/2-\epsilon)^2\le16C/L^2\le1/2\) for our choice of \(L\).
Thus, conditional on a hit, with probability at least \(1/2\) the norm
stays at least \(\|Y_T\|/2>0\). Since \(q_t\ge p\),
\(\Pr(Y_s\nrightarrow0\mid\mathcal F_t)\ge p/2\) at every integer \(t\ge m\).
By L\'evy's upward theorem these probabilities converge almost surely to the
indicator of the same event. For each fixed \(m\), the modified process
therefore has probability zero of converging to zero. On \(\Gamma\)
the original expanding coordinate tends to zero and agrees with one such
modification from \(m\) onward. Taking the countable union over \(m\)
gives \(\Pr(\Gamma)=0\). Theorem~\ref{thm:equilibrium-structure}(i) makes the
set of SMVE finite at the fixed sensitivity, so the union over all its
linearly unstable members also has probability zero.
\end{proof}

\section{Proof of the equilibrium structure theorem}
\label{app:equilibrium-structure}

We prove Theorem~\ref{thm:equilibrium-structure} for any fixed strictly
positive implementation kernel \(\Upsilon\), with uniform selection as
a special case. Set \(n:=|\mathcal S|\) and
\(E_s:=\{(x,a)\in E:\rho(x,a)=s\}\). Write
\[
F(\vvec,\beta,\theta):=\vvec-G_\theta^\beta(\vvec),
\qquad
J(\vvec,\beta,\theta):=\mathrm D_{\vvec}G_\theta^\beta(\vvec)-I_n.
\]
An equilibrium is \emph{regular} if \(\mathrm D_{\vvec}F\) is
invertible. Hyperbolicity requires every eigenvalue of
\(J=-\mathrm D_{\vvec}F\) to have nonzero real part.

\begin{proof}[Proof of Theorem~\ref{thm:equilibrium-structure}]
\emph{1. Analyticity and definability.}
For finite \(\beta\), communication and positive action probabilities
make \(P_\theta^\beta(\vvec)\) irreducible. Its invariant distribution
is the unique solution of the stationarity equations and the normalization
\(\sum_x\mu_x=1\). Equivalently, writing \(\mathbf1_X\) for the
all-ones column vector on \(X\), its column version is
\[
\mu^\top
=\bigl[I-(P_\theta^\beta(\vvec))^\top
       +\mathbf1_X\mathbf1_X^\top\bigr]^{-1}\mathbf1_X.
\]
The matrix is invertible for every irreducible stochastic matrix. Indeed,
if it annihilates \(z\), multiplication by \(\mathbf1_X^\top\)
gives \(\mathbf1_X^\top z=0\), after which stationarity implies that
\(z\) is a scalar multiple of the invariant probability vector, hence zero.
Thus the invariant probabilities are rational functions of the transition
matrix entries, and are strictly positive.

Define the conditional observation weights
\begin{equation*}
\alpha_s(x,a;\vvec,\beta,P)
:=\frac{\mu_x^\beta(\vvec)\nu^\beta(a\mid x;\vvec)}
             {D_s^\beta(\vvec)},\qquad (x,a)\in E_s.
\end{equation*}
They are positive, sum to one on \(E_s\), and do not depend on
\(\pi\). The equilibrium map is
\begin{equation}
G_{\theta,s}^\beta(\vvec)
=\sum_{(x,a)\in E_s}\alpha_s(x,a;\vvec,\beta,P)
\left[\pi_a(x)+\gamma\sum_yP_a(y\mid x)
W_\beta(\mathcal S(y);\vvec)\right].
\label{eq:structure-weighted-payoffs}
\end{equation}
All these expressions are jointly real analytic in valuations, positive
sensitivity, and the relative coordinates of \(\Theta\).
They also extend analytically through \(\beta=0\): the analytic function
\(\log(|\omega|^{-1}\sum_{j\in\omega}e^{\beta v(j)})\) vanishes
at \(\beta=0\), so division by \(\beta\) has an analytic removable
singularity, with value \(|\omega|^{-1}\sum_{j\in\omega}v(j)\).

The same formulas are definable in the real exponential field
\(\mathbb R_{\exp}\), since logarithm is the inverse of exponential
on the positive real line. This field is o-minimal \citep{Wilkie1996}.
A definable set has finitely many connected components, each definably
path connected, and a zero-dimensional definable set is finite.
A definable subset of a smooth manifold with empty relative interior
has smaller dimension. A bounded definable function of one variable
has a limit at each endpoint by definable monotonicity \citep{Dries1998}.
We also use analytic cell decomposition in
\(\mathbb R_{\mathrm{an},\exp}\), which contains \(\mathbb R_{\exp}\)
\citep[Section~8]{DriesMiller1994}.

\paragraph{2. Bounds, existence, and degree.}
Fix \(\theta\), and suppress it temporarily. Put
\(L:=\underline r/(1-\gamma)\) and
\(U:=\overline r/(1-\gamma)\), so \(K=[L,U]^n\).
The minimum and maximum bounds for centered LogSumExp give, for every
\(\delta\ge0\),
\begin{equation}
G^\beta\bigl([L-\delta,U+\delta]^n\bigr)
\subseteq[L-\gamma\delta,U+\gamma\delta]^n,
\qquad \beta\ge0.
\label{eq:structure-box-bound}
\end{equation}
In particular, \(G^\beta\) maps \(K\) into itself, so Brouwer's
theorem gives an equilibrium, even if \(L=U\). Conversely, if
\(\vvec=G^\beta(\vvec)\), writing
\(m:=\min_s v(s)\) and \(M:=\max_s v(s)\) gives
\(m\ge\underline r+\gamma m\) and
\(M\le\overline r+\gamma M\); hence every equilibrium lies in \(K\).
The equilibrium set is closed in \(K\), and is therefore compact.
Joint continuity and this common compact bound imply upper hemicontinuity
in \(\beta\). They also imply that the sensitivity projection from
\(\mathcal G_\theta\) is proper: inverse images of compact sensitivity
sets are compact. The graph is definable, so it has finitely many connected,
path-connected components.

For the degree argument, choose \(\delta>0\) and the enlarged open box
\(Q_\delta:=(L-\delta,U+\delta)^n\). For any \(c\in K\),
\eqref{eq:structure-box-bound} ensures that
\[
\vvec-\bigl[(1-t)c+tG^\beta(\vvec)\bigr],\qquad 0\le t\le1,
\]
has no zero on \(\partial Q_\delta\). Homotopy invariance of Brouwer degree
therefore yields
\begin{equation}
\deg\bigl(F(\cdot,\beta,\theta),Q_\delta,0\bigr)=1
\qquad(0\le\beta<\infty).
\label{eq:structure-degree}
\end{equation}
This uses an enlarged box because, with discounting, \(G^\beta\) need
not map all of \(\mathbb R^n\) into \(K\).

\paragraph{3. Zero sensitivity.}
At \(\beta=0\), choices and conditional observation weights are
independent of valuations. With \(\alpha_s^0\) denoting these weights,
define
\[
\begin{aligned}
b_s&:=\sum_{(x,a)\in E_s}\alpha_s^0(x,a)\pi_a(x),\\
(C_0)_{sr}&:=\sum_{(x,a)\in E_s}\alpha_s^0(x,a)
\sum_yP_a(y\mid x)\frac{\mathbf1\{r\in\mathcal S(y)\}}
                              {|\mathcal S(y)|}.
\end{aligned}
\]
The matrix \(C_0\) is nonnegative with row sums one, and
\(G^0(\vvec)=b+\gamma C_0\vvec\). Since \(\gamma<1\),
\(I_n-\gamma C_0\) is invertible, and the unique equilibrium is
\(\vvec^0=(I_n-\gamma C_0)^{-1}b\). Every eigenvalue of
\(\gamma C_0-I_n\) has real part at most \(-(1-\gamma)\).
Thus the normalized equilibrium is hyperbolic and locally asymptotically
stable, as is its harmonic counterpart by
\eqref{eq:equilibrium-jacobian}.

The analytic implicit-function theorem gives a unique analytic equilibrium
branch near \((\vvec^0,0)\). This is the entire equilibrium graph for
sufficiently small nonnegative sensitivity: otherwise a sequence of other
equilibria with \(\beta\to0\) would have a limit in \(K\), necessarily
\(\vvec^0\), contradicting local uniqueness. The local degree at
\(\vvec^0\) is \(+1\), either by \eqref{eq:structure-degree} and
uniqueness or by the nonsingularity of \(I_n-t\gamma C_0\) for
\(0\le t\le1\).

\paragraph{4. Finite equilibrium sets and finitely many exceptional sensitivities.}
Fix \(\theta=(P,\pi)\) and let \(\Omega=\{\mathcal S(x):x\in X\}\).
For \(\beta>0\), write
\[
u_s=\beta v(s),\qquad z_s=e^{u_s},\qquad
m_\omega=\frac{1}{|\omega|}\sum_{j\in\omega}z_j,\qquad
y_\omega=\log m_\omega .
\]
Under the stationary law induced by \(z\), let \(g_s(z)\) be the expected
instantaneous reward conditional on selecting \(s\), and \(Q_{s\omega}(z)\)
the probability of facing menu \(\omega\) next period conditional on
selecting \(s\) today. Let \(S_{\omega s}(z)=\mathbf1\{s\in\omega\}
z_s/\sum_{j\in\omega}z_j\) be the class-choice matrix. The action
probabilities are rational in \(z\), as are the stationary probabilities
and conditional observation weights by step~1. Hence \(g,Q,S\) are
rational with denominators nonzero on the positive orthant, and \(Q,S\)
are row stochastic there. Since the continuation value is \(y_\omega/\beta\),
\eqref{eq:structure-weighted-payoffs} becomes
\[
u=\beta g(z)+\gamma Q(z)y .
\]

Consider any nonconstant real-analytic arc of equilibria \((\vvec,\beta)\)
with \(\beta>0\), parametrized by a connected open interval. Along it write
\(a=(z,m)\), \(\ell=(u,y)\) and \(b=\beta\), so that
\(a_i=e^{\ell_i}\) for each of the \(N=n+|\Omega|\) coordinates.
Let \(Y\) be the complex Zariski closure of \((a,\ell,b)\) and \(B\)
the complex Zariski closure of \(a\). We show that at some actual
point \(a_0\) of the projected arc, \(Y\) also contains the point with
the same exponential coordinates \(a_0\) and with \(\ell=b=0\).

Work in the field of meromorphic germs at an interior parameter, with
derivation \(\mathrm d/\mathrm dt\) and constant field \(\mathbb C\).
By analytic continuation, the polynomial relations in this field are
exactly those holding along the arc. Evaluation into the field has
prime kernel, so \(Y\) and \(B\) are irreducible. Let
\(\mathcal R=\{q\in\mathbb Q^N:q\cdot\ell \text{ is constant}\}\)
and write \(c_q\in\mathbb R\) for the corresponding constant. The affine
space
\[
 A=\{w\in\mathbb R^N:q\cdot w=c_q\text{ for all }q\in\mathcal R\}
\]
has dimension \(r=N-\dim_{\mathbb Q}\mathcal R\). If \(r>0\), select
\(r\) coordinates \(f_j\) of \(\ell\) independent over \(\mathbb Q\)
modulo constants. Their exponentials occur among the coordinates of
\(a\), and \((e^{f_j})'/e^{f_j}=f_j'\). The single-derivation case of
\citet[Theorem~3]{Ax1971}, as stated in
\citet[Lemma~2.4]{MantovaMasser2024}, gives
\[
 \dim_{\mathbb C}Y
 =\operatorname{trdeg}_{\mathbb C}\mathbb C(a,\ell,b)\ \ge\ r+1 .
\]
If \(r=0\), then \(\ell\) and \(a\) are constant, so \(b\) varies and
the same bound holds.

Choose \(a_0=(z_0,m_0)\) on the projected arc in the smooth locus of
\(B\), which is possible by Zariski density. Write \((\ell_0,b_0)\) for
the corresponding coordinates, \(d=\dim_{\mathbb C}B\), and \(g_0,Q_0,S_0\)
for \(g,Q,S\) at \(z_0\). Clearing denominators in the equilibrium
equations shows that the algebraic fiber \(Y_{a_0}\) is contained in the
complexification of the real affine space
\[
 \mathcal L=\{((u,y),b)\in A\times\mathbb R:
                   u=b g_0+\gamma Q_0 y\}.
\]
The fiber-dimension theorem gives
\(\dim_{\mathbb C}Y_{a_0}\ge\dim_{\mathbb C}Y-d\ge r+1-d\).%
\footnote{Apply the dimension inequality for a morphism to the dominant
projection \(Y\to B\) at the point above \(a_0\)
(\href{https://stacks.math.columbia.edu/tag/0B2L}{Stacks Project, Tag~0B2L}).}

Near \(a_0\), the coordinatewise logarithms of the positive real points of
\(B\) form a smooth real-analytic manifold \(M\) of dimension \(d\), since
\(B\) is defined over \(\mathbb R\) and \(a_0\) is smooth. We have
\(M\subseteq A\). Indeed, after clearing denominators in \(q\), each
relation \(q\cdot\ell=c_q\) gives a monomial identity in \(a\) that
holds on \(B\) after clearing negative powers. Taking real logarithms
recovers the relation on \(M\). The menu-average identities also hold on
\(B\), so on \(M\) we have \(y=L(u)\), where
\[
 L_\omega(u)=\log\!\left(\frac{1}{|\omega|}
                               \sum_{j\in\omega}e^{u_j}\right).
\]
In particular a tangent vector \(h=(h_u,h_y)\) to \(M\) at \(\ell_0\)
satisfies \(h_y=S_0h_u\).

Consider the affine map \(T((u,y),b)=u-b g_0-\gamma Q_0y\) on
\(A\times\mathbb R\). Its image is a linear space since it contains zero.
Its dimension is at most \(d\), since its zero set \(\mathcal L\) has
dimension at least \(r+1-d\). At fixed \(b\), the derivative of \(T\)
on the tangent space to \(M\) sends \(h\) to
\((I_n-\gamma Q_0 S_0)h_u\). This derivative is injective because
\(Q_0S_0\) is row stochastic and \(\gamma<1\). It is therefore an
isomorphism onto the image of \(T\), which has dimension exactly \(d\).
It follows that \(\dim\mathcal L=r+1-d=\dim_{\mathbb C}Y_{a_0}\).
A closed algebraic subset of a complex affine space with the same
dimension is the whole space, so \(Y_{a_0}=\mathcal L_{\mathbb C}\).
The analytic implicit-function theorem, applied to \(T\) on
\(M\times\mathbb R\) with this image as codomain, also gives a solution
\((u(b),L(u(b)))\in M\) of \(T=0\) for every \(b\) near \(b_0\).

With \(g_0,Q_0\) held fixed, the resulting equation is
\[
 u(b)=b g_0+\gamma Q_0 L(u(b)).
\]
Its right-hand side is a \(\gamma\)-contraction in the sup norm for
every real \(b\). Since \(\mathrm D L(u)\) is row stochastic,
\(I_n-\gamma Q_0\mathrm D L(u)\) is invertible at every solution. Hence
the unique solution depends real-analytically on \(b\). The affine equations of \(A\)
hold for \((u(b),L(u(b)))\) near \(b_0\), hence for all real \(b\) by
analyticity. At \(b=0\), centering gives \(L(0)=0\), so uniqueness gives
\(u(0)=0\). Thus \((0,0)\in\mathcal L\), and the fiber equality gives
\begin{equation}
 (a_0,0,0)\in Y .
 \label{eq:structure-arc-origin}
\end{equation}
This point need satisfy only the polynomial identities along the arc.
Its exponential coordinates \(a_0\) retain the original sampling law.

We apply \eqref{eq:structure-arc-origin} twice. First, an infinite
equilibrium set at a fixed \(\beta_*>0\) would contain a nonconstant
real-analytic arc by analytic cell decomposition. The polynomial
identity \(b=\beta_*\) would hold on \(Y\), contradicting
\eqref{eq:structure-arc-origin}.

Second, put \(\mathrm D_{\log z}f=(\mathrm D_z f)\operatorname{diag}(z)\).
Differentiating \(G^\beta(\vvec)=g(z)+(\gamma/\beta)Q(z)y\) with
respect to \(\vvec\) at fixed \(\beta>0\) gives the valuation Jacobian
\[
 J=b\,\mathrm D_{\log z}g(z)
   +\gamma\sum_{\omega\in\Omega} y_\omega\,
                \mathrm D_{\log z}Q_{\cdot\omega}(z)
   +\gamma Q(z)S(z)-I_n .
\]
Every entry on the right is rational in \((a,\ell,b)\), with
denominators nonzero at \(a_0\). If \(J\) has an eigenvalue on the
imaginary axis, the reality of \(J\) implies that two eigenvalues sum to
zero, allowing the same zero eigenvalue twice. Hence
\[
 \Delta(J):=\det(J\otimes I_n+I_n\otimes J)=0 ,
\]
since the eigenvalues of this matrix are all pairwise sums. If infinitely
many positive sensitivities supported a nonhyperbolic SMVE, the definable
set of equilibria with \(\Delta(J)=0\) would be infinite and hence
contain a nonconstant real-analytic arc. Clearing denominators makes
\(\Delta(J)=0\) a polynomial identity on its closure \(Y\). At
\eqref{eq:structure-arc-origin}, however, the displayed Jacobian reduces
to \(\gamma Q_0 S_0-I_n\). Every eigenvalue has real part at most
\(-(1-\gamma)\), so \(\Delta(J)\ne0\) there. This contradiction proves
that the set \(C_\theta\) of sensitivities supporting a nonhyperbolic SMVE
is finite. It excludes zero by step~3. The joint harmonic Jacobian has
only additional eigenvalues \(-1\) by \eqref{eq:equilibrium-jacobian},
so the same \(C_\theta\) applies to both dynamics.

The fibers of \(\mathcal G_\theta\) are now nonempty and finite over the
entire sensitivity axis. The definable fiber-dimension theorem gives
\(\dim\mathcal G_\theta=1\) \citep[Theorem~3.18]{Coste1999}.
The analytic implicit-function theorem gives a locally unique real-analytic
continuation through each regular SMVE, one-sided at zero.
At a regular sensitivity these finitely many local branches exhaust
all nearby equilibria by properness of the sensitivity projection, so
the number of SMVE is locally constant. Each equilibrium has local degree
\(\operatorname{sgn}\det\mathrm D_{\vvec}F\in\{-1,1\}\).
These indices sum to one by \eqref{eq:structure-degree}, so their number
is odd. This proves part~(i).

\paragraph{5. The principal component and essentiality.}
Fix \(b_*>0\). The finitely many components of \(\mathcal G_\theta\)
are closed, so their intersections with \(K\times[0,b_*]\) are
disjoint compact sets. Let \(C_*\) be the intersection of the principal
component with this strip. Choose a relatively open neighborhood
\(\mathcal U\) of \(C_*\) in \(\mathbb R^n\times[0,b_*]\) whose closure
lies in \(Q_\delta\times[0,b_*]\) and meets the equilibrium graph
exactly in \(C_*\). Its relative boundary contains no equilibrium.

For \(t\in[0,b_*]\), let
\(\mathcal U_t:=\{\vvec:(\vvec,t)\in\mathcal U\}\).
The integer
\(\deg(F(\cdot,t,\theta),\mathcal U_t,0)\), with degree zero
when there are no zeros, is locally constant in \(t\). To justify this
for varying domains, fix \(t_0\) and enclose all zeros in
\(\mathcal U_{t_0}\) in a bounded open set whose closure lies in
\(\mathcal U_{t_0}\). For nearby \(t\), its closure remains in
\(\mathcal U_t\) and the open set contains all zeros in that slice. Otherwise compactness
would produce either an omitted zero at \(t_0\) or a zero on the
relative boundary of \(\mathcal U\). Excision reduces the degree
to this fixed domain, on which homotopy invariance applies. If the slice
has no zeros, the same compactness argument gives no zeros in nearby
slices. One-sided neighborhoods handle the endpoints.

At \(t=0\) this degree is \(+1\) by step~3. At each \(t\in[0,b_*]\),
additivity over the finite fiber therefore gives at least one SMVE
in \(\mathcal U_t\) with nonzero local degree. Around this SMVE choose an
arbitrarily small open ball whose closure contains no other zero.
On the boundary, \(\|F(\cdot,t,\theta)\|\) has a positive minimum.
By joint continuity, for all sufficiently close admissible
\((t',\theta')\) the straight-line homotopy to \(F(\cdot,t',\theta')\)
has no boundary zero. The degree on the ball remains nonzero, so the
perturbed problem has an SMVE there. This proves essentiality.
Since \(b_*\) was arbitrary, the principal component reaches every
finite sensitivity. No other component meets the singleton fiber at
zero, proving part~(ii).

\paragraph{6. Limiting MVE consistency for every primitive.}
The high-sensitivity limit set can be written as
\[
\mathcal V_\theta(\infty)
=\bigcap_{b>0}\overline{\bigcup_{\beta\ge b}
                                  \mathcal V_\theta(\beta)}.
\]
The sets in the intersection are nonempty compact subsets of \(K\)
and are nested, so the intersection is nonempty and compact.
Let \(\beta_k\to\infty\) and
\(\vvec^k\in\mathcal V_\theta(\beta_k)\) converge to
\(\vvec^*\). After passing to a subsequence, the finitely many
menu-choice distributions and the invariant distributions converge to
\(\sigma^*\) and \(\mu^*\), respectively. If
\(v^*(s)<\max_{j\in\omega}v^*(j)\), the valuation gap is bounded
below by a positive constant for large \(k\), so logit choice assigns
vanishing probability to \(s\) in \(\omega\). Thus \(\sigma^*\)
satisfies MVE optimality, and retains dependence only on the class menu.
The fixed implementation kernel makes the induced action policies and
transition matrices converge. Passing to the limit in stationarity gives
\(\mu^*=\mu^*P^{\sigma^*}\), without requiring the limiting matrix
to be irreducible.

For \(M_{\mathrm{menu}}:=\max_x|\mathcal S(x)|\) and \(\beta>0\),
\[
0\le\max_{j\in\omega}v(j)-W_\beta(\omega;\vvec)
\le\frac{\log M_{\mathrm{menu}}}{\beta}.
\]
Consequently \(H_a^{\beta_k}(x;\vvec^k)\to
H_a^\infty(x;\vvec^*)\) for every feasible pair.
Multiplying each equilibrium consistency equation by its class frequency
and taking limits therefore gives
\[
v^*(s)D_s(\sigma^*,\mu^*)
=\sum_x\mu_x^*\sum_{\substack{a\in A(x):\rho(x,a)=s}}
\nu^{\sigma^*}(a\mid x)H_a^\infty(x;\vvec^*).
\]
For positive-frequency classes, division proves valuation consistency;
for zero-frequency classes, the identity imposes no further condition.
Hence \((\vvec^*,\sigma^*,\mu^*)\) is an MVE as defined in
Definition~\ref{def:MVE}.
If equilibria at arbitrarily high sensitivities stayed a fixed positive
distance from \(\mathcal V_\theta(\infty)\), a convergent subsequence in
\(K\) would contradict the definition of that limit set.

\paragraph{7. Analytic branches and finite limiting valuations for every primitive.}
Fix a component \(I\) of \((0,\infty)\setminus C_\theta\).
Every SMVE above \(I\) is hyperbolic, hence regular. At each \(\beta\in I\)
the finitely many local analytic graphs given by the implicit-function
theorem exhaust all equilibria on some neighborhood of \(\beta\), by
properness as in step~4. Thus the sensitivity projection above \(I\)
is a finite covering. Since \(I\) is an interval, each connected
component of the covering is the graph of a single real-analytic map
on \(I\). These components are definable, and their finitely many
disjoint graphs give continuity of the correspondence on \(I\).
The number of unstable directions is constant along each such branch
by continuity of the spectrum.

Put \(\bar\beta_\theta=\max(C_\theta\cup\{0\})\). On the final interval
\((\bar\beta_\theta,\infty)\), there is at least one such graph by
existence. Every valuation coordinate is bounded in \(K\) and eventually
monotone or constant by definability, so each branch has a unique
valuation limit. Conversely, every sequence defining an LSMVE has a
subsequence on one of the finitely many branches. Thus their limits are
precisely \(\mathcal V_\theta(\infty)\). The choice probabilities, invariant
state probabilities, and conditional observation weights from step~1 are
also bounded and definable along each branch, so each has a limit.
Together with the MVE inclusion and distance bound in step~6, this proves
part~(iii).

\paragraph{8. Smoothness of the entire graph for generic primitives.}
Let \(d:=\dim\Theta\). On
\(\mathbb R^n\times(0,\infty)\times\Theta\), the map \(F\)
is a submersion. Indeed, for \(c\in\mathbb R^n\), perturb rewards by
\(\pi_a^c(x)=\pi_a(x)+c_{\rho(x,a)}\). The conditional weights
are unchanged and sum to one within each class, so
\[
G_{(P,\pi^c)}^\beta(\vvec)=G_{(P,\pi)}^\beta(\vvec)+c.
\]
Thus the reward derivative of \(F\) is surjective. The universal
equilibrium set
\[
\mathcal M:=\{(\vvec,\beta,\theta):\beta>0,
                         \ F(\vvec,\beta,\theta)=0\}
\]
is a definable real-analytic manifold of dimension \(d+1\).

Consider parameter projection \(q:\mathcal M\to\Theta\).
A parameter is a regular value of \(q\) exactly when
\begin{equation}
\operatorname{rank}\mathrm D_{(\vvec,\beta)}F(\vvec,\beta,\theta)=n
\quad\text{at every equilibrium with }\beta>0.
\label{eq:structure-joint-rank}
\end{equation}
For completeness, write the derivative of \(F\) as
\(A\xi+B\zeta\), separating valuation-sensitivity and parameter
directions. The tangent space to \(\mathcal M\) consists of the pairs
with \(A\xi+B\zeta=0\). Surjectivity of \(A\) permits a solution
\(\xi\) for every \(\zeta\), which is surjectivity of \(\mathrm Dq\).
Conversely, surjectivity of \(\mathrm Dq\) implies
\(\operatorname{im}B\subseteq\operatorname{im}A\); since
\([A\ B]\) is surjective, \(A\) must be surjective.

Sard's theorem makes the critical-value set of \(q\) null. This set
is also definable: the critical-point condition is a rank condition on
definable derivatives, and projection preserves definability. A definable
null subset of the \(d\)-dimensional parameter space has dimension below
\(d\), and is therefore nowhere dense. Its complement
\(\Theta_{\mathrm{reg}}\) is consequently both comeager and of full
measure. For every parameter in this same set,
\eqref{eq:structure-joint-rank} and the analytic regular-level-set
theorem give a one-dimensional analytic embedded positive-sensitivity
graph. Step~3 supplies its unique boundary chart at zero. There are no
other finite-sensitivity boundary points, since all equilibria are zeros
of \(F\) on the open valuation domain \(\mathbb R^n\).

Fix any transition kernel \(P\in\mathcal P\). The same classwise reward
shifts make \(\mathrm D_\pi F\) surjective, so the equilibrium triples
\((\vvec,\beta,\pi)\) at this \(P\), for \(\beta>0\), form a manifold
of dimension \(|E|+1\). By \eqref{eq:structure-joint-rank}, the critical
values of its projection onto rewards are exactly those \(\pi\) for which
\((P,\pi)\notin\Theta_{\mathrm{reg}}\). This set is definable and null
by Sard's theorem, hence nowhere dense in \(\mathbb R^E\).
Thus \(\Theta_{\mathrm{reg}}\) is generic also in every fixed-\(P\) reward
section.

\paragraph{9. The principal branch for generic primitives.}
For \(\theta\in\Theta_{\mathrm{reg}}\), the principal component is a connected
one-dimensional manifold with exactly one boundary point, hence is
homeomorphic to \([0,\infty)\). By step~5 it meets at least one of the
graphs on the final interval in step~7. Each graph it meets is connected
and therefore lies entirely in the component. Under the homeomorphism
from \([0,\infty)\), the inverse image of each such graph is connected
and unbounded. Indeed, the sensitivity projection is bounded on the
image of every compact initial interval of the ray. Two connected unbounded
subsets of \([0,\infty)\) intersect, whereas the graphs in step~7 are
disjoint. The principal component therefore contains exactly one of these
branches and has a unique limit by part~(iii).

\paragraph{10. Generic folds and essentiality.}
Write \(A=\mathrm D_{\vvec}F\) and \(\mathcal D=\det A\).
We show that, generically, at every singular SMVE with \(\beta>0\),
\[
 \operatorname{rank}\mathrm D_{(\vvec,\beta)}(F,\mathcal D)=n+1.
\]
Thus \(\mathcal D\) has a simple zero along the equilibrium curve.
We work first on the manifold \(\mathcal M\) of step~8.

For \(e=(x,a)\in E_s\), abbreviate the weight in
\eqref{eq:structure-weighted-payoffs} by \(\alpha_e\), the reward by
\(\pi_e\), and the transition row by \(P_e\). Set
\(W=(W_\beta(\mathcal S(y);\vvec))_{y\in X}\) and write
\[
 r_e=\pi_e+\gamma P_eW-v(s),\qquad
 \sum_{e\in E_s}\alpha_e r_e=0.
\]
The second equality is precisely class \(s\)'s equilibrium equation.
Since the weights are positive and independent of rewards, we may
eliminate one deviation per class. The remaining deviations \(r\),
together with \((\vvec,\beta,P)\), give analytic coordinates on
\(\mathcal M\), since they recover all rewards uniquely.
Differentiating at \emph{fixed primitives} and using
\(\sum_{e\in E_s}\mathrm D_{\vvec}\alpha_e=0\) gives
\[
 A=I_n-\gamma C-B,\qquad
 C_{s\cdot}=\sum_{e\in E_s}\alpha_e P_e\mathrm D_{\vvec}W,\qquad
 B_{s\cdot}=\sum_{e\in E_s}r_e\,\mathrm D_{\vvec}\alpha_e.
\]
The rows of \(\mathrm D_{\vvec}W\) are choice probabilities, so \(C\)
is stochastic. At fixed \((\vvec,\beta,P)\), each free deviation enters
only one row of \(A\), linearly. Hence \(\mathcal D\) is a polynomial
affine in each deviation separately, with nonzero constant term
\(\det(I_n-\gamma C)\).

Consider a point where \(\mathcal D=0\) and
\(\mathrm D_r\mathcal D=0\). The polynomial is nonzero, so some mixed
derivative \(\partial_I\mathcal D\), differentiating once in each
coordinate in \(I\), is nonzero there. Choose \(I\) of smallest
cardinality. Then \(|I|\ge2\). For distinct \(i,j\in I\), the functions
\(\partial_{I\setminus\{i\}}\mathcal D\) and
\(\partial_{I\setminus\{j\}}\mathcal D\) both vanish there. Their
Jacobian in \((r_i,r_j)\) is \((\partial_I\mathcal D)I_2\) since each
coordinate enters affinely. Thus these points lie in a finite union of
submanifolds of codimension two in \(\mathcal M\), one for each choice
of derivatives restricted to where \(\partial_I\mathcal D\ne0\).
Their projections to the \(d\)-dimensional parameter space are null,
since \(\dim\mathcal M=d+1\).

The remaining singular points form the smooth hypersurface
\(\mathcal H=\{\mathcal D=0,\ \mathrm D_r\mathcal D\ne0\}\)
in \(\mathcal M\). By Sard's theorem, outside a null set of primitives
the projection \(q|_{\mathcal H}\) has invertible derivative at every
point of its fiber, since \(\dim\mathcal H=d\). Hence the tangent line
to the equilibrium curve from step~8, which is the kernel of
\(\mathrm Dq\), is transverse to \(\mathcal H\). Thus
\(\mathcal D\) has nonzero derivative along this line, proving the
rank condition. The same argument with \(P\) fixed drops the
\(P\) coordinates and replaces \(d\) by \(|E|\). Failure of the rank
condition at some singular SMVE is definable and the test involves
only derivatives in \((\vvec,\beta)\). Its exceptional set is therefore
null and nowhere dense both jointly and in every fixed-\(P\) reward
section.

At a singular SMVE for such generic primitives,
\eqref{eq:structure-joint-rank} gives a nonzero
\(n\times n\) minor \(M\) of \([A\ \partial_\beta F]\), necessarily
including the last column. Use the omitted valuation coordinate \(u\)
as a local parameter. Differentiating \(F=0\) and applying Cramer's
rule gives \(\beta'(u)=\pm\mathcal D(u)/M(u)\). Since \(\mathcal D\)
vanishes simply, \(\beta'=0\) and \(\beta''\ne0\) at the singularity.
Thus, in a fixed neighborhood, there are two regular SMVE on one
side of the critical sensitivity and none on the other. The fold is
inessential even under perturbations of sensitivity alone. Every
regular SMVE persists under joint perturbations by the implicit
function theorem, including at zero by step~3. This proves part~(iv).
\end{proof}

\section{Proof of the least-rarity refinement}
\label{app:least-rarity}

We first compute stationary rarity rates and prove
Lemma~\ref{lem:least-rarity-refinement}. We then establish uniform
conditional-sampling estimates used in the strict-equilibrium theorem.
All arguments allow an arbitrary fixed, strictly positive implementation
kernel \(\Upsilon\). For \(s\in\mathcal S(x)\), write
\begin{equation}
\begin{aligned}
\bar\pi_s(x)&:=\sum_{a\in A_s(x)}\Upsilon(a\mid x,s)\pi_a(x),\\
\bar P_s(y\mid x)&:=\sum_{a\in A_s(x)}\Upsilon(a\mid x,s)P_a(y\mid x).
\end{aligned}
\label{eq:least-rarity-class-averages}
\end{equation}
Thus
\(P^\beta(\vvec)(y\mid x)=\sum_{s\in\mathcal S(x)}
\sigma^\beta(s\mid\mathcal S(x);\vvec)\bar P_s(y\mid x)\).
Strict positivity of \(\Upsilon\) implies that
\(\bar P_s(y\mid x)>0\) precisely when some action in \(A_s(x)\)
has positive transition probability to \(y\).

\subsection{Stationary rarity and conditional concentration}

For a feasible edge \(x\to y\), define
\begin{equation}
\begin{aligned}
c(x,y;\vvec)
&:=\min_{\substack{a\in A(x)\,:\,P_a(y\mid x)>0}}
                  \Delta_{\rho(x,a)}(x;\vvec)\\
&=\min_{\substack{s\in\mathcal S(x)\,:\,\bar P_s(y\mid x)>0}}
                  \Delta_s(x;\vvec).
\end{aligned}
\label{eq:least-rarity-edge-cost}
\end{equation}
Let \(\mathcal T_x\) be the directed spanning trees on \(X\), using
feasible edges and pointing toward root \(x\). Each nonroot vertex has
one outgoing edge, and following these edges reaches \(x\).
Communication makes \(\mathcal T_x\) nonempty for every root. If
\(|X|=1\), its only tree has no edges; empty products and sums below
are one and zero, respectively. Put
\begin{equation}
\begin{aligned}
R(x;\vvec)&:=\min_{T\in\mathcal T_x}
                 \sum_{(z,y)\in T}c(z,y;\vvec),\\
\widetilde I(x;\vvec)&:=R(x;\vvec)-\min_{z\in X}R(z;\vvec).
\end{aligned}
\label{eq:least-rarity-tree-cost}
\end{equation}
The functions \(c\), \(R\), and \(\widetilde I\) are continuous,
being finite minima and differences of continuous functions. We show that
\(\widetilde I\) equals the state-rarity cost \(I\) defined in the
main text, and that its rate formula remains valid along convergent
valuation sequences.

\begin{proof}[Proof of Lemma~\ref{lem:least-rarity-refinement}]
Fix \(\beta_n\to\infty\) and \(\vvec^n\to\vvec\).
For each feasible state-class pair,
\[
\frac{e^{-\beta_n\Delta_s(x;\vvec^n)}}{|\mathcal S(x)|}
\le\sigma^{\beta_n}(s\mid\mathcal S(x);\vvec^n)
\le e^{-\beta_n\Delta_s(x;\vvec^n)}.
\]
It follows that the negative logarithm of this choice probability,
divided by \(\beta_n\), converges to \(\Delta_s(x;\vvec)\).

We use repeatedly the following finite-sum observation. If \(a_j>0\)
are fixed and \(b_j^n\to b_j\) for finitely many indices, then
\[
-\frac1{\beta_n}\log\sum_j a_j e^{-\beta_n b_j^n}
\longrightarrow\min_j b_j.
\]
Indeed, with \(b_n:=\min_j b_j^n\), the sum is between
\((\min_j a_j)e^{-\beta_n b_n}\) and
\((\sum_j a_j)e^{-\beta_n b_n}\). The same conclusion holds for
positive terms whose negative logarithmic rates converge, by writing
each term as an exponential with its actual rate.

Apply this observation to the finite sum defining each positive entry
of \(P^{\beta_n}(\vvec^n)\). Its rate is
\(c(x,y;\vvec)\); coefficients \(\bar P_s(y\mid x)>0\) are
fixed and do not affect the rate. For the irreducible finite-sensitivity
chain, the Markov-chain tree formula
\citep[Corollary~9.11]{AldousFill2002} gives
\[
\mu_x^{\beta_n}(\vvec^n)
=\frac{\tau_x^n}{\sum_z\tau_z^n},
\qquad
\tau_x^n:=\sum_{T\in\mathcal T_x}
             \prod_{(z,y)\in T}P^{\beta_n}(\vvec^n)(y\mid z).
\]
Rates add under products, and the rate of a finite positive sum is the
minimum of its terms' rates. Hence
\[
-\frac1{\beta_n}\log\tau_x^n\longrightarrow R(x;\vvec),
\qquad
-\frac1{\beta_n}\log\mu_x^{\beta_n}(\vvec^n)
\longrightarrow\widetilde I(x;\vvec).
\]
Taking the constant sequence \(\vvec^n=\vvec\) proves existence of
the limit defining \(I\) and identifies it with \(\widetilde I\).
Thus, more generally,
\begin{equation*}
-\frac1{\beta_n}\log\mu_x^{\beta_n}(\vvec^n)
\longrightarrow I(x;\vvec).
\end{equation*}
This argument requires only \(\vvec^n\to\vvec\); it imposes no
condition on the speed of convergence relative to \(\beta_n\).

Fix a class \(s\). The stationary joint probability of state \(x\)
and class \(s\), for \(x\in X_s\), has rate
\(I(x;\vvec)+\Delta_s(x;\vvec)=\mathcal R_s(x;\vvec)\).
Summing these joint probabilities gives \(D_s^{\beta_n}(\vvec^n)\),
whose rate is \(\min_{y\in X_s}\mathcal R_s(y;\vvec)\).
Consequently,
\begin{equation*}
-\frac1{\beta_n}\log\zeta_s^{\beta_n}(x;\vvec^n)
\longrightarrow
\mathcal R_s(x;\vvec)
-\min_{y\in X_s}\mathcal R_s(y;\vvec).
\end{equation*}
The limit is strictly positive outside \(T_s(\vvec)\). Each such
conditional probability tends to zero, and their finite sum tends to
zero. This proves the concentration assertion.

Now suppose \(\vvec^n\) are SMVE valuations. By passing to a
subsequence in the finite product of probability simplexes, we can make
all menu-choice distributions, the invariant state distributions, and
all conditional state distributions converge simultaneously. Denote their
limits by \(\sigma\), \(\mu\), and \(\zeta_s\).
As in the proof of Theorem~\ref{thm:equilibrium-structure}, vanishing
logit probabilities for strictly inferior classes give optimality,
and passing to the limit in stationarity gives \(\mu=\mu P^\sigma\).
The multiplied consistency identities give MVE valuation consistency for
every class with \(D_s(\sigma,\mu)>0\).

For all classes, including those with zero limiting frequency, the
conditional form of finite-sensitivity consistency is
\[
v^n(s)
=\sum_{x\in X_s}\zeta_s^{\beta_n}(x;\vvec^n)
                 H_s^{\beta_n}(x;\vvec^n),
\]
where
\[
H_s^\beta(x;u):=\sum_{a\in A_s(x)}
                 \Upsilon(a\mid x,s)H_a^\beta(x;u).
\]
The centered LogSumExp bound
\[
0\le\max_{j\in\omega}u(j)-W_\beta(\omega;u)
\le\frac{\log|\omega|}{\beta}
\]
and \(\vvec^n\to\vvec\) imply convergence of every dynamic payoff
in this finite sum to \(H_s^\infty(x;\vvec)\).
Concentration gives \(\operatorname{supp}\zeta_s\subseteq T_s(\vvec)\).
Passing to the limit therefore yields
\[
v(s)=\sum_{x\in T_s(\vvec)}\zeta_s(x)H_s^\infty(x;\vvec)
\in\operatorname{co}
\{H_s^\infty(x;\vvec):x\in T_s(\vvec)\}.
\]
In particular, every zero-frequency class satisfies least-rarity
consistency. Together with the preceding MVE conditions, this proves the
assertion for every LSMVE. The limiting transition matrix may have more
than one invariant distribution; the proof uses the one obtained along
the same subsequence.
\end{proof}

\subsection{Uniform conditional-sampling estimates}

For the local analysis we need derivative estimates as well as
concentration. We write \(\mathrm D_{\vvec}\zeta_s^\beta(x;\vvec)\)
for a row gradient and use its \(\ell^1\) norm.

\begin{lemma}[Conditional tree bounds]
\label{lem:conditional-tree-bounds}
For each root \(x\), there is a nonempty finite set
\(\mathcal N_x\subset\mathbb N_0^{\mathcal S}\) and positive
coefficients \(a_{x,k}\), with
\(\sum_s k_s=|X|-1\) for every \(k\in\mathcal N_x\), such that
\begin{equation}
\begin{aligned}
F_x^\beta(\vvec)&:=\sum_{k\in\mathcal N_x}a_{x,k}e^{\beta k\cdot\vvec},\\
\zeta_s^\beta(x;\vvec)
&=\frac{F_x^\beta(\vvec)}{\sum_{y\in X_s}F_y^\beta(\vvec)}
\quad(x\in X_s).
\end{aligned}
\label{eq:least-rarity-exact-tree-sums}
\end{equation}
In particular, for all \(\beta>0\) and valuations,
\begin{equation}
\|\mathrm D_{\vvec}\zeta_s^\beta(x;\vvec)\|_1
\le 2(|X|-1)\beta\zeta_s^\beta(x;\vvec).
\label{eq:least-rarity-gradient-bound}
\end{equation}
For any fixed candidate \(\vvec^*\), there are a compact neighborhood
\(U\) of \(\vvec^*\) and constants \(K,\eta>0\) such that,
simultaneously for all classes and uniformly over \(\vvec\in U\),
\begin{equation}
\sum_{x\in X_s\setminus T_s(\vvec^*)}
\left[
\zeta_s^\beta(x;\vvec)
+\beta^{-1}\|\mathrm D_{\vvec}\zeta_s^\beta(x;\vvec)\|_1
\right]
\le K e^{-\beta\eta},\qquad \beta\ge1.
\label{eq:least-rarity-uniform-gap}
\end{equation}
If \(T_s(\vvec^*)=\{x_s\}\), its conditional law therefore
converges uniformly on \(U\) to the point mass at \(x_s\), with
probability error \(O(e^{-\beta\eta})\) and derivative error
\(O(\beta e^{-\beta\eta})\).
\end{lemma}

\begin{proof}
Put \(Z_z^\beta(\vvec):=\sum_{r\in\mathcal S(z)}e^{\beta v(r)}\).
For an edge \(z\to y\),
\[
P^\beta(\vvec)(y\mid z)
=\frac{\sum_{r\in\mathcal S(z)}
             \bar P_r(y\mid z)e^{\beta v(r)}}{Z_z^\beta(\vvec)}.
\]
Expanding the products in the tree formula amounts to labeling each
tree edge \(z\to y\) by a class \(r\in\mathcal S(z)\) with
\(\bar P_r(y\mid z)>0\). Each labeled tree has coefficient equal
to the product of these positive transition probabilities. Let \(k_r\)
count its edges labeled \(r\). There are \(|X|-1\) edges, so
\(\sum_r k_r=|X|-1\). Grouping trees with the same count vector
gives the stated positive coefficients and
\[
\tau_x^\beta(\vvec)
=\frac{F_x^\beta(\vvec)}
       {\prod_{z\ne x}Z_z^\beta(\vvec)}.
\]
Multiplication by the logit probability of class \(s\) in state \(x\)
gives
\[
\tau_x^\beta(\vvec)
\sigma^\beta(s\mid\mathcal S(x);\vvec)
=\frac{e^{\beta v(s)}}{\prod_{z\in X}Z_z^\beta(\vvec)}
 F_x^\beta(\vvec).
\]
The factor preceding \(F_x^\beta\), and the normalization of the
stationary distribution, cancel upon conditioning on class \(s\).
This proves \eqref{eq:least-rarity-exact-tree-sums}.

The gradient \(\beta^{-1}\mathrm D\log F_x^\beta\) is a convex
combination of the vectors in \(\mathcal N_x\), and hence has
\(\ell^1\) norm \(|X|-1\). The same property holds for
\(\beta^{-1}\mathrm D\log\sum_{y\in X_s}F_y^\beta\).
Differentiating their ratio gives
\eqref{eq:least-rarity-gradient-bound}. This also covers \(|X|=1\),
when both gradients vanish.

To prove uniform concentration, define
\(h_x(\vvec):=\max_{k\in\mathcal N_x}k\cdot\vvec\) and
\(m(z;\vvec):=\max_{r\in\mathcal S(z)}v(r)\).
For a fixed unlabelled tree, maximizing its labeled score selects at each
edge the highest-valued class capable of producing that transition.
By \eqref{eq:least-rarity-edge-cost}, this gives
\[
h_x(\vvec)=\sum_{z\ne x}m(z;\vvec)-R(x;\vvec).
\]
Consequently,
\begin{equation*}
\begin{aligned}
\mathcal R_s(x;\vvec)
&=\sum_{z\in X}m(z;\vvec)-\min_zR(z;\vvec)-v(s)\\
&\qquad-h_x(\vvec),\qquad x\in X_s.
\end{aligned}
\end{equation*}
Thus \(T_s(\vvec^*)\) is precisely the set of roots in \(X_s\)
maximizing \(h_x(\vvec^*)\).
For every nonmaximizing root, the gap to
\(h_s^{\max}(\vvec):=\max_{y\in X_s}h_y(\vvec)\) is positive
at \(\vvec^*\). The functions \(h_x\) are continuous. Finiteness
therefore permits a compact neighborhood \(U\) and \(\eta>0\)
such that every such gap is at least \(\eta\) throughout \(U\),
simultaneously for all classes.

Let \(a_{\min}>0\) be the smallest positive coefficient in all root
sums and let \(a_{\mathrm{sum}}\) be their total coefficient sum.
For \(x\notin T_s(\vvec^*)\),
\[
\zeta_s^\beta(x;\vvec)
\le\frac{a_{\mathrm{sum}}e^{\beta h_x(\vvec)}}
          {a_{\min}e^{\beta h_s^{\max}(\vvec)}}
\le\frac{a_{\mathrm{sum}}}{a_{\min}}e^{-\beta\eta}.
\]
Summing and applying \eqref{eq:least-rarity-gradient-bound} proves
\eqref{eq:least-rarity-uniform-gap}. If there are no nonmaximizing
roots for a class, its sum is empty and the bound is automatic; if this
holds for every class, any compact neighborhood and any \(\eta>0\)
suffice. Finally, for a unique minimizing root, its probability is one
minus the sum of the other probabilities, and its gradient is minus the
sum of their gradients. The last assertion follows.
\end{proof}

\subsection{The fallback example}
\label{app:fallback-example}

We verify uniqueness of the LSMVE and the Bellman comparison in the
two-state example from the discussion of least-rarity consistency.
Fix \(\beta>0\) and an SMVE, and abbreviate its valuations by
\((a,b,c)\). Write \(\sigma_A,\sigma_B,\sigma_C\) for the
choice probabilities at \(x\), and \(W_x\) for its centered
continuation value. The continuation value at \(y\) is \(b\), since
only \(B\) is available there. Stationarity gives
\[
\mu_x=\frac1{1+\sigma_C},
\qquad
\mu_y=\frac{\sigma_C}{1+\sigma_C}.
\]
Consequently, conditional on observing \(B\), the relative weights
of \(x\) and \(y\) are \(\sigma_B\) and \(\sigma_C\).
The three valuation-consistency equations are
\begin{align*}
a&=1+\tfrac12W_x,\\
b&=\tfrac12W_x+\frac{\sigma_C-\sigma_B}{\sigma_B+\sigma_C},\\
c&=-1+\tfrac12b.
\end{align*}
Subtracting the second equation from the first gives
\[
a-b=\frac{2\sigma_B}{\sigma_B+\sigma_C}
=\frac2{1+e^{\beta(c-b)}}.
\]
Every SMVE belongs to \([-2,2]^3\), by the general reward bounds.
Thus \(c-b=-1-b/2\le0\), and the last identity implies
\(1\le a-b\le2\). In particular, \(a\) is the largest valuation,
so \(a-\log3/\beta\le W_x\le a\). The first consistency equation
therefore yields
\[
2-\frac{\log3}{\beta}\le a\le2,
\qquad
b\ge a-2\ge-\frac{\log3}{\beta}.
\]
It follows that
\[
e^{\beta(c-b)}
=e^{-\beta(1+b/2)}\le\sqrt3\,e^{-\beta}.
\]
These bounds hold for every SMVE. As \(\beta\to\infty\), they
give \(a\to2\), \(a-b\to2\), \(b\to0\), and \(c\to-1\).
Existence of an SMVE at every finite sensitivity, established in
Theorem~\ref{thm:equilibrium-structure}, then implies that
\((2,0,-1)\) is the unique LSMVE.

For the objective Bellman problem, the candidate values
\(V^*(x)=V^*(y)=2\) give
\[
Q_A^*(x)=2,\qquad Q_B^*(x)=Q_C^*(x)=0,
\qquad Q_B^*(y)=2.
\]
They satisfy the Bellman optimality equations, whose discounted operator
is a contraction. Hence these are the optimal values, and the unique
optimal policy chooses \(A\) in \(x\) and \(B\) in \(y\).
The LSMVE implements this policy while assigning \(B\) in \(y\)
the pooled valuation zero and assigning \(C\) the valuation \(-1\).

\section{Proof of strict LSMVE characterization and local stability}
\label{app:strict-lsmve}

We prove Theorem~\ref{thm:strict-lsmve}. Use the class-averaged rewards
and transition probabilities from \eqref{eq:least-rarity-class-averages}.
For finite sensitivity, write
\[
H_s^\beta(x;\vvec)
:=\bar\pi_s(x)+\gamma\sum_y\bar P_s(y\mid x)
W_\beta(\mathcal S(y);\vvec).
\]
Thus the expected dynamic payoff map has the exact representation
\begin{equation}
G_s^\beta(\vvec)
=\sum_{x\in X_s}\zeta_s^\beta(x;\vvec)H_s^\beta(x;\vvec).
\label{eq:strict-state-average}
\end{equation}
All derivatives below are with respect to valuations. For a scalar function,
\(\|\mathrm Df\|_1\) is the sum of the absolute values of its partial
derivatives; for a matrix, \(\|\cdot\|_\infty\) is the maximum absolute
row sum. Constants in the estimates may depend on the fixed primitives and
candidate, but not on sensitivity.

\begin{proof}[Proof of Theorem~\ref{thm:strict-lsmve}]
\emph{1. A neighborhood preserving strict choice.}
Fix the candidate \(\vvec^*\) and its selector \(\varphi\). Choose a
closed sup-norm ball \(Q\) centered at \(\vvec^*\), with positive
radius, small enough that \(\varphi(x)\) remains the unique maximizing
class in every state throughout \(Q\). Finiteness supplies a number
\(\eta_0>0\) such that
\[
v(\varphi(x))-v(s)\ge\eta_0
\qquad
\bigl(\vvec\in Q,\ s\in\mathcal S(x)\setminus\{\varphi(x)\}\bigr).
\]
If there are no such pairs, any positive \(\eta_0\) suffices. We may
shrink \(Q\) subsequently while preserving this property. Put
\(T_s^*:=T_s(\vvec^*)\) and
\(\mathcal S^+:=\mathcal S\setminus\mathcal S^0\).
The latter set is nonempty because the stationary class frequencies sum
to one. On \(Q\), define the affine limiting expected dynamic payoff
\[
H_s^\varphi(x;\vvec)
:=\bar\pi_s(x)+\gamma\sum_y\bar P_s(y\mid x)v(\varphi(y)).
\]
It equals \(H_s^\infty(x;\vvec)\) on \(Q\), is nondecreasing in
each valuation, and has derivative row sum \(\gamma\).

\paragraph{2. Uniform policy, stationary-distribution, and continuation estimates.}
The strict gap gives, uniformly on \(Q\),
\begin{equation}
\begin{aligned}
\sigma^\beta(s\mid\mathcal S(x);\vvec)
&=\mathbf1\{s=\varphi(x)\}+O(e^{-\beta\eta_0}),\\
\mathrm D\sigma^\beta(s\mid\mathcal S(x);\vvec)
&=O(\beta e^{-\beta\eta_0}),\\
P^\beta(\vvec)-P^\varphi&=O(e^{-\beta\eta_0}),\\
\mathrm DP^\beta(\vvec)&=O(\beta e^{-\beta\eta_0}).
\end{aligned}
\label{eq:strict-policy-estimates}
\end{equation}
The estimates include the maximizing choice, since its probability is one
minus the sum of the other probabilities. The fixed implementation kernel
then gives the transition estimates by finite summation.

A finite stochastic matrix with a unique invariant probability has a
one-dimensional stationary eigenspace. Consequently the matrix
\[
I-(P^\varphi)^\top+\mathbf1_X\mathbf1_X^\top
\]
is invertible: a vector in its kernel has coordinate sum zero and is
stationary, hence is zero. Matrix inversion is smooth on a neighborhood
of this matrix. Applying the stationary-distribution formula from
Appendix~\ref{app:equilibrium-structure} to
\eqref{eq:strict-policy-estimates} therefore gives
\begin{equation}
\mu^\beta(\vvec)-\mu^\varphi=O(e^{-\beta\eta_0}),
\qquad
\mathrm D\mu^\beta(\vvec)=O(\beta e^{-\beta\eta_0})
\label{eq:strict-stationary-estimates}
\end{equation}
uniformly on \(Q\). In particular, every \(\mu_x^\beta\) with
\(x\in C\) is bounded away from zero for all sufficiently large
\(\beta\). This argument permits transient states and periodicity.

Writing \(m_y:=|\mathcal S(y)|\), the centered continuation operator
satisfies the exact identity
\[
W_\beta(\mathcal S(y);\vvec)
=v(\varphi(y))-\frac{\log m_y}{\beta}
+\frac1\beta\log\left(
1+\sum_{j\in\mathcal S(y)\setminus\{\varphi(y)\}}
e^{-\beta[v(\varphi(y))-v(j)]}\right).
\]
Hence, uniformly on \(Q\),
\begin{equation}
\begin{aligned}
W_\beta(\mathcal S(y);\vvec)
&=v(\varphi(y))-\frac{\log m_y}{\beta}
 +O(\beta^{-1}e^{-\beta\eta_0}),\\
\mathrm DW_\beta(\mathcal S(y);\vvec)
&=e_{\varphi(y)}^\top+O(e^{-\beta\eta_0}),\\
H_s^\beta(x;\vvec)-H_s^\varphi(x;\vvec)&=O(\beta^{-1}),\\
\mathrm DH_s^\beta(x;\vvec)-\mathrm DH_s^\varphi(x;\vvec)
&=O(e^{-\beta\eta_0}).
\end{aligned}
\label{eq:strict-continuation-estimates}
\end{equation}
For every \(\beta\), each derivative \(\mathrm DH_s^\beta\) is
nonnegative and its entries sum to \(\gamma\), because the gradient
of centered LogSumExp is a probability vector.

\paragraph{3. Conditional sampling and necessity.}
For \(s\in\mathcal S^+\), define
\[
\xi_s(x):=
\frac{\mu_x^\varphi\mathbf1\{\varphi(x)=s\}}{D_s^\varphi},
\qquad x\in X_s.
\]
The denominator is positive. Equations
\eqref{eq:strict-policy-estimates}--\eqref{eq:strict-stationary-estimates}
and the quotient rule imply, uniformly on \(Q\),
\begin{equation}
\zeta_s^\beta(x;\vvec)-\xi_s(x)=O(e^{-\beta\eta_0}),
\qquad
\mathrm D\zeta_s^\beta(x;\vvec)
=O(\beta e^{-\beta\eta_0}).
\label{eq:strict-positive-frequency-weights}
\end{equation}
For \(s\in\mathcal S^0\), shrink \(Q\) so that
Lemma~\ref{lem:conditional-tree-bounds} holds simultaneously for all
classes. For suitable constants \(K,\eta>0\), it gives
\begin{equation}
\begin{aligned}
\|\mathrm D\zeta_s^\beta(x;\vvec)\|_1
&\le K\beta\zeta_s^\beta(x;\vvec),\\
\sum_{x\in X_s\setminus T_s^*}
\left(\zeta_s^\beta(x;\vvec)
 +\beta^{-1}\|\mathrm D\zeta_s^\beta(x;\vvec)\|_1\right)
&\le Ke^{-\beta\eta}
\end{aligned}
\label{eq:strict-rare-weight-bounds}
\end{equation}
for \(\beta\ge1\) and \(\vvec\in Q\). The minimizing states in
these estimates are those at the fixed candidate \(\vvec^*\); their
relative weights may change within \(Q\).

Now suppose \(s\in\mathcal S^0\), \(T_s^*\subseteq C\), and
\(\varphi(x)=w_s\) for every \(x\in T_s^*\). Define
\[
\xi_s(x):=\frac{\mu_x^\varphi\mathbf1\{x\in T_s^*\}}
{\sum_{y\in T_s^*}\mu_y^\varphi},\qquad x\in X_s.
\]
Throughout \(Q\), the logit odds of \(s\) relative to \(w_s\) are
\(\exp(\beta[v(s)-v(w_s)])\) at every state of \(T_s^*\). This factor
cancels on conditioning on \(T_s^*\), giving, for \(x\in T_s^*\),
\[
\frac{\zeta_s^\beta(x;\vvec)}
     {\sum_{y\in T_s^*}\zeta_s^\beta(y;\vvec)}
=\frac{\mu_x^\beta(\vvec)\,\sigma^\beta(w_s\mid\mathcal S(x);\vvec)}
      {\sum_{y\in T_s^*}\mu_y^\beta(\vvec)\,
          \sigma^\beta(w_s\mid\mathcal S(y);\vvec)} .
\]
By \eqref{eq:strict-policy-estimates} and \eqref{eq:strict-stationary-estimates},
the numerator is \(\mu_x^\varphi+O(e^{-\beta\eta_0})\) and its gradient
is \(O(\beta e^{-\beta\eta_0})\). The denominator converges uniformly
to \(\sum_{y\in T_s^*}\mu_y^\varphi>0\) by recurrence. The quotient rule
and \eqref{eq:strict-rare-weight-bounds}, which controls the mass and
its derivative outside \(T_s^*\), therefore give, for every \(x\in X_s\)
and uniformly on \(Q\),
\begin{equation}
\zeta_s^\beta(x;\vvec)=\xi_s(x)+O(e^{-\beta\eta}),\qquad
\|\mathrm D\zeta_s^\beta(x;\vvec)\|_1=O(\beta e^{-\beta\eta})
\label{eq:strict-common-winner-weights}
\end{equation}
after reducing \(\eta>0\) if necessary.

If \(\vvec^*\) is an LSMVE, Lemma~\ref{lem:least-rarity-refinement}
provides a supporting MVE satisfying least-rarity consistency. Strictness
forces its choice profile to select \(\varphi(x)\) in every state, and
uniqueness of the invariant distribution forces its state distribution
to be \(\mu^\varphi\). Thus the candidate MVE itself satisfies
\eqref{eq:least-rarity-consistency}. For recurrent minimizers with a
common winner, take limits along any approximating SMVE sequence in
\eqref{eq:strict-state-average}.
Equations \eqref{eq:strict-common-winner-weights} and
\eqref{eq:strict-continuation-estimates} give
\eqref{eq:common-winner-valuation}, proving necessity.

\paragraph{4. Localization and existence.}
Suppose the candidate satisfies the consistency conditions in part~(i)
of the theorem. For a zero-frequency class with a single minimizing
state or equal expected dynamic payoffs on \(T_s^*\), the convex hull
in \eqref{eq:least-rarity-consistency} is a singleton. Hence
\begin{equation}
H_s^\varphi(x;\vvec^*)=v^*(s)
\qquad (x\in T_s^*).
\label{eq:strict-candidate-payoff-equality}
\end{equation}
For a positive-frequency class or a zero-frequency class whose
minimizers are recurrent and share a winner, the affine map
\[
g_s^\varphi(\vvec)
:=\sum_{x\in X_s}\xi_s(x)H_s^\varphi(x;\vvec)
\]
has \(g_s^\varphi(\vvec^*)=v^*(s)\) by ordinary MVE consistency or
\eqref{eq:common-winner-valuation}, respectively. Its Lipschitz constant
in the sup norm is at most \(\gamma\). The sampling estimates
\eqref{eq:strict-positive-frequency-weights} and
\eqref{eq:strict-common-winner-weights}, together with
\eqref{eq:strict-continuation-estimates}, give
\(G_s^\beta(\vvec)=g_s^\varphi(\vvec)+O(\beta^{-1})\) uniformly on \(Q\).

For each remaining \(s\in\mathcal S^0\) and \(x\in T_s^*\),
\eqref{eq:strict-candidate-payoff-equality} gives
\[
|H_s^\beta(x;\vvec)-v^*(s)|
\le\gamma\|\vvec-\vvec^*\|_\infty+O(\beta^{-1}).
\]
All other pair assessments are uniformly bounded on \(Q\), and their
conditional mass is exponentially small by
\eqref{eq:strict-rare-weight-bounds}. Combining these observations over
the finitely many classes gives a constant \(K_0\) such that
\begin{equation}
\|G^\beta(\vvec)-\vvec^*\|_\infty
\le\gamma\|\vvec-\vvec^*\|_\infty+\frac{K_0}{\beta}
\qquad(\vvec\in Q)
\label{eq:strict-localization-bound}
\end{equation}
for all sufficiently large \(\beta\).

Choose \(L>K_0/(1-\gamma)\), and set
\[
\mathcal B_\beta
:=\{\vvec:\|\vvec-\vvec^*\|_\infty\le L/\beta\}.
\]
For large \(\beta\), this closed ball lies in the interior of \(Q\),
and \eqref{eq:strict-localization-bound} maps it into its own interior.
Brouwer's theorem gives a fixed point in \(\mathcal B_\beta\).
Every fixed point in \(Q\) satisfies
\[
\|\vvec-\vvec^*\|_\infty
\le\frac{K_0}{(1-\gamma)\beta}<\frac L\beta,
\]
so all such fixed points lie in \(\mathcal B_\beta\). In particular,
existence for every sufficiently large sensitivity and this estimate already
show that \(\vvec^*\) is an LSMVE. It remains to establish uniqueness
and stability.

\paragraph{5. The derivative in positive-frequency rows.}
Order the coordinates as \(\vvec=(\vvec_+,\vvec_0)\), according
to \(\mathcal S^+\) and \(\mathcal S^0\). We will show that on
\(\mathcal B_\beta\), uniformly as \(\beta\to\infty\),
\begin{equation}
\begin{gathered}
\mathrm DG^\beta
=\begin{pmatrix}A_\beta&E_\beta\\B_\beta&F_\beta\end{pmatrix},\\
\begin{aligned}
\|A_\beta\|_\infty&\le\gamma+o(1),
&\|E_\beta\|_\infty&=o(1),\\
\|B_\beta\|_\infty&\le K_2,
&\|F_\beta\|_\infty&\le\gamma+o(1)
\end{aligned}
\end{gathered}
\label{eq:strict-block-derivative-bounds}
\end{equation}
for a constant \(K_2<\infty\).
If \(\mathcal S^0\) is empty, only the upper-left block is present.

For \(s\in\mathcal S^+\), differentiation of
\eqref{eq:strict-state-average} and the estimates above give
\[
\mathrm DG_s^\beta(\vvec)
=\sum_{x\in X_s}\xi_s(x)\mathrm DH_s^\varphi(x;\vvec)+o(1)
\]
uniformly even on \(Q\). Every state carrying positive \(\xi_s\)
lies in \(C\) and has \(\varphi(x)=s\). The recurrent class \(C\)
is closed under \(P^\varphi\), and
\(\bar P_s(\cdot\mid x)=P^\varphi(\cdot\mid x)\) at such states.
Thus its continuation visits only states \(y\in C\), whose winning
classes \(\varphi(y)\) belong to \(\mathcal S^+\).
The limiting derivative row is nonnegative, has sum \(\gamma\),
and is zero in the \(\mathcal S^0\) columns. This proves the two
upper block bounds in \eqref{eq:strict-block-derivative-bounds}.

\paragraph{6. Singleton minimizers and common winners.}
If \(T_s^*=\{x_s\}\), let \(\xi_s\) be the point mass at \(x_s\). Equation
\eqref{eq:strict-rare-weight-bounds} gives
\(\zeta_s^\beta(x_s)=1-O(e^{-\beta\eta})\).
Because the weights sum to one,
\[
\mathrm D\zeta_s^\beta(x_s)
=-\sum_{x\ne x_s}\mathrm D\zeta_s^\beta(x),
\]
so all weight derivatives have total norm \(O(\beta e^{-\beta\eta})\).
For recurrent minimizers with a common winner,
\eqref{eq:strict-common-winner-weights} gives the same bound for the
full gradient. Differentiating \eqref{eq:strict-state-average}
and using the continuation estimates gives in both cases
\[
\mathrm DG_s^\beta(\vvec)
=\sum_{x\in X_s}\xi_s(x)\mathrm DH_s^\varphi(x;\vvec)+o(1)
\]
uniformly on \(Q\). The limiting row is nonnegative with sum
\(\gamma\), which gives both lower block bounds for this row.

\paragraph{7. Recurrent ties with equal expected dynamic payoffs.}
The remaining zero-frequency classes have several minimizing states with
different winners. By Assumption~\ref{ass:least-rare-observations}(ii),
these states all belong to \(C\) and satisfy
\eqref{eq:strict-candidate-payoff-equality}.
Define
\[
\begin{gathered}
Z_x^\beta(\vvec):=\sum_{r\in\mathcal S(x)}e^{\beta v(r)},\\
q_{s,x}^\beta(\vvec)
:=\frac{\mu_x^\beta(\vvec)/Z_x^\beta(\vvec)}
{\displaystyle\sum_{y\in T_s^*}\mu_y^\beta(\vvec)/Z_y^\beta(\vvec)},
\quad x\in T_s^*.
\end{gathered}
\]
These are the conditional weights after restricting the observation to
\(T_s^*\); the common factor \(e^{\beta v(s)}\) cancels.
For \(j\in\mathcal S^0\) and \(x\in C\), the class \(j\) never
maximizes at \(x\). Since \(\mu_x^\beta\) is bounded away from
zero on \(Q\),
\begin{equation}
\begin{aligned}
\partial_{v(j)}\log\frac{\mu_x^\beta(\vvec)}{Z_x^\beta(\vvec)}
&=\frac{\partial_{v(j)}\mu_x^\beta(\vvec)}{\mu_x^\beta(\vvec)}
 -\beta\sigma^\beta(j\mid\mathcal S(x);\vvec)\\
&=O(\beta e^{-\beta\eta_0}),
\end{aligned}
\label{eq:strict-recurrent-log-weights}
\end{equation}
with the choice probability interpreted as zero when \(j\) is unavailable.
Differentiating the normalization of \(q_{s,x}^\beta\) subtracts its
weighted average log derivative from the log derivative of its numerator.
It follows from \eqref{eq:strict-recurrent-log-weights} that
\[
\sum_{x\in T_s^*}
\bigl|\partial_{v(j)}q_{s,x}^\beta(\vvec)\bigr|
=O(\beta e^{-\beta\eta_0})
\qquad(j\in\mathcal S^0).
\]
Put \(\epsilon_s^\beta:=\sum_{x\notin T_s^*}\zeta_s^\beta(x)\).
For \(x\in T_s^*\),
\(\zeta_s^\beta(x)=(1-\epsilon_s^\beta)q_{s,x}^\beta\).
Equation \eqref{eq:strict-rare-weight-bounds} bounds both
\(\epsilon_s^\beta\) and \(\mathrm D\epsilon_s^\beta\).
Restoring the omitted states and reducing \(\eta\) if needed therefore gives
\begin{equation}
\sum_{x\in X_s}
\|\mathrm D_{\vvec_0}\zeta_s^\beta(x;\vvec)\|_1
=O(\beta e^{-\beta\eta})
\label{eq:strict-rare-coordinate-derivatives}
\end{equation}
uniformly on \(Q\).

To control the remaining derivatives, differentiate
\eqref{eq:strict-state-average} in centered form:
\begin{equation*}
\begin{aligned}
\mathrm DG_s^\beta(\vvec)
&=\sum_{x\in X_s}\zeta_s^\beta(x;\vvec)
       \mathrm DH_s^\beta(x;\vvec)\\
&\quad+\sum_{x\in X_s}\mathrm D\zeta_s^\beta(x;\vvec)
       [H_s^\beta(x;\vvec)-v^*(s)].
\end{aligned}
\end{equation*}
The first sum is nonnegative with row sum \(\gamma\). On
\(\mathcal B_\beta\), equations
\eqref{eq:strict-candidate-payoff-equality} and
\eqref{eq:strict-continuation-estimates} give
\[
\sup_{x\in T_s^*}|H_s^\beta(x;\vvec)-v^*(s)|
=O(\beta^{-1}).
\]
The general derivative bound in \eqref{eq:strict-rare-weight-bounds}
therefore bounds the second sum in all coordinates by a constant on
\(\mathcal B_\beta\): its \(O(\beta)\) weight derivatives multiply
\(O(\beta^{-1})\) payoff differences on \(T_s^*\), while the
complement contributes \(O(\beta e^{-\beta\eta})\).
In the \(\mathcal S^0\) columns the second sum is \(o(1)\), by
\eqref{eq:strict-rare-coordinate-derivatives} and boundedness of all
assessments on \(Q\). Hence the lower-right block has norm at most
\(\gamma+o(1)\) and the lower-left block has a uniform finite bound.
Together with steps~5 and~6, this proves
\eqref{eq:strict-block-derivative-bounds}.

\paragraph{8. Uniqueness and local exponential stability.}
If \(\mathcal S^0\) is nonempty, choose a fixed \(M>0\) large enough
that \(\gamma+K_2/M<1\), and equip the valuation space with
\[
\|(z_+,z_0)\|_M
:=\max\{\|z_+\|_\infty,\ \|z_0\|_\infty/M\}.
\]
In the induced matrix norm, the upper and lower block-row bounds are
respectively
\[
\gamma+o(1)+M o(1),\qquad
\gamma+o(1)+K_2/M.
\]
Thus there is \(q<1\) such that
\(\|\mathrm DG^\beta(\vvec)\|_M\le q\) for all
\(\vvec\in\mathcal B_\beta\) and all sufficiently large \(\beta\).
The ball \(\mathcal B_\beta\) is convex, so the mean-value formula
gives the same Lipschitz bound between any two of its points. Consequently
the fixed point supplied by step~4 is unique in \(\mathcal B_\beta\),
and localization makes it unique in \(Q\). If \(\mathcal S^0\) is
empty, step~5 instead gives
\(\|\mathrm DG^\beta\|_\infty\le\gamma+o(1)<1\), and the
same conclusion follows using the ordinary sup norm and a fixed
\(q\in(\gamma,1)\) after increasing the sensitivity threshold.

Take the fixed open neighborhood \(U:=\operatorname{int}Q\).
For sufficiently large \(\beta\), its unique fixed point
\(\vvec^\beta\) lies in the interior of \(\mathcal B_\beta\) and
satisfies the stated \(O(\beta^{-1})\) estimate. Every eigenvalue
\(\lambda\) of \(\mathrm DG^\beta(\vvec^\beta)\) has modulus
at most \(q<1\). Hence every eigenvalue of the normalized Jacobian
\(\mathrm DG^\beta(\vvec^\beta)-I\) has strictly negative real part.
The smooth normalized vector field therefore has a locally exponentially
stable equilibrium at \(\vvec^\beta\).

At each finite \(\beta\), the corresponding harmonic equilibrium is
\((\vvec^\beta,D^\beta(\vvec^\beta))\), whose frequency vector
has strictly positive coordinates. Equation~\eqref{eq:equilibrium-jacobian},
restricted to the tangent space of the frequency simplex, adds exactly
\(|\mathcal S|-1\) eigenvalues equal to \(-1\) to the normalized
spectrum. Its Jacobian is therefore also Hurwitz, proving local exponential
stability under the harmonic joint dynamics. This completes the proof.
\end{proof}

\begin{corollary}[A third limiting valuation]
\label{cor:third-lsmve}
Fix the primitives and the discount factor. If \(\vvec^1\) and \(\vvec^2\)
are distinct strict LSMVE satisfying the hypotheses of
Theorem~\ref{thm:strict-lsmve}, then there is a third LSMVE valuation
\(\vvec^3\notin\{\vvec^1,\vvec^2\}\). Along some sequence \(\beta_n\to\infty\),
SMVE with negative fixed-point index converge to \(\vvec^3\).
\end{corollary}

\begin{proof}
Choose disjoint open balls \(B_1,B_2\) centered at \(\vvec^1,\vvec^2\)
whose closures lie in their respective neighborhoods of uniqueness from
Theorem~\ref{thm:strict-lsmve}(ii). For all sufficiently large finite
\(\beta\), the unique SMVE in each neighborhood lies inside its ball,
since its valuations converge to the center. The preceding proof places
every eigenvalue of \(\mathrm D_{\vvec}G^\beta\) at these two SMVE inside
the unit disk. Hence \(\det(I-\mathrm D_{\vvec}G^\beta)>0\) at both
equilibria, and each has fixed-point index \(+1\).

All SMVE lie in the compact Bellman box \(K\), and
\eqref{eq:structure-degree} gives \(I-G^\beta\) degree \(+1\) on the
enlarged open box. By Theorem~\ref{thm:equilibrium-structure}(i), there
are finitely many SMVE at this sensitivity. Additivity of degree implies
that the indices of the SMVE outside \(B_1\cup B_2\) sum to
\(1-1-1=-1\). At least one of them therefore has negative index.

Take any sequence \(\beta_n\to\infty\) and, for each sufficiently large
\(n\), choose such an SMVE \(\mathbf w_n\). Compactness of \(K\) gives a
convergent subsequence. Its limit \(\vvec^3\) is an LSMVE by
Definition~\ref{def:LSMVE}. Since the two balls have fixed positive
radii, \(\vvec^3\) is distinct from both \(\vvec^1\) and \(\vvec^2\).
\end{proof}

If every strict LSMVE satisfies the hypotheses of Theorem~\ref{thm:strict-lsmve},
then at \(\vvec^3\) at least two classes tie for the highest valuation in
some feasible menu. Indeed, if \(\vvec^3\) were strict, part~(ii) would
give it a fixed neighborhood whose unique SMVE has index \(+1\) at every
sufficiently large sensitivity, contradicting the negative indices of
the approximating sequence. In the five-menu example, the payoff equations
further show that Alice mixes between \(a\) and \(b\) at this tie for
\(1/16<\gamma<2/15\) (Appendix~\ref{welg:app}).

\subsection{Equal menu sizes}
\label{app:equal-menu-size}

If every menu contains the same number \(m\) of classes, both conclusions
of Theorem~\ref{thm:strict-lsmve} remain valid when the recurrence
requirement is dropped from the equal-payoff alternative in
Assumption~\ref{ass:least-rare-observations}(ii). For a candidate
satisfying the consistency conditions in Theorem~\ref{thm:strict-lsmve}(i),
the unique nearby SMVE
satisfies the sharper estimate
\begin{equation}
\vvec^\beta
=\vvec^*-
\frac{\gamma\log m}{(1-\gamma)\beta}\mathbf1
+O(e^{-\beta\eta})
\label{eq:equal-menu-equilibrium-expansion}
\end{equation}
for some \(\eta>0\). The common first-order correction is what permits
local stability even when tied least-rare observations include transient
states.

\begin{proof}
Use the notation and strict neighborhood \(Q\) from the preceding proof.
The concentration bound \eqref{eq:strict-rare-weight-bounds} applies
also to transient minimizers. For recurrent minimizers with a common
winner, \eqref{eq:strict-common-winner-weights} gives the limiting weights.
Hence step~3 again gives necessity. For sufficiency, suppose the
candidate satisfies the stated consistency conditions.

Define the common shift and its center by
\[
a_\beta:=\frac{\gamma\log m}{(1-\gamma)\beta},
\qquad
\mathbf b_\beta:=\vvec^*-a_\beta\mathbf1.
\]
Because all menus have size \(m\), the continuation expansion in
\eqref{eq:strict-continuation-estimates} gives, uniformly on \(Q\),
\begin{equation*}
\begin{aligned}
H_s^\beta(x;\vvec)-b_\beta(s)
&=H_s^\varphi(x;\vvec^*)-v^*(s)\\
&\quad+\gamma\sum_y\bar P_s(y\mid x)
 [v(\varphi(y))-b_\beta(\varphi(y))]
+O(\beta^{-1}e^{-\beta\eta_0}).
\end{aligned}
\end{equation*}
Here \(a_\beta-\gamma a_\beta-\gamma\log m/\beta=0\).
For a zero-frequency class with a single minimizer or equal expected
dynamic payoffs on \(T_s^*\), the first term vanishes on \(T_s^*\) by
\eqref{eq:strict-candidate-payoff-equality}, and the conditional mass
outside that set is exponentially small. For the remaining classes,
its \(\xi_s\)-average vanishes by ordinary MVE
consistency or \eqref{eq:common-winner-valuation}. Equations
\eqref{eq:strict-positive-frequency-weights} and
\eqref{eq:strict-common-winner-weights} then bound its actual conditional
average in absolute value by \(O(e^{-\beta\eta})\). Averaging the
continuation term therefore gives constants \(K,\eta>0\) such that
\begin{equation}
\|G^\beta(\vvec)-\mathbf b_\beta\|_\infty
\le\gamma\|\vvec-\mathbf b_\beta\|_\infty+Ke^{-\beta\eta}
\qquad(\vvec\in Q).
\label{eq:equal-menu-localization}
\end{equation}

For sufficiently large \(\beta\), the closed ball
\[
\mathcal C_\beta
:=\left\{\vvec:
\|\vvec-\mathbf b_\beta\|_\infty
\le\frac{2K}{1-\gamma}e^{-\beta\eta}\right\}
\]
lies in the interior of \(Q\) and is mapped into its own interior by
\(G^\beta\). Every fixed point in \(Q\) belongs to the ball with
the same center and half this radius, by
\eqref{eq:equal-menu-localization}.

To prove contraction on \(\mathcal C_\beta\), differentiate the
conditional average after subtracting its constant center
\[
\mathrm DG_s^\beta(\vvec)
=\sum_x\zeta_s^\beta(x;\vvec)\mathrm DH_s^\beta(x;\vvec)
+\sum_x\mathrm D\zeta_s^\beta(x;\vvec)
 [H_s^\beta(x;\vvec)-b_\beta(s)].
\]
The first sum is a nonnegative row with row sum \(\gamma\).
For a zero-frequency class with a single minimizer or equal expected
dynamic payoffs on \(T_s^*\), the bracket is \(O(e^{-\beta\eta})\)
on \(T_s^*\) throughout \(\mathcal C_\beta\). Its product with
the weight derivatives is \(O(\beta e^{-\beta\eta})\), by
\eqref{eq:strict-rare-weight-bounds}. The same bound holds for the
complement because its weight derivatives are exponentially small
and its payoffs are bounded. For positive-frequency classes and for
recurrent minimizers with a common winner, the brackets are bounded
and the full weight gradients are
\(O(\beta e^{-\beta\eta})\) by \eqref{eq:strict-positive-frequency-weights}
or \eqref{eq:strict-common-winner-weights}, respectively. Reducing \(\eta\)
if necessary, we obtain
\[
\sup_{\vvec\in\mathcal C_\beta}
\|\mathrm DG^\beta(\vvec)\|_\infty
\le\gamma+O(\beta e^{-\beta\eta})<1
\]
for all sufficiently large \(\beta\).
The contraction theorem supplies a unique fixed point in
\(\mathcal C_\beta\), and localization makes it unique in the fixed
neighborhood \(\operatorname{int}Q\). This proves
\eqref{eq:equal-menu-equilibrium-expansion} and sufficiency for LSMVE.
The derivative bound makes
\(\mathrm DG^\beta(\vvec^\beta)-I\) Hurwitz. At the corresponding
joint harmonic equilibrium, \eqref{eq:equilibrium-jacobian} adds only
frequency eigenvalues equal to \(-1\). Thus the equilibrium is locally
exponentially stable under the joint harmonic dynamics.
\end{proof}

\subsection{Tied least-rare states with proportional leading coefficients}
\label{app:proportional-leading-coefficients}

When several states minimize the total rarity of observing a class \(s\),
their relative frequencies can still be pinned down by the transitions.
In the tree formula \eqref{eq:least-rarity-exact-tree-sums}, \(a_{x,k}\)
is the total weight of the trees rooted at \(x\) with class counts \(k\).
Set \(a_{x,k}=0\) when no such tree exists. Among the counts that occur
at states offering \(s\), write
\[
\mathcal K_s:=\bigcup_{x\in X_s}\mathcal N_x,\qquad
\mathcal K_s^*:=\argmax_{k\in\mathcal K_s}k\cdot\vvec^*.
\]
Each \(k\in\mathcal K_s\) gives a distribution over states,
\[
A_{s,k}:=\sum_{y\in X_s}a_{y,k},\qquad
q_{s,k}(x):=\frac{a_{x,k}}{A_{s,k}}\quad(x\in X_s).
\]
We say the \emph{leading coefficients are proportional} for \(s\) if
all \(k\in\mathcal K_s^*\) give the same distribution \(\xi_s\).
This holds in particular when a single count vector maximizes
\(k\cdot\vvec^*\), even if it occurs at several roots.

\begin{proposition}[Strict LSMVE with proportional leading coefficients]
\label{prop:strict-proportional-coefficients}
Let \((\vvec^*,\varphi,\mu^\varphi)\) be a strict MVE whose greedy policy
has a unique invariant distribution. Suppose the leading coefficients
are proportional for every \(s\) in a subset \(J\subseteq\mathcal S^0\),
and every \(s\in\mathcal S^0\setminus J\) satisfies one of the alternatives
in Assumption~\ref{ass:least-rare-observations}. Then \(\vvec^*\) is an
LSMVE if and only if each \(s\in\mathcal S^0\setminus J\) satisfies its
valuation conditions in Theorem~\ref{thm:strict-lsmve}(i) and
\begin{equation}
v^*(s)=\sum_{x\in T_s^*}\xi_s(x)H_s^\infty(x;\vvec^*)
\qquad(s\in J).
\label{eq:proportional-class-valuation}
\end{equation}
Whenever these conditions hold, a fixed neighborhood of \(\vvec^*\)
contains exactly one SMVE valuation \(\vvec^\beta\) at each sufficiently
large finite \(\beta\). It satisfies
\(\|\vvec^\beta-\vvec^*\|_\infty=O(\beta^{-1})\), and the corresponding
joint harmonic equilibrium is locally exponentially stable.
If all menus have the same size, the equal-payoff alternative outside
\(J\) also allows transient states, and
\eqref{eq:equal-menu-equilibrium-expansion} holds.
\end{proposition}

\begin{proof}
For \(s\in J\), the tree formula gives the exact mixture
\[
\zeta_s^\beta(\cdot;\vvec)=\sum_{k\in\mathcal K_s}p_{s,k}^\beta(\vvec)q_{s,k},
\qquad
p_{s,k}^\beta(\vvec):=
\frac{A_{s,k}e^{\beta k\cdot\vvec}}
     {\sum_{j\in\mathcal K_s}A_{s,j}e^{\beta j\cdot\vvec}}.
\]
The roots at which at least one maximizing count occurs are precisely
\(T_s^*\), by Lemma~\ref{lem:conditional-tree-bounds}. Hence
\(\xi_s\) has support \(T_s^*\). Choose a closed ball \(Q\) about
\(\vvec^*\) on which the strict choices persist. By finiteness, we can
shrink \(Q\) so that, for each \(s\in J\), every count outside
\(\mathcal K_s^*\) scores at least \(\eta>0\) below the best count
in \(\mathcal K_s^*\) throughout \(Q\). The total weight of those
outside counts is \(O(e^{-\beta\eta})\). Moreover,
\[
\mathrm Dp_{s,k}^\beta
=\beta p_{s,k}^\beta
\Bigl(k-\sum_{j\in\mathcal K_s}p_{s,j}^\beta j\Bigr)^\top,\qquad
\|\mathrm Dp_{s,k}^\beta\|_1\le 2(|X|-1)\beta p_{s,k}^\beta .
\]
Subtracting \(\xi_s\) from the mixture leaves only the terms
\(p_{s,k}^\beta(q_{s,k}-\xi_s)\) for outside counts. Thus, uniformly
on \(Q\) for \(\beta\ge1\),
\begin{equation}
\sum_{x\in X_s}\left(
|\zeta_s^\beta(x;\vvec)-\xi_s(x)|
+\beta^{-1}\|\mathrm D\zeta_s^\beta(x;\vvec)\|_1\right)
\le K e^{-\beta\eta}.
\label{eq:proportional-weight-bounds}
\end{equation}
If every count maximizes at \(\vvec^*\), the left side is zero.

For any class \(s\), proportionality is also necessary for the conditional
law to have the same limit along every sequence \(\beta\to\infty\),
\(\vvec\to\vvec^*\). Suppose that limit is \(\xi_s\).
Evaluating the mixture at \(\vvec=\vvec^*+h/\beta\) and clearing its
limiting denominator gives
\[
\sum_{k\in\mathcal K_s^*}A_{s,k}e^{k\cdot h}(q_{s,k}-\xi_s)=0
\qquad\text{for every }h\in\mathbb R^{\mathcal S}.
\]
Take \(h=tu\) with the numbers \(k\cdot u\) pairwise distinct.
The exponentials in \(t\) are linearly independent, so each
\(q_{s,k}=\xi_s\).

For \(s\in J\), put
\(g_s^\varphi(\vvec)=\sum_{x\in X_s}\xi_s(x)H_s^\varphi(x;\vvec)\).
On \(Q\) the greedy choices are fixed, so \(g_s^\varphi\) is affine
with nonnegative derivative entries summing to \(\gamma\).
Equations \eqref{eq:strict-state-average}, \eqref{eq:strict-continuation-estimates},
and \eqref{eq:proportional-weight-bounds}, together with the product rule,
give uniformly on \(Q\)
\[
G_s^\beta(\vvec)=g_s^\varphi(\vvec)+O(\beta^{-1}),\qquad
\mathrm DG_s^\beta(\vvec)=\mathrm Dg_s^\varphi+o(1).
\]
Along any sequence of SMVE converging to \(\vvec^*\), the first estimate
gives \eqref{eq:proportional-class-valuation}. Necessity for the other
classes follows as in step~3 of the proof of Theorem~\ref{thm:strict-lsmve}.

Conversely, under \eqref{eq:proportional-class-valuation},
\(g_s^\varphi(\vvec^*)=v^*(s)\). Its Lipschitz bound \(\gamma\) gives
\eqref{eq:strict-localization-bound} for each \(s\in J\). Step~4 gives
the same bound for the other classes. Taking \(L>K_0/(1-\gamma)\) as in
that step, the closed ball of radius \(L/\beta\) about \(\vvec^*\) maps
into itself and contains every fixed point in \(Q\) for large \(\beta\).
Each new derivative row has absolute row sum
at most \(\gamma+o(1)\), so it satisfies both lower-block bounds in
\eqref{eq:strict-block-derivative-bounds}. Steps~5--7 give the bounds
for the other rows. The weighted norm of step~8 therefore makes
\(G^\beta\) a contraction on that ball. Its unique fixed point converges
to \(\vvec^*\), and all eigenvalues of \(\mathrm DG^\beta-I\) there have
negative real parts. The joint Jacobian \eqref{eq:equilibrium-jacobian}
adds only frequency eigenvalues equal to \(-1\).

Finally, when all menus have size \(m\), use the shifted center
\(\mathbf b_\beta\) of Appendix~\ref{app:equal-menu-size}. For each \(s\in J\),
the term \(H_s^\varphi(x;\vvec^*)-v^*(s)\) in the expansion about this
center has \(\xi_s\)-mean zero. Its actual conditional mean is therefore
\(O(e^{-\beta\eta})\) by \eqref{eq:proportional-weight-bounds}, giving
\eqref{eq:equal-menu-localization} for that row. The same bound on the
weight derivatives makes their contribution to \(\mathrm DG_s^\beta\)
\(O(\beta e^{-\beta\eta})\), since the dynamic payoffs are bounded on
\(Q\). The localization and contraction proof of
Appendix~\ref{app:equal-menu-size} now applies with the same shifted center,
including when an equal-payoff class outside \(J\) has transient minimizers.
\end{proof}

\paragraph{Two follow-up states.}
Let \(\gamma=1/2\). In state \(0\), \(A\) pays \(2\) and keeps Alice
there. The alternative \(E\) pays zero and takes her to state \(1\) with
probability \(2/3\) or state \(2\) with probability \(1/3\). Both
follow-up states offer only \(B\), which pays \(0\) in state \(1\) and
\(3\) in state \(2\), then returns her to state \(0\). Every trial of
\(E\) therefore generates exactly one observation of \(B\). How often
Alice tries \(E\) affects how often she observes \(B\), but the lottery
after \(E\) fixes the proportions of the two observations. Indeed,
\[
F_1^\beta(\vvec)=\tfrac23 e^{\beta(v(E)+v(B))},\qquad
F_2^\beta(\vvec)=\tfrac13 e^{\beta(v(E)+v(B))}.
\]
If Alice ranks \(A\) above \(E\), only state \(0\) is recurrent and
\(v^*(A)=2+\tfrac12v^*(A)=4\). The two transient states tie for the
least total rarity of observing \(B\) because either observation requires
one trial of \(E\), followed by a forced choice of \(B\). Its expected dynamic payoffs
are \(0+\tfrac12(4)=2\) and \(3+\tfrac12(4)=5\). Least-rarity
consistency alone permits any value between \(2\) and \(5\) for \(B\).
The conditional weights instead pin down \(v^*(B)=\tfrac23(2)+\tfrac13(5)=3\),
giving \(v^*(E)=\tfrac12v^*(B)=3/2<4\). The ranking is strict, and
Proposition~\ref{prop:strict-proportional-coefficients} gives a locally
exponentially stable SMVE near these valuations at every sufficiently
large finite sensitivity.

\subsection{A transient least-rare state with unequal menus}
\label{app:transient-rarity-counterexample}

With unequal menu sizes, equality of the limiting expected dynamic
payoffs at tied least-rare states does not by itself ensure local
stability. We construct a strict, least-rarity-consistent MVE with a
unique nearby SMVE for every sufficiently large sensitivity. This SMVE
is unstable under the joint harmonic dynamics.

\paragraph{Primitives and the limiting candidate.}
There are two states, \(R\) and \(T\), and the discount factor is
\(\gamma=99/100\). The class menus are
\[
\mathcal S(R)=\{a,b,c\},
\qquad
\mathcal S(T)=\{c,d_1,\ldots,d_{242}\}.
\]
Each available class contains a single action in that state.
Set \(L:=\log3\) and \(\Delta:=4\log3=\log(243/3)\).
Choose \(p\in(0,1)\) to satisfy
\begin{equation}
-\log(1-p)
=\gamma\Delta\frac{1-p/2}{1-\gamma p/2}.
\label{eq:transient-counter-calibration}
\end{equation}
The left side increases strictly from zero to infinity, while the right
side is positive and strictly decreasing. Thus \(p\) exists and is
unique. Moreover,
\[
\frac{49}{50}<p<\frac{99}{100}.
\]
Indeed, \(21/5<\Delta<9/2\), \(\log50<4\), and
\(\log100>9/2\). At \(p=49/50\), the right side of
\eqref{eq:transient-counter-calibration} exceeds
\(106029/25745>4\); at \(p=99/100\), it is less than
\(\gamma\Delta<9/2\). Rewards are deterministic, with primitives
\begin{center}
\begin{tabular}{ccll}
\hline
State & Class & Reward & Next state \\
\hline
\(R\) & \(a\) & \(0\) & \(R\) \\
\(R\) & \(b\) & \(-(1-\gamma)\) & \(T\) \\
\(R\) & \(c\) & \(-1\) & \(R\) \\
\(T\) & \(c\) & \(-1+\gamma p\) &
\(T\) with probability \(p\), \(R\) otherwise \\
\(T\) & each \(d_j\) & \(-2\) & \(R\) \\
\hline
\end{tabular}
\end{center}
The available transitions communicate. Consider
\[
v^*(a)=0,\qquad v^*(b)=v^*(c)=-1,\qquad v^*(d_j)=-2.
\]
The strict selector chooses \(a\) at \(R\) and \(c\) at \(T\).
Its unique invariant distribution is concentrated on \(R\), and \(T\)
is transient. In fact, every available state-class pair satisfies
\[
H_s^\infty(x;\vvec^*)=v^*(s).
\]
In particular,
\[
H_c^\infty(R;\vvec^*)=-1,
\qquad
H_c^\infty(T;\vvec^*)
=-1+\gamma p+\gamma[p(-1)+(1-p)0]=-1.
\]
The state-rarity costs are \(I(R;\vvec^*)=0\) and
\(I(T;\vvec^*)=1\), because reaching \(T\) from \(R\)
requires choosing \(b\), whose valuation loss is one. Both states
have total rarity one for class \(c\). All other zero-frequency
classes occur in just one state. Hence the candidate is a strict MVE
satisfying least-rarity consistency and pointwise payoff equality at
every tied least-rare state. The two minimizers for \(c\) have different
winning classes, \(a\) at \(R\) and \(c\) at \(T\). Since \(T\) is
transient, this equal-payoff tie violates the recurrence requirement in
Assumption~\ref{ass:least-rare-observations}(ii).

\paragraph{Exact finite-sensitivity equations.}
Abbreviate the two centered continuation values by \(W_R\) and
\(W_T\). Stationarity gives
\[
\frac{\mu_T^\beta}{\mu_R^\beta}
=\frac{\sigma^\beta(b\mid\mathcal S(R);\vvec)}
 {1-p\sigma^\beta(c\mid\mathcal S(T);\vvec)}.
\]
Consequently, the conditional fraction of class-\(c\) observations
that occur at \(T\) is exactly
\begin{equation}
w_\beta(\vvec)
=\frac{e^{\beta[v(b)-v(c)]}}
 {1-p+e^{\beta[v(b)-v(c)]}
       +\sum_{j=1}^{242}e^{\beta[v(d_j)-v(c)]}}.
\label{eq:transient-counter-weight}
\end{equation}
The expected dynamic payoff map therefore satisfies
\begin{equation}
\begin{aligned}
G_a^\beta&=\gamma W_R,&
G_b^\beta&=-(1-\gamma)+\gamma W_T,\\
G_{d_j}^\beta&=-2+\gamma W_R,&
G_c^\beta&=-1+\gamma W_R
 +\gamma p\,w_\beta(\vvec)(1+W_T-W_R).
\end{aligned}
\label{eq:transient-counter-map}
\end{equation}
These equations hold for arbitrary valuations, without imposing equality
of the \(d_j\) coordinates.

\paragraph{The limiting scaled equations.}
Put \(\epsilon:=1/\beta\), write
\(\vvec=\vvec^*+\epsilon z\), and define the scaled residual
\[
\mathcal F_\epsilon(z)
:=\epsilon^{-1}
 [G^{1/\epsilon}(\vvec^*+\epsilon z)-\vvec^*-\epsilon z].
\]
The exact continuation formulas become
\begin{align*}
W_R&=\epsilon(z_a-L)
 +\epsilon\log\!\left[1+e^{-1/\epsilon}
 (e^{z_b-z_a}+e^{z_c-z_a})\right],\\
W_T&=-1+\epsilon(z_c-L-\Delta)
 +\epsilon\log\!\left[1+e^{-1/\epsilon}
 \sum_j e^{z_{d_j}-z_c}\right].
\end{align*}
Similarly, \eqref{eq:transient-counter-weight} becomes
\[
w_\epsilon(z)
=\frac{e^{z_b-z_c}}
 {1-p+e^{z_b-z_c}+e^{-1/\epsilon}\sum_j e^{z_{d_j}-z_c}}
\longrightarrow
w(z):=\frac{e^{z_b-z_c}}{1-p+e^{z_b-z_c}}.
\]
Replacing \(e^{-1/\epsilon}\) by zero for \(\epsilon\le0\)
extends the resulting formula for \(\mathcal F_\epsilon\) smoothly
across zero. The denominators remain positive, and all derivatives of
the exponential remainder vanish at zero on bounded sets of \(z\).
The zeros of \(\mathcal F_0\) are thus characterized by
\begin{equation}
\begin{aligned}
z_a&=\gamma(z_a-L),&
z_b&=\gamma(z_c-L-\Delta),\\
z_{d_j}&=\gamma(z_a-L),&
z_c&=\gamma(z_a-L)
 +\gamma p\,w(z)(z_c-z_a-\Delta).
\end{aligned}
\label{eq:transient-counter-scaled}
\end{equation}

Write \(\theta:=\gamma p\) and \(h:=\theta/2\). A solution is
\begin{equation*}
\begin{aligned}
z_a^*&=-\frac{\gamma L}{1-\gamma},&
z_{d_j}^*&=z_a^*,\\
z_c^*&=z_a^*-\frac{h\Delta}{1-h},&
z_b^*&=\gamma(z_c^*-L-\Delta).
\end{aligned}
\end{equation*}
Indeed, \eqref{eq:transient-counter-calibration} implies
\[
z_b^*-z_c^*
=-\gamma\Delta\frac{1-p/2}{1-\gamma p/2}
=\log(1-p),
\]
so \(w(z^*)=1/2\), which verifies all four equations.

\paragraph{A branch with two unstable valuation directions.}
Define \(k:=\theta\Delta/[4(1-h)]\). Order the scaled coordinates
as \(a,(c,b),d_1,\ldots,d_{242}\). The Jacobian
\(\mathrm D_z\mathcal F_0(z^*)\) is block lower triangular, with
diagonal blocks \(\gamma-1\),
\begin{equation}
A:=\begin{pmatrix}h+k-1&-k\\ \gamma&-1\end{pmatrix},
\label{eq:transient-counter-unstable-block}
\end{equation}
and \(-I_{242}\). To see the entries involving conditional sampling,
note that \(\partial_{z_b}w=1/4\),
\(\partial_{z_c}w=-1/4\), and
\(z_c^*-z_a^*-\Delta=-\Delta/(1-h)\).
The \(c\) row has additional entry \(\gamma-h\) in column \(a\),
and each \(d_j\) row has entry \(\gamma\) in column \(a\).
All remaining entries outside the displayed diagonal blocks vanish.
Thus the calculation includes every valuation coordinate.

The bounds on \(p\) and \(\Delta\) give
\[
\frac{12}{25}<h<\frac12,
\qquad
\frac{19}{10}<k<\frac94.
\]
It follows that
\[
\operatorname{tr}A=h+k-2>\frac{19}{50}>0,
\qquad
\det A=1-h-(1-\gamma)k>\frac{191}{400}>0.
\]
Both eigenvalues of \(A\) have strictly positive real parts.
The full scaled Jacobian is invertible, so the implicit-function theorem
gives a locally unique branch \(z(\epsilon)\to z^*\) of zeros for
all sufficiently small positive \(\epsilon\). Hence
\[
\vvec^\beta=\vvec^*+\beta^{-1}z(1/\beta)
\]
is an SMVE valuation for every sufficiently large \(\beta\), and
\(\vvec^*\) is an LSMVE. Moreover,
\[
\mathrm DG^\beta(\vvec^\beta)-I
=\mathrm D_z\mathcal F_{1/\beta}(z(1/\beta))
\longrightarrow\mathrm D_z\mathcal F_0(z^*).
\]
Thus this SMVE has exactly two unstable valuation eigenvalues for all
sufficiently large \(\beta\).

\paragraph{Uniqueness in a fixed neighborhood.}
We next rule out other branches approaching the same candidate.
Every limiting state-class payoff at \(\vvec^*\) equals its class
valuation. Since the maximum operator is 1-Lipschitz and centered
LogSumExp differs from it by at most \(\log243/\beta\),
\[
\|G^\beta(\vvec)-\vvec^*\|_\infty
\le\gamma\|\vvec-\vvec^*\|_\infty
 +\frac{\gamma\log243}{\beta}.
\]
In particular, every SMVE in a fixed neighborhood of \(\vvec^*\)
obeys
\[
\|\beta(\vvec-\vvec^*)\|_\infty
\le\frac{\gamma\log243}{1-\gamma}.
\]
Its scaled valuation therefore lies in a fixed compact set.

The limiting system \eqref{eq:transient-counter-scaled} has only one
zero. To prove this, any zero has the stated \(a\) and \(d_j\)
coordinates and, writing \(w=w(z)\in(0,1)\), satisfies
\[
z_c-z_a=-\frac{\theta w\Delta}{1-\theta w}.
\]
Eliminating \(z_b\) from the definition of \(w\) leaves the scalar
equation
\[
F(w):=\log\frac{w}{1-w}+\log(1-p)+\gamma\Delta
 -\frac{(1-\gamma)\theta w\Delta}{1-\theta w}=0.
\]
Its derivative is
\[
F'(w)=\frac1{w(1-w)}
 -\frac{(1-\gamma)\theta\Delta}{(1-\theta w)^2}.
\]
The identity
\[
(1-\theta w)^2-4(1-\theta)w(1-w)
=[1-(2-\theta)w]^2\ge0
\]
and the bounds
\[
(1-\gamma)\theta\Delta
<\frac9{200}<\frac{199}{2500}<4(1-\theta)
\]
imply \(F'(w)>0\). The already constructed root \(w=1/2\)
is therefore unique and determines \(z^*\) uniquely.

If additional SMVE existed in a fixed neighborhood for arbitrarily large
sensitivities, their scaled valuations would have a convergent subsequence.
Uniform convergence of \(\mathcal F_\epsilon\) on compact sets would
make its limit a zero of \(\mathcal F_0\), hence \(z^*\).
This contradicts local uniqueness from the implicit-function theorem.
Thus the constructed SMVE is the unique one in a fixed neighborhood for
every sufficiently large sensitivity.

\paragraph{Instability under joint harmonic learning.}
For every finite \(\beta\), communication makes
\(D^\beta(\vvec^\beta)\) strictly positive. At the corresponding
joint equilibrium, \eqref{eq:equilibrium-jacobian}, restricted to the
frequency simplex, adds \(244\) eigenvalues equal to \(-1\) to the
valuation spectrum. The two unstable valuation eigenvalues persist.
Consequently the unique nearby SMVE is unstable under the joint harmonic
dynamics for every sufficiently large finite sensitivity.

The reason equality at the limit is insufficient can be seen directly
along this branch. The two class-\(c\) expected dynamic payoffs satisfy
\[
H_c^\beta(T;\vvec^\beta)-H_c^\beta(R;\vvec^\beta)
=-\frac{\theta\Delta}{(1-h)\beta}+o(\beta^{-1}),
\]
while \(\partial_{v(c)}w_\beta=-\beta/4+o(\beta)\) and
\(\partial_{v(b)}w_\beta=\beta/4+o(\beta)\).
Their products generate the nonvanishing entries \(k\) and \(-k\)
in \eqref{eq:transient-counter-unstable-block}. With equal menu sizes,
the common shift in \eqref{eq:equal-menu-equilibrium-expansion}
instead makes these payoff differences exponentially small.

\section{Proof of common-menu convergence}
\label{app:common-menu-convergence}

The following criterion applies both to Theorem~\ref{thm:common-menu-convergence}
and to its varying-menu extension in Appendix~\ref{app:varying-menu-convergence}.
Write \(F(\vvec):=G^\beta(\vvec)-\vvec\) for the vector of expected
prediction errors at sensitivity \(\beta\).

\subsection{A diagonal-potential criterion}

\begin{lemma}[Convergence under a \(C^1\) valuation potential]
\label{lem:diagonal-potential-convergence}
Under Assumptions~\ref{ass:reward-moments} and~\ref{ass:communication},
fix \(\beta\in[0,\infty)\) and \(\gamma\in[0,1)\). Suppose
\(\Phi:\mathbb R^{\mathcal S}\to\mathbb R\) is continuously differentiable
and there are continuous functions \(m_s:\mathbb R^{\mathcal S}\to(0,\infty)\)
such that, for every \(\vvec\),
\begin{equation}
\partial_{v(s)}\Phi(\vvec)=m_s(\vvec)F_s(\vvec),
\qquad s\in\mathcal S.
\label{eq:diagonal-potential-identity}
\end{equation}
Every solution of~\eqref{eq:joint-mean-field} from a finite valuation vector
and an interior frequency vector converges to
\((\vvec^*,D^\beta(\vvec^*))\), where
\(\vvec^*\in\mathcal V(\beta)\). From every initial state and admissible
prior, discrete-time learning converges almost surely to one such joint
equilibrium.
\end{lemma}

\begin{proof}
Choose a box \(Q=[\ell,u]^{\mathcal S}\) containing the initial ODE
valuations and the Bellman box \(K\). On the upper face \(v(s)=u\),
\(F_s(\vvec)\le\overline r+\gamma u-u\le0\), and on the lower face
\(v(s)=\ell\), \(F_s(\vvec)\ge\underline r+\gamma\ell-\ell\ge0\).
The positive factors \(D_s^\beta(\vvec)/p_s\) preserve these signs, so
valuations stay in \(Q\). At every finite sensitivity the logit transition
matrix is analytic in valuations and irreducible by communication.
Solving the normalized stationarity equations by Cramer's rule gives an
analytic, strictly positive invariant distribution. Each class has
positive stationary frequency, so the denominators in \(G^\beta\)
are positive and both \(G^\beta\) and \(D^\beta\) are locally Lipschitz.
In particular, \(d_Q:=\min_{\vvec\in Q,\,s\in\mathcal S}D_s^\beta(\vvec)>0\).
The frequency equation gives
\[
p_s(t)\ge e^{-t}p_s(0)+(1-e^{-t})d_Q
\ge\min\{p_s(0),d_Q\}>0.
\]
Since the frequencies sum to one, these bounds keep the trajectory in a
compact subset of the interior. The locally Lipschitz joint ODE thus
has a unique global forward solution in
\(\mathbb R^{\mathcal S}\times\Delta^\circ(\mathcal S)\).

An ODE trajectory is an asymptotic pseudo-trajectory of its own semiflow.
By Lemma~\ref{lem:harmonic-stability} and
Proposition~\ref{prop:continuous-approximation}, the interpolation of
discrete learning is also a precompact asymptotic pseudo-trajectory in
the same domain on an event of probability one. Let \(\Lambda\) be the
limit set of either path. It is nonempty, compact, connected, and
internally chain transitive \citep[Theorem~5.7(i)]{Benaim1999}.
It is invariant under the joint semiflow \(\varphi_t\), in the sense that
\(\varphi_T(\Lambda)=\Lambda\) for every \(T>0\).

Along the joint ODE, \eqref{eq:diagonal-potential-identity} gives
\[
\frac{\mathrm d}{\mathrm dt}\Phi(\vvec(t))
=\sum_{s\in\mathcal S}m_s(\vvec)\frac{D_s^\beta(\vvec)}{p_s}
F_s(\vvec)^2.
\]
Every coefficient is positive, so the derivative vanishes exactly when
\(F(\vvec)=0\). Consider a point \((\vvec^*,\mathbf p_0)\in\Lambda\)
with \(F(\vvec^*)=0\). For any \(T>0\), invariance supplies an ODE
segment in \(\Lambda\) on \([-T,0]\) ending at this point. Hold the
segment's frequency path \(\mathbf p(t)\) fixed. Its coordinates are
bounded away from zero, so the valuation equation is locally Lipschitz
in \(\vvec\), uniformly on this segment. The constant valuation
\(\vvec^*\) solves that equation with terminal value \(\vvec^*\).
Uniqueness after reversing time gives \(\vvec(t)=\vvec^*\) throughout
the segment. Integrating the frequency equation now yields
\[
\|\mathbf p_0-D^\beta(\vvec^*)\|_\infty
=e^{-T}\|\mathbf p(-T)-D^\beta(\vvec^*)\|_\infty\le e^{-T},
\]
since both frequency vectors belong to the simplex. Letting \(T\to\infty\)
gives \(\mathbf p_0=D^\beta(\vvec^*)\). Thus every point of \(\Lambda\)
with zero prediction errors is a joint equilibrium.

Let \(E_\Lambda\) be the set of joint equilibria in \(\Lambda\). It is
nonempty because a maximizer of \(\Phi\) on \(\Lambda\) must have zero
derivative along the ODE. On the semiflow restricted to \(\Lambda\),
\(L(\vvec,\mathbf p):=-\Phi(\vvec)\) is constant along equilibria and
strictly decreasing along every other trajectory. Indeed, the derivative
is strictly negative away from \(E_\Lambda\), and local uniqueness
precludes reaching an equilibrium in finite time from a different point.
By Theorem~\ref{thm:equilibrium-structure}(i), there are finitely many
SMVE valuations, each with a unique stationary frequency vector. Thus
\(E_\Lambda\) is finite and invariant, and its finite image \(L(E_\Lambda)\)
has empty interior. Since the chains for \(\Lambda\) already lie in
\(\Lambda\), \citet[Proposition~6.4]{Benaim1999} applied to this
restricted semiflow gives \(\Lambda\subseteq E_\Lambda\). Connectedness
makes \(\Lambda\) a singleton. Precompactness then gives convergence of
the entire ODE trajectory and, on the probability-one event above, of
the discrete iterates.
\end{proof}

\subsection{Proof of Theorem~\ref{thm:common-menu-convergence}}

\begin{proof}
First suppose \(\beta>0\), and set
\[
w_s:=e^{\beta v(s)},\qquad Z:=\sum_s w_s,\qquad
\sigma_s:=w_s/Z,\qquad n:=|\mathcal S|.
\]
The stationary distribution \(\mu(\sigma)\) is analytic on
\(\operatorname{ri}\Delta(\mathcal S)\), by the stationary-equation
argument in Lemma~\ref{lem:diagonal-potential-convergence}. Thus the
functions \(g_s(\sigma)\) and \(R(\sigma)\) are analytic there. Since
\(\partial_{w_s}\sigma_j=(\mathbf1\{j=s\}-\sigma_j)/Z\), the envelope gives
\begin{equation*}
\partial_{w_s}[ZR(\sigma)]
=R(\sigma)+\sum_jg_j(\sigma)(\mathbf1\{j=s\}-\sigma_j)=g_s(\sigma).
\end{equation*}
Define the real-analytic potential on valuation space by
\begin{equation}
\Phi_\beta(\vvec)
=ZR(\sigma)-\frac1\beta\sum_s w_s(\log w_s-1)
+\frac\gamma\beta\bigl[Z\log(Z/n)-Z\bigr].
\label{eq:common-menu-full-potential}
\end{equation}
Using~\eqref{eq:common-menu-dynamic-payoff} and
\(W_\beta(\mathcal S;\vvec)=\beta^{-1}\log(Z/n)\),
\[
\partial_{v(s)}\Phi_\beta
=\beta w_s\left[g_s(\sigma)-v(s)+\frac\gamma\beta\log(Z/n)\right]
=\beta w_sF_s(\vvec).
\]
Lemma~\ref{lem:diagonal-potential-convergence}, with
\(m_s(\vvec)=\beta w_s>0\), proves both conclusions of the theorem.
The displayed derivative and the chain rule give the potential identities
in the main text.
At \(\beta=0\), class choice is uniform, \(\sigma_s^0=1/n\), so
\[
G_s^0(\vvec)=g_s(\sigma^0)+\frac\gamma n\sum_jv(j).
\]
The quadratic function
\begin{equation*}
\Phi_0(\vvec)
=\sum_sg_s(\sigma^0)v(s)-\frac12\sum_s v(s)^2
+\frac\gamma{2n}\left(\sum_s v(s)\right)^2
\end{equation*}
has gradient \(G^0(\vvec)-\vvec\). Its Hessian is
\(-I+(\gamma/n)\mathbf1\mathbf1^\top\), whose eigenvalues are
\(-1\) on the zero-sum subspace and \(-(1-\gamma)\) on the common
direction. There is exactly one critical point, explicitly
\[
v^*(s)=g_s(\sigma^0)+\frac\gamma{1-\gamma}
\left(\frac1n\sum_jg_j(\sigma^0)\right).
\]
Applying Lemma~\ref{lem:diagonal-potential-convergence} with \(m_s=1\)
proves deterministic and stochastic convergence at zero sensitivity.
\end{proof}

\subsection{The continuity-and-maintenance example}
\label{app:common-example}

We verify the Bellman, stationary-payoff, equilibrium, stability, and convergence
claims for the example in Section~\ref{sec:common-menu-convergence}.
Its four objective states are $(i,j)\in\{A,B\}^2$, both classes are
available in every state, and selecting $s$ leads to $(j,s)$. From any
initial state, selecting $i'$ and then $j'$ reaches $(i',j')$. Hence the
objective transition graph is strongly connected. The deterministic rewards
in~\eqref{eq:continuity-maintenance-reward} are bounded, so the maintained
communication and reward-moment assumptions hold.

\paragraph{The Bellman benchmark.}
Fix an initial state \((i,j)\), write \(a_{-2}=i\), \(a_{-1}=j\), and
let \(a_0,a_1,\ldots\) be any action sequence. Moving each deferred
maintenance charge back to the repetition that generated it gives, with
\(c_\gamma:=\lambda(1-\gamma/2)>0\),
\[
\begin{aligned}
\sum_{t\ge0}\gamma^t r_{a_t}(a_{t-2},a_{t-1})
&=-\frac{\lambda}{2}\mathbf1\{i=j\}\\
&\quad+\sum_{t\ge0}\gamma^t
\left[c_\gamma\mathbf1\{a_t=a_{t-1}\}
+\varepsilon\mathbf1\{a_t=A\}\right].
\end{aligned}
\]
The initial charge is independent of the action sequence. After \(A\),
using \(A\) forever attains the largest possible transformed reward
\(c_\gamma+\varepsilon\) in every period. After \(B\), it therefore
suffices to compare waiting times before a permanent switch to \(A\).
For \(0<\gamma<1\), switching after \(k\) repetitions of \(B\)
rather than using \(B\) forever changes discounted reward by
\[
\gamma^k\left[\frac{\varepsilon}{1-\gamma}-c_\gamma\right].
\]
The bracket is positive precisely when
\(\varepsilon>\lambda(1-\gamma)(1-\gamma/2)\).
The expression on the right decreases strictly from \(\lambda\) to zero
as \(\gamma\) increases from zero to one. Its equality with
\(\varepsilon\) therefore has the unique solution
\[
\gamma^\star=\frac{3-\sqrt{1+8\varepsilon/\lambda}}2\in(0,1).
\]
Below this threshold, repeating the last method is the unique Bellman-optimal
policy. Above it, choosing \(A\) in every state is the unique
Bellman-optimal policy. At the threshold, either action is optimal after
\(B\), including any delay before permanent use of \(A\).
At \(\gamma=0\), the strict inequality \(\varepsilon<\lambda\)
also makes repetition the unique optimal action in each state.

\paragraph{Stationary rewards and the envelope.}
For a fixed interior choice vector $\sigma=(\sigma_A,\sigma_B)$, the probability vector
$\mu_{ij}=\sigma_i\sigma_j$ is invariant: the total inflow into $(j,s)$ is
\[
\sum_{i\in\{A,B\}}\mu_{ij}\sigma_s
=\sum_i \sigma_i\sigma_j\sigma_s=\sigma_j\sigma_s.
\]
Irreducibility makes this the unique invariant distribution. The current
class choice is independent of the current objective state under the
frozen policy. Consequently,
\[
\begin{aligned}
g_s(\sigma)&=\lambda \sigma_s-\frac{\lambda}{2}\sum_j\sigma_j^2
+\varepsilon\mathbf1\{s=A\},\\
R(\sigma)&=\sum_s\sigma_sg_s(\sigma)
=\frac{\lambda}{2}\sum_j\sigma_j^2+\varepsilon\sigma_A,
\end{aligned}
\]
as stated in~\eqref{eq:continuity-maintenance-payoffs}. For every tangent
direction $h$ with $h_A+h_B=0$,
\[
\sum_sg_s(\sigma)h_s
=\lambda\sum_s\sigma_sh_s+\varepsilon h_A
=\mathrm DR(\sigma)[h].
\]
Thus Assumption~\ref{ass:stationary-payoff-envelope} holds for all interior
choice vectors.

\paragraph{Equilibrium count.}
Set $d=v(A)-v(B)$ and $c=v(B)$. In these coordinates, write
\[
\sigma_A^\beta(d):=\frac{e^{\beta d}}{1+e^{\beta d}},
\qquad
\ell_\beta(d):=
\begin{cases}
\displaystyle\frac1\beta\log\!\left(\frac{1+e^{\beta d}}2\right),
&\beta>0,\\[1ex]
d/2,&\beta=0.
\end{cases}
\]
The choice probabilities are $\sigma_A=\sigma_A^\beta(d)$ and $\sigma_B=1-\sigma_A^\beta(d)$, and
$W_\beta(\{A,B\};\vvec)=c+\ell_\beta(d)$. In these coordinates the
frequency-normalized valuation equations are
\begin{align}
\dot d&=f_\beta(d):=
\varepsilon+\lambda\tanh(\beta d/2)-d,
\label{eq:common-example-gap-flow}\\
\dot c&=\lambda\bigl(1/2-\sigma_A^\beta(d)^2\bigr)
+\gamma\ell_\beta(d)-(1-\gamma)c.
\label{eq:common-example-level-flow}
\end{align}
They are used here to identify equilibria and their linearization. Every
root $d^*$ of $f_\beta$ determines exactly one equilibrium level,
\begin{equation}
c^*=\frac{\lambda\bigl(1/2-\sigma_A^\beta(d^*)^2\bigr)
+\gamma\ell_\beta(d^*)}{1-\gamma},
\qquad
\vvec^*=(c^*+d^*,c^*).
\label{eq:common-example-equilibrium-level}
\end{equation}
Conversely, every SMVE has this form. At zero sensitivity,
\(f_0(d)=\varepsilon-d\), so the unique equilibrium has gap
\(d=\varepsilon\) and assigns probability \(1/2\) to each method.
For \(\beta>0\),
\[
f_\beta'(d)=\frac{\beta\lambda}{2}
\operatorname{sech}^2(\beta d/2)-1,
\qquad
f_\beta''(d)=-\frac{\beta^2\lambda}{2}
\operatorname{sech}^2(\beta d/2)\tanh(\beta d/2).
\]
Since \(f_\beta(0)=\varepsilon>0\),
\(f_\beta(\lambda+\varepsilon)<0\), and \(f_\beta\) is strictly
concave on \((0,\infty)\), it has exactly one positive root \(d_+\).
At that root \(f_\beta'(d_+)<0\).
If \(\beta\lambda\le2\), the function is decreasing everywhere,
with a possible zero derivative only at zero, so there are no other roots.

If \(\beta\lambda>2\), the negative half-line contains exactly one
critical point, a strict minimum at
\(d_{\min}=-2u/\beta\), where \(u>0\) satisfies
\(\cosh^2u=\beta\lambda/2\). Its value is
\[
f_\beta(d_{\min})
=\varepsilon-\lambda\left[\tanh u-u\operatorname{sech}^2u\right].
\]
The function in brackets increases strictly from zero to one, since its
derivative is \(2u\operatorname{sech}^2u\tanh u>0\).
There is therefore a unique \(u_* >0\) satisfying
\[
\tanh u_*-u_*\operatorname{sech}^2u_*=\frac{\varepsilon}{\lambda},
\qquad
\beta_{\mathrm{SN}}:=\frac{2\cosh^2u_*}{\lambda}.
\]
Below \(\beta_{\mathrm{SN}}\) there is exactly one SMVE.
At the threshold the negative minimum is a double root, giving two distinct
SMVE. Since \(f_\beta(d)\to+\infty\) as \(d\to-\infty\) and
\(f_\beta(0)=\varepsilon>0\), above the threshold there are three simple roots
\(d_-<d_0<0<d_+\), with
\(f_\beta'(d_-)<0<f_\beta'(d_0)\).
The double root is a saddle-node bifurcation, since
\(f_\beta''(d_{\min})>0\) and
\(\partial_\beta f_\beta(d_{\min})
=(\lambda d_{\min}/2)\operatorname{sech}^2(\beta d_{\min}/2)<0\).

\paragraph{High-sensitivity limits.}
The positive root satisfies \(d_+>\varepsilon\), so the gap equation
implies \(d_+\to\lambda+\varepsilon\). On any sufficiently small
fixed interval around \(\varepsilon-\lambda<0\),
\(f_\beta(d)\to\varepsilon-\lambda-d\) uniformly.
The signs at its endpoints give a root there for all sufficiently large
\(\beta\). Since \(d_{\min}\to0\), this is the outer negative root,
and \(d_-\to\varepsilon-\lambda\).
The middle root lies in \((d_{\min},0)\), so \(d_0\to0\).
Its choice probability follows directly from the gap equation,
\[
\sigma_A^\beta(d_0)
=\frac12\left(1+\frac{d_0-\varepsilon}{\lambda}\right)
\longrightarrow\frac12\left(1-\frac{\varepsilon}{\lambda}\right).
\]
Equation~\eqref{eq:common-example-equilibrium-level} then determines
the limiting valuation level on each of the three branches.
The outer limits are precisely the two strict LSMVE, with policies
always \(A\) and always \(B\). The middle limit is mixed.
Their characterization holds for every \(\gamma\in[0,1)\), since
\(\gamma\) enters only the common valuation level.

\paragraph{Local stability and convergence.}
The Jacobian of~\eqref{eq:common-example-gap-flow}--\eqref{eq:common-example-level-flow}
is triangular. At an equilibrium with $\sigma_A=\sigma_A^\beta(d^*)$, its eigenvalues are
\begin{equation*}
f_\beta'(d^*)=2\beta\lambda \sigma_A(1-\sigma_A)-1,
\qquad -(1-\gamma).
\end{equation*}
The positive root is locally exponentially stable at every sensitivity.
For \(\beta>\beta_{\mathrm{SN}}\), the negative outer root is also
locally exponentially stable, and the middle root is a saddle.
By~\eqref{eq:equilibrium-jacobian}, restricting
frequency perturbations to the one-dimensional simplex adds the eigenvalue
$-1$ and leaves these valuation eigenvalues unchanged. This proves the
same stability and instability claims for the harmonic joint dynamics.
At \(\beta=\beta_{\mathrm{SN}}\), the double root has a zero gap
eigenvalue. The convergence conclusion below applies at this threshold too.

By Theorem~\ref{thm:common-menu-convergence}, every harmonic ODE trajectory
converges to one of the equilibria just identified and its stationary
frequencies. Discrete learning does so almost surely from every initial
state and admissible prior.
For \(\beta>\beta_{\mathrm{SN}}\), the two locally exponentially stable equilibria
have distinct open neighborhoods of attraction, establishing dependence of
the deterministic learning outcome on initial conditions.
Theorem~\ref{thm:smve-selection}(ii) excludes the middle saddle as a
limit of discrete learning. Thus learning converges almost surely to one of
the two outer equilibria, each with positive probability from every
initial state and admissible prior by part~(i).

For the calibration in Figure~\ref{fig:continuity-maintenance-phase},
\(\lambda=1\), \(\varepsilon=\gamma=1/2\), and \(\beta=8\).
Since \(f_8(-1/4)=3/4-\tanh1<0\), the two negative roots already
exist, so the figure has two attracting SMVE and one saddle.
Also \(\gamma^\star=(3-\sqrt5)/2<1/2\), so the Bellman policy
chooses \(A\) in every state at this calibration.

\subsection{Regret at a common-menu equilibrium}
\label{app:regret-equilibrium}

\begin{proof}[Proof of Corollary~\ref{cor:regret-equilibrium}]
At a common-menu SMVE, the stationary probability of observing \((x,i)\)
is \(\mu_x(\sigma)\sigma_i\). Hence
\(\Delta(i,j)=\sigma_i[g_j(\sigma)-g_i(\sigma)]\). Put
\(g^*=\max_j g_j(\sigma)\). Summing over source classes and then
maximizing over the replacement gives
\(R^{\rm ext}=\sum_i\sigma_i[g^*-g_i(\sigma)]\). Every positive pairwise
gain is bounded by the corresponding nonnegative summand, so
\(R^{\rm int}\le R^{\rm ext}\). By~\eqref{eq:common-menu-dynamic-payoff}
the continuation term is common to all classes. Valuation consistency
and the logit rule thus give
\(\beta[g_j(\sigma)-g_i(\sigma)]=\log\sigma_j-\log\sigma_i\). Consequently
\[
 \beta R^{\rm ext}
 =\log\max_j\sigma_j-\sum_i\sigma_i\log\sigma_i
 \le -\sum_i\sigma_i\log\sigma_i\le\log m .
\]

For the empirical assertion write \(\sigma_k=\sigma^\beta(\vvec_k)\)
and let \(\widehat\mu_N\) be the empirical distribution of
\(x_0,\ldots,x_{N-1}\). Conditional on the history through \(x_k\) before
choice, the next state has law \(P_{\sigma_k}(\cdot\mid x_k)\), the
transition law induced by \(\sigma_k\). The bounded martingale
difference strong law, applied to each next-state indicator, and
telescoping the first and last state counts give
\[
 \widehat\mu_N(y)-\frac1N\sum_{k<N}P_{\sigma_k}(y\mid x_k)\longrightarrow0
 \qquad (y\in X)
\]
almost surely. On the event of convergence to an SMVE,
\(\sigma_k\to\sigma^*\) for its possibly random choice vector
\(\sigma^*\). Continuity of the kernel and finiteness of \(X\) imply that
every limit point of \(\widehat\mu_N\) is invariant under \(P_{\sigma^*}\).
The logit rule has full support, so communication gives the unique
invariant distribution \(\mu(\sigma^*)\). Applying the same martingale
law to \(\mathbf1\{x_k=x\}(\mathbf1\{s_k=i\}-\sigma_{k,i})\) now gives
empirical frequency \(\mu_x(\sigma^*)\sigma_i^*\) for every state--class
pair in the limit. These finitely many martingale laws hold on one
probability-one event. The empirical gains are linear in these
frequencies, and taking a finite maximum and a positive part preserves
the limits.
\end{proof}

\section{Convergence with varying menus}
\label{app:varying-menu-convergence}

The common-menu theorem extends to varying menus under a condition on how
classes encounter current and subsequent choice opportunities. Let
\(\Omega:=\{\mathcal S(x):x\in X\}\) be the set of feasible class menus.
Fix \(\beta\in[0,\infty)\). For each frozen valuation vector \(\vvec\),
let \(\Pr_{\vvec}\) and \(\mathbb E_{\vvec}\) refer to the objective
process with its state initially distributed according to
\(\mu^\beta(\vvec)\), and with the corresponding fixed logit policy and
within-class selection rule. These probabilities are well defined even when
the objective chain is periodic.

\begin{assumption}[Conditional menu balance]
\label{ass:conditional-menu-balance}
There are constants \(m_\omega>0\), \(\omega\in\Omega\), such that, with
\(a_s:=\sum_{\omega\ni s}m_\omega\), for every \(\vvec\), every class
\(s\), and every \(\omega\in\Omega\),
\begin{equation}
\Pr_{\vvec}(\omega_k=\omega\mid s_k=s)
=\Pr_{\vvec}(\omega_{k+1}=\omega\mid s_k=s)
=\frac{m_\omega}{a_s}\mathbf1\{s\in\omega\}.
\label{eq:varying-menu-balance}
\end{equation}
\end{assumption}

The constants in this assumption are fixed across valuation vectors. The
condition fixes the conditional mix of menus associated with a selected
class. It allows the distribution of objective states within those menus,
and consequently the rewards experienced by the class, to depend on
valuations. Multiplying every \(m_\omega\) by the same positive constant
does not change the condition.

Write
\begin{equation*}
g_s(\vvec):=\mathbb E_{\vvec}[r_{k+1}\mid s_k=s],
\qquad
R(\vvec):=\sum_sD_s^\beta(\vvec)g_s(\vvec).
\end{equation*}
Here \(R\) is stationary average immediate reward. At the fixed
sensitivity, the stationary-payoff envelope is
\begin{equation}
\mathrm DR(\vvec)[h]
=\sum_sg_s(\vvec)\,\mathrm DD_s^\beta(\vvec)[h],
\qquad \vvec,h\in\mathbb R^{\mathcal S}.
\label{eq:varying-menu-envelope}
\end{equation}
Equivalently, \(\sum_sD_s^\beta(\vvec)\,\mathrm Dg_s(\vvec)[h]=0\).
All these functions are real analytic: at finite sensitivity the induced
transition matrix is analytic and irreducible, its invariant distribution
is analytic, and all conditional sampling denominators are positive.

\begin{theorem}[Convergence with balanced menu exposure]
\label{thm:varying-menu-convergence}
Under Assumptions~\ref{ass:reward-moments} and~\ref{ass:communication}, fix
\(\beta\in[0,\infty)\) and \(\gamma\in[0,1)\). Suppose
Assumption~\ref{ass:conditional-menu-balance} and
\eqref{eq:varying-menu-envelope} hold at this sensitivity. Every solution of
\eqref{eq:joint-mean-field} starting from a finite valuation vector and
\(\mathbf p(0)\in\operatorname{ri}\Delta(\mathcal S)\) converges to
\(\bigl(\vvec^*,D^\beta(\vvec^*)\bigr)\) for some
\(\vvec^*\in\mathcal V(\beta)\). From every initial state and admissible
prior, discrete-time learning converges almost surely to one such joint
equilibrium.
\end{theorem}

\begin{proof}
First, conditional menu balance and communication imply that the
menu-overlap graph is connected. This graph has vertex set \(\Omega\)
and joins two distinct menus when they share a class. Consider any feasible
state-action pair \((x,a)\), let \(s=\rho(x,a)\), and suppose
\(P_a(y\mid x)>0\). At finite sensitivity, the stationary probability
of selecting \(a\) at \(x\) is strictly positive. If
\(s\notin\mathcal S(y)\), this transition would contribute strictly
positive probability to a next menu not containing \(s\), conditional on
selecting \(s\). This contradicts \eqref{eq:varying-menu-balance}.
Thus every objective transition joins states whose menus share the selected
class. A path in the strongly connected objective transition graph induces
a path in the menu-overlap graph, proving connectedness.

For now allow any finite \(\beta\), and set
\[
w_s=e^{\beta v(s)},\qquad
Z_\omega=\sum_{s\in\omega}w_s,\qquad
Z=\sum_\omega m_\omega Z_\omega=\sum_sa_sw_s.
\]
Let \(\eta_\omega(\vvec):=\Pr_{\vvec}(\omega_k=\omega)\).
Every feasible menu has positive stationary probability. The current-menu
part of \eqref{eq:varying-menu-balance} and logit choice give
\[
\frac{\eta_\omega w_s}{Z_\omega D_s^\beta}
=\frac{m_\omega}{a_s},\qquad s\in\omega.
\]
Hence \(\eta_\omega/(m_\omega Z_\omega)
=D_s^\beta/(a_sw_s)\) on every menu-class incidence. Connectedness makes
these ratios a common scalar. Since \(\sum_\omega\eta_\omega=1\),
\begin{equation}
\eta_\omega(\vvec)=\frac{m_\omega Z_\omega}{Z},\qquad
D_s^\beta(\vvec)=\frac{a_sw_s}{Z}.
\label{eq:varying-menu-frequencies}
\end{equation}
The next-menu part of the assumption yields
\begin{equation}
G_s^\beta(\vvec)
=g_s(\vvec)+\frac\gamma{a_s}
\sum_{\omega\ni s}m_\omega W_\beta(\omega;\vvec).
\label{eq:varying-menu-dynamic-payoff}
\end{equation}

Suppose \(\beta>0\). We may regard every function of \(\vvec\) as a
function on \((0,\infty)^{\mathcal S}\) by setting
\(v(s)=\beta^{-1}\log w_s\). Differentiating
\eqref{eq:varying-menu-frequencies} gives
\[
\frac{\partial D_j^\beta}{\partial w_s}
=\frac{a_s}{Z}\bigl(\mathbf1\{j=s\}-D_j^\beta\bigr).
\]
Applying \eqref{eq:varying-menu-envelope} in these coordinates, and using
\(R=\sum_jD_j^\beta g_j\), therefore gives
\begin{equation}
\frac{\partial}{\partial w_s}[ZR]
=a_sR+Z\sum_jg_j\frac{\partial D_j^\beta}{\partial w_s}
=a_sg_s.
\label{eq:varying-menu-reward-gradient}
\end{equation}
Define the real-analytic function
\begin{equation}
\begin{split}
\Phi_\beta(\vvec)
={}&ZR(\vvec)-\frac1\beta\sum_sa_sw_s(\log w_s-1)\\
&+\frac\gamma\beta\sum_\omega m_\omega
\left[Z_\omega\log\!\left(\frac{Z_\omega}{|\omega|}\right)-Z_\omega\right].
\end{split}
\label{eq:varying-menu-potential}
\end{equation}
Differentiating \eqref{eq:varying-menu-potential} and using
\eqref{eq:varying-menu-reward-gradient} gives
\[
\frac{\partial\Phi_\beta}{\partial w_s}
=a_sg_s-\frac{a_s}{\beta}\log w_s
+\frac\gamma\beta\sum_{\omega\ni s}m_\omega
\log\!\left(\frac{Z_\omega}{|\omega|}\right)
=a_s\bigl[G_s^\beta(\vvec)-v(s)\bigr].
\]
Consequently,
\begin{equation*}
\frac{\partial\Phi_\beta}{\partial v(s)}
=\beta a_sw_s\bigl[G_s^\beta(\vvec)-v(s)\bigr],\qquad
\dot v(s)=\frac1{\beta Zp_s}
\frac{\partial\Phi_\beta}{\partial v(s)}.
\end{equation*}
Lemma~\ref{lem:diagonal-potential-convergence}, with positive diagonal
weights \(\beta a_sw_s\), proves point convergence of the joint dynamics
and almost-sure convergence of discrete learning.

At \(\beta=0\), the policy, invariant distribution, immediate conditional
payoffs \(g_s^0\), and class frequencies are independent of valuations.
Equation~\eqref{eq:varying-menu-dynamic-payoff} becomes
\[
G_s^0(\vvec)=g_s^0+
\frac\gamma{a_s}\sum_{\omega\ni s}\frac{m_\omega}{|\omega|}
\sum_{j\in\omega}v(j).
\]
It is a \(\gamma\)-contraction in the sup norm. More explicitly, the
quadratic function
\begin{equation*}
\Phi_0(\vvec)
=\sum_sa_sg_s^0v(s)-\frac12\sum_sa_sv(s)^2
+\frac\gamma2\sum_\omega\frac{m_\omega}{|\omega|}
\left(\sum_{s\in\omega}v(s)\right)^2
\end{equation*}
has gradient \(\partial_s\Phi_0=a_s[G_s^0-v(s)]\). For every nonzero
\(z\in\mathbb R^{\mathcal S}\), Cauchy--Schwarz gives
\[
z^\top\mathrm D^2\Phi_0z
\le -(1-\gamma)\sum_sa_sz_s^2<0.
\]
Thus the equilibrium is unique, and
Lemma~\ref{lem:diagonal-potential-convergence} applies with weights
\(a_s\), proving both convergence conclusions also at zero sensitivity.
\end{proof}

With a single common menu, taking \(m_{\mathcal S}=1\) gives
\(a_s=1\) and \(D^\beta=\sigma^\beta\). The potential and envelope then
reduce to those in the common-menu theorem. The next example shows that
the extension also accommodates endogenous experienced payoffs and several
attracting equilibria under an asymmetric representation.

\subsection{An asymmetric example with multiple attracting equilibria}
\label{app:varying-menu-example}

There are two contexts, \(c=1,2\), with class menus
\(\omega_1=\{A,B\}\) and \(\omega_2=\{A,C\}\). Each context offers
two objective actions, \(a\) and \(b\). Action \(a\) belongs to class
\(A\) in both contexts, whereas action \(b\) belongs to \(B\) in context
1 and \(C\) in context 2. The classes ignore the phase and history
variables introduced below. Thus one action pools contexts while the other
distinguishes them.

The objective state space consists of
\[
(c,0),\qquad (c,1,i),\qquad (c,2,i,j),
\qquad i,j\in\omega_c,
\]
with \(1+2+4=7\) states per context. In phase 0, choosing class \(i\)
leads to \((c,1,i)\). In phase 1, choosing \(j\) leads to
\((c,2,i,j)\). In phase 2, choosing \(s\) leads to \((c',0)\), with
\[
\Pr(c'\mid s)=\frac1{a_s}\mathbf1\{s\in\omega_{c'}\},
\qquad a_A=2,\quad a_B=a_C=1.
\]
Rewards are zero in phases 0 and 1. In phase 2 the reward is
\begin{equation}
r_s(c,2,i,j)=3\lambda
\left[\mathbf1\{s=j\}-\frac12\mathbf1\{i=j\}\right],
\qquad\lambda>0.
\label{eq:varying-menu-example-reward}
\end{equation}
The rewards are bounded. From any state, the process can reach a phase-2
state and select \(A\), thereby reaching phase 0 in either context with
positive probability. Subsequent choices can reach every specified
phase-1 or phase-2 history in that context. Thus the objective transition
graph is strongly connected.

\begin{proposition}[Asymmetric convergence with multiplicity]
\label{prop:varying-menu-example}
The fourteen-state MDP above satisfies conditional menu balance and the
stationary-payoff envelope at every finite sensitivity. For every such
sensitivity and \(\gamma<1\), each harmonic ODE trajectory converges to
a joint equilibrium, and discrete learning does so almost surely from
every initial state and admissible prior. If
\(\beta\lambda>2\), there are at least three SMVE, including two that
are locally exponentially stable under the full harmonic dynamics.
\end{proposition}

\begin{proof}
For fixed valuations, put
\[
w_s=e^{\beta v(s)},\qquad
Z_c=\sum_{s\in\omega_c}w_s,\qquad
Z=Z_1+Z_2=2w_A+w_B+w_C,
\]
and write
\[
\sigma_{c,s}:=\sigma^\beta(s\mid\omega_c;\vvec)=\frac{w_s}{Z_c}\quad(s\in\omega_c).
\]
Here \(\sigma_c=(\sigma_{c,s})_{s\in\omega_c}\) is the choice vector
in context \(c\). Set \(\nu_c=Z_c/Z\). The unique invariant distribution is
\begin{equation*}
\mu(c,0)=\frac{\nu_c}{3},\qquad
\mu(c,1,i)=\frac{\nu_c\sigma_{c,i}}3,\qquad
\mu(c,2,i,j)=\frac{\nu_c\sigma_{c,i}\sigma_{c,j}}3.
\end{equation*}
The first two transitions verify invariance for phases 1 and 2 directly.
The inflow into \((c',0)\) is
\[
\frac13\sum_c\nu_c
\sum_{s\in\omega_c\cap\omega_{c'}}\frac{\sigma_{c,s}}{a_s}
=\frac1{3Z}\sum_{s\in\omega_{c'}}
\frac{w_s}{a_s}\sum_{c:s\in\omega_c}1
=\frac{Z_{c'}}{3Z},
\]
which proves the remaining invariance equation. Normalization and
communication establish the claim.

In each phase, the joint stationary probability of context \(c\) and
selection of \(s\) is \(\nu_c\sigma_{c,s}/3=w_s/(3Z)\) when
\(s\in\omega_c\). Consequently,
\[
D_s^\beta=\frac{a_sw_s}{Z},\qquad
\Pr_{\vvec}(c,\text{phase }\ell\mid s_k=s)
=\frac1{3a_s}\mathbf1\{s\in\omega_c\},
\quad \ell=0,1,2.
\]
The current context, conditional on \(s\), is therefore uniform over
contexts containing \(s\). In phases 0 and 1 the next context is unchanged;
in phase 2 it is redrawn from those same conditional weights. Thus the
next-context law is identical, proving
Assumption~\ref{ass:conditional-menu-balance} with
\(m_{\omega_1}=m_{\omega_2}=1\).

Conditional on phase 2 and context \(c\), the recorded choices \(i,j\)
are independent with distribution \(\sigma_c\), including after conditioning
on the currently selected class. The factor 3 in
\eqref{eq:varying-menu-example-reward} cancels the conditional frequency
\(1/3\) of that phase. Hence
\begin{equation}
g_s(\vvec)=\frac\lambda{a_s}\sum_{c:s\in\omega_c}
\left[\sigma_{c,s}-\frac12\sum_{j\in\omega_c}\sigma_{c,j}^2\right].
\label{eq:varying-menu-example-payoffs}
\end{equation}
For \(w\in(0,\infty)^3\), define the homogeneous function of degree one
\begin{equation*}
\mathcal U(w)=\frac\lambda2
\left[\frac{w_A^2+w_B^2}{w_A+w_B}
+\frac{w_A^2+w_C^2}{w_A+w_C}\right].
\end{equation*}
Direct differentiation gives
\[
\frac{\partial\mathcal U}{\partial w_s}
=\lambda\sum_{c:s\in\omega_c}
\left[\sigma_{c,s}-\frac12\sum_{j\in\omega_c}\sigma_{c,j}^2\right]
=a_sg_s.
\]
Euler's identity yields
\(\mathcal U=\sum_sa_sw_sg_s=ZR\). Differentiating this equality and
using \(D_s^\beta=a_sw_s/Z\) shows
\[
\mathrm dR
=\frac1Z\left(\sum_sa_sg_s\,\mathrm dw_s-R\,\mathrm dZ\right)
=\sum_sg_s\,\mathrm dD_s^\beta.
\]
For \(\beta>0\), the change of coordinates between \(w\) and \(\vvec\)
is invertible, so this is \eqref{eq:varying-menu-envelope}. At
\(\beta=0\), both \(R\) and \(D^0\) are constant in valuations, and
the envelope holds as well. The convergence assertion follows from
Theorem~\ref{thm:varying-menu-convergence}.

It remains to prove multiplicity and full-space local stability. The
normalized valuation dynamics are invariant under interchanging \(B\)
and \(C\). On their invariant subspace \(v(B)=v(C)=b\), write
\(d=v(A)-b\) and
\(\sigma_A:=\sigma_{1,A}=\sigma_{2,A}=(1+e^{-\beta d})^{-1}\).
Both menus have the same continuation value
\[
W=b+\frac1\beta\log\!\left(\frac{1+e^{\beta d}}2\right).
\]
Equation~\eqref{eq:varying-menu-example-payoffs} gives
\(g_A=\lambda(2\sigma_A-\sigma_A^2-1/2)\) and
\(g_B=g_C=\lambda(1/2-\sigma_A^2)\). Therefore the normalized equations on
this subspace are
\begin{equation}
\begin{aligned}
\dot d&=\lambda\tanh(\beta d/2)-d,\\
\dot b&=\lambda(1/2-\sigma_A^2)
+\frac\gamma\beta\log\!\left(\frac{1+e^{\beta d}}2\right)
-(1-\gamma)b.
\end{aligned}
\label{eq:varying-menu-example-symmetric-dynamics}
\end{equation}
When \(\beta\lambda>2\), the odd function
\(f(d)=\lambda\tanh(\beta d/2)-d\) has exactly three roots:
zero and one on each side of zero. Indeed, \(f'(0)>0\),
\(f''(d)<0\) for \(d>0\), and \(f(d)\to-\infty\) as
\(d\to\infty\). Its derivative is strictly negative at its positive
root, and by symmetry also at its negative root. Each root determines
exactly one \(b\) from the second equation in
\eqref{eq:varying-menu-example-symmetric-dynamics}, because
\(1-\gamma>0\). These are three distinct equilibria of the full
valuation system.

At any of these equilibria, the symmetric perturbation subspace
\(\{(u_A,u_B,u_B)\}\) and the antisymmetric subspace
\(\operatorname{span}\{(0,1,-1)\}\) are invariant under the normalized
Jacobian. The triangular system
\eqref{eq:varying-menu-example-symmetric-dynamics} gives the two
symmetric eigenvalues
\[
k-1,\qquad -(1-\gamma),\qquad
k:=2\beta\lambda \sigma_A(1-\sigma_A).
\]
For an antisymmetric perturbation \((0,u,-u)\), the probability of
\(A\) in context 1 changes by \(-\beta \sigma_A(1-\sigma_A)u\), and in context 2
by \(+\beta \sigma_A(1-\sigma_A)u\). Their contributions to \(G_A\) cancel.
Since \(g_B=\lambda(1/2-\sigma_{1,A}^2)\), the derivative of its immediate
payoff is \(2\beta\lambda \sigma_A^2(1-\sigma_A)u\). Its continuation derivative
is \(\gamma(1-\sigma_A)u\). The antisymmetric eigenvalue is consequently
\begin{equation*}
2\beta\lambda \sigma_A^2(1-\sigma_A)+\gamma(1-\sigma_A)-1
=\sigma_A k+\gamma(1-\sigma_A)-1.
\end{equation*}
At either outer root, \(k-1=f'(d)<0\), so
\[
\sigma_A k+\gamma(1-\sigma_A)-1
<-(1-\gamma)(1-\sigma_A)<0.
\]
All three valuation eigenvalues are therefore negative. The harmonic
Jacobian~\eqref{eq:equilibrium-jacobian} adds two eigenvalues equal to
\(-1\) on the frequency simplex, proving local exponential stability
under the full harmonic dynamics. At the symmetric central equilibrium,
the eigenvalue \(k-1=\beta\lambda/2-1\) is positive, so that equilibrium
is unstable. The argument establishes three equilibria on the symmetric
subspace and does not require excluding additional asymmetric equilibria.
\end{proof}

\section{Proof of convergence under self-correcting feedback}
\label{app:self-correcting-convergence}

Fix a finite sensitivity \(\beta\) and \(\gamma\in[0,1)\). We use the
fixed, strictly positive within-class implementation kernel \(\Upsilon\),
which includes uniform implementation as a special case. Suppress the
superscript \(\beta\) on \(G,D,\mu,\nu,H\) where convenient, and put
\[
F(\vvec)=G(\vvec)-\vvec,\qquad
L=\frac{\underline r}{1-\gamma},\qquad
U=\frac{\overline r}{1-\gamma},\qquad
K=[L,U]^{\mathcal S}.
\]

\subsection{The dynamic-payoff covariance identity}

At every finite valuation vector, communication and positive action
probabilities make the induced transition matrix irreducible. Its
stationary equations, with one redundant equation replaced by
normalization, have a nonsingular coefficient matrix. Their coefficients
are smooth functions of valuations, so the unique invariant distribution
is smooth as well. Every coordinate of \(\mu\) is positive, as is every
class frequency \(D_s\). Hence \(\eta_s^{\vvec}\),
\(\log\mu_x\), and \(G_s\) are continuously differentiable. This
argument also applies at \(\beta=0\): the policy and invariant
distribution are then constant in valuations, while the continuation
assessment is linear.

For an observation with \(\rho(x,a)=s\), the fixed implementation rule
gives \(\nu(a\mid x;\vvec)=\sigma_s(x;\vvec)\Upsilon(a\mid x,s)\).
Consequently,
\begin{equation}
\frac{\partial}{\partial v(j)}\log[\mu_x(\vvec)\nu(a\mid x;\vvec)]
=\frac{\partial\log\mu_x(\vvec)}{\partial v(j)}
 +\beta\bigl[\mathbf1\{s=j\}-\sigma_j(x;\vvec)\bigr].
\label{eq:corrective-observation-score}
\end{equation}
If positive unnormalized weights \(\xi_z\) are normalized into weights
\(w_z=\xi_z/\sum_{z'}\xi_{z'}\), differentiating a conditional expectation
gives
\[
\partial\sum_z w_zh_z
=\sum_z w_z\partial h_z
 +\operatorname{Cov}_w(h_z,\partial\log \xi_z).
\]
Apply this identity with \(\xi_{x,a}=\mu_x\nu(a\mid x)\) over
\(\rho(x,a)=s\), and with \(h_{x,a}=H_a(x;\vvec)\). The constant
\(\beta\mathbf1\{s=j\}\) in
\eqref{eq:corrective-observation-score} drops out of the covariance,
leaving \(-\psi_j(x;\vvec)\). Differentiating the continuation
assessment yields
\[
\frac{\partial H_a(x;\vvec)}{\partial v(j)}
=\gamma\sum_yP_a(y\mid x)\sigma_j(y;\vvec).
\]
These two observations establish
\eqref{eq:dynamic-payoff-covariance}. The identity holds for every
\(s,j\), including \(s=j\), although the theorem uses only distinct
classes. At zero sensitivity the observation weights do not change with
valuations, so \(\psi_j=0\) and only the displayed continuation
derivative remains.

Adding the same constant to every valuation preserves all choice
probabilities, the induced transition matrix, and its invariant
distribution. Centered LogSumExp, including its mean convention at zero
sensitivity, satisfies \(W_\beta(\omega;\vvec+c\mathbf1)
=W_\beta(\omega;\vvec)+c\). Therefore
\begin{equation*}
G(\vvec+c\mathbf1)=G(\vvec)+\gamma c\mathbf1,\qquad
\mathrm DG(\vvec)\mathbf1=\gamma\mathbf1,\qquad
\mathrm DF(\vvec)\mathbf1=-(1-\gamma)\mathbf1.
\end{equation*}
Under \eqref{eq:self-correcting-covariance},
\eqref{eq:dynamic-payoff-covariance} makes every off-diagonal derivative
of \(G\) nonnegative on \(K\). Thus \(\mathrm DF\) has
nonnegative off-diagonal entries and row sums \(-(1-\gamma)\) there.

\subsection{Proof of Theorem~\ref{thm:self-correcting-convergence}}

\begin{proof}
Theorem~\ref{thm:equilibrium-structure}(i) gives an SMVE valuation
\(\vvec^*\), and the Bellman bounds place every SMVE valuation in \(K\).
For distinct \(\vvec,\mathbf u\in K\), put \(e=\vvec-\mathbf u\) and choose
\(i\) with \(|e_i|=\|e\|_\infty>0\). The off-diagonal entries of
\(\mathrm DF\) are nonnegative on the segment from \(\mathbf u\) to
\(\vvec\), and each row sums to \(-(1-\gamma)\). Since
\(\operatorname{sgn}(e_i)e_j\le |e_i|\) for every \(j\), integrating
the \(i\)th row along this segment gives
\begin{equation}
\operatorname{sgn}(e_i)\bigl[F_i(\vvec)-F_i(\mathbf u)\bigr]
\le -(1-\gamma)\|e\|_\infty.
\label{eq:corrective-active-coordinate}
\end{equation}
This proves uniqueness and, on the invariant box \(K\), sup-norm
contraction at rate \(1-\gamma\) for the normalized flow. At \(\vvec^*\),
the same row bounds give \(\operatorname{Re}\lambda\le\gamma-1<0\) for
every eigenvalue of \(\mathrm DF\) by Gershgorin's theorem. The joint
Jacobian~\eqref{eq:equilibrium-jacobian} adds only eigenvalues \(-1\),
so the equilibrium is locally exponentially stable under both ODEs.

Let \(\Lambda\) be the limit set of a joint ODE trajectory or of the
discrete iterates. For the ODE, the Bellman bounds keep valuations in
a cube \(Q=[\ell,u]^{\mathcal S}\) containing \(K\) and the initial
valuations, and \(p_s(t)\ge\min\{p_s(0),\min_Q D_s\}>0\) by the frequency
equation. Lemma~\ref{lem:harmonic-stability} gives the same precompactness
in the interior for learning almost surely. In either case \(\Lambda\)
is nonempty, compact, and invariant under the joint ODE
(Proposition~\ref{prop:continuous-approximation} for discrete learning).
Thus each point of \(\Lambda\) lies on a complete ODE trajectory in \(\Lambda\).

Let \(M\) and \(m\) be the largest and smallest valuation coordinates
on \(\Lambda\). At a point attaining either extremum, the corresponding
coordinate has zero derivative along a complete trajectory. Since
\(D_s(\vvec)/p_s>0\), that valuation equals its expected dynamic
payoff there. The Bellman bounds give \(M\le\overline r+\gamma M\)
and \(m\ge\underline r+\gamma m\), so every valuation in \(\Lambda\)
lies in \(K\).

Now let \(E=\max_{(\vvec,\mathbf p)\in\Lambda}\|\vvec-\vvec^*\|_\infty\).
If \(E>0\), choose a point and a coordinate \(i\) attaining it. The
signed error in that coordinate has zero derivative at its maximum
along the complete trajectory, yet \eqref{eq:corrective-active-coordinate}
gives
\[
\operatorname{sgn}\bigl(v(i)-v^*(i)\bigr)\,\dot v(i)
\le -\frac{D_i(\vvec)}{p_i}(1-\gamma)E<0.
\]
Hence \(\vvec=\vvec^*\) throughout \(\Lambda\). At both the maximum
and the minimum of \(p_s\) on \(\Lambda\), the frequency equation now
gives \(0=D_s(\vvec^*)-p_s\). Thus
\(\Lambda=\{(\vvec^*,D(\vvec^*))\}\). Precompactness gives global
attraction for the joint ODE and almost-sure convergence of discrete
learning from every prior. With unit adjustment rates the same valuation
argument gives global attraction for the normalized ODE.
\end{proof}

\subsection{The asymmetric fatigue example}
\label{app:asymmetric-fatigue}

We verify the claims about the example in the main text. The objective
state space is \(X=\{1,2\}\times\{A,B,C\}\), and both objective actions
\(a_0,a_1\) are feasible at every state. The similarity map is
\[
\rho((c,i),a_0)=A,\qquad
\rho((1,i),a_1)=B,\qquad
\rho((2,i),a_1)=C.
\]
Thus \(\mathcal S((c,i))=\omega_c\), with
\(\omega_1=\{A,B\}\) and \(\omega_2=\{A,C\}\).
If action \(a\) belongs to class \(s=\rho((c,i),a)\), its reward is
\(b-\lambda\mathbf1\{i=s\}\), and its next state is \((c',s)\),
where \(c'\) is uniform on \(\{1,2\}\). This specifies the objective
kernel underlying~\eqref{eq:fatigue-reward}. Each available class has
one feasible action in each state, so its within-class implementation
is unique.

\paragraph{Maintained assumptions and stationary observations.}
Rewards are bounded in absolute value by \(|b|+\lambda\), so the
reward-moment assumption holds. To reach a specified state \((c',j)\)
from any initial state, first select an available class and draw a context
containing \(j\); then select \(j\) and draw \(c'\). Both context
draws have positive probability. Hence the objective transition graph
is strongly connected.

Fix \(\beta<\infty\) and \(\vvec\), and suppress their arguments
and the sensitivity superscript where convenient. Let
\(\sigma_s(c)=\sigma^\beta(s\mid\omega_c;\vvec)\), with zero
probability for unavailable classes. These choice probabilities do not
depend on the previous routine \(i\). At stationarity the context is
uniform because its next realization is always an independent uniform
draw. Consequently,
\[
D_s=\frac12\sum_{c=1}^2\sigma_s(c)>0.
\]
The candidate probability vector \(\mu(c,i)=D_i/2\) is normalized.
Its inflow into a specified state \((c',s)\) is
\[
\sum_{c=1}^2\sum_{i\in\mathcal S}
\frac{D_i}{2}\sigma_s(c)\frac12
=\frac14\sum_{c=1}^2\sigma_s(c)
=\frac{D_s}{2}.
\]
Thus it is invariant, and communication and positive logit choice make
it the unique invariant distribution. This proves
\eqref{eq:fatigue-stationary-law}.

Because an available class has only one implementing action, we can
identify an observation assigned to \(s\) with its state \((c,i)\).
Its conditional distribution is
\begin{equation}
\eta_s^{\vvec}(c,i)
=\frac{\mu(c,i)\sigma_s(c)}{D_s}
=\frac{\sigma_s(c)}{2D_s}D_i.
\label{eq:fatigue-conditional-law}
\end{equation}
In particular, conditional on selecting \(s\), the current context and
the previous routine are independent, and the latter has distribution
\(D\). Every action also induces the same uniform distribution of the
next context. With
\[
\overline W_\beta(\vvec)
=\frac12\sum_{c=1}^2W_\beta(\omega_c;\vvec),
\]
the expected dynamic payoff of selecting \(s\) in state \((c,i)\) is
\[
H_s^\beta(c,i;\vvec)
=b-\lambda\mathbf1\{i=s\}
+\gamma\overline W_\beta(\vvec).
\]
Averaging under~\eqref{eq:fatigue-conditional-law} gives
\(G_s^\beta(\vvec)=b-\lambda D_s(\vvec)
+\gamma\overline W_\beta(\vvec)\), proving
\eqref{eq:fatigue-dynamic-payoff}.

\paragraph{Self-correcting feedback and global convergence.}
For a class \(j\ne s\), the logit derivative gives
\begin{equation}
\frac{\partial D_s}{\partial v(j)}
=-\frac{\beta}{2}\sum_{c=1}^2\sigma_s(c)\sigma_j(c).
\label{eq:fatigue-frequency-derivative}
\end{equation}
This formula holds at \(\beta=0\) as well, with both sides zero.
Since \(\mu(c,i)=D_i/2\), the observation-displacement score is
\[
\psi_j((c,i);\vvec)
=\beta\sigma_j(c)-\frac{\partial\log D_i}{\partial v(j)}.
\]
Conditional independence in~\eqref{eq:fatigue-conditional-law} implies
that the covariance of \(H_s^\beta\) with \(\beta\sigma_j(c)\)
vanishes. Moreover,
\[
\sum_iD_i\frac{\partial\log D_i}{\partial v(j)}
=\sum_i\frac{\partial D_i}{\partial v(j)}=0.
\]
Only the fatigue term in \(H_s^\beta\) contributes to its covariance
with the remaining score. Hence
\begin{align*}
\operatorname{Cov}_{\eta_s^{\vvec}}(H_s^\beta,\psi_j)
&=\lambda\operatorname{Cov}_{D}
\left(\mathbf1\{i=s\},
\frac{\partial\log D_i}{\partial v(j)}\right)\\
&=\lambda D_s\frac{\partial\log D_s}{\partial v(j)}
=\lambda\frac{\partial D_s}{\partial v(j)}
\leq0.
\end{align*}
Combining this identity with~\eqref{eq:fatigue-frequency-derivative}
proves~\eqref{eq:fatigue-covariance} for every finite valuation vector
and every \(\beta\geq0\). Theorem~\ref{thm:self-correcting-convergence}
therefore gives a unique SMVE and global convergence under the harmonic
and normalized dynamics for every fixed finite sensitivity and every
\(\gamma\in[0,1)\). It also gives almost-sure convergence of the
harmonic stochastic recursion.

\paragraph{Equilibrium characterization.}
Interchanging contexts 1 and 2 and labels \(B\) and \(C\) preserves
the objective kernel, rewards, and similarity representation. Equivalently,
the displayed formula for \(G^\beta\) is equivariant under the
permutation exchanging coordinates \(B\) and \(C\). This permutation
must fix the unique equilibrium, so \(v(B)=v(C)=u\). Set
\(d=v(A)-u\) and let \(\sigma_A\) be the probability of choosing
\(A\) in either context. Then
\[
\sigma_A=\frac{1}{1+e^{-\beta d}},\qquad
D_A=\sigma_A,\qquad D_B=D_C=\frac{1-\sigma_A}{2}.
\]
Subtracting the consistency equation for \(B\) from that for \(A\)
cancels the common continuation term and gives
\[
d=\lambda(D_B-D_A)
=\frac{\lambda}{2}(1-3\sigma_A),
\]
which proves~\eqref{eq:fatigue-equilibrium-gap}.

For \(\beta>0\), the scalar probability equation can be written
\[
\log\frac{\sigma_A}{1-\sigma_A}
-\frac{\beta\lambda}{2}(1-3\sigma_A)=0.
\]
Its left side has derivative
\(1/[\sigma_A(1-\sigma_A)]+3\beta\lambda/2>0\) on \((0,1)\).
At \(\sigma_A=1/3\) its value is \(-\log2<0\), while at
\(\sigma_A=1/2\) its value is \(\beta\lambda/4>0\). Thus it has
exactly one root, and that root lies in \((1/3,1/2)\). It follows that
\(d<0\), so \(A\) has the lower valuation, while
\(D_A>D_B=D_C\), so it is used more frequently in the stationary
stream of observations.

To determine the common level, define
\[
\ell_\beta(d):=
\begin{cases}
\displaystyle\frac1\beta\log\!\left(\frac{1+e^{\beta d}}2\right),
&\beta>0,\\[1ex]
d/2,&\beta=0.
\end{cases}
\]
Both menus have continuation value \(u+\ell_\beta(d)\). The
consistency equation for \(B\) therefore determines the unique level
\begin{equation}
u=
\frac{b-\lambda(1-\sigma_A)/2+\gamma\ell_\beta(d)}{1-\gamma},
\qquad \vvec=(u+d,u,u).
\label{eq:fatigue-equilibrium-level}
\end{equation}
Conversely, a solution of the scalar gap equation together with this
level satisfies all three valuation-consistency equations and the logit
rule. At \(\beta=0\), the equations give explicitly
\[
\sigma_A=\frac12,\qquad d=-\frac\lambda4,\qquad
u=\frac{b-\lambda/4-\gamma\lambda/8}{1-\gamma}.
\]

\paragraph{High-sensitivity limit.}
For \(\beta>0\), the bounds \(1/3<\sigma_A<1/2\) imply
\[
-\log2<\beta d
=\log\frac{\sigma_A}{1-\sigma_A}<0.
\]
Hence \(d\to0\) as \(\beta\to\infty\), and the gap equation
implies \(\sigma_A\to1/3\). Therefore
\(D_A,D_B,D_C\to1/3\). Also
\[
\frac1\beta\log\frac34<\ell_\beta(d)<0,
\]
so \(\ell_\beta(d)\to0\). For each fixed \(\gamma<1\),
equation~\eqref{eq:fatigue-equilibrium-level} now gives
\[
u\longrightarrow\frac{b-\lambda/3}{1-\gamma},
\qquad
v(A),v(B),v(C)\longrightarrow\frac{b-\lambda/3}{1-\gamma}.
\]
This proves~\eqref{eq:fatigue-high-sensitivity-limit}. In either
context the probability of \(A\) tends to \(1/3\), and the probability
of its available competitor tends to \(2/3\). The limiting probability
of repeating any specified routine, conditional on selecting it, is
\(1/3\), so the limiting expected instantaneous rewards are all
\(b-\lambda/3\). The limiting indifference and asymmetric menu mixing
therefore equalize fatigue exposure across the three classes.

\section{Mixing at high sensitivity}
\label{app:high-sensitivity-mixing}

Throughout this section, fix \(\gamma\in[0,1)\) and maintain
Assumptions~\ref{ass:reward-moments} and~\ref{ass:communication}.

\begin{proof}[Proof of Proposition~\ref{prop:high-sensitivity-mixing}]
Fix any \(\beta>0\) and any SMVE \((\vvec^\beta,\sigma^\beta,\mu^\beta)\).
Let \(w_s=\exp(\beta v^\beta(s))\) and set
\(\bar v:=\sum_sD_s(w)v^\beta(s)\). For each \(s\), valuation consistency
reads
\[
v^\beta(s)=g_s(w)+\gamma\,\mathbb E_w
  [W_\beta(\omega_{k+1};\vvec^\beta)\mid s_k=s].
\]
If \(v^\beta(i)=\min_s v^\beta(s)\), every continuation value is at least
\(v^\beta(i)\), giving \(g_i(w)\le(1-\gamma)v^\beta(i)\).
For the upper bound, the logit formula and Jensen's inequality give, in
each menu \(\omega\),
\[
W_\beta(\omega;\vvec^\beta)
=-\frac1\beta\log\!\left(\sum_{s\in\omega}
     \sigma^\beta(s\mid\omega)e^{-\beta v^\beta(s)}\right)
\le\sum_{s\in\omega}\sigma^\beta(s\mid\omega)v^\beta(s).
\]
Averaging the consistency equations and using stationarity of the menu
distribution yields
\[
\bar v
=R(w)+\gamma\,\mathbb E_w[W_\beta(\omega_{k+1};\vvec^\beta)]
=R(w)+\gamma\,\mathbb E_w[W_\beta(\omega_k;\vvec^\beta)]
\le R(w)+\gamma\bar v.
\]
Since \(v^\beta(i)\le\bar v\), this proves~\eqref{eq:lowest-class-reward-bound}.
Condition~\eqref{eq:competitive-mixing-condition} therefore gives
\(C_i(w)\ge\varepsilon\) for every lowest-valued class at this equilibrium.

Now fix any high-sensitivity branch of Theorem~\ref{thm:equilibrium-structure}(iii).
Along it, valuations are bounded definable functions of \(\beta\) in
\(\mathbb R_{\exp}\). The logit formula and the linear equations for the
unique stationary distribution make the coordinates of \(\sigma^\beta\)
and \(\mu^\beta\) bounded definable functions as well. Each coordinate
has a limit by definable monotonicity.
Write \((\vvec^\infty,\sigma^\infty,\mu^\infty)\) for the resulting profile.
Passing to the limit in the stationarity equations gives invariance of
\(\mu^\infty\) under \(\sigma^\infty\). Every limiting SMVE profile
arises in this way, since the finitely many branches exhaust all
equilibria at sufficiently high sensitivity.

There are finitely many classes, so along a sequence \(\beta_n\to\infty\)
on this branch the same class \(i\) minimizes valuations. Let
\(\eta_\omega^\infty=\sum_{x:\mathcal S(x)=\omega}\mu_x^\infty\) be the
limiting stationary frequency of menu \(\omega\). Taking the limit along
this sequence in the finite sum defining \(C_i\) gives
\[
\varepsilon\le
\sum_{\substack{\omega\ni i\\|\omega|\ge2}}
  \eta_\omega^\infty\,\sigma^\infty(i\mid\omega).
\]
The menu frequencies in this sum add to at most one. Hence some competitive
menu \(\omega\) with \(\eta_\omega^\infty>0\) satisfies
\(\sigma^\infty(i\mid\omega)\ge\varepsilon\). For each \(j\in\omega\),
logit choice gives \(\sigma^{\beta_n}(j\mid\omega)\ge
\sigma^{\beta_n}(i\mid\omega)\), so \(\sigma^\infty(j\mid\omega)\ge\varepsilon\)
as well. The log odds of \(j\) against \(i\) in this menu therefore have a
finite limit. Since those log odds equal
\(\beta_n[v^{\beta_n}(j)-v^{\beta_n}(i)]\), it follows that
\(v^\infty(j)=v^\infty(i)=\min_{s\in\mathcal S}v^\infty(s)\).
\end{proof}

The singleton-payoff comparison in the bandit example also applies when
menu frequencies depend on behavior. Suppose that under every \(w>0\),
the singleton menu of every class has stationary probability at least
\(a>0\), and competitive menus together have probability at least \(p>0\).
Add a common bonus \(z>0\) to singleton rewards, and let \(L\) be the
difference between the highest and lowest primitive mean rewards before
the bonus. Among selections of \(i\), the share earning the bonus is at
least \(a/(a+C_i(w))\).
The overall share is at most \(1-p\). Thus in the MDP with the bonus,
\[
g_i(w)-R(w)\ge -L+z\left(p-\frac{C_i(w)}{a+C_i(w)}\right).
\]
For \(z>L/p\) the right side is positive for all sufficiently small
\(C_i(w)\), uniformly in \(w\). Thus the bonus satisfies the reward
condition~\eqref{eq:competitive-mixing-condition}, and
Proposition~\ref{prop:high-sensitivity-mixing} gives full support in some
positively visited competitive menu on every limiting branch.

\begin{proposition}[Full support of the limiting policy]
\label{prop:high-sensitivity-full-support}
Suppose self-correcting feedback~\eqref{eq:self-correcting-covariance}
holds at every sufficiently large \(\beta\). Write
\((\vvec^\beta,\sigma^\beta,\mu^\beta)\) for the unique SMVE at each such
sensitivity and use the superscript \(\infty\) for its limit. If some
\(w>0\) gives \(g_s(w)=g\) for every class \(s\), then
\[
\left\|\vvec^\beta-\frac{g}{1-\gamma}\mathbf1\right\|_\infty
=O(\beta^{-1}),
\]
and \(\sigma^\infty\) has full support in every feasible menu.
Conversely, suppose the graph joining classes that appear together in a
feasible menu is connected. If \(\sigma^\infty\) has full support in
every menu, then \(\sigma^\infty=\sigma^w\) for some \(w>0\) that
equalizes stationary mean rewards across classes.
\end{proposition}

\begin{proof}
Let \(c=g/(1-\gamma)\), set \(h_s=\log w_s\), and write
\(\mathbf u^\beta=c\mathbf1+\mathbf h/\beta\).
If \(\underline r=\overline r\), the payoff box is the singleton
\(\{c\mathbf1\}\) and equilibrium choice is uniform in every menu, proving
the forward implication in this case. Suppose now that \(\underline r<\overline r\).
Under \(\sigma^w\), communication and the positive within-class selection
rule give every feasible state-action pair positive stationary probability.
Their mean reward is \(R(w)=g\), so
\(\underline r<g<\overline r\) and \(\mathbf u^\beta\in K\) for all
sufficiently large \(\beta\).

The valuations \(\mathbf u^\beta\) induce exactly the policy \(\sigma^w\)
at sensitivity \(\beta\). Moreover,
\(W_\beta(\omega;\mathbf u^\beta)=c+\beta^{-1}W_1(\omega;\mathbf h)\)
in every menu. Since \(g+\gamma c=c\), the consistency error at
\(\mathbf u^\beta\) is
\[
G_s^\beta(\mathbf u^\beta)-u^\beta(s)
=\frac{\gamma\,\mathbb E_w[W_1(\omega_{k+1};\mathbf h)\mid s_k=s]-h_s}
       {\beta}.
\]
The numerator is bounded uniformly across the finitely many classes.
Applying~\eqref{eq:corrective-active-coordinate} to
\(\mathbf u^\beta,\vvec^\beta\in K\) and using
\(G^\beta(\vvec^\beta)=\vvec^\beta\) gives
\[
\|\mathbf u^\beta-\vvec^\beta\|_\infty
\le\frac{\|G^\beta(\mathbf u^\beta)-\mathbf u^\beta\|_\infty}{1-\gamma}.
\]
This proves the stated rate. Within each menu, every log odds ratio
\(\beta(v^\beta(s)-v^\beta(j))\) therefore stays bounded. As there are
finitely many classes, each has positive limiting probability whenever
available. Communication then gives every state positive limiting
stationary probability as well.

For the converse, suppose the graph is connected and \(\sigma^\infty\)
has full support. Whenever \(s\) and \(j\) share a menu \(\omega\),
\[
\beta(v^\beta(s)-v^\beta(j))
=\log\frac{\sigma^\beta(s\mid\omega)}{\sigma^\beta(j\mid\omega)}
\longrightarrow
\log\frac{\sigma^\infty(s\mid\omega)}{\sigma^\infty(j\mid\omega)}.
\]
Fix a class \(s_0\). Summing along a path from \(s_0\) to \(s\) gives a
finite limit \(h_s\) for \(\beta(v^\beta(s)-v^\beta(s_0))\). The weights
\(w_s=e^{h_s}\) thus implement \(\sigma^\infty\), and all valuations
converge to a common level \(c\). Communication gives this policy a unique
invariant distribution, namely \(\mu^\infty\), with \(D_s(w)>0\) for
every \(s\). The conditional mean rewards consequently converge to
\(g_s(w)\), and each continuation value converges to \(c\) since it lies
between the lowest and highest valuations in its menu. Taking limits in
valuation consistency gives \(c=g_s(w)+\gamma c\) for every \(s\).
\end{proof}

In the fatigue example, weights \(w_A:w_B:w_C=1:2:2\) give each routine
stationary frequency \(1/3\) and hence mean reward \(b-\lambda/3\).
The proposition gives full support. Since \(A\) competes with both \(B\)
and \(C\), the converse requires the limiting policy to equalize rewards
and hence usage frequencies. Each adapted routine is available in just
one of the two equally likely contexts, so frequency \(1/3\) requires
choosing it with probability \(2/3\) when available.

\section{Proof of instability and cycling}
\label{app:instability-cycling}

\subsection{The equilibrium and the instability threshold}

Throughout this subsection, \(0<\delta<1/6\) and \(0\le\gamma<1\).
Under a fixed choice vector \(\sigma\), averaging the three probabilities
of a fresh draw in market \(i\) gives
\[
2h_i(\sigma)=1-\delta(3\sigma_i-1)
                   +\tfrac12(\sigma_{i+1}-\sigma_{i-1}).
\]
At stationarity, \(\mu_i h_i=\tfrac13\sum_j\mu_j h_j\), since each
fresh draw assigns probability \(1/3\) to market \(i\). This proves
the expression for \(\mu_i\) in~\eqref{eq:cycling-market-payoffs}.
A product matches the market with probability \(\mu_i\) conditional on
being offered, because it is offered with the same probability in every
state. Its mean reward is therefore \(3\mu_i-1\). At uniform choice, an
increase in \(\sigma_i\) taken equally from its rivals changes
\((\mu_i,\mu_{i+1},\mu_{i-1})\), per unit increase, by
\[
\left(\delta,\ \tfrac14-\tfrac{\delta}{2},\
                    -\tfrac14-\tfrac{\delta}{2}\right).
\]
The first two derivatives are positive and the second exceeds the
first for \(0<\delta<1/6\), as claimed in the example.

For \(\beta>0\), the common continuation term
in~\eqref{eq:common-menu-dynamic-payoff} and logit choice require the
rankings of \(\sigma_i\) and \(g_i(\sigma)\) to agree at an SMVE.
Rotate the indices so that \(x=\sigma_0\) is maximal, and write
\(y=\sigma_1,\ z=\sigma_2\). If \(x\ge y\ge z\), then
\[
2(h_0-h_1)=(1/2-3\delta)(x-y)+(y-z).
\]
Unless all probabilities are equal, \(h_0>h_1\), so \(g_1>g_0\)
despite \(\sigma_0\ge\sigma_1\). For the other ordering, \(x\ge z\ge y\),
\[
2(h_2-h_1)=(x-z)+(1/2-3\delta)(z-y).
\]
Any nonuniform policy then gives \(g_1>g_2\) despite
\(\sigma_2\ge\sigma_1\). Thus \(\sigma=\mu=\mathbf1/3\). At \(\beta=0\)
the choice rule itself gives this policy. All three mean rewards are
zero under uniform choice, and valuation consistency gives a common
valuation \(c=\gamma c\). The resulting zero vector and uniform policy
are the same at all sensitivities. This proves
Theorem~\ref{thm:instability-cycling}(i).

To analyze the joint dynamics, write
\(\langle x\rangle=\sum_j x_j/3\) and \(\Pi x=x-\langle x\rangle\mathbf1\)
for the mean and the centered part of a three-vector. Fix \(\beta>0\),
and let \(t\) denote the learning time of~\eqref{eq:joint-mean-field}. Set
\[
\varepsilon=1/\beta,\qquad u=\Pi\vvec/\varepsilon,\qquad
L=(1-\gamma)\langle\vvec\rangle,\qquad \theta=t/\varepsilon .
\]
Then \(\sigma_j=e^{u_j}/\sum_k e^{u_k}\), \(D_j^\beta(\vvec)=\sigma_j\), and
the centered LogSumExp of the common menu is
\(\langle\vvec\rangle+\varepsilon\ell(u)\), where
\(\ell(u)=\log(\tfrac13\sum_j e^{u_j})\). Define
\[
b_j=\frac{\sigma_j}{p_j}
       \big[g_j(\sigma)-L+\varepsilon(\gamma\ell(u)-u_j)\big].
\]
With primes denoting derivatives in \(\theta\), the full system becomes
\begin{equation}
u'=\Pi b,\qquad \mathbf p'=\varepsilon(\sigma-\mathbf p),\qquad
L'=\varepsilon(1-\gamma)\langle b\rangle.
\label{eq:cycling-scaled-dynamics}
\end{equation}
These equations extend smoothly to \(\varepsilon=0\) and \(\gamma=1\)
near \(u=0,\ \mathbf p=\mathbf1/3,\ L=0\).

Use a complex coordinate for the two-dimensional plane of valuation
differences. Set \(\omega_3=e^{2\pi\mathrm i/3}\), where
\(\mathrm i^2=-1\), and write
\(u_j=z\omega_3^j+\bar z\omega_3^{-j}\). Every real centered vector
has a unique such coefficient \(z\). Let \(y\) be the coefficient of
\(3\sigma-\mathbf1\), and put \(\alpha=1/(2\sqrt3)\).
The logit formula gives \(y=z+O(|z|^2)\). The coefficient of
\(2h-\mathbf1\) is \((-\delta+\mathrm i\alpha)y\), and taking normalized
reciprocals to obtain \(3\mu-\mathbf1\) changes the sign of this term
to first order. At equilibrium, changes in \(\mathbf p,L\) make zero
first-order contribution to \(\Pi b\). The linearized gap equation is
therefore \(z'=(\delta-\varepsilon-\mathrm i\alpha)z\). In the original
learning time its eigenvalues are \(\beta\delta-1\pm\mathrm i\beta\alpha\).
The common valuation direction has eigenvalue \(-(1-\gamma)\), and the two
independent frequency directions add eigenvalues \(-1\)
by~\eqref{eq:equilibrium-jacobian}. Thus the equilibrium is locally
exponentially stable for \(0<\beta<1/\delta\) and linearly unstable for
\(\beta>1/\delta\). At \(\beta=0\) local exponential stability follows
from Theorem~\ref{thm:equilibrium-structure}(ii).

\subsection{The rotating orbit and its local attraction}
\label{app:market-rotating-orbit}

Let \(S\) be cyclic permutation, \((Sx)_j=x_{j-1}\). On the gap
coordinate \(z\), it is multiplication by \(\bar\omega_3\).
Equation~\eqref{eq:cycling-scaled-dynamics} commutes with \(S\).
Consequently a solution that reaches \((Su(0),S\mathbf p(0),L(0))\)
in time \(T\) returns to its full initial condition in time \(3T\).
We use this symmetry to construct the orbit and establish local
attraction for all sufficiently small \(\delta>0\), every
\(0<\varepsilon<\delta\), and every \(\gamma\in[0,1)\).\footnote{For the use of
symmetry in the analysis of periodic bifurcations, see
\citet{GolubitskyStewart1985}.} Write \(\lambda=1-\gamma\) and \(k=2\alpha^2\).

\paragraph{The change in the size of valuation differences.}
First take \(\delta=\varepsilon=0\), \(\mathbf p=\mathbf1/3\) and \(L=0\).
At these parameters \(\mathbf p,L\) are constant. Let \(d\) and \(m\)
denote the complex coefficients of \(2h-\mathbf1\) and \(3\mu-\mathbf1\).
Expanding the logit probabilities and the stationary distribution
in~\eqref{eq:cycling-market-payoffs} gives
\[
y=z+\tfrac12\bar z^2-\tfrac12z|z|^2+O(|z|^4),\qquad
d=\mathrm i\alpha y,\qquad
m=-d+\bar d^2-d|d|^2+O(|d|^4).
\]
For two centered vectors with coefficients \(y,m\), the centered part
of their componentwise product has coefficient \(\bar y\bar m\).
Thus the coefficient of \(\Pi b=\Pi((3\sigma)g)\) is \(m+\bar y\bar m\).
Substituting the expansions gives
\begin{align*}
z'&=-\mathrm i\alpha z+A\bar z^2+Bz|z|^2+O(|z|^4),\\
A&=-\alpha^2+\mathrm i\alpha/2,\qquad
B=-2\alpha^2+\mathrm i(3\alpha/2-\alpha^3).
\end{align*}
Make the local change \(z=w+c\bar w^2\), with
\(c=A/(3\mathrm i\alpha)\). This change commutes with \(S\) and
eliminates the quadratic term. The coefficient of \(w|w|^2\) becomes
\(B+2A\bar c\), whose real part is \(-2\alpha^2\).
Hence the radius satisfies
\[
\frac{\mathrm d}{\mathrm d\theta}|w|=-2\alpha^2|w|^3+O(|w|^4).
\]

\paragraph{A return after cyclic permutation.}
Set \(T_0=2\pi/(3\alpha)\), the time for the linearized gap vector to
rotate by one third of a turn at \(\delta=\varepsilon=0\).
Start at \(w(0)=r\in\mathbb R\),
\(\mathbf p(0)=\mathbf1/3+\xi\) with \(\langle\xi\rangle=0\), and
\(L(0)=l\). For given \(r,T,\delta,\varepsilon,\gamma\), determine
\(\xi,l\) from
\begin{equation}
\mathbf p(T)=S\mathbf p(0),\qquad
\frac1T\int_0^T\langle b(\theta)\rangle\,\mathrm d\theta=0 .
\label{eq:cycling-joint-return}
\end{equation}
The first condition gives two independent equations. The second is
equivalent to \(L(T)=L(0)\) for \(\varepsilon>0,\gamma<1\), and remains
regular at both parameter endpoints. At \(r=\delta=\varepsilon=0\),
\(T=T_0\), the solution is \((\xi,l)=(0,0)\).
The derivative of the first two equations in \(\xi\) is \(I-S\), which
is invertible on centered vectors, and their derivative in \(l\) is
zero. The last equation has derivative \(-1\) in \(l\), since at
\(\mathbf p=\mathbf1/3,\ u=0,\ \varepsilon=0\) a level \(L=l\)
gives \(\langle b\rangle=-l\) and \(u'=0\).
By smooth dependence of the flow and the implicit function theorem,
there are unique smooth \(\xi,l\) near these values. At \(r=0\) both
are zero. The neighborhoods can be chosen uniformly over
\(\gamma\in[0,1]\) by compactness and local uniqueness.

At \(\delta=\varepsilon=0\), equations~\eqref{eq:cycling-joint-return}
give \(\mathbf p=\mathbf1/3\) throughout and
\[
l=\frac1T\int_0^T\sum_j\sigma_j(\theta)g_j(\sigma(\theta))\,
         \mathrm d\theta=O(r^3).
\]
Indeed \(\sum_j g_j=0\) at every \(\sigma\), and the derivative of
\(g\) with respect to \(3\sigma-\mathbf1\) at uniform choice acts on
the centered plane as multiplication by \(-\mathrm i\alpha\).
It is skew-symmetric, so the quadratic term in \(\sum_j\sigma_jg_j\)
vanishes pointwise. Smooth dependence gives \(u=O(r)\) on this bounded
time interval. The level \(l\) therefore changes \(\Pi b\) by
\(-l(3\sigma-\mathbf1)=O(r^4)\). Closing the two frequency coordinates
and the common valuation level preserves the cubic radial term.

It remains to close the gap coordinates. With \(\xi,l\) selected
by~\eqref{eq:cycling-joint-return}, write
\[
Z(r,T,\delta,\varepsilon,\gamma)=\omega_3\,w(T)/r .
\]
Since \(w(T)=0\) at \(r=0\), the ratio extends smoothly to zero radius.
There its value is
\(\omega_3\exp((\delta-\varepsilon-\mathrm i\alpha)T)\), by the gap
linearization. At \(T=T_0,\ r=\delta=\varepsilon=0\), the derivative
of \(\operatorname{Im}Z\) in \(T\) equals \(-\alpha\). The implicit
function theorem gives a time \(T=T(r,\delta,\varepsilon,\gamma)\)
near \(T_0\) for which \(Z\) is real and positive. At \(r=0\) this time
is \(T_0\) for all nearby parameters. At the selected time put \(J=Z-1\).
Then
\[
J(0,\delta,\varepsilon,\gamma)=e^{(\delta-\varepsilon)T_0}-1,\qquad
J(r,0,0,\gamma)=-2\alpha^2T_0r^2+O(r^3).
\]
The second equality follows by integrating the radial equation for time
\(T=T_0+O(r)\) and dividing the change in radius by \(r>0\).
At \(\delta=\varepsilon=0\) this calculation is independent of \(\gamma\).

\paragraph{The rotating branch.}
The displacement has \(J_\delta=T_0>0\) at \(r=\delta=\varepsilon=0\).
Solving \(J=0\) gives \(\delta=\Delta(r,\varepsilon,\lambda)\) with
\(\Delta(0,\varepsilon,\lambda)=\varepsilon\). For each small signed
\(r\ne0\) on this branch, the return equations already close the joint
orbit after three intervals. The same orbit crosses the opposite real
ray at \(\hat r=-r+O(r^2)\), since the linearized motion at the
crossing is rotation at speed \(-\alpha\). Starting there preserves
the relative return by equivariance. It also preserves the integral
condition in~\eqref{eq:cycling-joint-return}, even if
\(\varepsilon\lambda=0\), since \(\langle b\rangle\) repeats after
a third of a turn. Uniqueness in the shooting equations gives
\(\Delta(\hat r,\varepsilon,\lambda)=\Delta(r,\varepsilon,\lambda)\),
hence \(\Delta_r(0,\varepsilon,\lambda)=0\). The quadratic term of
\(J\) gives
\[
  \Delta=\varepsilon+r^2 c(r,\varepsilon,\lambda),
  \qquad c(0,0,\lambda)=k>0 .
\]
Smoothness and compactness of \(\lambda\in[0,1]\) give a common
neighborhood where \(c\) is bounded away from zero and
\(\Delta_r>0\) for \(r>0\). Thus for some \(\delta_0\in(0,1/6]\),
every \(0<\varepsilon<\delta<\delta_0\) gives a unique small positive
section radius, uniformly in \(\lambda\).

At that radius \(w(T)=\bar\omega_3w(0)\), and
\eqref{eq:cycling-joint-return} returns the initial frequencies up
to cyclic relabeling and the mean valuation to its starting level.
For \(\gamma<1\), recovering
\(\vvec=\varepsilon u+L\mathbf1/(1-\gamma)\) gives a period
\(3\varepsilon T\) in the original learning time. The nonzero gap vector
changes after one interval, so both valuations and logit probabilities
vary. Constant historical frequencies would imply constant
\(\sigma=\mathbf p\) by~\eqref{eq:joint-mean-field}. This proves
Theorem~\ref{thm:instability-cycling}(ii).

\phantomsection\label{app:market-rotating-multipliers}
\paragraph{Stability in the joint dynamics.}
Let \(M=S^{-1}D\Phi_T(X)\) denote the derivative of the fast flow
after a third of a turn and cyclic relabeling, evaluated at the
branch point \(X\) with return time \(T\). Here \(S\) acts linearly
in the centered coordinates. The full-period derivative is \(M^3\).
At positive radius the flow direction gives one eigenvalue of one.
At zero radius, where \(\delta=\varepsilon\), the five eigenvalues are
\[
  1,\quad 1,\quad e^{-\varepsilon\lambda T_0},\quad
  \omega_3 e^{-\varepsilon T_0},\quad
  \bar\omega_3 e^{-\varepsilon T_0}.
\]
The last pair remains simple and separated from the first three.
Call it \(\nu,\bar\nu\). At \(\varepsilon=0\) the frequency vector
is frozen, so this pair has modulus one along the branch. At
\(r=\varepsilon=0\), \(\partial_\varepsilon\log|\nu|=-T_0\).
Smoothness thus gives \(|\nu|<1\) for all small \(r\) and positive
\(\varepsilon\), uniformly in \(\lambda\).

Let \(m_1,m_2\) be the remaining two eigenvalues after removing this
pair and the flow eigenvalue. Their product \(P=m_1m_2\) and
\(Q=(1-m_1)(1-m_2)\) are smooth real functions, since they are
coefficients of the remaining quadratic or combinations of them.
Changing the starting point along the orbit conjugates the relative
return, so \(P(\hat r,\varepsilon,\lambda)=P(r,\varepsilon,\lambda)\)
and \(P_r(0,\varepsilon,\lambda)=0\).
To compute the quadratic term at \(\varepsilon=0\), recall that
\(\mathbf p=\mathbf1/3\) is fixed. The mean condition selects
\(L=O(\delta r^2+r^3)=O(r^3)\), since it averages \(\sum_i\sigma_i g_i\)
and the quadratic term in this sum vanishes at \(\delta=0\) by skew-symmetry.
On this planar fiber the normal form has linear coefficient
\(\delta-L-\mathrm i\alpha\) and cubic coefficient with real part
\(-k\) at \(\delta=L=0\). Its real divergence on the orbit is
\[
 2(\delta-L)-4k|w|^2
   +O\big((|\delta|+|L|)|w|+|w|^3\big)=-2kr^2+O(r^3).
\]
Here \(\delta=kr^2+O(r^3)\) and
\(w(\theta)=r e^{-\mathrm i\alpha\theta}+O(r^2)\) over the return.
The planar relative return has determinant equal to the exponential
of the integrated divergence, since relabeling is a rotation.
Its phase eigenvalue and the frozen level eigenvalue are both one.
Using \(P(0,\varepsilon,\lambda)=e^{-\varepsilon\lambda T_0}\),
Taylor expansion therefore yields
\[
 1-P=1-e^{-\varepsilon\lambda T_0}
      +r^2 b(r,\varepsilon,\lambda),\qquad b(0,0,\lambda)=2kT_0>0 .
\]
In particular \(P<1\) throughout the small positive branch.

To determine the sign of \(Q\), first observe that the derivative of
the five shooting equations in the four section coordinates and \(T\) is nonsingular
when \(r,\varepsilon,\lambda>0\). The frequency, mean and angle
equations have the invertible derivatives used in their implicit
solutions. The last radial derivative at fixed \(\delta\) is
\(J_r=-J_\delta\Delta_r\ne0\). Restoring the factors \(r\) and
\(\varepsilon\lambda T\) divided out in the shooting equations
preserves nonsingularity. After relabeling, the derivative has columns
given by \(M-I\) on the section and the flow vector in the time column.
The flow crosses the section transversely. A second eigenvector at
one, or a generalized eigenvector mapped to the flow vector by
\(M-I\), would give a nonzero kernel vector in this bordered system.
Hence the phase eigenvalue is simple and \(Q\ne0\).

Fix a small \(\varepsilon>0\) and
\(\lambda=1/2\). At the Hopf crossing \(\delta=\varepsilon\), the gap
eigenvalues are \(\pm\mathrm i\alpha\) and the three other eigenvalues
have negative real parts. A local \(C^3\) center manifold, with \(\delta\)
adjoined as a constant parameter, is a graph over \((w,\delta)\)
and contains the small rotating orbits. On this manifold write the
full-turn return on the positive real ray as
\(r\mapsto r[1+H(r,\delta)]\). The angular speed stays away from zero,
so using the angle as time gives a continuously differentiable \(H\)
up to \(r=0\).
The linearized gap motion gives
\(1+H(0,\delta)=e^{3T_0(\delta-\varepsilon)}\), hence
\(H_\delta>0\) near the crossing. Along the branch
\(H(r,\Delta(r,\varepsilon,1/2))=0\), so
\(H_r=-H_\delta\Delta_r<0\) for small \(r>0\).
The radial return derivative \(1+rH_r\) lies strictly between zero and
one. The three transverse multipliers off the center manifold remain
inside the unit circle by continuity at these fixed positive
\(\varepsilon,\lambda\). This gives \(Q>0\) at an interior branch point.

Since \(Q\ne0\) on the connected small positive
\((r,\varepsilon,\lambda)\) branch, the sign holds throughout,
including \(\lambda=1\). If \(m_1,m_2\) are conjugate, their squared
modulus is \(P<1\). If they are real, both are close to one, \(Q>0\)
puts them on the same side of one, and \(P<1\) puts both below one.
All four transverse multipliers of the full joint return therefore
have modulus strictly below one. The orbit is locally asymptotically
stable for every \(0<\varepsilon<\delta<\delta_0\) and
\(0<\lambda\le1\), after a single reduction of \(\delta_0\).

\subsection{Discrete learning above the instability threshold}
\label{app:market-stochastic}

\paragraph{Nonconvergence of valuations, choices, and historical frequencies.}
Fix \(0<\delta<1/6\), \(\gamma\in[0,1)\), and finite \(\beta>1/\delta\).
At the unique SMVE the conjugate valuation eigenvalues have real part
\(\beta\delta-1>0\). Theorem~\ref{thm:smve-selection}(ii) therefore
rules out convergence to this equilibrium from every prior.

A limit of the historical frequencies would force precisely this convergence.
By Proposition~\ref{prop:continuous-approximation}, the joint limit set
is almost surely compact in the interior and contains the complete ODE
trajectory through each of its points. If \(\mathbf p_k\to p\), each
such trajectory has constant frequencies \(p\). The frequency equation
then gives \(\sigma=p\) throughout it. Logit choice fixes all valuation
differences, so \(\vvec=d+c\mathbf1\), where \(d_0=0\) and
\(d_j=\beta^{-1}\log(p_j/p_0)\). All adjustment factors equal one,
and the common level satisfies
\[
  \dot c=g_0(p)+\gamma W_\beta(\mathcal S;d)-(1-\gamma)c .
\]
Its only bounded solution defined for all time is constant. Thus every
point of the limit set would be a steady state, forcing convergence
to the unique SMVE. If current choice probabilities converged, historical
frequencies would converge to the same vector by the martingale strong law
for \(\mathbf1\{s_k=j\}-\sigma_j^\beta(\vvec_k)\). Valuation convergence
would in turn imply convergence of choice probabilities. All three events
therefore have probability zero, proving the first assertion of
Theorem~\ref{thm:instability-cycling}(iii).

\begin{corollary}[Product rankings reverse infinitely often]
\label{cor:market-ranking-reversals}
In the three-product market, fix \(0<\delta<1/6\), \(\gamma\in[0,1)\),
and finite \(\beta>1/\delta\). From every initial market state, finite
initial valuations, and positive prior counts, almost surely there is
a pair of products \(i,j\) for which
\[
  \liminf_{k\to\infty}\bigl(v_k(i)-v_k(j)\bigr)<0<
  \limsup_{k\to\infty}\bigl(v_k(i)-v_k(j)\bigr).
\]
The same strict inequalities hold for their difference in current
choice probabilities. The pair may depend on the learning history.
\end{corollary}

\begin{proof}
We first show that, for any finite \(\beta>0\), the only nonempty
compact invariant set contained in a single weak ordering of valuations
is the symmetric equilibrium. Let \(K\) be such a set. For any pair
\(i,j\), take a complete trajectory through a point of \(K\) maximizing
\(d_{ij}=v(i)-v(j)\) and place that point at time zero. Along this
trajectory write \(Z=\sum_\ell e^{\beta v(\ell)}\),
\(W=\beta^{-1}\log(Z/3)\), and \(B_i=p_i e^{-\beta v(i)}\).
In the original learning time the joint equations give
\[
  \dot p_i+p_i=\sigma_i,\qquad
  \dot B_i+B_i=\frac{1+\beta[v(i)-g_i(\sigma)-\gamma W]}{Z}.
\]
At every past date \(t\le0\), logit choice gives
\(\sigma_i(t)\le e^{\beta d_{ij}(0)}\sigma_j(t)\).
Integrating the first equation from the infinite past gives the same
inequality for \(p_i(0),p_j(0)\), hence \(B_i(0)\le B_j(0)\).
Integrating the difference of the second equations therefore gives
\[
  0\ge B_i(0)-B_j(0)
   =\beta\int_{-\infty}^{0}\frac{e^t}{Z(t)}
     \bigl[d_{ij}(t)-g_i(\sigma(t))+g_j(\sigma(t))\bigr]\,dt .
\]
Compactness of \(K\) justifies both integrations. The common
continuation value cancels in the difference.

Relabel cyclically so that product \(0\) is weakly highest on \(K\).
The payoff comparisons used to prove uniqueness of the SMVE identify
a pair whose valuation gap is nonnegative throughout \(K\) while its
payoff gap is strictly negative wherever choices are nonuniform.
Take \((i,j)=(0,1)\) when \(v(0)\ge v(1)\ge v(2)\) and
\((i,j)=(2,1)\) when \(v(0)\ge v(2)\ge v(1)\).
For this pair the integrand is everywhere nonnegative. If \(K\)
contains a nonuniform point, we can choose a nonuniform maximizer
of \(d_{ij}\). A positive maximum requires one, and if the maximum
is zero every point of \(K\) is a maximizer. The integrand is then
strictly positive at time zero and, by continuity, on an interval
preceding it. This contradicts the displayed inequality.
Thus choice is uniform on \(K\). The only complete bounded solution
of \(\dot{\mathbf p}=\mathbf1/3-\mathbf p\) is \(\mathbf p=\mathbf1/3\).
The common valuation then satisfies \(\dot v=-(1-\gamma)v\), whose
only complete bounded solution is zero.

Now let \(K\) be the stochastic limit set. Almost surely it is
nonempty, compact, and invariant by
Proposition~\ref{prop:continuous-approximation}. For \(\beta>1/\delta\)
the equilibrium avoidance proved above rules out the singleton
equilibrium. If no pair took both strict signs on \(K\), the relation
\(i\succeq j\) whenever \(v(i)\ge v(j)\) everywhere on \(K\) would
be complete and transitive. This would place \(K\) in a single weak
ordering. Hence some pair has strictly opposite gaps at two limit
points. Subsequences approaching them give the two strict inequalities
for valuations, and continuity and strict monotonicity of the logit
odds give them for current choices as well.
\end{proof}

\paragraph{Positive probability of cycling.}
\label{app:market-cycle-capture}
For the smaller market range \(0<\delta<\delta_0\) in
Theorem~\ref{thm:instability-cycling}, the rotating orbit attracts a
neighborhood in the full joint dynamics at every finite
\(\beta>1/\delta\), by Appendix~\ref{app:market-rotating-orbit}.
Lemma~\ref{lem:positive-attractor-capture} therefore gives positive
probability, from every admissible prior, that this orbit is the entire
set of subsequential limits. This proves the second assertion of
Theorem~\ref{thm:instability-cycling}(iii).

\subsection{Almost-sure cycling at high sensitivity}
\label{app:market-high-beta}

Fix \(0<\delta<\delta_0\) and \(\gamma\in[0,1)\). To prove the
almost-sure assertion of Theorem~\ref{thm:instability-cycling}(iv),
we bound all complete trajectories in compact invariant sets as
sensitivity increases. Stationary laws of the fast valuation dynamics
then restrict the historical frequencies and locate all recurrent
behavior near uniform choice. Within that region, the only possible
stochastic limit sets are the symmetric equilibrium and the rotating
orbit. Appendix~\ref{app:market-stochastic} has already excluded the
equilibrium.

\subsubsection{Bounds on complete trajectories}
\label{app:market-high-beta-global}

We first locate all compact invariant sets of the joint dynamics as
sensitivity increases. Throughout the proof, invariance means that
the complete trajectory through each point stays in the set. Write
\(e=\mathbf1/3\) for uniform choice and \(\lambda=1-\gamma\). With indices modulo three,
let \((K\sigma)_i=(\sigma_{i+1}-\sigma_{i-1})/2\). The refresh probabilities and
stationary rewards in~\eqref{eq:cycling-market-payoffs} satisfy
\[
 d_i=2h_i(\sigma),\qquad d=\mathbf1-3\delta(\sigma-e)+K\sigma,\qquad
 g_i(\sigma)=\frac{3/d_i}{\sum_j1/d_j}-1,\qquad \sum_i g_i(\sigma)=0 .
\]
Retain the fast clock \(\theta=t/\varepsilon\) and the centered
valuations \(u\) and common level \(L\)
from~\eqref{eq:cycling-scaled-dynamics}. Define the rescaled common
level \(\widehat L\) by
\[
 S_p=\sum_i p_i e^{-u_i},\qquad
 C=\frac{1}{(\sum_i e^{u_i})S_p},\qquad
 \widehat L=\frac{L}{\varepsilon}-\lambda\log S_p .
\]
The frequency equation and the equation for \(u\) are given by~\eqref{eq:cycling-scaled-dynamics}.
For \(y_i=p_i e^{-u_i}/S_p\), the identity \(y_i\sigma_i/p_i=C\) and
\(\sum_i g_i=0\) give, on differentiating \(\log S_p\),
\[
 \widehat L'=-3\varepsilon\lambda C
 \left[\widehat L+\lambda\log S_p+1-\frac1{3C}-\gamma\ell(u)\right].
\]
For each fixed \(\gamma<1\), Lemma~\ref{lem:market-high-beta-compact} below
bounds \(u\) and \(\widehat L\) on compact invariant sets. Since
\(\lvert\log S_p\rvert\leq\lVert u\rVert_\infty\), the common level satisfies
\(L=\varepsilon(\widehat L+\lambda\log S_p)=O(\varepsilon)\) there.
As \(\varepsilon\downarrow0\), the valuation differences thus evolve at
fixed \(\mathbf p,\widehat L\) according to
\begin{equation}
 u'=\Pi f,\qquad f_i=\frac{\sigma_i}{p_i}g_i(\sigma),\qquad
 \sigma_i=\frac{e^{u_i}}{\sum_j e^{u_j}},\qquad
 \mathbf p,\widehat L\ \text{constant}.
 \label{eq:market-frozen-gaps}
\end{equation}

\begin{lemma}\label{lem:market-high-beta-compact}
There is a \(\delta_1>0\) such that, for each fixed
\(\lambda\in(0,1]\), there exist \(c,M,\varepsilon_1>0\) with the
following property. If \(0\le\delta\le\delta_1\) and
\(0<\varepsilon<\varepsilon_1\), every point of every compact
invariant set satisfies \(p_i,\sigma_i\ge c\) for each \(i\) and
\(\|u\|+|\widehat L|\le M\).
\end{lemma}

\begin{proof}
At \(\delta=0\) the three positive \(d_j\) have arithmetic mean one.
Their harmonic mean is strictly smaller than one on the boundary
of the choice simplex, since \(K\sigma=0\) there would require \(\sigma=e\).
On the face \(\sigma_{i-1}=0\) we have \(d_i=1+\sigma_{i+1}/2\ge1\), while
\(1+g_i\) is the harmonic mean divided by \(d_i\).
By compactness and continuity there is an \(a>0\) such that, for
all sufficiently small \(\delta\ge0\),
\(g_i\le-a\) on this face. In particular \(g_i(e_i)\le-a\) at
the \(i\)-th unit vector. On the edge with active products \(i\)
and \(j=i+1\), Lipschitz continuity at \(e_j\) gives
\(\sigma_jg_j\le-a+B\sigma_i\) for a common \(B\ge a\).

On each compact invariant set, \(\|\vvec\|_\infty\le2/\lambda\).
Indeed, a complete trajectory through a point attaining the largest
absolute coordinate has derivative zero in that coordinate there, \(|g_i|\le2\), and the absolute
continuation value is at most that largest coordinate in absolute
value. Abbreviate \(W=W_\beta(\mathcal S;\vvec)\). For
\(E=\sum_i p_i e^{-\beta v_i}\), the joint equations in learning
time and \(\sigma_i e^{-\beta v_i}=e^{-\beta W}/3\) give
\[
 \dot E+E=e^{-\beta W}\big[1+\beta(\langle\vvec\rangle-\gamma W)\big]
 \le \max_x e^{-x}(1+\lambda x)=\lambda e^{\gamma/\lambda}.
\]
Here \(W\ge\langle\vvec\rangle\) by Jensen's inequality.
Integration from the infinite past bounds \(E\) by the same
constant. Also \(m_i=p_i v_i\) satisfies
\(\dot m_i=\sigma_i(g_i+\gamma W)-m_i\).
Thus \(\mathbf p,m\) are equibounded and equi-Lipschitz on
complete trajectories for fixed \(\lambda\).

Consider a sequence of such trajectories with \(\beta_n\to\infty\).
On compact time intervals extract locally uniform limits of
\(\mathbf p,m\), a limit of \(\delta\), and a time-dependent law
\(\nu_t(d\sigma)\) of choice probabilities by taking a weak limit of
\(dt\,\delta_{\sigma_n(t)}\). On an open interval where the set
\(I=\{i:p_i(t)>0\}\) is constant, the \(v_{i,n}\) for \(i\in I\)
converge locally uniformly to the locally Lipschitz functions
\(v_i=m_i/p_i\). The bound on \(p_{i,n}e^{-\beta_n v_{i,n}}\)
implies \(v_i\ge0\). Integrating
\(\dot p_{j,n}=\sigma_{j,n}-p_{j,n}\) for \(j\notin I\) shows that
\(\sigma_{j,n}\to0\) in local \(L^1\). Hence \(W_n\) converges in
measure locally to \(M_I=\max_{i\in I}v_i\). In fact, wherever
at least half of the choice mass lies in \(I\), the largest valuation
in \(I\) differs from \(W_n\) by at most \(\log(6)/\beta_n\).
The logit odds of strictly submaximal products in \(I\) tend to zero.
Thus, almost everywhere, \(\nu_t\) is supported on mixtures of the
maximizing set \(J(t)=\{i\in I:v_i(t)=M_I(t)\}\).
Passing to the limit in the moment and frequency equations yields
\[
 p_i\dot v_i=\int \sigma_i[g_i(\sigma)+\gamma M_I-v_i]\,d\nu_t(\sigma),
 \qquad i\in I .
\]

At almost every time at which two locally Lipschitz valuations
are equal, their derivatives are equal. We claim that when \(J\)
is a proper subset of the three products, \(\dot M_I\le-b<0\)
almost everywhere for a common \(b\). A unique maximizing product
receives its own vertex payoff, so the claim follows from
\(g_i(e_i)\le-a\) and \(M_I\ge0\). For \(J=\{i,j=i+1\}\), write
\(h=\int \sigma_i\,d\nu_t\). The two tied equations yield
\(p_i\dot M_I\le-ah\) and \(p_j\dot M_I\le-a+Bh\).
Use the first inequality when \(h\ge a/(2B)\) and the second
otherwise, recalling \(p_i,p_j\le1\).

If some limiting \(p_k\) vanished at a time, it would vanish on
its entire past since \(e^tp_k(t)\) is nondecreasing. Each product
can enter the support at most once, so on a past half-line \(I\)
would be constant and proper. There \(\dot M_I\le-b\) would
contradict boundedness. Taking complete trajectories through
points where a frequency approaches zero rules out such a
sequence and gives the uniform lower bound for \(\mathbf p\).
All valuations now converge locally uniformly along the extracted
subsequence. Wherever their span (largest minus smallest) is
positive, the minimizing products have zero limiting choice mass
and their derivative is zero. The span therefore decreases at
rate at least \(b\) almost everywhere on its positive set. A
bounded nonnegative absolutely continuous function on the entire
real line with this property vanishes. Indeed, any positive component would
extend to the infinite past and grow at least linearly backwards.
Thus the largest valuation span over compact invariant sets tends
to zero.

To obtain its rate, suppose there were compact invariant sets
with maximum spans \(r_n\) satisfying \(\beta_n r_n\to\infty\).
Start a complete trajectory at a point realizing that span and
put \(w_{i,n}(s)=[v_{i,n}(r_ns)-v_{0,n}(0)]/r_n\).
The frequency bound makes \(w_n\) equi-Lipschitz and bounded on
each compact time interval. Along a subsequence
\(\mathbf p_n(r_ns)\to p^*\) is constant and the common unscaled
valuation converges locally uniformly to a constant \(c_0\ge0\),
since \(r_n\to0\). The choice probabilities are proportional to
\(\exp(\beta_n r_n w_{i,n})\). Their limiting laws \(\nu_s\) are
therefore supported on mixtures of the maximizing indices of
\(w(s)\). The rescaled equations imply
\(p_i^*w_i'=\int \sigma_i(g_i-\lambda c_0)\,d\nu_s\).
The two face inequalities give the same strictly negative bound
on the derivative of the maximum wherever the span is positive,
while the minimum there has derivative zero. The span is bounded
by one for all \(s\) and equals one at zero, a contradiction.
Thus \(u=\beta\Pi\vvec\) is uniformly bounded, giving a positive
lower bound on \(\sigma_i\). In the equation for \(\widehat L\), \(C\) is now
bounded away from zero and the forcing inside the brackets is
bounded. Integration from the infinite past bounds \(\widehat L\).
\end{proof}

\subsubsection{Localization using stationary laws of the fast dynamics}
\label{app:market-high-beta-localization}
Fix \(\delta,\lambda\) in this range and let \(\varepsilon\downarrow0\).
On the original learning clock extract a complete limiting frequency
trajectory \(\mathbf p(t)\) and a time-dependent law \(\nu_t\) of
the centered valuations from any sequence of complete trajectories
in compact invariant sets. For almost every \(t\), \(\nu_t\) is an
invariant probability of~\eqref{eq:market-frozen-gaps} at
\(\mathbf p(t)\). Indeed, for a smooth test function \(\phi(u)\),
integrate \(\varepsilon\,d\phi(u(t))/dt\) against a smooth
compactly supported function of \(t\). Integration by parts gives
a bound of order \(\varepsilon\).
Lemma~\ref{lem:market-high-beta-compact} permits passage to the
limit, giving \(\int D\phi(u)\Pi f\,d\nu_t=0\) almost everywhere.
A countable dense family of tests gives this identity simultaneously
for all tests. Applying it to a test composed with the smooth
frozen flow gives invariance. The limiting frequency equation is
\(\dot{\mathbf p}=\int \sigma(u)\,d\nu_t(u)-\mathbf p\).

At frozen frequencies \((\log S_p)'=\langle f\rangle\), since
\(y_i \sigma_i/p_i=C\) and \(\sum_i g_i=0\). Thus
\((u_i+\log S_p)'=\sigma_i g_i/p_i\). Integration under any compactly
supported frozen invariant law gives three separate restrictions
on its induced choice law \(\nu\). One may use a smooth cutoff equal to
one near the compact support when testing \(u_i+\log S_p\).
\begin{equation}
          \int \sigma_i g_i(\sigma)\,d\nu(\sigma)=0,\qquad i=0,1,2.
 \label{eq:market-frozen-moments}
\end{equation}

\begin{lemma}\label{lem:market-frozen-bounds}
For every sufficiently small \(\delta\ge0\), any choice law satisfying
\eqref{eq:market-frozen-moments} has
\(3/20\le\int \sigma_i\,d\nu\le11/20\) for every product. At \(\delta=0\),
for every fixed positive \(\mathbf p\) with
\(\max_i p_i/\min_i p_i\le4\), uniform choice is globally
asymptotically stable in the interior of~\eqref{eq:market-frozen-gaps}.
\end{lemma}

\begin{proof}
Put \(\xi=\sigma-e,\ A_i=\tfrac34(\xi_i^2-\|\xi\|^2/3)\),
\(F=K\sigma+A\), and \(B=\sum_{i<j}d_i d_j>0\).
Multiplying the normalized reciprocals by \(\prod_j d_j\) gives
\(B g_i=3d_{i+1}d_{i-1}-B\). At \(\delta=0\) this gives \(g=-3F/B\).
To bound the mean share of product \(0\), write \((a,b,c)=\sigma\).
By~\eqref{eq:market-frozen-moments}, any linear combination of the
\(\sigma_i g_i\) has mean zero. We add such terms to \(11/20-a\)
and \(a-3/20\) and clear the common denominator to obtain
\begin{align*}
 U&=B\big[\tfrac{11}{20}-a-\tfrac{17}{4}a g_0-3b g_1-6c g_2\big],\\
 V&=B\big[a-\tfrac{3}{20}-\tfrac{14}{5}a g_0-\tfrac{41}{10}b g_1-\tfrac{19}{10}c g_2\big].
\end{align*}
Let \(M=(a^3,b^3,c^3,a^2b,ab^2,a^2c,ac^2,b^2c,bc^2,abc)\).
Substituting \(d_i=1+(K\sigma)_i\) at \(\delta=0\) and using \(a+b+c=1\) gives
\begin{align*}
 80U &= a(28a-20)^2+b(26b-11)^2+c(29c-11)^2\\
     &\quad +(7,16,37,15,51,15,57,5,11,101)\cdot M,\\
 80V &= a(21a-4)^2+b(24b-13)^2+c(21c-15)^2\\
     &\quad +(10,10,7,9,6,45,36,15,9,159)\cdot M .
\end{align*}
In each remainder the pure cubes have coefficients at least seven, and
the mixed monomials have positive coefficients. Since \(a^3+b^3+c^3\ge1/9\),
both \(U\) and \(V\) are at least \(7/720\) on the closed simplex at \(\delta=0\).
Joint continuity in \((\delta,\sigma)\) and compactness preserve strict
positivity throughout the simplex for all sufficiently small \(\delta\ge0\).
Dividing by \(B>0\) and integrating gives
\[
 0<\int U/B\,d\nu=\tfrac{11}{20}-\int\sigma_0\,d\nu,\qquad
 0<\int V/B\,d\nu=\int\sigma_0\,d\nu-\tfrac{3}{20}.
\]
Cyclically relabeling these inequalities gives the same bounds for each product.

For the stability assertion, use \(y_i=p_i e^{-u_i}/S_p\) and
\(Z=\sum_i p_i/y_i\), so \(\sigma_i=(p_i/y_i)/Z\). This change of
coordinates is a diffeomorphism between the centered valuation
plane and the interior simplex in \(y\). Direct differentiation
gives \(y_i'=-g_i/Z\). At \(\delta=0\), after a positive change
of time the vector field is \(F(\sigma(y))\).
Let \(w_i=1/p_i\), set \(w_i s_i=2(Kw)_i/9\), and multiply the
field by the positive function \(D=Z\prod_i y_i^{s_i}\).
The planar divergence of \(D(y)F(\sigma(y))\), divided by \(DZ\), is
\[
 P_w(\sigma)=\sum_i w_i \sigma_i^2(A_i-\xi_i/2)
                  +\tfrac29\sum_i(Kw)_i \sigma_i F_i .
\]
Indeed, under the homogeneous extension of \(\sigma(y)\),
\(\partial_{y_i}\sigma_j=Zw_i\sigma_i^2(\sigma_j-\mathbf1_{\{i=j\}})\) and
\(\partial_{y_i}\log Z=-Zw_i\sigma_i^2\). The linear and quadratic
parts of \(F_i\) give
\((\sigma-e_i)\cdot\nabla F_i-F_i=A_i-\xi_i/2\).
The planar divergence equals the ambient trace, since the
coordinates of the extended field have zero sum.

Since \(P_w\) is linear in \(w\), we may divide the weights by
\(\min_i w_i\). The frequency-ratio assumption puts the normalized weights
in \([1,4]^3\). Its six nonconstant vertices are cyclic permutations of
\((4,1,1)\) and \((1,4,4)\). To check these two cases, put
\(x=\sigma_0,\ h=\sigma_1-\sigma_2,\ z=3x-1\), so that
\(0\le x\le1\) and \(|h|\le1-x\).
Substituting \(\sigma=(x,(1-x+h)/2,(1-x-h)/2)\) into \(P_w\) gives
\begin{align*}
 -P_{(4,1,1)}
 &=\tfrac{13+18x-15x^2}{96}z^2+\tfrac{3x-5}{144}zh
   +\left(\tfrac{3x^2+2x+1}{16}+\tfrac{h}{48}-\tfrac{h^2}{32}\right)h^2,\\
 -P_{(1,4,4)}
 &=\tfrac{3-2x}{24}z^2-\tfrac{3x-5}{144}zh
   +\left(\tfrac{16+12x-27x^2}{24}-\tfrac{h}{48}-\tfrac{h^2}{8}\right)h^2 .
\end{align*}
The coefficients multiplying \(h^2\) are at least \(1/16-1/48-1/32=1/96\)
and \((25+37x-60x^2)/48\ge1/24\), respectively. The second bound uses
\(|h|\le1-x\) and concavity in \(x\). The coefficients of \(z^2\) are at
least \(13/96\) and \(1/24\), respectively, and \(|3x-5|\le5\). Hence
\begin{align*}
 -288P_{(4,1,1)}&\ge39z^2+3h^2-10|zh|
     =(5|z|-|h|)^2+14z^2+2h^2,\\
 -288P_{(1,4,4)}&\ge12(z^2+h^2)-10|zh|\ge7(z^2+h^2).
\end{align*}
Both are strictly positive whenever \(\sigma\ne e\). Cyclic permutation
gives the sign at the other nonconstant vertices. The two constant vertices
satisfy \(5P_{(1,1,1)}=P_{(4,1,1)}+P_{(1,4,4)}\) and
\(P_{(4,4,4)}=4P_{(1,1,1)}\). Thus \(P_w(\sigma)<0\) at every vertex
for \(\sigma\ne e\), and by linearity throughout the cube.

It remains to control the boundary. In choice coordinates the
frozen field extends to the closed simplex as
\(\sigma_i'=\sigma_i(f_i-\sigma\cdot f)\). Each open edge carries a scalar
autonomous equation, so every recurrent boundary point is an
equilibrium. By recurrence, every invariant boundary law is
supported on these equilibria. At an equilibrium with \(m<3\)
active products, their \(f_i\) have a common value \(c<0\).
The sign follows at a vertex from its own negative payoff and on
a two-product edge from the strictly negative payoff of one of
its active products, as in Lemma~\ref{lem:market-high-beta-compact}.
Thus \(J=\sum_i f_i-3\sigma\cdot f\), the derivative of
\(\log\prod_i \sigma_i\) in the interior, extends continuously to the
boundary and equals \((m-3)c>0\) at its equilibria.

These bounds also give uniform separation from the boundary on
every compact interior invariant set of the frozen system with
\(p_i\in[3/20,11/20]\) and sufficiently small \(\delta\ge0\).
The boundary equilibria over this compact parameter set form a
compact set with \(J\) bounded below there by some \(2a_0>0\).
For some finite \(T\) the average of \(J\) over \([0,T]\) exceeds
\(a_0\) on every boundary trajectory, uniformly in these parameters.
Otherwise a weak limit of increasingly long occupation measures,
along a converging parameter subsequence, would be an invariant
boundary law of mean at most \(a_0\). By continuity the same
averages exceed \(a_0/2\) on a fixed boundary neighborhood.
The product of shares therefore increases by a fixed factor over
any block of length \(T\) starting there. Outside this neighborhood
it has a positive lower bound, and within a block it is at least
its initial value times \(e^{-T\|J\|_\infty}\).
On a compact interior invariant set take a time-\(T\) predecessor
of a minimizer of the product. If it started in the boundary
neighborhood, the product would strictly increase before reaching
its minimum. It must therefore start outside, giving the uniform bound.
For a fixed positive \(\mathbf p\) in the lemma, the same estimates
eventually trap every interior forward trajectory away from the boundary.
Consecutive blocks starting in the boundary neighborhood increase the
product geometrically until a block starts outside. Every block starting
outside ends with product at least the outside minimum times
\(e^{-T\|J\|_\infty}\), and every block starting inside raises the product.
The within-block estimate then gives a positive lower bound at all later times.

At \(\delta=0\) the only interior equilibrium is \(\sigma=e\), since
\(g=0\) requires equal \(d_i\) and hence \(K\sigma=0\).
Indeed at any interior equilibrium of the frozen equation all
\(f_i\) coincide, and \(0=\sum_i g_i=\sum_i (p_i/\sigma_i) f_i\)
forces their common value to vanish. On the centered plane its
linearization in \(u\) is \(-\Pi\operatorname{diag}(1/(3p_i))K/3\).
The first factor restricted to this plane is symmetric positive
definite before multiplication by the minus sign, and \(K\) is
skew-symmetric and invertible there. The linearization therefore
has nonzero imaginary eigenvalues. The equilibrium maps to \(y=\mathbf p\).
In affine coordinates on the \(y\)-simplex centered there, a linear change
puts the linearization of the positively rescaled field in rotation form.
Its angular speed is bounded away from zero on a small punctured disk.
Close a one-turn trajectory by a segment of its starting ray. An outward
return would give positive outward flux across the segment and zero flux
along the trajectory. An equal-radius return would give a closed orbit
with zero flux. Both contradict Green's theorem, since the divergence
is strictly negative away from the equilibrium. Thus each small positive
radius returns strictly inward. Successive radii decrease to zero, since
any positive limit would be a fixed point of the continuous return map.
Turn times are locally bounded, so continuous dependence gives local
asymptotic stability of the flow. The same divergence sign excludes
periodic orbits throughout the interior. Interior trapping and the planar
Poincar\'e--Bendixson theorem now give convergence to \(e\) from every
interior point.
\end{proof}

Returning to complete limiting frequency trajectories, integrating
\(\dot{\mathbf p}=\int \sigma\,d\nu_t-\mathbf p\) from the infinite
past and applying Lemma~\ref{lem:market-frozen-bounds} gives
\(3/20\le p_i(t)\le11/20\). In particular,
\(\max_i p_i(t)/\min_i p_i(t)\le11/3<4\), as required for the
lemma's stability conclusion at \(\delta=0\).
Through each accumulation point of the joint invariant sets as
\(\varepsilon\downarrow0\), Lemma~\ref{lem:market-high-beta-compact}
also gives a complete trajectory in fast time of
\eqref{eq:market-frozen-gaps} with this fixed \(\mathbf p\). Its
closure lies in a compact interior set, initially depending on
\(\lambda\). The uniform boundary estimate in the preceding proof
puts all such frozen trajectories in one compact subset independent
of \(\lambda\). They approach \(u=0\) uniformly as \(\delta\downarrow0\).
Otherwise a further limit would be a bounded complete frozen
trajectory at \(\delta=0\), with balanced \(\mathbf p\), containing
a point away from \(u=0\). Global asymptotic stability implies
uniform attraction on its compact trajectory closure. Applying
this attraction to arbitrarily remote past points gives a contradiction.

Consequently, given any neighborhood of \((u,\mathbf p,\widehat L)=(0,e,0)\),
there exists \(\delta_2>0\) such that for every fixed
\(0<\delta<\delta_2\), every fixed \(\lambda\in(0,1]\), and all
sufficiently small \(\varepsilon>0\) depending on the pair, every
compact invariant set lies in this neighborhood. Indeed, the
preceding bounds put the limiting supremum of \(\|u\|\) below
a function of \(\delta\) alone that tends to zero. Integration of
the complete frequency equation then gives the same smallness for
\(\mathbf p-e\). In the scalar equation for \(\widehat L\) the expression
\(\lambda\log S_p+1-1/(3C)-\gamma\ell(u)\) vanishes at \(u=0\)
uniformly in \(\lambda\). Integration from the infinite past gives
the desired bound for \(\widehat L\). Thus the required market bound can
be chosen independently of the discount factor.

\subsubsection{The rotating orbit and the stochastic limit set}
\label{app:market-high-beta-return}

We now classify the compact internally chain transitive sets inside the
neighborhood obtained above. In the fast equation~\eqref{eq:market-frozen-gaps}
the rescaled level \(\widehat L\) is held fixed and drops out of the
valuation differences. The origin \(u=0\) is an equilibrium for each
historical frequency vector \(\mathbf p\). On the centered plane let
\(A_{\mathbf p}\) be the restriction of
\(\Pi\operatorname{diag}(1/(3p_i))\). This operator is symmetric and
positive definite. The fast linearization is
\(A_{\mathbf p}(\delta I-K/3)\). Since \(K\) is skew-symmetric, the
trace is \(\delta\operatorname{tr} A_{\mathbf p}\). At \(\delta=0\) the
determinant is positive, so the eigenvalues are purely imaginary and
their imaginary parts stay bounded away from zero near \(\mathbf p=e\).
Thus the real parts cross zero with positive derivative as \(\delta\)
increases. At \(\mathbf p=e\) the cubic radial coefficient at that crossing
is \(-2\alpha^2<0\), by Appendix~\ref{app:market-rotating-orbit}. The
coefficient remains negative on a fixed neighborhood of \(e\).

\paragraph{A rotation at fixed historical frequencies.}
For all sufficiently small positive \(\delta\), the frozen origin repels,
and one attracting cycle surrounds it in a fixed small disk. To see the
uniformity in \(\mathbf p\), take the planar Hopf normal form with
\(\mathbf p\) as a parameter, and orient the angle in the direction of
rotation. On a radial section the displacement after one turn, divided
by the starting radius \(r\), has expansion
\[
 a(\mathbf p)\delta-b(\mathbf p)r^2+
 O(\delta^2+\delta r+r^3),\qquad a(\mathbf p),b(\mathbf p)>0.
\]
The coefficients and differentiated remainders are uniform for
\(\mathbf p\) near \(e\). Every positive zero lies between constant
multiples of \(\sqrt\delta\), where the derivative in \(r\) is strictly
negative. Substituting \(r=\sqrt\delta\,s\) and dividing by \(\delta\)
gives a simple positive zero in \(s\) at \(\delta=0\). The implicit
function theorem gives a smooth positive \(s\) in
\((\sqrt\delta,\mathbf p)\). Over a whole turn, parameterized by the
fraction of its period, the frozen cycle and its first derivatives
with respect to \(\mathbf p\) are therefore \(O(\sqrt\delta)\).
Its fast-time period \(T(\mathbf p)\) is bounded above and away from
zero, with bounded first derivatives. The radial return is increasing
and its displacement is positive below the cycle and negative above it.
Consequently every frozen trajectory in a sufficiently small disk,
apart from the origin, approaches this cycle. The disk can be chosen
inside a slightly larger one where angular velocity stays positive and
the outer boundary points inward in normal-form coordinates.

\paragraph{Historical frequencies and the common valuation over a turn.}
Fix such a positive \(\delta\). As the three slow coordinates
\(y=(\mathbf p,\widehat L)\) vary near \((e,0)\), the frozen equilibria
form a normally repelling manifold and the frozen cycles form a normally
attracting manifold. The normal rates on each manifold are bounded away
from zero for this fixed \(\delta\). Along the family of cycles,
variation in the period with \(\mathbf p\) produces at most linear
growth of derivatives in the tangent directions. We can therefore apply
persistence of normally hyperbolic manifolds and their local stable
and unstable fibers \citep[Chapter~4]{HirschPughShub1977}. To apply the
compact-manifold version, embed a slightly larger slow-coordinate
neighborhood in a torus. Smoothly replace the frozen parameter outside
this neighborhood by an interpolation to \(e\) within the range of the
Hopf calculation, and extend the perturbation with a cutoff.
The two frozen families then extend over a compact base.
In the fast coordinates, we choose a disk containing both families in
its interior and embed it in a compact surface without boundary.
A smooth cutoff extends the vector field to this surface while leaving
it unchanged near both families.

To obtain the dependence on \(\varepsilon\), fix \((\delta,\lambda)\).
After substituting \(L=\varepsilon(\widehat L+\lambda\log S_p)\), the
fast system is smooth for signed \(\varepsilon\) near zero. Adjoin a
circle coordinate \(q\) with \(q'=0\) and set
\(\varepsilon=\eta\sin q\). At \(\eta=0\) the product of either frozen
manifold with the circle is \(2\)-normally hyperbolic. Indeed, the
tangent derivatives grow at most linearly in either time direction,
so the exponential normal rates dominate their squares. For fixed
sufficiently small \(\eta>0\), persistence
therefore gives an invariant graph jointly \(C^2\) in the original
manifold coordinates and \(q\). Its slice at \(q=0\) is the frozen
manifold by local uniqueness. Taking \(q=\arcsin(\varepsilon/\eta)\)
and bounding the mixed derivatives shows that each graph differs
from its frozen counterpart by \(O_{\delta,\lambda}(\varepsilon)\)
in \(C^1\) on the original neighborhood.

On the repelling manifold the physical-time drift of the slow
coordinates is
\[
 (e-\mathbf p,-\lambda\widehat L)+O_{C^1}(\varepsilon).
\]
The symmetric equilibrium lies on this manifold because its forward
trajectory stays in the repelling neighborhood at all times.
For fixed \(\lambda>0\) and sufficiently small \(\varepsilon\), the
symmetric part of the displayed drift's derivative is uniformly
negative definite on a convex neighborhood. Distances contract in
forward time there. Comparing a complete trajectory in this
neighborhood with the equilibrium from arbitrarily far in the past
shows that the equilibrium is the only such trajectory on the graph.

On the attracting manifold take a section at a fixed angle. Let
\(\overline\sigma(\mathbf p)\), \(a_0(\mathbf p)\), and \(a_1(\mathbf p)\)
denote the respective fast-time averages over the frozen cycle of
\[
 \sigma,\qquad 3C,\qquad
 3C\big[\lambda\log S_p+1-(3C)^{-1}-\gamma\ell(u)\big].
\]
The return map in the slow coordinates is
\begin{equation}
\begin{split}
 P_\varepsilon(\mathbf p,\widehat L)
 ={}&(\mathbf p,\widehat L)
 +\varepsilon T(\mathbf p)
 \big(\overline\sigma(\mathbf p)-\mathbf p,\,
     -\lambda[a_0(\mathbf p)\widehat L+a_1(\mathbf p)]\big)\\
 &+O_{C^1,\delta,\lambda}(\varepsilon^2).
\end{split}
\label{eq:market-high-beta-return}
\end{equation}
Indeed, writing the slow equation in fast time as \(y'=\varepsilon G\)
gives \(P_\varepsilon(y)=y+\varepsilon Q(\varepsilon,y)\), where
\(Q\) is the integral of \(G\) over one turn. The section is transverse,
so the return time and this integral are jointly \(C^2\) in
\((\varepsilon,y)\). Since \(Q(0,y)\) is the frozen period times
the displayed average drift, bounded mixed derivatives of \(Q\) give
the stated \(C^1\) remainder.
At \(u=0\), \(S_p=\sum_i p_i=1\), \(C=1/3\), and \(\ell(0)=0\), so the
three integrands equal \(e,1,0\) for every \(\mathbf p\).
Thus \(\overline\sigma-e,\ a_0-1,\ a_1\) and their first
\(\mathbf p\)-derivatives are \(O(\sqrt\delta)\), uniformly in
\(\lambda\in(0,1]\). Cyclic symmetry and uniqueness of the frozen
cycle at \(e\) imply \(\overline\sigma(e)=e\).

To see why the full return contracts, take a small convex neighborhood
of \((e,0)\). The upper-left derivative block in
\eqref{eq:market-high-beta-return} has norm at most
\(1-c\varepsilon+O(\varepsilon^2)\) for a \(c>0\). This follows from the
positive lower bound on \(T\) and the small norms of
\(D\overline\sigma\) and
\((\overline\sigma-\mathbf p)\otimes DT\).
The leading frequency displacement is independent of \(\widehat L\), so
the upper-right block is \(O(\varepsilon^2)\).
The lower-left block has norm at most
\(M\varepsilon\lambda+O(\varepsilon^2)\). The lower-right entry is
positive and at most \(1-c\varepsilon\lambda+O(\varepsilon^2)\), reducing
\(c\) if necessary. Use the norm
\(\max\{\|\Delta\mathbf p\|_2,h|\Delta\widehat L|\}\), with \(hM<c/2\).
Both block row sums are strictly below one for sufficiently small
\(\varepsilon\) at fixed \((\delta,\lambda)\). The neighborhood, the
bound on \(\delta\), and \(c,h\) can all be chosen independently of
\(\lambda\). Here it matters that the entire leading level displacement
has the factor \(\lambda\).

The leading displacement \(Q(0,\cdot)\) in~\eqref{eq:market-high-beta-return} has a
nondegenerate zero at
\((e,-a_1(e)/a_0(e))\) in this neighborhood. Apply the implicit function
theorem to \(Q(\varepsilon,y)=0\) to obtain a fixed point for
small \(\varepsilon>0\). Its three multipliers on the section within
the manifold have modulus below one. The fourth transverse multiplier,
in the fast radial direction, also has modulus below one by normal
attraction. The resulting joint periodic orbit is hyperbolic and
locally attracting.

\paragraph{Excluding other long-run behavior.}
Choose the localization neighborhood in Appendix~\ref{app:market-high-beta-localization}
strictly inside the one used for the preceding return estimates,
so every compact invariant set is contained there. For fixed
\(\delta>0\), take disjoint local tubes around the repelling and
attracting manifolds. For some \(\rho>0\) the repelling tube contains
all radii \(r<2\rho\) over the inner neighborhood, uniformly for
small \(\varepsilon\). Every frozen trajectory starting between
radius \(\rho\) and the outer edge of the inner disk enters the
interior of a thinner attracting tube in finite fast time. By continuous
dependence and a finite cover of this compact set of initial conditions
and slow parameters, these entrance times have a common finite upper
bound. The entrances persist for sufficiently small \(\varepsilon>0\).
A trajectory confined to the inner neighborhood that enters this tube
tracks a trajectory on the attracting manifold along its stable fiber.
Taking the tube thin enough keeps the latter trajectory in the larger
return neighborhood. Its successive crossings converge to the fixed
point by contraction.

A compact internally chain transitive set that meets the basin of this
attracting periodic orbit equals the orbit. Indeed, it contains the
orbit by invariance and closedness. A sufficiently small trapping
neighborhood precludes arbitrarily accurate long-time chains from the
orbit to any point of the set outside that neighborhood
\citep[Corollary~5.4]{Benaim1999}.
Any remaining compact internally chain transitive set stays in the
repelling tube. Forward confinement forces its trajectories onto the
repelling manifold, where the only complete trajectory in the
neighborhood is the symmetric equilibrium. Every periodic orbit is
itself a compact internally chain transitive set. This proves uniqueness
and identifies the cycle with the one constructed in
Appendix~\ref{app:market-rotating-orbit}.

The smallness restrictions on \(\delta\) used to localize all compact
invariant sets and to choose these neighborhoods are independent of
\(\lambda=1-\gamma\). Reduce \(\delta_0\) in
Theorem~\ref{thm:instability-cycling} to satisfy them. For each fixed
\(\delta\in(0,\delta_0)\) and \(\gamma<1\) one can now choose a finite
\(\beta_{\mathrm{cyc}}(\delta,\gamma)\ge1/\delta\) so that all the
required bounds on \(\varepsilon=1/\beta\) hold when
\(\beta>\beta_{\mathrm{cyc}}(\delta,\gamma)\).
Proposition~\ref{prop:continuous-approximation} makes the stochastic
limit set almost surely compact and internally chain transitive.
From every admissible initialization, convergence to the equilibrium has
probability zero by Appendix~\ref{app:market-stochastic}.
Hence the set of subsequential limits of \((\vvec_k,\mathbf p_k)\)
is almost surely the entire periodic orbit in part~(ii).

\begin{proof}[Proof of Corollary~\ref{cor:market-robustness}]
Write \(\xi=(P,\pi)\) and denote the original market by \(\xi_0\).
Keep the states, products, and classes fixed. All transition entries
are positive at \(\xi_0\), so we may perturb each row within its simplex
and each expected reward independently. The stochastic conclusions hold
for every joint kernel inducing these primitives and satisfying
Assumption~\ref{ass:reward-moments}.

With a common menu, \(D_i^\beta=\sigma_i\) and
\(G_i^\beta=\sum_x\mu_x^\xi(\sigma)\pi_i(x)+\gamma W_\beta(\mathcal S;\vvec)\).
The normalized stationarity equations make \(\mu^\xi(\sigma)\) smooth in
\((\xi,\sigma)\). Thus the strict comparison of marginal profits at uniform
choice persists, and the joint vector fields converge in \(C^1\) on
compact subsets of the interior as \(\xi\to\xi_0\).

Let \(R\) bound absolute expected rewards across nearby markets.
On any nonempty compact invariant set, let \(M\) be the maximum of
\(\|\vvec\|_\infty\). A coordinate attaining \(M\) in absolute value
has zero derivative there along its complete trajectory, so
\(M\le R+\gamma M\).
On the box \(\|\vvec\|_\infty\le R/(1-\gamma)\), each logit probability
is bounded below by some \(d>0\) at the fixed finite \(\beta\).
At a minimum of \(p_i\) on the set, \(p_i=\sigma_i\ge d\).
The valuation box together with \(p_i\ge d\) for all \(i\) is forward
invariant by~\eqref{eq:joint-mean-field}. The flows therefore converge
uniformly there over bounded forward time intervals.

At \(\xi_0\) the unique steady state is hyperbolic, with two eigenvalues
of real part \(\beta\delta-1>0\) and all others of negative real part.
The implicit function theorem gives a locally unique continuation
\(z_\xi\) that remains linearly unstable. Any additional steady states
along a sequence \(\xi_n\to\xi_0\) would have a subsequence converging
to the original steady state by the common bound, contradicting local
uniqueness. Theorem~\ref{thm:smve-selection}(ii) rules out convergence
to \(z_\xi\). As in Appendix~\ref{app:market-stochastic}, convergence
of choice probabilities implies convergence of historical frequencies.
Constant frequencies on a complete limit trajectory fix the choice
probabilities and hence all valuation differences.
The common level then solves a scalar affine equation with slope
\(-(1-\gamma)\), whose only bounded complete solution is constant.
Thus convergence of any of the three sequences would imply convergence
to \(z_\xi\), proving part~(i).

By the \hyperref[app:market-rotating-multipliers]{multiplier calculation
in Appendix~\ref*{app:market-rotating-orbit}}, for every \(\beta>1/\delta\)
the derivative of the return map at the original cycle's fixed point on
a transverse section has spectral radius below one. Its operator norm
is thus below one in a suitable norm. The return maps vary smoothly,
so on a small closed ball in the section they are uniform contractions
into its interior for all nearby markets. Their fixed points give
hyperbolically attracting periodic orbits \(\Gamma_\xi\).
Lemma~\ref{lem:positive-attractor-capture} proves part~(ii).
At the initial phase in Appendix~\ref{app:market-rotating-orbit},
\(u=(2r,-r,-r)+O(r^2)\), so product \(0\) leads strictly.
Cyclic permutation gives each rival a strict lead in turn.
These three comparisons persist by continuity of the orbit.

Now suppose \(\beta>\beta_{\mathrm{cyc}}(\delta,\gamma)\).
We first show that each of the two original invariant sets has a fixed
neighborhood in which its continuation is the only nonempty compact
invariant set for all nearby markets. For the cycle, take a thin tube
in which the angular coordinate along the original orbit increases at
a rate bounded away from zero and all section crossings lie in the
contraction ball. These properties persist by continuity. A complete
trajectory confined to the tube crosses the section arbitrarily far in
the past. Iterating the contraction from those crossings puts every
crossing at the fixed point.

For the steady state, failure of this claim would give markets
\(\xi_n\to\xi_0\) and nonconstant complete trajectories \(x_n\)
with \(a_n:=\sup_{t\in\mathbb R}\|x_n(t)-z_{\xi_n}\|\to0\).
Shift time so that \(y_n=(x_n-z_{\xi_n})/a_n\) satisfies
\(\|y_n(0)\|\ge1/2\). Using independent frequency coordinates,
\(C^1\) convergence gives \(\dot y_n=Ay_n+o(1)\) uniformly in time,
where \(A\) is the original joint linearization. Along a subsequence
\(y_n(0)\to y\ne0\), so \(y_n(t)\to e^{tA}y\) on every bounded time
interval. This gives a nonzero solution bounded on the entire real
line, contradicting hyperbolicity.

Finally, suppose there were other nonempty compact internally chain
transitive sets \(K_n\) for markets \(\xi_n\to\xi_0\). By compactness
of the common box, pass to a subsequence converging in Hausdorff distance
to a nonempty compact set \(K\). Writing \(\Phi^\xi_t\) for the flow,
we obtain \(\Phi^{\xi_0}_t(K)=K\) for every \(t\ge0\) by passing to the
limit in \(\Phi^{\xi_n}_t(K_n)=K_n\).

The set \(K\) is also internally chain transitive. Given \(x,y\in K\)
and a minimum duration \(T>0\), join approximating points in \(K_n\)
by chains in \(K_n\) with jumps at most \(1/n\) and durations at least
\(T\). Split the flow segments into lengths in \([T,2T]\) without
adding any positive jumps. Move each node to a nearest point of \(K\),
using \(x,y\) at the ends. Uniform convergence of the flows and uniform
continuity of the limiting flow over \([T,2T]\) make the largest jump
of the resulting chain tend to zero, regardless of the number of
segments. Invariance keeps every segment in \(K\).

By the classification just proved for the original market, \(K\) is
either \(\{z_{\xi_0}\}\) or \(\Gamma_{\xi_0}\). Hence \(K_n\) eventually
lies in one of the two neighborhoods above and must equal the corresponding
continuation, a contradiction. Every periodic orbit is itself internally
chain transitive, so \(\Gamma_\xi\) is the only nonconstant periodic
orbit. Proposition~\ref{prop:continuous-approximation} leaves just the
steady state and the orbit as possible stochastic limit sets. Part~(i)
excludes the former almost surely, proving part~(iii).
\end{proof}

\paragraph{Phase on the harmonic learning clock.}
Return to the market of Theorem~\ref{thm:instability-cycling}. Let
\(\Gamma\) be a hyperbolically attracting periodic orbit, parameterized
by learning time with period \(T\). Along the entire
branch in part~(ii), the \hyperref[app:market-rotating-multipliers]{multiplier
calculation in Appendix~\ref*{app:market-rotating-orbit}} gives a simple
phase multiplier and four transverse multipliers of modulus below one. On the event
that the recursion approaches \(\Gamma\), there is almost surely a
random phase \(\Xi\), defined modulo \(T\), such that
\[
  \big\|(\vvec_k,\mathbf p_k)-\Gamma(\tau_k+\Xi)\big\|\longrightarrow0 .
\]
Here \(\tau_k\) is the harmonic clock in~\eqref{eq:learning-clock}.
For the orbit in Theorem~\ref{thm:instability-cycling}, this event
has positive probability at every finite \(\beta>1/\delta\) and
probability one at every finite \(\beta>\beta_{\mathrm{cyc}}(\delta,\gamma)\).
To prove the phase assertion, use moment coordinates
\(U=(\mathbf m,\mathbf p)\), with
\(m_i=p_i v(i)\), and write \(\Gamma_m(t)\) for the image of
\(\Gamma(t)\) in these coordinates. A smooth hyperbolically attracting
cycle has a \(C^2\) phase map \(\Theta\) on an open tube in its basin,
taking values in \(\mathbb R/T\mathbb Z\). It satisfies
\(\Theta(\Gamma_m(t))=t\bmod T\) and \(D\Theta\,\bar h=1\) there
\citep[Theorem~1 and Proposition~1]{EngelKuehn2021}. On a compact
tube inside this one, the Poisson-corrected recursion
\eqref{eq:poisson-corrected-update} gives
\[
 \widehat U_{k+1}-\widehat U_k
 =\eta_k[\bar h(\widehat U_k)+\xi_{k+1}+O(\eta_k)],
 \qquad \widehat U_k-U_k=O(\eta_k).
\]
The market rewards are bounded, so the one-step remainder is
\(O(\eta_k^2)\) and the conditionally centered innovations
\(\xi_{k+1}\) are uniformly bounded on the tube.
On the event of approaching \(\Gamma\), the original and corrected
iterates eventually remain in the tube. Taylor expansion of each short
phase increment in a real lift gives
\[
 \Theta(\widehat U_{k+1})-\Theta(\widehat U_k)
 =\eta_k+\eta_k D\Theta(\widehat U_k)\xi_{k+1}+O(\eta_k^2)
 \pmod T .
\]
For the martingale term, multiply its predictable coefficient by the
indicator that \(U_k,\widehat U_k\) belong to the compact tube. The
resulting series converges almost surely since \(\sum_k\eta_k^2<\infty\).
On the event in question its increments eventually agree with the original
ones, and the remainders are absolutely summable. Hence
\(\Theta(\widehat U_k)-\tau_k\) converges modulo \(T\) to a random
phase \(\Xi\) on this event. Distance to the orbit tends to zero and the
continuous map \(U\mapsto\Gamma_m(\Theta(U))\) is the identity on the
orbit. Thus \(\widehat U_k-\Gamma_m(\tau_k+\Xi)\to0\) there.
The correction tends to zero and the map \(v(i)=m_i/p_i\) is smooth on
the tube, giving the same tracking in \((\vvec_k,\mathbf p_k)\).

\subsubsection{Regret on the market cycle}
\label{app:regret-cycling}

\begin{proof}[Proof of Corollary~\ref{cor:regret-cycling}]
Fix \(\gamma<1\), put \(\varepsilon=1/\beta\), and take \(\delta>0\)
sufficiently small for Theorem~\ref{thm:instability-cycling}.
Write \(\langle f\rangle\) for the mean of an observable over a full
period of its rotating orbit, in learning time. We first compute the
gains over a period and then pass to averages over calendar dates.

\emph{Gains over a period.}
Write \(e=\mathbf1/3\), \(z=\sigma-e\), \((Sz)_i=z_{i-1}\), and
\((Kz)_i=(z_{i+1}-z_{i-1})/2\), with indices modulo three.
The refresh probabilities satisfy \(2h=\mathbf1-3\delta z+Kz\).
Expanding the stationary rewards in~\eqref{eq:cycling-market-payoffs}
at \(e\) gives \(g=3\delta z-Kz+O(\|z\|^2)\), uniformly for small \(\delta\).
On the zero-sum plane \(S=-I/2-K\), \(K^\top=-K\), and
\(K^\top K=3I/4\). The sum of the three successor gains therefore satisfies
\[
 \sum_i \sigma_i(g_{i+1}-g_i)
 =[(S-I)z]^\top g
 =\left(\frac34-\frac92\delta\right)\|z\|^2+O(\|z\|^3),
\]
where \(\|\cdot\|\) is the Euclidean norm.

Appendix~\ref{app:market-rotating-orbit} constructs the orbit from
a section of radius \(r>0\), with
\(\delta-\varepsilon=r^2c(r,\varepsilon,1-\gamma)\) and \(c\) bounded
above and away from zero. The time \(T\) to advance one third of a turn
on the fast clock stays bounded. Throughout this turn \(\|z\|/r\) is
bounded above and away from zero. Indeed, the centered gap vanishes at
\(r=0\), and its derivative in the section radius at
\(r=\delta=\varepsilon=0\) is a nonzero rotating vector at each fast time.
Smooth dependence on this bounded time interval gives both bounds at
nearby parameters. The derivative of the logit map from the rescaled
centered gaps to \(z\) is invertible on the zero-sum plane at zero.
Cyclic relabeling gives the same bounds on the other two thirds.
Thus for \(0<\varepsilon\le\delta/2\), \(\|z\|\) lies between positive
constant multiples of \(\sqrt\delta\) all around the orbit. Reducing
the upper bound on \(\delta\) if necessary, the sum of the three gains
is at least \(a\delta\) throughout, for some \(a>0\) independent of
\(\varepsilon\). A shift by one third of the period permutes the
three functions \(F_i(\sigma)=\sigma_i[g_{i+1}(\sigma)-g_i(\sigma)]\).
Their period means are equal, so each satisfies
\(\langle F_i\rangle\ge a\delta/3\).
The same symmetry gives equal means for the three \(g_j\), and
\(\sum_jg_j=0\) pointwise implies \(\langle g_j\rangle=0\).

To compute Alice's own mean profit put \(R(\sigma)=\sum_i\sigma_i g_i(\sigma)\).
By Lemma~\ref{lem:market-high-beta-compact}, the centered gaps \(u\) and
the level \(\widehat L\) are bounded on the orbit at fixed \((\delta,\gamma)\)
for sufficiently small \(\varepsilon\). Since
\(L=\varepsilon[\widehat L+(1-\gamma)\log S_p]\) and
\(|\log S_p|\le\|u\|_\infty\), the reconstruction
\(\vvec=\varepsilon u+L\mathbf1/(1-\gamma)\) gives
\(\|\vvec\|_\infty=O_{\delta,\gamma}(\varepsilon)\).
The centered continuation \(W_\beta(\mathcal S;\vvec)\) lies between the
smallest and largest valuations. By~\eqref{eq:joint-mean-field}
and~\eqref{eq:common-menu-dynamic-payoff}, the moment \(m_i=p_i v(i)\)
satisfies \(\dot m_i=\sigma_i[g_i+\gamma W_\beta(\mathcal S;\vvec)]-m_i\).
Summing and averaging over a period gives
\[
 \langle R\rangle
 =\big\langle \textstyle\sum_i p_i v(i)-\gamma W_\beta(\mathcal S;\vvec)\big\rangle
 =O_{\delta,\gamma}(\varepsilon).
\]

\emph{Averages over calendar dates.}
Fix a finite \(\beta>\beta_{\mathrm{cyc}}(\delta,\gamma)\) large enough for
the preceding estimates. For a test \(A(x,i)\) of the market and product
offered, write \(f_\sigma(x)=\sum_i\sigma_i A(x,i)\) and
\(\bar A(\sigma)=\sum_x\mu_x(\sigma)f_\sigma(x)\).
Let \(\sigma_k=\sigma^\beta(\vvec_k)\). We claim that almost surely
\[
 \frac1N\sum_{k<N}\big[A(x_k,s_k)-\bar A(\sigma_k)\big]\longrightarrow0.
\]
To see this, set \(b_\sigma(x)=[f_\sigma(x)-\bar A(\sigma)]/h_x(\sigma)\).
By~\eqref{eq:cycling-market-payoffs}, \(\sum_x b_\sigma(x)=0\).
A fresh draw is uniform, so the state kernel satisfies
\((I-P_\sigma)b_\sigma=f_\sigma-\bar A(\sigma)\).
The \(h_x\) are bounded away from zero on the simplex, hence \(b_\sigma\)
is bounded and Lipschitz in \(\sigma\). Conditional on the history through
\(x_k\) before choice, both \(A(x_k,s_k)-f_{\sigma_k}(x_k)\) and
\(b_{\sigma_k}(x_{k+1})-(P_{\sigma_k}b_{\sigma_k})(x_k)\) have mean zero.
Their averages vanish by the bounded martingale difference strong law.
After subtracting these terms, the remaining sum telescopes up to an
error bounded by \(2\sup_\sigma\|b_\sigma\|_\infty+
\operatorname{Lip}(b)\sum_{k<N-1}\|\sigma_{k+1}-\sigma_k\|\).
The phase argument immediately above gives
\(\sigma_k-\sigma_\Gamma(\tau_k+\Xi)\to0\) almost surely for the choice
vector on the orbit and a random phase \(\Xi\). In particular,
\(\|\sigma_{k+1}-\sigma_k\|\to0\) since \(\tau_{k+1}-\tau_k\to0\).
The error is therefore \(o(N)\), proving the claim.

Set \(t_k=\tau_k+\Xi\) and \(f(t)=\bar A(\sigma_\Gamma(t))\).
Phase tracking permits replacing \(\bar A(\sigma_k)\) by \(f(t_k)\)
with vanishing average error. To average \(f\) on the calendar clock, let
\[
 B(t)=\int_0^\infty e^{-s}f(t-s)\,ds .
\]
This periodic function satisfies \(B'=f-B\) and
\(\langle B\rangle=\langle f\rangle\). Since \(B\) lies between the
extrema of \(f\), \(\|B-\langle f\rangle\|_\infty\le
T_\beta(\max f-\min f)\), where \(T_\beta=3\varepsilon T\) is the
period in learning time. By~\eqref{eq:learning-clock},
\(t_{k+1}-t_k=1/(\chi+k+1)\). Taylor's formula gives
\[
 (\chi+k+1)B(t_{k+1})-(\chi+k)B(t_k)
 = f(t_k)+O_\beta\big((\chi+k+1)^{-1}\big).
\]
Here \(f\) is smooth and periodic at each fixed \(\beta\), so the error
is uniform in phase. Summing and dividing by \(N\) yields
\(N^{-1}\sum_{k<N}f(t_k)=B(t_N)+o(1)\). Thus every limiting calendar
average differs from \(\langle f\rangle\) by at most
\(T_\beta(\max f-\min f)\).

For a fixed \(j\), apply this estimate to the three tests of \((x,i)\)
given by \(\bar\pi_j(x)\), \(\bar\pi_i(x)\), and
\(\mathbf1\{i=j\}[\bar\pi_{j+1}(x)-\bar\pi_j(x)]\).
Their stationary means are respectively \(g_j\), \(R\), and \(F_j\).
All three tests are bounded independently of \(\beta\), and
\(T_\beta=O(\varepsilon)\). Every limit point of a fixed product's
average reward or of Alice's own average reward therefore lies in
\([-C_1\varepsilon,C_1\varepsilon]\). Each successor gain has limit inferior at
least \(a\delta/3-C_2\varepsilon\). External regret is the positive part
of the best fixed product's average reward less Alice's average reward.
Taking \(\bar\beta\) large enough that \(C_2/\bar\beta\le a\delta/6\)
gives the assertions, for example with \(c=a\delta/6\). There are
only finitely many tests, so these bounds hold simultaneously almost
surely from every admissible initialization.
\end{proof}

\subsection{Minimum numbers of classes and states}
\label{app:market-minimality}

\begin{proposition}[Existence of a locally stable SMVE]
\label{prop:stable-smve-minimality}
Under Assumptions~\ref{ass:reward-moments} and~\ref{ass:communication},
fix a finite sensitivity \(\beta\ge0\). With at most two similarity
classes, there is at least one locally asymptotically stable SMVE
under the joint harmonic dynamics for every \(\gamma\in[0,1)\).
At \(\gamma=0\) the same conclusion holds with at most two objective
states and any number of classes. In either case, if all \(m\) SMVE
are regular, exactly \((m+1)/2\) are locally attracting and each of
the remaining \((m-1)/2\) has one unstable direction.
\end{proposition}

\begin{proof}
Theorem~\ref{thm:equilibrium-structure}(i) gives finitely many SMVE at
the given sensitivity. In each case a scalar equation orders the equilibria.

\paragraph{At most two classes.}
With one class the valuation drift is affine with slope \(-(1-\gamma)\),
so the unique SMVE is locally exponentially stable. With two classes,
put \(d=v(1)-v(2)\), \(\ell=v(2)\), and \(g_i(d)=G_i^\beta((d,0))\).
A common shift of \(\ell\) in valuations adds \(\gamma\ell\) to each
assessment. In \((d,\ell)\) coordinates the normalized drifts are
therefore \(f(d)=g_1(d)-g_2(d)-d\) and \(g_2(d)-(1-\gamma)\ell\).
Each zero of \(f\) gives exactly one SMVE, with
\(\ell=g_2(d)/(1-\gamma)\) and \(\mathbf p=D^\beta((d,0))\).
Since continuation values range over an interval of length at most
\(|d|\), we have
\(\lvert g_1(d)-g_2(d)\rvert\le\overline r-\underline r+\gamma|d|\).
Thus \(f\) is positive for all sufficiently negative \(d\) and negative
for all sufficiently positive \(d\). At any root \(d^*\), the triangular
normalized system and \eqref{eq:equilibrium-jacobian} give joint
eigenvalues \(f'(d^*),-(1-\gamma),-1\).

If \(f'(d^*)=0\), the zero eigenvalue is simple and its center direction
has nonzero \(d\)-coordinate. Parameterize a local center manifold by
\(d\), write its valuations as \(V(d)\), and put \(k_i=D_i^\beta(V(d))/p_i\)
on this manifold. Subtracting the two valuation equations after dividing
each by its adjustment rate gives
\[
f(d)=\left(\frac{V_1'(d)}{k_1}-\frac{V_2'(d)}{k_2}\right)\dot d.
\]
The coefficient tends to one at \(d^*\), since \(k_1,k_2\to1\) and
\(V_1(d)-V_2(d)=d\). The center flow thus has the sign of \(f\).

\paragraph{At most two states at zero discount.}
With one state, each class has a fixed mean payoff, so the unique SMVE
has only eigenvalues \(-1\). With two states, let
\(Z_x=\sum_{j\in\mathcal S(x)}e^{\beta v(j)}\) and \(\mu=\mu^\beta(\vvec)\).
For a class available in both states, its own logit weight cancels from
the conditional probability that an observation comes from state \(1\),
giving
\[
a(\vvec)=\frac{\mu_1/Z_1}{\mu_1/Z_1+\mu_2/Z_2}\in(0,1).
\]
Classes available in only one state have fixed mean payoffs. Hence
\(G^\beta(\vvec)=c+b\,a(\vvec)\) for fixed vectors \(c,b\). If \(b=0\),
the unique equilibrium is again a sink. Otherwise the SMVE correspond
one-to-one to the zeros of \(f(z)=a(c+bz)-z\), with \(f(0)>0>f(1)\).
At a root \(z^*\), the normalized Jacobian is
\(-I+b\,\mathrm Da(c+bz^*)\), so the joint eigenvalues are \(f'(z^*)\)
and copies of \(-1\).

If \(f'(z^*)=0\), the zero eigenvalue is simple and the valuation
component of its center direction is proportional to \(b\). Choose
\(j\) with \(b_j\ne0\) and parameterize a local center manifold by
\(z=(v(j)-c_j)/b_j\). Write its valuations as \(V(z)\), so
\(V'(z^*)=b\), and put \(k_s=D_s^\beta(V(z))/p_s\). The \(j\)th
valuation equation gives \(a(V(z))=z+\dot z/k_j\). Substituting
this identity in each valuation equation yields
\[
V_s(z)-c_s-b_sz
=\left(\frac{b_s}{k_j}-\frac{V_s'(z)}{k_s}\right)\dot z
=o(1)\dot z \qquad (z\to z^*),
\]
since every \(k_s\) tends to one. Smoothness of \(a\) then gives
\(f(z)=(1/k_j+o(1))\dot z\), so the center flow again has the sign of \(f\).

\paragraph{Stability and the number of attracting equilibria.}
In both reductions the endpoint signs and finiteness of the root set
guarantee a downward crossing, where \(f\) is positive just to the left
and negative just to the right. A simple downward crossing is a sink.
At a singular downward crossing, the center flow points toward equilibrium on both
sides and all transverse eigenvalues are negative, giving local
asymptotic stability by the center-manifold stability principle.
If every SMVE is regular, the eigenvalue formulas imply that every root
is simple. Ordered from left to right, the crossings alternate in
direction, beginning and ending with a downward crossing. Of the \(m\)
equilibria, exactly \((m+1)/2\) are therefore sinks. Each of the
\((m-1)/2\) upward crossings has one positive eigenvalue.
\end{proof}

By Theorem~\ref{thm:smve-selection}(i), from every admissible
prior the discrete recursion converges to each such locally stable
equilibrium with positive probability.
Thus the three-product market attains both lower bounds for an example
with a unique unstable SMVE throughout the discount range.

\subsection{Convergence with two states and varying menus}
\label{app:two-state-two-class-convergence}

\begin{proof}[Proof of Proposition~\ref{prop:two-state-two-class-convergence}(i)]
Fix \(\gamma<1\), put \(\alpha=1-\gamma\), and fix a finite \(\beta\ge0\).
It suffices to show that every nonempty compact internally chain transitive
set \(K\) of the joint dynamics in the interior frequency domain is a
single equilibrium. Indeed, any centered valuation cube containing the
initial valuations and \([-M,M]^{\mathcal S}\), with
\(M=\max_{x,a}|\pi_a(x)|/\alpha\), is forward invariant. On this cube
each stationary class frequency has a positive minimum, so the frequency
equation keeps historical frequencies bounded away from zero. Every
joint trajectory therefore has such a limit set. The same holds almost
surely for discrete learning by Proposition~\ref{prop:continuous-approximation}
and Lemma~\ref{lem:harmonic-stability}.

If all menus are singletons or \(\beta=0\), the class observation laws
are fixed and \(G^\beta\) is a sup-norm contraction of modulus \(\gamma\).
On \(K\) the maximum valuation error from its fixed point decays at rate
at least \(\alpha\min_{K,i}D_i^\beta/p_i>0\). Boundedness along complete
past trajectories fixes the valuations, and then the frequencies, at
their unique equilibrium values. This equilibrium is a sink by the
contraction bound and \eqref{eq:equilibrium-jacobian}.
If both classes are always available,
part~(ii) applies. It remains to consider \(\beta>0\) with both classes
available in state \(x\) and only class \(0\) available in state \(x'\).

\paragraph{The stationary frequency of class \(1\).}
Let \(a_i=P(x'\mid x,i)\) and \(b=P(x\mid x',0)>0\), using the fixed
within-class choice rule. Write \(d=v_1-v_0\) and
\(\sigma=(1+e^{-\beta d})^{-1}\) for the probability of choosing class
\(1\) in \(x\). Flow balance between the states gives its stationary
frequency
\[
 q=D(d)=\frac{b\sigma}{b+(1-\sigma)a_0+\sigma a_1}
       =\frac{b e^{\beta d}}{b+a_0+(b+a_1)e^{\beta d}} .
\]
Thus \(D'(d)>0\) and \(q\) determines the gap \(d=\ell(q)\), where
\(\ell=D^{-1}\) on \(J=(0,b/(b+a_1))\). The historical frequency \(p\)
of class \(1\) satisfies \(\dot p=q-p\). Along each complete trajectory
in \(K\), \(p(t)=\int_{-\infty}^t e^{u-t}q(u)\,\mathrm du\). Hence both
\(p\) and \(q\) lie in the compact interval \([\min_K q,\max_K q]\subset J\).

\paragraph{Point convergence.}
We use the frequency equations of Appendix~\ref{app:two-class-common-menu-extensions}
with \(q\) as the current stationary frequency. Choose \(e\) on \(J\)
with \(e'=\ell\), so \(e''>0\), and put
\(D_e(s,t)=e(s)-e(t)-\ell(t)(s-t)\). Let \(F_i=G_i^\beta(\vvec)-v_i\)
be the prediction error for class \(i\) and \(F=(1-q)F_0+qF_1\) their
current weighted mean. Define
\[
 w=v_0+qd-e(q),\qquad h(q)=F_1-F_0,\qquad \Psi(q)=F+\alpha w .
\]
A common shift of \(c\) in valuations subtracts \(\alpha c\) from both
errors and adds \(c\) to \(w\). Thus \(h\) and \(\Psi\) depend only on
the gap and are smooth functions of \(q\). The zeros of \(h\) correspond
one-to-one to SMVE by Appendix~\ref{app:market-minimality} and are
finite by Theorem~\ref{thm:equilibrium-structure}(i).

Write \(\bar v=v_0+pd\) and \(y=\alpha[\bar v-e(p)]\). The two valuation
equations give
\[
 \dot{\bar v}=F+(q-p)d,\qquad
 p(1-p)\dot d=q(1-q)h(q)+(q-p)F .
\]
Since \(w=y/\alpha+D_e(p,q)\) and
\((q-p)(\ell(q)-\ell(p))=D_e(q,p)+D_e(p,q)\), these identities give
exactly \eqref{eq:common-menu-entropy-barrier} with current frequency
\(q\). The trapping argument following that equation applies on the
compact frequency interval above and forces \(p\) to be constant on
\(K\). Then \(q=p\), \(h(p)=0\), and
\(\dot y=\alpha[\Psi(p)-y]\). Bounded completeness fixes \(y=\Psi(p)\),
so the gap, the valuation levels, and the historical frequency are all
fixed. This proves point convergence at every finite sensitivity.

\paragraph{Which equilibria learning selects.}
Write \(f_\beta(d)=F_1-F_0\). At \(\beta>0\), put \(z=\beta d\) and
evaluate the two class observation laws at scores \(z,0\) and unit
sensitivity. Let \(R(z)\) be the difference in their conditional mean
current rewards and \(C(z)\) the difference in their conditional means
of the next menu's centered continuation \(W_1\). These laws are the
same as at scores \(d,0\) and sensitivity \(\beta\), while the
continuation scales by \(1/\beta\). Hence
\[
 \beta f_\beta(d)=\beta R(z)-H(z),\qquad H(z)=z-\gamma C(z).
\]
Both \(R\) and \(H\) are analytic and definable
(Appendix~\ref{app:equilibrium-structure}). Every continuation lies
between \(\min(0,z)\) and \(\max(0,z)\), so \(|C(z)|\le |z|\).
Thus \(H\) vanishes only at zero and \(H'(0)\ge\alpha>0\). A multiple
root at \(z\ne0\) requires \(R(z)\ne0\) and \(\beta\) to be a critical
value of \(H/R\). There are finitely many such values because the
definable critical set is a finite union of points and intervals and
\(H/R\) is constant on each critical interval. At zero, a multiple
root requires \(\beta R'(0)=H'(0)>0\), which adds at most one
sensitivity for the fixed \(\gamma\).

At all other positive sensitivities the joint eigenvalues at a root
\(d^*\) are \(f_\beta'(d^*),-\alpha,-1\)
(Appendix~\ref{app:market-minimality}). Each SMVE is therefore a sink
or has an unstable direction. Theorem~\ref{thm:smve-selection}
excludes convergence to the latter and gives each locally asymptotically
stable SMVE positive probability at every finite sensitivity.
\end{proof}

\subsection{Convergence when both classes are available in every state}
\label{app:two-class-common-menu-extensions}

\begin{proof}[Proof of Proposition~\ref{prop:two-state-two-class-convergence}(ii)]
Fix \(\gamma\in[0,1)\) and put \(\alpha=1-\gamma\). Let \(P_i\) and
\(r_i\) be the transition matrix and the vector of mean rewards under
class \(i\in\{0,1\}\), using its fixed within-class choice rule. When
class \(1\) is chosen with probability \(\sigma\) in every state, the
transition matrix is \(P_\sigma=(1-\sigma)P_0+\sigma P_1\).
Communication gives a unique invariant law \(\mu(\sigma)\) for
\(0<\sigma<1\). Since class choice is independent of the current
state, the conditional mean reward of class \(i\) is
\(R_i(\sigma)=\sum_x\mu_x(\sigma)r_i(x)\). Write \(B=R_1-R_0\).
The balance and normalization equations give rational functions
\(R_i\) by Cramer's rule, since \(P_\sigma\) is affine in \(\sigma\).
They are analytic on \((0,1)\), and boundedness makes any endpoint
singularities removable.

By the compactness and fixed-policy arguments at the start of
Appendix~\ref{app:two-state-two-class-convergence}, it suffices to
consider \(\beta>0\) and show that every nonempty compact internally
chain transitive set \(K\) in the interior frequency domain is a single
equilibrium. Each point of \(K\) lies on a bounded complete trajectory
in \(K\). Let \(p\) denote the historical frequency of class \(1\), so
\(\dot p=\sigma-p\).

\paragraph{Current choices and historical frequencies.}
The current choice probability \(\sigma\) determines the valuation gap
\(d=v_1-v_0=\ell(\sigma)\), where
\(\ell(s)=\beta^{-1}\log[s/(1-s)]\). The two classes have the same
continuation value, so the difference in their prediction errors is
\(h_\beta(\sigma)=B(\sigma)-\ell(\sigma)\). Its zeros correspond
one-to-one to SMVE by Appendix~\ref{app:market-minimality}, so
Theorem~\ref{thm:equilibrium-structure}(i) gives finitely many at this sensitivity.

Let \(U(s)=(1-s)R_0(s)+sR_1(s)\) be the stationary mean reward and write
\[
 e(s)=\frac{\log 2+s\log s+(1-s)\log(1-s)}{\beta},\qquad
 D_e(s,t)=e(s)-e(t)-\ell(t)(s-t).
\]
Since \(e'=\ell\) and \(e\) is strictly convex, \(D_e(s,t)\ge0\),
with equality exactly when \(s=t\). Set \(\Psi=U-e\),
\(\bar v=(1-p)v_0+pv_1\), and \(y=\alpha[\bar v-e(p)]\). The common
continuation satisfies \(W_\beta=v_0+\sigma d-e(\sigma)
=y/\alpha+D_e(p,\sigma)\). The joint equations become
\begin{equation}
\begin{aligned}
 \dot p&=\sigma-p,\\
 \dot y&=\alpha\big[\Psi(\sigma)-y+D_e(\sigma,p)+\gamma D_e(p,\sigma)\big],\\
 p(1-p)\dot d&=\sigma(1-\sigma)h_\beta(\sigma)
   +(\sigma-p)\big[\Psi(\sigma)-y-\alpha D_e(p,\sigma)\big].
\end{aligned}
\label{eq:common-menu-entropy-barrier}
\end{equation}
Indeed, differentiating the historical average gives
\(\dot{\bar v}=U(\sigma)+\gamma W_\beta-\bar v\). The last identity
follows by writing the two valuation drifts in terms of the difference
\(h_\beta(\sigma)\) in their prediction errors and the current
choice-weighted mean of those errors, \(\Psi(\sigma)-\alpha W_\beta\).

\paragraph{A lower bound on the historical range.}
For this and the next step we need only the system
\eqref{eq:common-menu-entropy-barrier}, with \(e'=\ell\), \(\ell'>0\),
\(\Psi\) locally Lipschitz, and \(h_\beta\) having only isolated zeros
on the frequency interval.
Let \(I=[\min_K\sigma,\max_K\sigma]\) and
\(H=[P,Q]=[\min_K p,\max_K p]\). At either extremum of \(p\) on \(K\),
\(\dot p=0\) along a complete trajectory, so \(\sigma=p\) and
\(H\subseteq I\). If \(P=Q\), then \(\sigma=p=P\) throughout \(K\).
The gap is constant, and \eqref{eq:common-menu-entropy-barrier} gives
\(h_\beta(P)=0\) and \(\dot y=\alpha[\Psi(P)-y]\).
Bounded completeness forces \(y=\Psi(P)\). Since \(p,d,y\) determine
both valuations, \(K\) is the corresponding joint steady state.

Suppose \(P<Q\), and put \(m=\min_H\Psi\). We claim that
\[
 y\ge m \qquad\text{at every point of \(K\) with \(\sigma\in H\).}
\]
Integrating the \(y\)-equation along a bounded complete past and using
\(D_e\ge0\) gives \(y\ge c_0:=\min_I\Psi\) on \(K\).
For \(c_0\le c\le m\), let \(J_c\) be the component of
\(\{s\in I:\Psi(s)\ge c\}\) containing \(H\), and let
\(K_c=K\cap\{\sigma\in J_c\}\). The intervals \(J_c\) are closed and
shrink as \(c\) increases. We raise \(c\) while maintaining \(y\ge c\)
on \(K_c\).

Fix a level \(c<m\) for which this bound holds. If \(y=c\) at a
point of \(K_c\), then \(\dot y>0\) there. Indeed, when \(\sigma=p\)
we have \(\Psi(\sigma)\ge m>c\), and when \(\sigma\ne p\) we have
\(D_e(\sigma,p)>0\) and \(\Psi(\sigma)\ge c\). Immediately before
equality, the trajectory therefore has \(y<c\) and \(\sigma\notin J_c\).
Consider a return to \(J_c\) from below. The left endpoint \(a\) it
crosses satisfies \(a<P\) and \(\Psi(a)=c\), since \(\Psi>c\) on \(H\).
During the preceding excursion below \(a\), \(\dot p\le a-P<0\).
The excursion began at a finite time because \(p\in[P,Q]\).
At departure and return \(\sigma=a\), and the historical frequency
is strictly higher at departure, with both values above \(a\).

At either crossing, \(\ell'>0\) gives \(\dot\sigma\) the sign of
\[
 a(1-a)h_\beta(a)+(p-a)(y-c)+\alpha(p-a)D_e(p,a).
\]
This expression is strictly larger at departure than at return.
The middle term is nonnegative at departure and zero at return.
The last term is strictly increasing in \(p\) on either side of \(a\),
since \(D_e(p,a)+(p-a)(\ell(p)-\ell(a))>0\) for \(p\ne a\).
Yet departure requires \(\dot\sigma\le0\) and return requires \(\dot\sigma\ge0\).
For an excursion above a right endpoint \(a>Q\), \(p<a\) increases
during the excursion. The middle term is now nonpositive at departure
and zero at return, so the expression is strictly smaller at departure.
This contradicts the reversed crossing directions.

It follows that \(y>c\) on the compact set \(K_c\). Its minimum there
exceeds \(c\), so \(K_{c'}\subseteq K_c\) gives \(y\ge c'\) on
\(K_{c'}\) for every sufficiently close higher level \(c'\le m\).
At the supremum \(c_*\) of the levels satisfying the bound, the same
nesting gives \(y\ge c_*\) on \(K_{c_*}\). The strict improvement for
\(c_*<m\) forces \(c_*=m\). Since \(H\subseteq J_m\), the claim follows.

\paragraph{Ruling out a nonconstant historical frequency.}
Choose \(a\in H\) with \(\Psi(a)=m\). Since \(P<Q\) and \(h_\beta\) has
only finitely many zeros, there is an open interval adjoining \(a\)
inside \((P,Q)\) on which \(h_\beta\) has one strict sign. Let \(\eta=1\)
if the interval is above \(a\), and \(\eta=-1\) if it is below.
For \(p\in H\) set \(r(p)=a+\eta\varepsilon\exp(\eta Lp)\).
The function \(\Psi\) is Lipschitz on \(H\), and
\(\min_{p,t\in H}p(1-p)\ell'(t)>0\). Choose \(L>0\) so that \(L\)
times this minimum exceeds a Lipschitz constant of \(\Psi\) on \(H\).
Then take \(\varepsilon>0\) small enough that \(r(H)\) lies in the
chosen interval and \(0<r'<1\). Since \(r'=L|r-a|\), we have
\[
 p(1-p)\ell'(r(p))r'(p)\ \ge\ \Psi(r(p))-m\qquad(p\in H).
\]
The curve crosses the diagonal at a unique \(b\in(P,Q)\) because
\(r(P)>P\), \(r(Q)<Q\), and \(r'<1\).

Suppose first that \(h_\beta>0\) on \(r(H)\) and consider
\(C=K\cap\{p\ge b,\ \sigma\ge r(p)\}\). On the face \(\sigma=r(p)\),
write \(r=r(p)\). Equation~\eqref{eq:common-menu-entropy-barrier} gives
\[
\begin{aligned}
 p(1-p)\frac{\mathrm d}{\mathrm dt}\big[d-\ell(r(p))\big]
  &=r(1-r)h_\beta(r)\\
  &\quad +(r-p)\big[\Psi(r)-y-\alpha D_e(p,r)
                    -p(1-p)\ell'(r)r'(p)\big].
\end{aligned}
\]
The bracket is nonpositive by the historical-range bound and the choice
of slope. On this face \(p\ge b\) gives \(r\le p\), so the drift is
strictly inward. On the face \(p=b,\ \sigma>b\), we have \(\dot p>0\).
At the corner \(p=\sigma=b\), \(\dot p=0\) and
\(\ddot p=\dot\sigma=h_\beta(b)/\ell'(b)>0\), so the trajectory
immediately satisfies both strict inequalities.
If \(h_\beta<0\) on \(r(H)\), use \(C=K\cap\{p\le b,\ \sigma\le r(p)\}\).
Here \(r\ge p\) on the curved face, and the same calculation gives
strict entry into the lower region, including at the corner.

In either case a trajectory in the strict region cannot reach its
boundary from inside, by the inward drift on each face. Hence for
every \(T>0\), \(\Phi_T(C)\) is a compact subset of the interior of
\(C\) relative to \(K\). Forward invariance gives
\(\Phi_t(C)\subseteq\Phi_T(C)\) for every \(t\ge T\).
An internal chain with sufficiently small jumps and orbit segments of
length at least \(T\) therefore cannot leave \(C\).
At the two historical extrema we have \(\sigma=p=P\) and \(\sigma=p=Q\).
One point lies strictly inside \(C\) and the other strictly outside,
contradicting internal chain transitivity. Thus \(P=Q\), which proves
point convergence for the joint dynamics and almost surely for discrete
learning at every finite sensitivity.

\paragraph{Which equilibria learning selects.}
For \(\beta>0\), set \(z=\beta d\) and \(R(z)=B(\Lambda(z))\), where
\(\Lambda(z)=(1+e^{-z})^{-1}\). The gap equation is \(\beta R(z)=z\).
At a multiple root with \(z\ne0\), \(R(z)\ne0\) and \(\beta=z/R(z)\)
is a critical value of the definable function \(z/R(z)\) on \(\{R\ne0\}\).
Its critical set is a finite union of points and intervals, and the ratio
is constant on each critical interval. This gives finitely many critical
values. At \(z=0\), a multiple root requires \(R(0)=0\) and
\(\beta R'(0)=1\), which adds at most one positive sensitivity. The
exceptional set is determined by \(B\) and is therefore independent of \(\gamma\).

For \(\beta>0\) outside this set, the joint eigenvalues at a root \(s\) of \(h_\beta\)
are \(\beta s(1-s)h_\beta'(s),-\alpha,-1\), by
Appendix~\ref{app:market-minimality}. Thus each downward crossing is a
sink and each upward crossing is linearly unstable. Theorem~\ref{thm:smve-selection}
excludes convergence to any of the latter and gives each sink strictly
positive probability from every initial state and admissible prior.
Together with point convergence this proves the stochastic selection
claim.
\end{proof}

\section{Proofs of the welfare results}
\label{app:welfare}

\subsection{The informed coarse benchmark}
\label{app:welb-oracle}

\begin{proof}[Proof of Proposition~\ref{prop:welb-oracle}]
Let \(m^{\vvec}(x,a)=\mu_x^1(\vvec)\nu^1(a\mid x;\vvec)\) and let
\(\mathcal M\subseteq\Delta(E)\) be the closure of these frequency vectors as
\(\vvec\) ranges over \(\mathbb R^{\mathcal S}\). Communication ensures that
each finite vector determines a unique stationary law. For each
\(m\in\mathcal M\), compactness of the product of the menu-choice simplices
gives a subsequence along which the policies generating \(m\) also converge.
If \(\sigma\) denotes the limit policy and
\(\mu_x=\sum_{a\in A(x)}m(x,a)\), then stationarity and the fixed
within-class rule pass to the limit. Thus \(\mu P^\sigma=\mu\) and
\(m(x,a)=\mu_x\nu^\sigma(a\mid x)\).

Write \(\pi=(\pi_a(x))_{(x,a)\in E}\). The set \(\mathcal M\) is nonempty,
compact, and independent of \(\pi\), so the benchmark equals
\[
F(\pi)=\max_{m\in\mathcal M}\langle \pi,m\rangle.
\]
This function is convex and Lipschitz because \(\mathcal M\) lies in the
unit simplex. It is differentiable at Lebesgue-almost every \(\pi\) by
Rademacher's theorem. At a differentiability point, any maximizer \(m\)
satisfies \(F(\pi+th)\ge F(\pi)+t\langle h,m\rangle\) for each direction
\(h\) and every real \(t\). Taking the two one-sided derivatives at zero
gives \(\langle h,m\rangle=\langle h,\nabla F(\pi)\rangle\) for every \(h\),
so the maximizing frequency vector is unique. For any state with
\(\mu_x>0\), this vector identifies
\[
\sigma(s\mid\mathcal S(x))
=\frac{\sum_{a\in A_s(x)}m(x,a)}{\mu_x}.
\]
Each menu with positive stationary probability occurs at such a state.
Finally, every limiting SMVE occupation belongs to \(\mathcal M\) because
its finite-sensitivity approximants have the same policies as the
sensitivity-one scores \(\beta\vvec\).
\end{proof}

\begin{proof}[Proof of Theorem~\ref{thm:welb-learning}]
\emph{Part (i). Averaging over calendar dates.}
Use the notation in the proof of Proposition~\ref{prop:welb-oracle}. At
valuations \(\vvec\) the stationary frequency vector is
\(m^{\beta\vvec}\in\mathcal M\), including at \(\beta=0\). Write
\(R^\beta(\vvec)=\langle\pi,m^{\beta\vvec}\rangle\) for the corresponding
average instantaneous reward, so \(R^{\rm or}=F(\pi)\). If \(\widehat m_N\)
is the empirical distribution of \((x_k,a_k)\) over \(0\le k<N\), then
almost surely
\begin{equation}
 \widehat m_N-\frac1N\sum_{k<N}m^{\beta\vvec_k}\longrightarrow0,
 \qquad
 \widehat R_N-\langle\pi,\widehat m_N\rangle\longrightarrow0 .
 \label{eq:welb-empirical-averaging}
\end{equation}
Indeed, for each pair \((x,a)\), subtract from its date-\(k\) indicator
its conditional mean \(\mathbf1\{x_k=x\}\nu^\beta(a\mid x;\vvec_k)\)
given \(\mathcal H_k\). The difference is a bounded martingale
difference. The reward residual \(r_{k+1}-\pi_{a_k}(x_k)\) is also a
martingale difference, with uniformly bounded conditional second moment
by Assumption~\ref{ass:reward-moments}. Both series weighted by
\(\eta_k=1/(\chi+k+1)\) thus converge almost surely.

To center the conditional mean, apply the proof of
\eqref{eq:markov-noise-summability} to the function of state \(y\)
\[
 g(U,y)=\mathbf1\{y=x\}\nu^\beta(a\mid x;\vvec)-m^{\beta\vvec}(x,a).
\]
It has stationary mean zero and is smooth in the moment coordinates
\(U\) of Appendix~\ref{app:approximation}. On each \(K_R\) its Poisson
solution~\eqref{eq:controlled-poisson} is bounded and Lipschitz.
Multiplication by the predictable indicator \(\mathbf1\{k<\theta_R\}\)
gives bounded martingale differences for the Poisson innovations.
Their weighted series converges, and the summation-by-parts remainder
converges on \(\{\theta_R=\infty\}\) by~\eqref{eq:increment-control}.
These events cover almost every path as \(R\) ranges over the positive
integers, by Lemma~\ref{lem:harmonic-stability}. Thus
\(\sum_k\eta_k g(U_k,x_k)\) converges almost surely. Kronecker's lemma
applied to the three series gives~\eqref{eq:welb-empirical-averaging}.
In particular, \(\widehat R_N\) is almost surely bounded, since
\(\widehat m_N\) is a probability vector and \(\pi\) is finite.

\emph{Which averages can occur?}
Work on a path satisfying~\eqref{eq:welb-empirical-averaging},
Lemma~\ref{lem:harmonic-stability}, and
Proposition~\ref{prop:continuous-approximation}. The sequence
\(Z_k=(\vvec_k,\mathbf p_k)\) is relatively compact in
\(\mathbb R^{\mathcal S}\times\Delta^\circ(\mathcal S)\), and its limit set
\(\Lambda\) is nonempty, compact, connected, and invariant. Thus the
joint ODE defines a continuous flow \(\Phi_t\) on \(\Lambda\) for
all real \(t\), with valuation component \(\vvec_z(t)\) from \(z\).
If \(Z_{N_j}\to z\), then for every \(0<x\le1\),
\[
 Z_{\lfloor xN_j\rfloor}\longrightarrow\Phi_{\log x}(z).
\]
Indeed, \(\tau_{N_j}-\tau_{\lfloor xN_j\rfloor}\to-\log x\)
by~\eqref{eq:learning-clock}. By relative compactness and
\eqref{eq:apt-property}, every limit point at the earlier dates must
flow to \(z\) in this time. Uniqueness of ODE solutions identifies
that point. Integrating the step functions
\(x\mapsto m^{\beta\vvec_{\lfloor xN_j\rfloor}}\) over \((0,1)\),
using bounded convergence and setting \(x=e^{-u}\), gives
\begin{equation}
 \widehat m_{N_j}\longrightarrow
   \int_0^\infty e^{-u}m^{\beta\vvec_z(-u)}\,du,\qquad
 \widehat R_{N_j}\longrightarrow
   \int_0^\infty e^{-u}R^\beta(\vvec_z(-u))\,du=B_\beta(z).
 \label{eq:welb-calendar-limits}
\end{equation}
Every \(z\in\Lambda\) arises this way, and every convergent subsequence
of averages admits a further subsequence with \(Z_{N_j}\) convergent.
Thus the set of limiting averages is \(B_\beta(\Lambda)\). Since the
flow is continuous and \(R^\beta\) is bounded and continuous, dominated
convergence gives continuity of \(B_\beta\). Compactness and connectedness
of \(\Lambda\) now give the interval in part~(i).

Along each trajectory in \(\Lambda\), a change of variables gives
\[
 B_\beta(\Phi_t(z))
 =\int_{-\infty}^t e^{r-t}R^\beta(\vvec_z(r))\,dr,\qquad
 \frac{d}{dt}B_\beta(\Phi_t(z))
 =R^\beta(\vvec_z(t))-B_\beta(\Phi_t(z)).
\]
If \(\widehat R_N\to c\), then \(B_\beta\equiv c\) on \(\Lambda\),
so the derivative at \(t=0\) gives \(R^\beta(\vvec_z(0))=c\) for
every \(z\in\Lambda\). Conversely, if the stationary reward equals \(c\)
throughout \(\Lambda\), so does \(B_\beta\). The bounded sequence
\(\widehat R_N\) then has the single limit point \(c\) and converges to it.

\emph{Part (ii). The oracle bound.}
Since \(m^{\beta\vvec}\in\mathcal M\), we have
\(R^\beta(\vvec)\le R^{\rm or}\) at every valuation vector, hence
\(B_\beta(z)\le R^{\rm or}\) on \(\Lambda\). By part~(i), continuity
of \(R^\beta\), and strict positivity of the weight
in~\eqref{eq:welb-calendar-limits}, the upper limit equals \(R^{\rm or}\)
precisely when some \(z\in\Lambda\) satisfies
\(R^\beta(\vvec_z(t))=R^{\rm or}\) for all \(t\le0\). In particular,
the steady state of an optimal SMVE in the limit set suffices.

Suppose now that only finitely many frequency vectors maximize reward.
On such a past trajectory, continuity forces \(m^{\beta\vvec_z(t)}\)
to be a single vector \(m^*\) for all \(t\le0\). Its class frequencies
\(D_s^*=\sum_{\rho(x,a)=s}m^*(x,a)\) are strictly positive at finite
sensitivity. The only solution of \(\dot{\mathbf p}=D^*-\mathbf p\)
bounded on the whole past is \(\mathbf p=D^*\). Thus the valuation
equation along that past is \(\dot\vvec=\mathcal T\vvec-\vvec\), where
\[
 (\mathcal T\vvec)_s=\sum_{\rho(x,a)=s}\frac{m^*(x,a)}{D_s^*}
               H_a^\beta(x;\vvec).
\]
With fixed weights, nonexpansiveness of \(W_\beta\) makes \(\mathcal T\) a
\(\gamma\)-contraction in the sup norm. For its fixed point \(\vvec^*\),
variation of constants and Gronwall's inequality give, for every \(h>0\),
\[
 \|\vvec_z(0)-\vvec^*\|_\infty
 \le e^{-(1-\gamma)h}\|\vvec_z(-h)-\vvec^*\|_\infty .
\]
Letting \(h\to\infty\) gives \(\vvec_z(0)=\vvec^*\) by boundedness, so
\(z\) is an optimal steady state.

\emph{Part (iii). Welfare losses along a cycle.}
Suppose \(\Lambda=\Gamma\) and fix \(z\in\Gamma\). Write
\(f(t)=R^\beta(\vvec_z(t))\),
\(\overline R_\Gamma=T^{-1}\int_0^T f(t)\,dt\), and
\(d(t)=R^{\rm or}-f(t)\ge0\). Splitting the integral into successive
periods and summing the geometric series gives
\[
 R^{\rm or}-B_\beta(\Phi_t(z))
 =\frac{1}{1-e^{-T}}\int_0^T e^{-u}d(t-u)\,du .
\]
By part~(i), every subsequential limit \(w\) of \(\widehat R_N\)
equals \(B_\beta(\Phi_t(z))\) for some \(t\in[0,T]\). Since
\(e^{-T}\le e^{-u}\le1\) on this interval and the integral of
\(d\) over any turn is \(T(R^{\rm or}-\overline R_\Gamma)\), we obtain
\[
 \frac{T}{e^T-1}\bigl(R^{\rm or}-\overline R_\Gamma\bigr)
 \ \le\ R^{\rm or}-w\ \le\
 \frac{T}{1-e^{-T}}\bigl(R^{\rm or}-\overline R_\Gamma\bigr).
\]
Taking \(w=\limsup_N\widehat R_N\) gives part~(iii). A positive loss
at any phase makes the mean loss positive by continuity. Whenever this
mean loss is positive, the ratio of each limiting loss to the mean loss
therefore tends to one uniformly over phases as \(T\to0\).
\end{proof}

\begin{proof}[Proof of Corollary~\ref{cor:welb-cycling}]
\emph{The oracle's choice.}
Every interior product mix \(\sigma\) can be implemented by logit
scores. Since the refresh probabilities are positive on the whole
simplex, \eqref{eq:cycling-market-payoffs} extends continuously to
its boundary. Hence \(R^{\rm or}=\max_\sigma R(\sigma)\), where
\(R(\sigma)=\sum_j\sigma_jg_j(\sigma)\). At \(\sigma=(1/2,1/2,0)\),
\[
 8(h_0,h_1,h_2)=(5-2\delta,3-2\delta,4+4\delta),\qquad
 R_{01}=\frac{1+24\delta-12\delta^2}{47-12\delta^2}>\frac1{47}.
\]
Indeed, the mean spell length in market \(j\) is \(3/(2h_j)\), since a
fresh draw changes the market with probability \(2/3\).
Here \(1/h_0+1/h_1\ge4/(h_0+h_1)>4\), the sum under uniform choice,
while \(1/h_2<2\). Thus \(\mu_0+\mu_1>2/3\) and
\(R_{01}=\tfrac32(\mu_0+\mu_1)-1>0\).

To see why no interior mix maximizes profit, use the complex
coordinates of Appendix~\ref{app:market-rotating-orbit}. Write
\(\omega_3=e^{2\pi\mathrm i/3}\),
\(3\sigma_j-1=y\omega_3^j+\bar y\omega_3^{-j}\), and
\(d=\kappa y\), where \(\kappa=-\delta+\mathrm i\alpha\) and
\(\alpha=1/(2\sqrt3)\). Then
\(2h_j=1+d\omega_3^j+\bar d\omega_3^{-j}\).
Multiplying the two factors \(2h_{j-1}\) and \(2h_{j+1}\) gives
\[
 1-|d|^2+(\bar d^2-d)\omega_3^j+(d^2-\bar d)\omega_3^{-j}.
\]
Normalizing these products over \(j\) gives \(\mu_j\), so
\begin{equation}
 R(\sigma)=
 \frac{2\delta|y|^2+2\Re(\kappa^2y^3)}{1-|\kappa|^2|y|^2}.
 \label{eq:welb-market-profit}
\end{equation}
As \(\sigma\) varies over the simplex, \(y=\sum_j\sigma_j\omega_3^{-j}\)
ranges over a triangle in the closed unit disk. The denominator is
positive since \(|\kappa|<1/3\). On this triangle the polynomial
\[
 (2\delta+R^{\rm or}|\kappa|^2)|y|^2+2\Re(\kappa^2y^3)-R^{\rm or}
\]
is nonpositive, with equality at every maximizer. Its Laplacian in the
real and imaginary parts of \(y\) is \(4(2\delta+R^{\rm or}|\kappa|^2)>0\),
since the cubic term is harmonic. It cannot have an interior maximum.
At each finite sensitivity, Lemma~\ref{lem:harmonic-stability} confines
Alice's choice probabilities almost surely to a compact subset of the
interior. The maximum there is strictly below \(R^{\rm or}\). The first
claim follows from~\eqref{eq:welb-empirical-averaging}.

\emph{Profit around the orbit.}
Take \(0<\varepsilon=1/\beta<\delta\) with \(\delta\) sufficiently
small. We use the smooth family of Appendix~\ref{app:market-rotating-orbit},
parameterized by the signed section radius \(r\), \(\varepsilon\) and
\(\lambda=1-\gamma\), with
\(\delta=\varepsilon+r^2c(r,\varepsilon,\lambda)\) and \(c\) bounded
above and away from zero. The orbit of interest has \(r>0\). Its period
is \(3T\) on the fast clock \(\theta\) and \(T_\beta=3\varepsilon T\)
in learning time. All estimates below are uniform for small parameters
and \(\lambda\in[0,1]\), using the smooth extension of the scaled system.

Set \(\varphi=2\pi\theta/(3T)\). At \(r=0\), \(\delta=\varepsilon\)
and \(T=2\pi/(3\alpha)\). The linearized complex gap then satisfies
\(z'=-\mathrm i\alpha z\). On the section \(z(0)=r+O(r^2)\).
Since \(y=z+O(|z|^2)\), smooth dependence over the bounded fast period
gives \(y=r e^{-\mathrm i\varphi}+O(r^2)\) uniformly over a turn.
Substituting in~\eqref{eq:welb-market-profit} gives the stationary
profit at phase \(\varphi\),
\[
 f(\varphi)=2\delta r^2-\tfrac16r^3\cos(3\varphi)
                 +O\big((\delta+|r|)|r|^3\big).
\]
In particular, \(f\) is nonconstant and its oscillation is \(O(r^3)\).

\emph{The sign of mean profit.}
Let \(A(r,\varepsilon,\lambda)\) be the mean of \(f\) over a turn.
The preceding expansion alone does not determine its sign when
\(\varepsilon\) is much smaller than \(\delta\). We first show that
\(A(r,0,\lambda)=0\) exactly. At \(\varepsilon=0\),
\eqref{eq:cycling-scaled-dynamics} and~\eqref{eq:cycling-joint-return}
make \(\mathbf p\) constant and invariant under cyclic permutation,
hence uniform. The common level \(L\) is constant and
\(b_j=3\sigma_j(g_j-L)\), so \(\langle b\rangle=R(\sigma)-L\),
where \(\langle b\rangle=\sum_j b_j/3\).
Using \(u_j'=b_j-\langle b\rangle\) and \(\sum_j g_j=0\) gives
\[
 \frac{\mathrm d}{\mathrm d\theta}\log\sum_j e^{-u_j}
 =\langle b\rangle+
 \frac{9L}{(\sum_j e^{u_j})(\sum_j e^{-u_j})}.
\]
The log sum returns to its initial value after a third of a turn, and
the integral of \(\langle b\rangle\) over that interval vanishes
by~\eqref{eq:cycling-joint-return}. Thus \(L=0\), proving the claim
by cyclic symmetry.

Smoothness and the expansion of \(f\) give \(A=r^2 A_1\) with \(A_1\)
smooth and \(A_1(0,\varepsilon,\lambda)=2\varepsilon\).
Since \(A_1(r,0,\lambda)=0\) by the preceding argument and continuity,
integrating \(\partial_\varepsilon A_1\) from zero to \(\varepsilon\)
gives
\[
 A(r,\varepsilon,\lambda)=\varepsilon r^2\bigl(2+O(|r|)\bigr).
\]
By cyclic symmetry, \(\sigma_j\) and \(\mu_j\) each average \(1/3\)
over a turn, and the three products contribute equally to mean profit.
Since \(R(\sigma)=3\sum_j\sigma_j\mu_j-1\), for each \(j\) we have
\(\operatorname{Cov}(\sigma_j,\mu_j)=A/9>0\) under uniform averaging
over the phase, for small positive \(r\) and \(\varepsilon\).

\emph{Realized average profit.}
On approach to the orbit, the joint limit set is the entire orbit by
invariance. By Theorem~\ref{thm:welb-learning}(i), the subsequential
limits of \(\widehat R_N\) are exactly the range of the periodic function
\[
 B(t)=\int_0^\infty e^{-u}f\bigl(2\pi(t-u)/T_\beta\bigr)\,du .
\]
The derivative identity in its proof gives \(B'=f(2\pi t/T_\beta)-B\).
Thus \(B\) has mean \(A\) and is nonconstant. Since \(B\) lies between
the extrema of \(f\), its oscillation is at most
\(T_\beta(\max f-\min f)=O(\varepsilon r^3)\).
Consequently its minimum and maximum are distinct and both equal
\(\varepsilon r^2(2+O(r))\). Since \(r^2=O(\delta-\varepsilon)\),
both are strictly positive and below \(1/47\) for all sufficiently
small \(\delta\), and both vanish as \(\varepsilon\downarrow0\) at
fixed \((\delta,\gamma)\). The probabilities of approaching the orbit
are those in Theorem~\ref{thm:instability-cycling}(iii)--(iv).
\end{proof}

\begin{proof}[Proof of Proposition~\ref{prop:welb-efficiency}]
\emph{Part (i).}
The full-information decision-maker chooses among the classes in each
state, with rewards \(\bar\pi_s(x)\) and transitions \(\bar P_s(\cdot\mid x)\)
as in \eqref{eq:least-rarity-class-averages}. Communication and the strict
positivity of \(\Upsilon\) imply that a policy assigning positive probability
to every feasible class induces an irreducible chain. To obtain a solution
\((g^*,h)\) of the average-reward Bellman equation, shift mean rewards
into \([0,M]\) and let \(V_\delta\) denote optimal discounted values in
this class-choice problem for \(0<\delta<1\). The full-support policy
reaches any state \(y\) from any \(x\) in finite mean time
\(\mathbb E_x T_y\). Following it until \(T_y\) and
then optimizing gives
\[
 V_\delta(y)-V_\delta(x)
 \le (1-\mathbb E_x\delta^{T_y})V_\delta(y)\le M\mathbb E_x T_y .
\]
Thus, for a fixed reference state \(x_0\), both
\(V_\delta-V_\delta(x_0)\) and \((1-\delta)V_\delta(x_0)\) are bounded.
Taking a convergent subsequence as \(\delta\uparrow1\) in the discounted
Bellman equation gives the stated equation after undoing the reward
shift. Summing the Bellman inequalities over time bounds the limit
superior of each policy's expected average reward by \(g^*\). The terms in \(h\)
telescope, and a policy choosing maximizers attains this bound from
every initial state.

For each feasible class let
\[
 \bar\ell_s(x)=g^*+h(x)-\bar\pi_s(x)-\sum_y\bar P_s(y\mid x)h(y).
\]
This quantity is nonnegative and vanishes exactly when \(s\) is
Bellman-optimal in \(x\). For \(m\in\mathcal M\) as in the proof of
Proposition~\ref{prop:welb-oracle}, put
\(m_s(x)=\sum_{a\in A_s(x)}m(x,a)\). The shared rule gives
\(m(x,a)=m_s(x)\Upsilon(a\mid x,s)\) for \(a\in A_s(x)\), and
stationarity cancels the terms in \(h\). Hence
\[
 g^*-\langle\pi,m\rangle
 =\sum_{x\in X}\sum_{s\in\mathcal S(x)}m_s(x)\bar\ell_s(x).
\]
This identity holds for any solution of the Bellman equation.

We next show why a single vector with distinct scores suffices even if
efficiency was attained as the limit of an arbitrary sequence of scores.
At sensitivity one, write \(u_s\) for the score of class \(s\).
The tree expansion in Lemma~\ref{lem:conditional-tree-bounds} gives the
stationary frequency of the state-class pair \((x,s)\) as \(H_{xs}(u)/H(u)\), where
\[
 H_{xs}(u)=e^{u_s}F_x^1(u),\qquad
 H(u)=\sum_{y\in X}\sum_{j\in\mathcal S(y)} H_{yj}(u).
\]
By \eqref{eq:least-rarity-exact-tree-sums}, each \(H_{xs}\) is a finite
sum of exponentials \(e^{k\cdot u}\) with positive coefficients.
Consequently the welfare loss is \(B(u)/H(u)\), where
\(B(u)=\sum_{x\in X}\sum_{s\in\mathcal S(x)}\bar\ell_s(x)H_{xs}(u)\).
Every exponent appearing with positive coefficient in \(B\) also appears
in \(H\).

Suppose the oracle is efficient. By the definition of \(\mathcal M\),
there are scores \(u_n\) with \(B(u_n)/H(u_n)\to0\). If \(B\) vanishes
identically, every strict score vector yields zero loss. Otherwise, pass
to a subsequence on which the same exponent \(k\) of \(H\) maximizes
\(k\cdot u_n\). The denominator is at most a fixed multiple of
\(e^{k\cdot u_n}\), so \((k-j)\cdot u_n\to+\infty\) for each exponent
\(j\) of \(B\). There are only finitely many such \(j\). Take one
sufficiently late \(u_n\) and perturb it to a vector \(\vvec\) with
distinct entries, preserving \((k-j)\cdot\vvec>0\) for all of them.
Along \(u=t\vvec\), the denominator term with exponent \(k\) now
dominates the numerator, so \(B(t\vvec)/H(t\vvec)\to0\).

Along any fixed such ray the limiting state frequencies exist. Indeed,
\[
 \mu_x^1(t\vvec)=\mu_x^t(\vvec)=\sum_s H_{xs}(t\vvec)/H(t\vvec),
\]
where the sum is over feasible classes. Factoring out the largest
exponential in numerator and denominator shows that the limit is
positive exactly when their leading exponents agree, equivalently when
\(I(x;\vvec)=0\). In each menu the highest-valued class is chosen with
probability tending to one. The loss identity therefore gives zero limiting
loss exactly when the top class has \(\bar\ell_s(x)=0\) at every such
state. This proves both directions. If the optimal occupation is unique,
an efficient strict ray must realize that same occupation. Its choice
is pure on every positively visited menu, proving the mixing implication.
If all states have zero rarity for every strict vector, choose one
Bellman-maximizing class in each state and draw an edge from it to each
other available class. Such a selection can be implemented exactly when
its graph admits a topological ordering. This gives the stated acyclicity
test, including when there are ties among maximizers.

\emph{Part (ii).} We first derive the marginal welfare comparisons
under a common menu, without imposing the envelope. For interior
\(\sigma\), write \(P_\sigma=\sum_s\sigma_s\bar P_s\),
\(r_\sigma=\sum_s\sigma_s\bar\pi_s\) and \(\mu=\mu(\sigma)\), so
\(R(\sigma)=\mu r_\sigma\). Fix a state \(y\) and let
\(T_y=\inf\{k\ge0:x_k=y\}\). Define
\[
 u_y(x)=\mathbb E_x^\sigma\!\left[
 \sum_{k=0}^{T_y-1}\bigl(r_{k+1}-R(\sigma)\bigr)\right].
\]
The finite chain is irreducible, so \(\mathbb E_x^\sigma T_y<\infty\).
The sum is integrable since \(\{k<T_y\}\) is known before the reward
draw and Assumption~\ref{ass:reward-moments} bounds conditional first
absolute moments uniformly. First-step conditioning
gives \((I-P_\sigma)u_y=r_\sigma-R(\sigma)\mathbf1\) off \(y\).
Both sides have zero \(\mu\)-mean and \(\mu_y>0\), so equality also
holds at \(y\). Since the kernel of \(I-P_\sigma\) consists of the constants,
\(b_\sigma=u_y-(\mu u_y)\mathbf1\) is the unique centered solution,
independent of the choice of \(y\). As \(u_y(y)=0\), this proves the
relative-value interpretation.

For another interior policy \(\tau\), use the Poisson equation under
\(\sigma\) and stationarity under \(\tau\) to obtain
\[
\begin{aligned}
 R(\tau)-R(\sigma)
 &=\mu(\tau)\big[r_\tau-r_\sigma+(I-P_\sigma)b_\sigma\big]\\
 &=\sum_s(\tau_s-\sigma_s)\mu(\tau)
       \big[\bar\pi_s+\bar P_s b_\sigma\big].
\end{aligned}
\]
The invariant law is continuous on the interior by irreducibility.
Taking \(\tau=\sigma+t d\) for any \(d\) with \(\sum_s d_s=0\),
dividing by \(t\), and letting \(t\to0\) gives
\[
 \mathrm DR(\sigma)[d]=\sum_s d_s\big[g_s(\sigma)+\mu\bar P_s b_\sigma\big].
\]
In particular, \(d=e_s-e_j\) gives the displayed comparison in the
text. These directions span the tangent space, so the envelope holds
exactly when the terms \(\mu\bar P_s b_\sigma\) agree across classes at
every interior policy. Their common value must be zero since their
\(\sigma\)-weighted average is \(\mu P_\sigma b_\sigma=\mu b_\sigma=0\).

Fix \(0<\beta<\infty\) and put \(H(\sigma)=-\sum_s\sigma_s\log\sigma_s\)
and \(J_\beta=R+H/\beta\). At any SMVE, logit choice and
\eqref{eq:common-menu-dynamic-payoff} give
\[
 \beta^{-1}\log(\sigma_s/\sigma_j)=v(s)-v(j)=g_s(\sigma)-g_j(\sigma).
\]
Since \(\mathrm DH(\sigma)[e_s-e_j]=-\log(\sigma_s/\sigma_j)\),
we obtain \(\mathrm DJ_\beta(\sigma)[e_s-e_j]=\mu(\bar P_s-\bar P_j)b_\sigma\)
whether or not the envelope holds.

Now impose Assumption~\ref{ass:stationary-payoff-envelope}.
Setting the directional derivatives of \(J_\beta\) to zero gives
\(\log(\sigma_s/\sigma_j)=\beta[g_s(\sigma)-g_j(\sigma)]\) for all
\(s,j\), precisely the logit rule. Every interior class-choice vector
\(\sigma\) is induced at sensitivity one by the scores \((\log\sigma_s)_s\).
Since the oracle admits the closure of the resulting stationary frequencies,
its value \(F(\pi)\) is the supremum of \(R(\sigma)\) over the interior
simplex. The class payoffs \(g_s(\sigma)\) are bounded in absolute value
by \(M=\max_{(x,a)\in E}|\pi_a(x)|\). Integrating the envelope
identity~\eqref{eq:stationary-payoff-envelope} along line segments gives
\( |R(\sigma)-R(\sigma')|\le M\|\sigma-\sigma'\|_1 \).
Hence \(R\) extends continuously to the closed simplex, with maximum \(F(\pi)\).

Let \(\sigma_\beta\) maximize \(J_\beta\) on the closed simplex,
with \(0\log0=0\).
Every maximizer is interior. Moving mass \(t\) from a positive coordinate
to a zero one gains \(t\log(1/t)+O(t)\) in entropy and changes \(R\) by
at most \(2Mt\). Comparing \(J_\beta(\sigma_\beta)\) with its value at
an oracle optimum and using \(0\le H\le\log|\mathcal S|\) gives
\[
0\le F(\pi)-R(\sigma_\beta)\le\frac{\log|\mathcal S|}{\beta}.
\]

Write \(n=|\mathcal S|\), \(Z=\sum_s e^{\beta v(s)}\), and
\(\sigma_s=e^{\beta v(s)}/Z\). These coordinates give
\(v(s)=\beta^{-1}\log(Z\sigma_s)\). The valuation potential
in~\eqref{eq:common-menu-full-potential} becomes
\[
\Phi_\beta(\vvec)
=Z\left[J_\beta(\sigma)-\frac{\gamma}{\beta}\log n
+\frac{1-\gamma}{\beta}(1-\log Z)\right].
\]
At fixed \(\sigma\), this expression is strictly concave in \(Z>0\).
Its unique maximum occurs at \(\log Z=(\beta J_\beta(\sigma)-\gamma\log n)/(1-\gamma)\)
and equals \((1-\gamma)Z/\beta\) there. This maximum is strictly
increasing in \(J_\beta(\sigma)\). Thus the global maximizers of
\(\Phi_\beta\) are exactly the valuations obtained by pairing a maximizer
of \(J_\beta\) with its maximizing \(Z\). Write \(\vvec_\beta\) for
the valuation so obtained from \(\sigma_\beta\).

By the gradient identity~\eqref{eq:common-menu-potential-gradient},
every global maximizer of \(\Phi_\beta\) is an SMVE valuation.
Theorem~\ref{thm:equilibrium-structure}(i) gives only finitely many
SMVE valuations at this sensitivity.
Take an arbitrarily small closed ball about \(\vvec_\beta\) containing
no other SMVE valuation. Its boundary has strictly lower potential than
\(\vvec_\beta\). Since the potential is nondecreasing along the joint
dynamics, valuations starting sufficiently close to \(\vvec_\beta\) stay
in the ball. Theorem~\ref{thm:common-menu-convergence} then gives
convergence to \((\vvec_\beta,\sigma_\beta)\). The frequency equation
\(\dot{\mathbf p}=\sigma^\beta(\vvec)-\mathbf p\) makes \(\mathbf p(t)\)
a weighted average of \(\mathbf p(0)\) and the intervening choice
probabilities. By continuity of logit, frequencies therefore also stay
close to \(\sigma_\beta\) when the initial pair is sufficiently close.
This proves local asymptotic stability under the joint harmonic dynamics.

By Theorem~\ref{thm:smve-selection}(i), harmonic learning converges
to this pair with positive probability from every initial state and
admissible prior. On that event, multiply each historical average
in~\eqref{eq:historical-target-average} by \(\kappa_s+N_k(s)\), sum over
classes, and divide by \(k\). The prior terms vanish and the average of
the common continuation assessments tends to \(W_\beta(\mathcal S;\vvec_\beta)\).
Thus the realized average reward satisfies
\[
\lim_{k\to\infty}\frac{1}{k}\sum_{t=0}^{k-1}r_{t+1}
=\sum_s\sigma_{\beta,s}v_\beta(s)-\gamma W_\beta(\mathcal S;\vvec_\beta)
=R(\sigma_\beta),
\]
where the last equality uses~\eqref{eq:common-menu-dynamic-payoff}.

Finally, on each of the finitely many high-sensitivity branches
\(\vvec_i(\beta)\) of Theorem~\ref{thm:equilibrium-structure}(iii),
the potential value \(\Phi_\beta(\vvec_i(\beta))\) is definable.
For each pair of branches the set of sensitivities where the first value
weakly exceeds the second is a finite union of intervals and points.
Their ordering therefore stays fixed for all sufficiently large \(\beta\).
Since every global potential maximum is an SMVE, one branch maximizes
the potential throughout this range. Its valuations converge to an LSMVE,
and its policy and stationary state frequencies also converge. The
limiting state-action frequencies belong to \(\mathcal M\) and attain
\(F(\pi)\) by the welfare bound above. Their state marginal is invariant
under the limiting policy by the proof of Proposition~\ref{prop:welb-oracle}.
\end{proof}

\paragraph{Why the set of visited states matters.}
Consider states \(G,L\), both offering actions \(A,B\), with one class per
action. Only \(A\) in \(G\) and \(B\) in \(L\) pay one. The other choices
pay zero. In \(G\), \(A\) stays and \(B\) moves to \(L\). In \(L\), \(B\)
returns to \(G\). The two versions differ only in where \(A\) leads from
\(L\). In both, \(g^*=1\) and \(h=0\) solve the Bellman equation. The
unique maximizing actions require \(A\) above \(B\) in \(G\) and \(B\)
above \(A\) in \(L\).

First let \(A\) return to \(G\) from \(L\). If \(q\) is the common
probability of choosing \(A\), flow balance gives
\(\mu_G=1/(2-q)\). As \(q\to1\), the oracle spends all but a vanishing
fraction of dates in \(G\) and earns one in the limit. Now let \(A\)
stay in \(L\). Choosing \(B\) switches states in either direction, so
every \(0<q<1\) gives \(\mu_G=\mu_L=1/2\). The oracle earns
\([q+(1-q)]/2=1/2\), even in the limit. The required comparisons are
the same in both versions. In the first the oracle can make the state
where its ranking makes the wrong choice vanish from stationary experience.
In the second every ranking gives that state half the weight.

\paragraph{Welfare in the examples.}
In the fatigue example, successive contexts are independent, and a fixed
coarse choice policy depends only on the current context. Consecutive
routine choices are therefore independent with common distribution
\((D_A,D_B,D_C)\). The probability of a repetition is
\(D_A^2+D_B^2+D_C^2\), which is at least \(1/3\), with equality precisely
at equal shares. Because each adapted routine is available in just one
of the two equally likely contexts, equality requires choosing the
adapted routine with probability \(2/3\) in each context. Weights
\(e^{v(A)}:e^{v(B)}:e^{v(C)}=1:2:2\) implement this policy, and
\eqref{eq:fatigue-high-sensitivity-limit} shows that learning attains it
in the high-sensitivity limit. Any strict ranking selects at most two
routines across the two menus, so repetition has probability at least
\(1/2\), attained by choosing the adapted routine in both contexts.
With the full state observed, either menu always contains a routine
different from yesterday's, which attains the per-period upper bound \(b\).

For the continuity-and-maintenance example, write \(q=\sigma_A\). By
\eqref{eq:continuity-maintenance-payoffs}, stationary reward with the
bonus is \(R_\varepsilon(q)=\lambda[q^2+(1-q)^2]/2+\varepsilon q\).
For every \(q<1\),
\[
R_\varepsilon(1)-R_\varepsilon(q)
=(1-q)(\lambda q+\varepsilon)>0.
\]
Thus the informed coarse oracle uniquely chooses \(A\) always, earning
\(\lambda/2+\varepsilon\). Appendix~\ref{app:common-example}
establishes local exponential stability of both outer equilibrium branches
at every \(\beta>\beta_{\mathrm{SN}}\).
Lemma~\ref{lem:positive-attractor-capture} gives positive probability
of convergence to either from every initial state and admissible prior.
On the branch favoring \(B\), \(q\to0\) as sensitivity increases,
so its stationary reward tends to \(\lambda/2\) and its loss relative
to the oracle tends to \(\varepsilon\).

Here \(b_\sigma(i,j)=\frac{\lambda}{2}(\sigma_j-\mathbf1\{i=j\})\)
solves the centered Poisson equation by substitution. Choosing \(s\)
leads to \((j,s)\), where yesterday's method \(j\) has law \(\sigma\).
Thus \(\mu(\sigma)\bar P_s b_\sigma
=\frac{\lambda}{2}[\sigma_s-\Pr(j=s)]=0\).
Yet for \(q<1/2\), interchanging the choice probabilities preserves
entropy and raises reward by \(\varepsilon(1-2q)>0\). Thus any SMVE
favoring \(B\) is a stationary point of \(J_\beta\) that fails to maximize it.

Finally, with overtime probability \(p\), average profit is
\(\Pi(p)=ph+(1-p)\ell(p)\) in the notation of
Appendix~\ref{app:overtime-backlogs}. The difference in the expected
relative value of next week's state is therefore
\(\Pi'(p)-[h-\ell(p)]=(1-p)\ell'(p)>0\) for \(0<p<1\).
At the limiting mix, \(h=\ell(p)\), so this is the entire marginal gain.

\subsection{Investment, welfare, and commitment in the five-menu economy}
\label{welg:app}

\begin{proof}[Proof of Lemma~\ref{welg:lemma}]
Index the menus \(\{a,b\},\{b,c\},\{b\},\{c\},\{b,d\}\) by
\(1,\ldots,5\). Every excursion from menu 1 returns within five steps,
and every other menu reaches 1 within four steps. Thus every stationary
policy has a unique invariant distribution. The union transition graph is
strongly connected, and rewards are deterministic and bounded.

\emph{Part (i). Bellman policies.}
In menu order, write \(\pi^0=(b,c,b,c,b)\), \(\pi^C=(a,c,b,c,b)\), and
\(\pi^*=(a,c,b,c,d)\) for the policies taking neither investment, only
\(a\), and both investments, respectively. Let \(V_i\) denote the optimal
discounted value in menu \(i\). Since \(b\) in menu 5 leads to menu 1,
\(V_5\ge 1+\gamma V_1\). The advantage of \(c\) over \(b\) in menu 2
therefore satisfies
\[
 17+\gamma V_5-(1+\gamma V_1)
 \ge 16+\gamma-\gamma(1-\gamma)V_1
 \ge 16(1-\gamma)>0,
\]
where \(V_1\le17/(1-\gamma)\). Hence the Bellman choice in menu 2 is
always \(c\).

First consider \(0\le\gamma\le1/2\). The singleton menus give
\(V_3=1+17\gamma+\gamma^2 V_1\). Repeating the feasible policy \(\pi^C\)
from menu 1 yields \(0,17,1\) every three dates, so
\(V_1\ge(17\gamma+\gamma^2)/(1-\gamma^3)\). The advantage of \(d\)
over \(b\) in menu 5 is consequently bounded above by
\[
 \gamma V_3-(1+\gamma V_1)
 =\gamma+17\gamma^2-1-\gamma(1-\gamma^2)V_1
 \le \frac{16\gamma^4-1}{1+\gamma+\gamma^2}\le 0.
\]
We may thus choose \(b\) in menu 5, strictly optimally if \(\gamma<1/2\).
Both choices in menu 1 now return there after exactly three dates.
Their reward triples are \(0,17,1\) after \(a\) and \(1,1,17\) after \(b\).
The common continuation cancels, so the advantage of \(a\) is
\(16\gamma(1-\gamma)-1\). On \([0,1/2]\) this changes sign only at
\(\alpha=(2-\sqrt3)/4\), from negative to positive. At \(\gamma=\alpha\)
only the two choices in menu 1 tie. At \(\gamma=1/2\), \(\pi^C\) attains
\(V_1\), making the bound in the last display an equality. Thus only the
choices in menu 5 tie at that cutoff.

For \(1/2<\gamma<1\), evaluate \(\pi^*\). Its rewards from menu 1 repeat
\(0,17,0,1,17\), so its value there is
\((17\gamma+\gamma^3+17\gamma^4)/(1-\gamma^5)\). Substitution into the
two remaining Bellman comparisons gives the advantages of \(a\) in
menu 1 and \(d\) in menu 5 over \(b\), respectively,
\[
 \frac{-1+15\gamma-2\gamma^2-\gamma^3-\gamma^4}{S_5},
 \qquad
 \frac{16\gamma^4-1}{S_5},
 \qquad S_5=1+\gamma+\gamma^2+\gamma^3+\gamma^4 .
\]
The first numerator is at least \(11\gamma-1>0\), and the second is
positive for \(\gamma>1/2\). Thus \(\pi^*\) solves the Bellman equation
with \(c\) fixed in menu 2, which we have shown to be strictly optimal.
This proves uniqueness in the last regime. The cycle means of \(\pi^0\),
\(\pi^C\), and \(\pi^*\) are \(19/3\), \(6\), and \(7\). Moreover,
\(\pi^*\) is optimal for every discount factor sufficiently close to
one. Multiplying its discounted dominance by \(1-\gamma\) and letting
\(\gamma\uparrow1\) gives average-reward dominance over every stationary
policy. A ranking that puts \(a,c,d\) above \(b\) implements it for the
informed coarse oracle.

\emph{Part (ii). Exact myopia.}
At \(\gamma=0\), the vector of expected dynamic payoffs at any finite
sensitivity is constant at \((0,1,17,0)\) in action order \((a,b,c,d)\).
The unique limiting policy is therefore \(\pi^0\). For fixed finite
sensitivity, every joint trajectory converges to the corresponding
myopic equilibrium. Each valuation error solves
\(\dot e_j=-(D_j^\beta/p_j)e_j\), where the factor is bounded below by a
positive constant on the trajectory's bounded valuation set. The empirical
frequencies then converge by their linear equations. These equations
also give joint Lyapunov stability, since the valuation errors decrease
in absolute value and the stationary frequencies depend continuously on
valuations. Proposition~\ref{prop:continuous-approximation} gives
almost-sure convergence from every prior and initial menu.

\paragraph{Stationary observations and limiting equilibria in parts (ii) and (iii).}
In this proof write \(a,b,c,d\) also for the four respective valuations.
Let \(u,w,z\) denote the probabilities of taking \(a,b,d\) in menus
1, 2, 5, respectively, and \(W_i\) the centered continuation in menu \(i\).
Counting visits on one excursion from menu 1, define
\[
 k=1-u+u(1-w)z,\qquad h=1-k,\qquad C_0=u(1-w)+k,\qquad
 Z=3-uw+2u(1-w)z .
\]
The expected numbers of visits to the five menus are
\((1,u,k,k,u(1-w))\), whose sum is \(Z\). The stationary class frequencies
are \(D=(u,2-u,C_0,u(1-w)z)/Z\). Conditioning on each selected action gives
\begin{equation}
\begin{aligned}
 G_a&=\gamma W_2,& G_d&=\gamma b,\\
 G_b&=1+\gamma\frac{(1-u)b+kc+hW_1}{2-u},&
 G_c&=17+\gamma\frac{u(1-w)W_5+kW_1}{C_0}.
\end{aligned}
\label{welg:map}
\end{equation}
For example, each excursion beginning with \(b\) contains two choices of
\(b\), while each excursion beginning with \(a\) contains one. Counts of
\(b\) followed by menus 3, 4 and 1 are respectively \(1-u,k,h\) in
expectation, which gives its conditional continuation in \eqref{welg:map}.

At \(\gamma=0\) the finite-sensitivity equilibrium has
\(u=z=(1+e^\beta)^{-1}\) and \(w=(1+e^{16\beta})^{-1}\).
Realized average reward equals the empirical share of \(b\) plus
seventeen times that of \(c\). Its almost-sure limit at this sensitivity
is therefore
\[
 \frac{2-u+17[1-uw+u(1-w)z]}{3-uw+2u(1-w)z}.
\]
As \(\beta\to\infty\), the invariant law puts mass \(1/3\) on each of
menus 1, 3 and 4, and the reward tends to \(19/3\).

Fix \(0\le\gamma<1\). Along any sequence of SMVE with
\(\beta\to\infty\), take convergent subsequences of valuations and policies.
Valuations belong to \([0,17/(1-\gamma)]^4\) by the minimum and maximum
fixed-point inequalities, and \(b\ge1\). In the limit, choices maximize
valuations, \(a=\gamma\max(b,c)\), and \(d=\gamma b<b\), so \(z=0\).
These last two valuation identities follow from the finite-sensitivity
equations even when an action's limiting frequency vanishes.
If \(b\ge c\), then \(a<b\) and \(u=0\). Substitution gives
\(b=1+\gamma(b+c)/2\) and \(c=17+\gamma b\), implying
\(c-b=32/(2+\gamma)>0\). Hence \(c>b\), \(w=0\), and \(a=\gamma c\).
With \(m=\max(a,b)\), the two remaining equations become
\[
 b=1+\gamma\frac{(1-u)(b+c)+um}{2-u},\qquad
 c=17+\gamma[(1-u)m+ub].
\]
If \(u=0\), then \(m=b\) and \(b=1+\gamma(b+c)/2\). If \(u=1\),
then \(m=a\) and \(b=1+\gamma a\). In either case \(c=17+\gamma b\),
\(a=\gamma c\), and \(d=\gamma b\). Solving for \(b\) gives the two
valuations in the lemma and the respective gaps
\[
 a-b=\frac{15\gamma-2}{2+\gamma}\quad(u=0),\qquad
 a-b=\frac{16\gamma-1}{1+\gamma+\gamma^2}\quad(u=1).
\]
The myopic policy requires the first gap to be nonpositive, and the
policy taking only \(a\) requires the second to be nonnegative.
For \(0<u<1\), indifference gives \(a=b=\gamma c\).
Substitution gives \(c=17+\gamma b\), \((1-\gamma)b=2-u\), and
\(u=(2-15\gamma)/(1+\gamma)\). This probability is strictly between
zero and one precisely on \(1/16<\gamma<2/15\). For each candidate the
limiting menu frequencies are \((1,u,1-u,1-u,u)/3\), giving average
reward \((19-u)/3\).

First consider candidates with strict gaps. On a small ball about
either strict candidate the logit errors and their derivatives vanish
uniformly as \(\beta\to\infty\), and both denominators in
\eqref{welg:map} stay bounded away from zero. The two corresponding
affine limits of \(G^\beta\) are
\[
 H_0(v)=(\gamma c,1+\gamma(b+c)/2,17+\gamma b,\gamma b),\qquad
 H(v)=(\gamma c,1+\gamma a,17+\gamma b,\gamma b).
\]
The convergence is in \(C^1\) on compact sets with the respective
rankings. Each affine map fixes its candidate and has sup-norm
contraction modulus \(\gamma\). For all sufficiently large \(\beta\)
the corresponding ball thus contains exactly one SMVE, of fixed-point
index \(+1\). In the open coexistence interval there are two such
disjoint balls. Since \(I-G^\beta\) has degree one on the enlarged
reward box (Appendix~\ref{app:equilibrium-structure}), there is also a
fixed point outside both balls. Any limit of a subsequence of these
remaining fixed points has the interior probability just computed.
This realizes the mixed LSMVE.

At the two cutoffs we must determine which tied valuations arise as
limits of logit equilibria. Write \(x=a-b\), \(x_+=\max(x,0)\),
\(y=c-b\), and \(L=(1-\gamma)b\) at the finite-sensitivity equilibrium.
At either fixed cutoff all candidate limits have \(c>b>d\), so \(w,z\)
are exponentially small. The centered continuations differ from their
menu maxima by at most \(\log(2)/\beta\). Boundedness and
\eqref{welg:map} therefore give, up to \(O(1/\beta)\) errors,
\[
 x=\gamma y-L,\qquad
 L=1+\gamma\frac{(1-u)y+u x_+}{2-u},\qquad
 y=17-L+\gamma(1-u)x_+ .
\]
Eliminating \(y,L\) yields
\[
 [2-u+\gamma(1-u)]x-
 \gamma[\gamma-(1+2\gamma)u]x_+
 =15\gamma-2+(1+\gamma)u+O(1/\beta).
\]
The slope of the left side in \(x\) is positive and bounded away from
zero on either side of zero, uniformly in \(u\). At \(\gamma=1/16\)
the leading right side is \((1+\gamma)(u-1)\le0\), so \(\beta x\) is
bounded above. Since \(\beta x=\log(u/(1-u))\), this excludes \(u\to1\).
At \(\gamma=2/15\) the leading right side is \((1+\gamma)u\ge0\),
so \(\beta x\) is bounded below and \(u\to0\) is excluded.

For the patient range in part~(iii), write
\(v^\circ=(a^\circ,b^\circ,c^\circ,d^\circ)\) for the fixed point of
\(H\), with \(b^\circ=(1+17\gamma^2)/(1-\gamma^3)\). The gaps
\(c^\circ-a^\circ,a^\circ-b^\circ,b^\circ-d^\circ\) have numerators
\(17+\gamma,16\gamma-1,1+17\gamma^2\), respectively, over
\(1+\gamma+\gamma^2\). For each fixed \(1/2<\gamma<1\), all
subsequential equilibrium limits equal \(v^\circ\). Hence every SMVE
eventually lies in the contraction ball just constructed, and the unique
SMVE valuation tends to \(v^\circ\). The \hyperref[welg:uniform-patient]{proof
of part~(iii)} below gives a single sensitivity threshold for uniqueness
and global attraction throughout \(1/2<\gamma<1\).

\emph{Bounds on joint limit sets.}
For each fixed \(\beta<\infty\), a discounted reward
box enlarged to include the initial valuations is forward invariant. The
positive continuous frequencies \(D_j^\beta\) then have a positive lower
bound along the trajectory, as do the empirical frequencies by
\(\dot p_j=D_j^\beta-p_j\). The joint omega-limit set \(K\) is compact and
invariant. At an extremum of a valuation coordinate over \(K\), the
corresponding residual vanishes. Indeed a complete orbit through that point
stays in \(K\), and the factor \(D_j^\beta/p_j\) is positive. Applying
this observation to the smallest and largest valuations on \(K\) bounds
its valuation projection in \([0,17/(1-\gamma)]^4\), independently of
initial conditions and sensitivity.

\paragraph{Part (ii). Global attraction when the limiting policy is myopic.}
On \(0\le\gamma\le1/16\) the gaps at the fixed point of \(H_0\) are
uniformly strict. In particular \(b-a\ge17/33\), \(c-b=32/(2+\gamma)\),
and \(b-d=(2+17\gamma)/(2+\gamma)\). The local contraction above
therefore supplies an equilibrium \(v^\beta\) near this branch at a
common high sensitivity threshold. On any common compact convex region
with uniform positive gaps \(b-a,c-b,b-d\), the map \(G^\beta\) is a
contraction for all sufficiently large \(\beta\), uniformly in these
discounts. If this region contains \(v^\beta\) and the valuations of a
forward orbit, then along that orbit
\[
 D^+\|v-v^\beta\|_\infty
 \le -(1-q)\min_j(D_j^\beta/p_j)\,\|v-v^\beta\|_\infty ,
\]
where \(q<1\) bounds the contraction modulus. Each update rate is
bounded below at the fixed sensitivity, so the orbit converges to the
joint equilibrium. The same estimate on a small valuation ball, with
the linear frequency equations, gives joint local asymptotic stability.
It therefore suffices to find such a forward orbit in each joint
omega-limit set \(K\). A trajectory accumulating at this locally stable
equilibrium enters its basin.

For \(0\le\gamma\le1/20\), the conditional equations at coordinate
extrema on \(K\) give \(a,d\le17/19<1\le b\le36/19<17\le c\). The
convex hull of its valuation projection and \(v^\beta\) therefore
has the requisite gaps. Now take \(1/20\le\gamma\le1/16\). The same
reward bounds give
\[
  1\le b\le32/15,\qquad d\le(32/15)/16,\qquad c\ge17 .
\]
At their maxima, \(A=\max_K a\) and \(C=\max_K c\) satisfy
\(A\le\gamma C\) and \(C\le17+\gamma\max(A,32/15)\).
Thus \(A\le\max\{17\gamma/(1-\gamma^2),17\gamma+\gamma^2(32/15)\}
\le257/240\).

Let \(T=5/4\) and \(\xi_\beta=\log(2)/\beta\). From \eqref{welg:map},
\(W_1\ge b-\xi_\beta\), \(k\ge1-u\), and \(c\ge17\) give
\[
 R_b:=G_b^\beta-b
 \ge1-(1-\gamma)b+\gamma\frac{(1-u)(17-b)}{2-u}
       -\gamma\xi_\beta .
\]
For \(b\le T\) and \(u\le2/3\) this is at least
\(3/320-\xi_\beta/16>0\) at sufficiently large \(\beta\).
At the face \(b=T\) one has \(a\le257/240<T\), hence \(u<1/2\).
The portion of \(K\) with \(b\ge T\) is therefore forward invariant.
There all three rankings hold by uniform positive margins. If this
portion is nonempty, the contraction estimate applies on the convex hull
of its valuation projection and \(v^\beta\).

To exclude the remaining case, suppose \(M=\max_K b<T\).
At a point attaining \(M\) the residual \(R_b\) vanishes, hence
\(u>2/3\) and \(M<A\). Since also \(\max_K d\le\gamma M\), the extrema
now give \(C\le17+\gamma A\) and
\(A\le17\gamma/(1-\gamma^2)\le1/(1-\gamma)\). At a minimum of \(b\),
the same residual inequality gives
\(\min_K b\ge(1-\gamma\xi_\beta)/(1-\gamma)\). Consequently everywhere
on \(K\)
\[
 \beta(a-b)\le\frac{\gamma\log 2}{1-\gamma}\le\frac{\log 2}{15},
\]
which by the logit formula implies \(u<2/3\). This contradicts the
choice probability at the maximum. Every joint limit set thus contains
the locally stable equilibrium near the myopic policy, and the original
trajectory converges to it. Applying this argument to constant orbits
also proves uniqueness at each sufficiently large finite sensitivity.

Proposition~\ref{prop:continuous-approximation} gives almost-sure
convergence of the discrete recursion at each such parameter pair. Since
the strict equilibrium gaps are uniform on \([0,1/16]\),
\((u,w,z)\to(0,0,0)\) uniformly as \(\beta\to\infty\). The excursion
shares then give uniform convergence of the stationary reward to \(19/3\).
At each fixed pair the empirical shares give almost-sure convergence of
realized average reward to that stationary reward.

\phantomsection\label{welg:uniform-patient}
\paragraph{Part (iii). A uniform threshold for patient learning.}
Take any sequence \(\beta_n\to\infty\), any \(1/2<\gamma_n<1\), and a
joint omega-limit set \(K_n\) at each parameter pair. We show that for
all sufficiently large \(n\) every such set consists of the unique,
locally asymptotically stable equilibrium. When \(\gamma_n\le24/25\),
the valuations lie in a common bounded set. For higher discounts, the
common level of valuations can grow as \(\gamma_n\to1\). We first bound
the scaled level \((1-\gamma_n)b\), then use valuation differences to
identify the limiting choices. Below we suppress the index \(n\) when
working with a single member of the sequence.

For a lower bound, keep the weights in \eqref{welg:map} arbitrary and
evaluate the continuations at the menu maxima of \(v^\circ\). The resulting
\(a,d\) assessments equal \(a^\circ,d^\circ\), and the \(c\) assessment is
at least \(c^\circ\), since both continuations are at least \(b^\circ\).
The excess of the \(b\) assessment over \(b^\circ\) is
\[
 \frac{\gamma}{2-u}\left[(1-u)(b^\circ+c^\circ-2a^\circ)
          +u(1-w)z(c^\circ-a^\circ)\right]\ge0,
\]
since \(b^\circ+c^\circ-2a^\circ=3(6-5\gamma)/(1+\gamma+\gamma^2)>0\).
Monotonicity and translation covariance of menu maxima, together with the
binary centering error, now imply
\[
 G_j^\beta(v)\ge v_j^\circ+\gamma\min_i(v_i-v_i^\circ)
            -\gamma\log(2)/\beta .
\]
At the smallest valuation error on \(K\) the residual vanishes, hence
all coordinates on \(K\) satisfy
\(v_j\ge v_j^\circ-\gamma\log(2)/[\beta(1-\gamma)]\).

Write \(R_j=G_j^\beta-v(j)\) and \(\lambda_j=D_j^\beta/p_j\), so
\(\dot v(j)=\lambda_jR_j\). On a complete orbit in \(K\), the frequency
equations give
\[
 p_j(t)=\int_0^\infty e^{-s}D_j^\beta(v(t-s))\,ds .
\]
For upper bounds let \(A,M,C,D\) be the coordinate maxima of \(a,b,c,d\)
on \(K\), and put \(L_M=(1-\gamma)M\). The lower bound just proved gives
\[
 L_M\ge\frac{1+17\gamma^2}{1+\gamma+\gamma^2}
                -\frac{\gamma\log 2}{\beta}.
\]
The fraction is increasing on \([1/2,1]\) and equals \(3\) at \(1/2\).
We have \(D\le\gamma M\) and \(A\le\gamma\max(C,M)\). If \(C\le M\),
then every continuation at a maximum of \(b\) is at most \(M\),
contradicting \(L_M>1\). Thus \(Y:=C-M>0\).

At a maximum of \(c\), we have \(w\le1/2\). Write \(\theta=u(1-w)\), so
\(k=1-u+\theta z\), \(\theta+k\ge1/2\), and \(\theta z/(\theta+k)\le1/2\).
The centered continuation satisfies
\[
 W_1-M\le(a-M)_+,\qquad
 W_5-M\le(1-z)b+zd-M\le-zL_M .
\]
The bound for \(W_5\) uses the fact that the centered log-sum-exp is at
most the expected valuation under logit choice. Also
\((1-u)(a-M)_+\le1/(e\beta)\), since \(b\le M\). In the numerator
\(\theta W_5+(1-u+\theta z)W_1\) of the conditional continuation for
\(c\), pair \(\theta W_5\) with \(\theta z W_1\). Using \(A\le\gamma C\)
gives
\[
 Y\le 17-L_M+\tfrac{\gamma}{2}[\gamma Y-2L_M]_++O(1/\beta).
\]
In particular \(Y\) is uniformly bounded. At a maximum of \(b\) we have
\(z\le e^{-\beta L_M}\). The two excess continuations \(c-M\) and
\(W_1-M\) are bounded above by \(Y\) and \((\gamma Y-L_M)_+\).
Their weights in \eqref{welg:map} are \(k/(2-u)\) and \((1-k)/(2-u)\).
The terms involving \(\theta z\) contribute at most \(o(1)\) to the
upper bound, leaving a convex combination of \(Y/2\) and
\((\gamma Y-L_M)_+\). Consequently
\[
 L_M\le1+\gamma\max\{Y/2,(\gamma Y-L_M)_+\}+o(1).
\]

In terms of \((M,C)\), the two bounds just obtained read
\[
 \begin{aligned}
 M&\le1+\gamma\max\{(M+C)/2,\gamma C\}+o(1),\\
 C&\le17+\gamma\max\{M,\gamma(M+C)/2\}+o(1).
 \end{aligned}
\]
The right-hand side without errors is order preserving and is a
sup-norm contraction with modulus at most \(\gamma\). Its fixed point is
\[
 \overline B=\frac{2+17\gamma}{(1-\gamma)(2+\gamma)},\qquad
 \overline C=17+\gamma\overline B .
\]
Indeed \(\overline B-\gamma(\overline B+\overline C)/2=1\) and
\(\overline B-(1+\gamma^2\overline C)=3\gamma(6-5\gamma)/(2+\gamma)>0\).
Thus \(\Delta=\max\{0,M-\overline B,C-\overline C\}\) satisfies
\(\Delta\le\gamma\Delta+o(1)\). In particular,
\((1-\gamma)M\le(2+17\gamma)/(2+\gamma)+o(1)\) on the entire patient
interval.

\emph{Discount factors up to \(24/25\).}
Consider first a subsequence with \(\gamma_n\le24/25\). Here
\(\Delta=o(1)\), so \(A\le\gamma C\) and \(D\le\gamma M\) give
\[
 (A,M,C,D)\le
 (\gamma\overline C,\overline B,\overline C,\gamma\overline B)+o(1).
\]

The fixed-point and contraction arguments for \(G^\beta\) above also
apply along this subsequence. To see uniformity, take a further
subsequence with \(\gamma_n\to g\in[1/2,24/25]\). The reward box is
uniformly bounded, so the limiting fixed-point equations give precisely
\(v^\circ(g)\), including at \(g=1/2\). Its three policy gaps are
strict there as well. The affine map \(H\) has norm of its derivative at
most \(24/25\), and the \(C^1\) approximation is uniform on compact
regions with fixed strict gaps. Hence for all sufficiently large \(n\)
there is a unique equilibrium valuation \(v^\beta\), and
\(v^\beta-v^\circ(\gamma)\to0\).

Suppose a compact invariant subset has \(a-b,\ c-b,\ b-d\) bounded below
by positive margins independent of large \(\beta\). Intersect the valuation
box with the three half-spaces obtained by choosing margins smaller than
these bounds and the gaps at \(v^\circ\). The resulting compact convex set
also contains the equilibrium valuation \(v^\beta\) for large \(\beta\).
There \(G^\beta-H\to0\) in \(C^1\) and \(\|DH\|_\infty=\gamma\le24/25\),
so the Lipschitz constant of \(G^\beta\) is at most \((1+\gamma)/2\)
for all sufficiently large \(n\). Along a
complete orbit in the subset, the upper right derivative therefore satisfies
\[
 D^+\|v-v^\beta\|_\infty
 \le -\tfrac{1-\gamma}{2}\min_j\lambda_j\,\|v-v^\beta\|_\infty .
\]
At each fixed finite \(\beta\) the minimum rate has a positive lower bound
on the compact subset. Integrating from time \(-T\) and letting \(T\to\infty\)
gives \(v=v^\beta\), and then the frequency formula gives
\(\mathbf p=D^\beta(v^\beta)\). Thus the subset consists of the joint
equilibrium. The same estimate on a small valuation ball about \(v^\beta\)
keeps the ball invariant and gives exponential decay of valuation errors.
The linear frequency equations then give local asymptotic stability of
the joint equilibrium. Any trajectory whose limit set contains this point
therefore converges to it.

\emph{Strict rankings on the limit set.}
Write \(\overline D=\gamma\overline B\). We use the three inequalities
\[
 c^\circ-\overline B>0,\qquad
 (2-\gamma)b^\circ-\overline D>0,\qquad
 17\gamma-1+\gamma^2(a^\circ-\overline C)>0 .
\]
Multiplying their left sides by \((1-\gamma)(2+\gamma)(1+\gamma+\gamma^2)\)
gives, respectively,
\[
 \begin{aligned}
 P_1(t)&=32-18t^2-17t^3,\\
 P_2(t)&=4-2t+48t^2-19t^3-34t^4,\\
 P_3(t)&=-t^5-33t^4+17t^3-17t^2+33t-2
 \end{aligned}
\]
at \(t=\gamma\). All three polynomials are concave on \([1/2,24/25]\),
as direct differentiation shows. Each exceeds \(1/5\) at both endpoints,
so all three margins are positive throughout the interval. We will also use
\(a^\circ-\overline D=\gamma(c^\circ-\overline B)>0\) and
\[
 (1-\gamma)b^\circ-2
 =\frac{(3\gamma-1)(5\gamma+1)}{1+\gamma+\gamma^2}>0 .
\]

\emph{Comparing the updates of \(b\) and \(d\).}
The lower bound on \(c\) and upper bound on \(b\) give \(c>b\) by a
uniform positive margin, so \(w=o(1)\) uniformly on these sets as
\(\beta\to\infty\). The excursion counts give the exact ratios
\[
 \frac{D_d^\beta}{D_b^\beta}=\frac{u(1-w)z}{2-u}\le z,\qquad
 \frac{D_c^\beta}{D_b^\beta}=\frac{1-uw+u(1-w)z}{2-u}.
\]
Integrating the first inequality along the past of a complete orbit gives
\(p_d/p_b\le\max_K z\).

Suppose the minimum of \(b-d\) has no uniform positive lower bound for
all sufficiently large \(\beta\). Take \(\beta_n\to\infty\), joint limit
sets \(K_n\), and points maximizing \(d-b\) on \(K_n\) at which the
maxima have a nonnegative limit. A subsequence exists by boundedness.
At these points \(b\le\overline D+o(1)<a^\circ\), so \(u=1-o(1)\).
Because \(z\) increases with \(d-b\), \(z=\max_{K_n}z>0\) there. Hence
\[
 \frac{\lambda_d}{\lambda_b}
 =\frac{D_d^\beta}{D_b^\beta}\frac{p_b}{p_d}
 \ge\frac{u(1-w)}{2-u}=1-o(1).
\]
The residual \(R_d=\gamma b-d\) is at most
\(-(1-\gamma)b^\circ+o(1)\). In \eqref{welg:map}, \(u\to1\) and
\(w\to0\) make the continuation following \(b\) a convex combination
of \(a\) and \(c\), up to \(o(1)\). Both are at least \(a^\circ-o(1)\).
Thus \(R_b\ge 1+\gamma a^\circ-\overline D-o(1)
=b^\circ-\overline D-o(1)\). At a maximum of \(d-b\) its derivative
along a complete orbit vanishes, but the estimates give
\[
 \frac{\dot d-\dot b}{\lambda_b}
 \le \overline D-(2-\gamma)b^\circ+o(1)<0 .
\]
This proves the uniform positive lower bound on \(b-d\). Hence
\(z=o(1)\) uniformly on the limit sets as well.

\emph{Comparing the updates of \(c\) and \(b\).}
The second frequency ratio now gives
\((2-u)D_c^\beta/D_b^\beta=1+o(1)\). Since \(2-u\ge1\), the same
integral formula implies \(p_c/p_b\le1+o(1)\), and therefore
\((2-u)\lambda_c/\lambda_b\ge1-o(1)\).

If \(\gamma c-b\) has no uniform positive lower bound, choose minimizers
on \(K_n\) with a nonpositive limiting minimum. Then
\(c\le b/\gamma+o(1)\) and \(b\ge a^\circ-o(1)\). Each menu following
\(c\) contains \(b\), so its centered continuation is at least
\(b-\log(2)/\beta_n\). It follows that
\[
 \gamma R_c\ge17\gamma-(1-\gamma^2)b-o(1)
 \ge17\gamma-(1-\gamma^2)\overline B-o(1)
 =\frac{15\gamma-2}{2+\gamma}-o(1)>0 .
\]
With \(m=\max(a,b)\) and \(w,z=o(1)\), \eqref{welg:map} gives
\[
 (2-u)R_b=(1-u)[2+\gamma(b+c)-2b]+u[1+\gamma m-b]+o(1).
\]
The first bracket is at most \(2-(1-\gamma)b+o(1)<0\). If \(m=b\),
the second bracket is \(1-(1-\gamma)b<0\). If \(m=a\), then
\[
 \gamma R_c-[1+\gamma a-b]
 \ge17\gamma-1+\gamma^2 b-\gamma a-o(1)
 \ge17\gamma-1+\gamma^2(a^\circ-\overline C)-o(1)>0 .
\]
Thus \(\gamma R_c\) exceeds both brackets by a fixed positive margin.
It is positive and bounded at the chosen points, so the update-rate
bound implies
\[
 \frac{2-u}{\lambda_b}(\gamma\dot c-\dot b)
 \ge\gamma R_c-(2-u)R_b-o(1)>0 .
\]
This contradicts differentiation at a minimum along a complete orbit.
Hence \(\gamma c-b\ge\eta\) for some \(\eta>0\) on every limit set at
all sufficiently large sensitivities.

\emph{Entry into the region \(a>b,\ c>b,\ b>d\).}
Choose \(0<\varepsilon<\eta/2\) so that
\(1+\gamma\varepsilon<(1-\gamma)b^\circ\). Wherever
\(a-b\le\varepsilon\) on a limit set, \(R_a=\gamma W_2-a
\ge\eta-\varepsilon-o(1)>0\). At \(a-b=\varepsilon\) we also have
\(u=1-o(1)\), and hence
\(R_b=1+\gamma a-b+o(1)\le1+\gamma\varepsilon-(1-\gamma)b^\circ
+o(1)<0\). The flow can cross this boundary only towards larger
\(a-b\). A complete orbit through a point with \(a-b\le\varepsilon\)
would therefore have \(a-b\le\varepsilon\) at all previous times.
For each fixed \(\beta\), \(\lambda_a\) is bounded away from zero on
the compact set \(K\). Thus \(\dot a=\lambda_aR_a\) would be bounded
below by a positive constant on the entire past orbit, contrary to the
boundedness of \(a\).

All three rankings now hold by fixed positive margins on every joint
limit set. The contraction estimate proves convergence in this range.

\emph{Discount factors from \(24/25\) to one.}
Now take any subsequence with \(24/25\le\gamma_n<1\). Let
\(m=\min_K b\), \(L=(1-\gamma)m\), and \(\ell=(1-\gamma)b\).
Our lower valuation bound gives \(L>23/4\) for all sufficiently large
\(n\), by evaluating \((1+17\gamma^2)/(1+\gamma+\gamma^2)\) at \(24/25\).
Together with the upper bound on \(L_M\), this gives
\[
 23/4<L\le\ell\le L_M\le\frac{2+17\gamma}{2+\gamma}+o(1)
                    \le19/3+o(1)<51/8 .
\]

\emph{Entry from a minimum of \(b\).}
Every menu following \(c\) contains \(b\), and menu 2 following \(a\)
contains \(c\). At their respective minima this gives
\(c\ge17+\gamma m-O(1/\beta)\) and
\(a\ge17\gamma+\gamma^2m-O(1/\beta)\) throughout \(K\). Substituting
the upper bound on \(L\) yields
\[
 c-m\ge \frac{32}{2+\gamma}-o(1),\qquad
 a-m\ge \frac{15\gamma-2}{2+\gamma}-o(1).
\]
The two fractions are at least \(32/3\) and \(155/37\), respectively.
On the strip \(b\le m+1\), this gives \(u=1-o(1)\) and \(w=o(1)\).
If \(d\ge b\) there, then \(z\ge1/2\). In the conditional continuation
for \(b\) the weight on \(c\) is at least \(1/2-o(1)\), and the
combined weight on \(c,W_1\) is \(1-o(1)\). Using \(W_1\ge a-\log(2)/\beta\)
and the two lower bounds gives
\[
 R_b\ge 1-\frac{19}{3}-(b-m)
       +\frac{24}{25}\frac{155/37+32/3}{2}-o(1)>0,\qquad
 R_d=\gamma b-d<0.
\]
The part of the strip with \(d\ge b\) would be backward invariant, since
\(b\) increases and \(d-b\) decreases there under the forward flow.
Since both \(R_b\) and \(\lambda_b\) are bounded away from zero there,
following a complete orbit backwards would take \(b\) below \(m\). Hence \(d<b\) throughout the strip.

At a point minimizing \(b\), the residual \(R_b\) vanishes. The conditional
continuation above \(m\) is at least
\(\min(c-m,a-m-\log(2)/\beta)/(2-u)\). Since \(u=1-o(1)\) and
\(c-m\ge32/3-o(1)\), this bounds \(a(0)-m\) by
\((L-1)/\gamma+o(1)\le16/(2+\gamma)+o(1)\). Thus the most that \(a\)
can fall from this initial point is
\[
 F_\gamma+o(1),\qquad
 F_\gamma=\frac{18-15\gamma}{2+\gamma}\le\frac{45}{37}.
\]
Write \(x=a-b,\ y=c-b,\ s=c-a\), and \(\delta=1/16\). We seek entry into
\[
 \mathcal P=\{\,\delta\le x\le10,\quad 27/4\le y\le15,\quad
                        0\le s\le23/2,\quad d\le b\,\}.
\]
If \(c(0)\le m+15\), the initial point belongs to \(\mathcal P\) by the
bounds just proved. Otherwise follow its complete orbit backwards, using
elapsed time \(\tau=\int_t^0\lambda_b(r)\,dr\) for \(t\le0\). While
\(c\ge m+15,\ b\le m+1,\ a\le a(0)\), we have
\[
 \begin{aligned}
 R_a&\ge15\gamma-\frac{2+17\gamma}{2+\gamma}
                  -\frac{16}{2+\gamma}-o(1)>5/2,\\
 R_b&\ge-\gamma F_\gamma-(b-m)-o(1).
 \end{aligned}
\]
The second inequality follows by using the lower bound
\((15\gamma-2)/(2+\gamma)\) for both excess continuations above \(m\),
up to \(o(1)\). The excursion counts give \(D_a/D_b=u/(2-u)\le1\).
Integrating over the past gives \(p_a\le p_b\), so
\(\lambda_a/\lambda_b\ge1-o(1)\) on the strip. In backward time \(a\)
therefore falls by at least \((5/2-o(1))\tau\), preserving \(a\le a(0)\).
Meanwhile \(b-m\le(45/37+o(1))(e^\tau-1)\). At \(\tau=1/2\) the
fall in \(a\) would exceed \(45/37+o(1)\), while \(b-m<0.8\).
Thus \(c=m+15\) is reached first. At that point \(m\le b<m+0.8\) and
\(155/37-o(1)\le a-m\le200/37+o(1)\). These bounds put the point in
\(\mathcal P\).

\emph{Preserving the rankings.}
In this set \(u=1-o(1),\ w=o(1),\ 0<z\le1/2\).
The five-menu conditional equations give, up to uniform \(o(1)\) errors,
\[
 R_a=\gamma y-\ell-x,\qquad
 R_b=1-\ell+\gamma[(1-z)x+zy],\qquad
 R_c=17-\ell-y+\frac{\gamma zx}{1+z}.
\]
The last residual includes observations of \(c\) in both menu 2 and
the singleton menu 4. The excursion counts give
\(D_a\le D_b,\ D_c\le2D_b,\ D_d\le D_b\) for every policy. Integration
along a complete orbit gives the same inequalities for the empirical
shares. Combining them with the current share ratios gives
\[
 \lambda_a/\lambda_b\ge1-o(1),\qquad
 \lambda_c/\lambda_b\ge(1+z)/2-o(1),\qquad
 \lambda_d/\lambda_b\ge1/2-o(1)\quad\text{on }d=b
\]
(the first two bounds hold throughout \(\mathcal P\)).
We check the signs of the derivatives on the boundary, suppressing
uniform \(o(1)\) errors in the residuals.

\begin{itemize}
\item At \(x=\delta\), \(R_a\ge(24/25)(27/4)-51/8-\delta>0\), and
\(R_a-R_b=\gamma(1-z)(y-x)-1-x>0\). The bound on \(\lambda_a/\lambda_b\) gives
\(\dot x>0\). At \(x=10\), \(R_a\le15-23/4-10<0\) and
\(R_b\ge1-51/8+(24/25)10>0\), since \(y\ge x\).
\item At \(s=0\), \(R_a<0<R_c\) because \(y=x\le10\).
At \(s=23/2\),
\(R_a=23\gamma/2-(1-\gamma)x-\ell>0\) and
\(R_c\le17-23/4-23/2<0\).
\item At \(y=27/4\), \(R_c>0\) and, since \(x\le y\),
\[
 R_c/2-R_b\ge(15+\ell)/2-(\gamma+1/2)y\ge 1/4.
\]
Hence \(\dot y>0\).
At \(y=15\), \(x\ge7/2\) and \(R_c\le17-23/4-15+10/3<0\).
The expression \((1+z)R_c/2-R_b\) is affine in \(z\) with slope
\((17-\ell-y)/2+\gamma(3x/2-y)<0\). Its value at zero is
\(\ell/2-\gamma x\le51/16-(24/25)(7/2)<0\). Since \(R_c<0\), the
lower bound on \(\lambda_c/\lambda_b\) now gives \(\dot y<0\).
\item At \(d=b\), \(z=1/2,\ R_d=-\ell\), and \(R_b\ge1-\ell+\gamma y/2\).
Thus \((\dot d-\dot b)/\lambda_b\le\ell/2-1-\gamma y/2+o(1)<0\).
\end{itemize}
The strict margins give forward invariance of \(\mathcal P\) along
the orbit in \(K_n\) for all sufficiently large \(n\).

Let \(K'_n\) be the omega-limit set of this orbit, so
\(K'_n\subseteq K_n\cap\mathcal P\). On a complete orbit in \(K'_n\),
\(p_d/p_b\le\max_{K'_n}z\), since the exact share ratio is
\(D_d/D_b=u(1-w)z/(2-u)\le z\). At a point maximizing \(d-b\),
the logit probability \(z>0\) attains its maximum over \(K'_n\).
Consequently \(\lambda_d/\lambda_b\ge u(1-w)/(2-u)=1-o(1)\).
If \(b-d\le1/2\) at that point, then \(R_d\le1/2-\ell<0\) by the earlier
bound \(\ell>23/4\), while \(R_b\ge1-\ell-o(1)\).
The derivative of \(d-b\) divided by \(\lambda_b\) is therefore at most
\(-1/2+o(1)\), contradicting its vanishing at the maximum.
Hence \(b-d>1/2\) throughout \(K'_n\) for all sufficiently large \(n\).

The same reasoning applied to a constant orbit places every equilibrium
in this region with the same strict gaps. An equilibrium exists since
\(G^\beta\) is a continuous self-map of the discounted reward box.

\emph{Convergence within the invariant region.}
Suppress the index on \(K'_n\) and put \(\xi_\beta=\log(2)/\beta\),
\(\rho_\gamma=1-\gamma\).
Let \(U=(a,b,c)\), let \(P\) permute its entries as \(PU=(c,a,b)\), and
write \(r=(0,1,17)-\gamma\xi_\beta\mathbf 1\) and \(T_\gamma=\gamma P-I\). Put \(\epsilon=e^{-\delta\beta}\). On \(K'\),
\(1-u,w,z=O(\epsilon)\), so the three stationary frequencies are
\(1/3+O(\epsilon)\). The same holds for their historical frequencies
by integration over complete past orbits. Hence
\(\lambda_a,\lambda_b,\lambda_c=1+O(\epsilon)\). The excursion formulas
on the bounded \(a-b,c-b\) region give
\[
       \dot U=T_\gamma U+r+f,\qquad \|f\|_\infty\le C_1\epsilon .
\]
The constants \(C_i\) below are independent of the parameter pair.
For example \(W_5=b-\xi_\beta+O(e^{\beta(d-b)}/\beta)\), a bound that
holds however far \(d\) lies below \(b\). The three residuals are bounded
uniformly since \(\rho_\gamma b\) is bounded.

We use the following linear estimate twice. If a bounded complete
solution satisfies \(\dot E=T_\gamma E+F\), and
\(\bar E=(E_1+E_2+E_3)/3\), then
\[
 \rho_\gamma\|\bar E\|_\infty+\|E-\bar E\mathbf 1\|_\infty+
 \|\dot E\|_\infty\le C_2\|F\|_\infty ,
\]
where the suprema include all times. The mean solves
\(\dot{\bar E}=-\rho_\gamma\bar E+\bar F\). On the orthogonal plane the normal
matrix \(T_\gamma\) has eigenvalues with real part \(-1-\gamma/2\).
Integration from the infinite past on each subspace gives the first
two bounds, and the equation gives the derivative bound. Subtract the
constant affine equilibrium \(-T_\gamma^{-1}r\) in the preceding equation
for \(U\). This gives \(\sup_{K'}|\dot b|\le C_3\epsilon\).

For the rarely chosen action \(d\), abbreviate \(D_d^\beta(v(t))\) by
\(D_d(t)\). The product rule gives
\(\frac{d}{dt}(p_d d)=\gamma D_d b-p_d d\). Integration along a complete
orbit in \(K'\) gives
\[
 p_d(t)d(t)=\gamma\int_0^\infty e^{-s}D_d(t-s)b(t-s)\,ds,\qquad
 p_d(t)=\int_0^\infty e^{-s}D_d(t-s)\,ds .
\]
The probability measure with density \(e^{-s}D_d(t-s)/p_d(t)\) has
tail probability at most \(\min(1,e^{-s}/p_d(t))\) at age \(s\).
Integration bounds its mean by \(1+\log(1/p_d(t))\).
Let \(Q=\max_{K'}(b-d)\). The excursion formula gives
\(D_d\ge c_1 e^{-\beta Q}\) for an absolute \(c_1>0\), and the same
inequality holds for \(p_d\). Hence
\[
    |d-\gamma b|\le C_4(1+\beta Q)\sup_{K'}|\dot b|,
    \qquad Q\le 19/3+o(1)+C_5\epsilon(1+\beta Q).
\]
It follows that \(Q\) is bounded by an absolute constant. In particular
the mean age of the observations used for \(d\) is \(O(1+\beta)\)
throughout this discount range.

Choose an equilibrium \(v^*\) and let \(e=v-v^*\). Its fourth equation
is \(d^*=\gamma b^*\). Its valuation gaps from \(b^*\) and its scaled
level obey the same bounds as those on \(K'\). Write \(E=(e_a,e_b,e_c)\) and
\(\bar E=(e_a+e_b+e_c)/3\), and define
\[
 N=\sup_{K'}\left(\rho_\gamma|\bar E|+
     \|E-\bar E\mathbf 1\|_\infty+|e_d-e_b|\right).
\]
Subtracting the equilibrium equations for \(a,b,c\) gives
\(\dot E=T_\gamma E+F\) with
\(\|F\|_\infty\le C_6(1+\beta)\epsilon N\).
The difference between the conditional payoff map for \(a,b,c\) and
\(r+\gamma PU\) depends only on the three gaps from \(b\). Its first
derivatives in those gaps are \(O((1+\beta)\epsilon)\) on the line
segment joining \(v^*\) to any valuation from \(K'\), by the excursion
formulas, the bounded gaps and the strict margins. The remaining errors
come from multiplying \(T_\gamma E\) by \(\lambda_i-1=O(\epsilon)\).
The equilibrium residual is zero. These estimates yield the claimed
bound on \(F\).

Apply the linear estimate to \(E\). The rare-action integral also gives
\[
 |e_d-e_b|\le \rho_\gamma|e_b|+C_7(1+\beta)\sup_{K'}|\dot b| .
\]
Consequently \(N\le C_8(1+\beta)^2\epsilon N\). For large \(n\) the
coefficient is strictly below one, so \(N=0\). Each complete orbit in
\(K'\) has \(v=v^*\) and the historical frequency equation then gives
\(p=D(v^*)\). This argument applies also to any constant orbit and
therefore proves uniqueness.

At the joint equilibrium, the derivative of the valuation equations with
respect to empirical frequencies vanishes. The diagonal blocks of the
linearization are \(DG^\beta-I\) and \(-I\). Translation covariance
gives the exact valuation eigenvalue \(\gamma-1\) in the common direction
\(\mathbf 1\). The gap estimates give
\(DG^\beta-I=\gamma P_4-I+o(1)\), where
\(P_4(a,b,c,d)=(c,a,b,b)\). On the quotient by the common direction the
eigenvalues of \(\gamma P_4-I\) are \(-1\) and
\(-1-\gamma/2\pm i\sqrt{3}\gamma/2\). Their real parts stay at most
\(-1\) throughout this discount interval. Thus the joint equilibrium is
locally asymptotically stable for all sufficiently large \(n\). Since
\(K'_n\subseteq K_n\), the original trajectory accumulates at this
equilibrium, enters its basin, and converges. Starting the ODE at
\((v^*+s\mathbf 1,D^\beta(v^*))\) gives the exact valuation path
\(v(t)=v^*+s e^{-(1-\gamma)t}\mathbf 1\) with constant choice probabilities.

\emph{A common threshold and realized rewards.}
If no finite threshold worked throughout \(1/2<\gamma<1\), there would
be a sequence \(\beta_n\to\infty\) and discounts \(\gamma_n\) at which
uniqueness, local stability, or global attraction fails. A subsequence
would lie in one of the two ranges just treated, contradicting its
conclusion. Thus one \(\bar\beta\) works for every discount in the stated
interval. Proposition~\ref{prop:continuous-approximation} gives almost-sure
convergence of harmonic learning at each such pair, from every prior and
initial menu.

The realized reward on each date equals the indicator of choosing \(b\)
plus seventeen times the indicator of choosing \(c\). Since the empirical
shares differ from the prior-adjusted shares by \(O(1/n)\), their convergence
gives almost-sure convergence of realized average reward to
\(D_b^\beta(v^\beta)+17D_c^\beta(v^\beta)\). To see that this stationary
reward tends to \(6\) uniformly in \(\gamma\), consider again any sequence
\(\beta_n\to\infty\). For \(\gamma_n\le24/25\), the limiting equilibrium
argument on the compact discount interval gives \((u,w,z)\to(1,0,0)\).
For \(\gamma_n\ge24/25\), the uniform equilibrium gaps
\(a-b\ge1/16,\ c-b\ge27/4,\ b-d>1/2\) give the same limit. The
excursion counts then give \(D_b,D_c\to1/3\) in either range.

\end{proof}

\begin{proof}[Proof of Theorem~\ref{welg:thm}]
Since \(1/16<\alpha=(2-\sqrt3)/4\), the Bellman-optimal policy takes
neither investment throughout \([0,1/16]\) and takes both throughout
\((1/2,1)\). Parts (ii) and (iii) of Lemma~\ref{welg:lemma} give
the corresponding coarse limiting policies \(\pi^0\) and \(\pi^C\).
Their recurrent rewards give the stated averages.

Write \(R_\beta(\gamma)\) for the stationary average reward at the
unique coarse SMVE. The lemma gives uniform convergence to \(19/3\)
on the low-discount interval and to \(6\) on the patient interval.
Choose \(\bar\beta\) large enough for the convergence of learning in
both parts of the lemma and for both stationary rewards to be within
\(1/9\) of their respective limits. Then for all finite
\(\beta_L,\beta_H\ge\bar\beta\) and all discount pairs in the stated ranges,
\[
 R_{\beta_L}(\gamma_L)-R_{\beta_H}(\gamma_H)
 >\frac{19}{3}-6-\frac{2}{9}=\frac{1}{9}.
\]
At each such choice of parameters, each learner's realized average reward
converges almost surely to its stationary value from every prior and
initial menu. On the intersection of these two probability-one events
the strict inequality holds for the realized long-run averages. Taking
\(\beta_L=\beta_H\) gives the comparison at a common sensitivity.
The sensitivity threshold and the stationary welfare comparison are
uniform over the stated discount ranges. The speed at which learning
approaches equilibrium may depend on the discount factor.

For each fixed \(\gamma_H\in(1/2,1)\), the strict comparison with the
correctly specified patient policy also persists at sufficiently large
finite sensitivity. Its smoothed Bellman fixed point converges to the
ordinary Bellman fixed point (Section~\ref{sec:continuous-approximation}),
whose choices are strict. The excursion formula gives continuity of the
stationary reward.
\end{proof}

\phantomsection\label{welg:discount}
\paragraph{Discounted welfare from a common initial menu.}
Evaluate all policies at the patient discount \(\gamma=\gamma_H\in(1/2,1)\).
Write \(V_\gamma^\pi(i)\) for the objective discounted sum of rewards
under \(\pi\) from menu \(i\). For every \(\gamma_L\in[0,1/16]\) the
less patient learner's limiting policy is \(\pi^0\). Its three-date
cycle and that of \(\pi^C\) give
\[
 \Delta_\gamma:=V_\gamma^{\pi^0}(1)-V_\gamma^{\pi^C}(1)
 =\frac{(1+\gamma+17\gamma^2)-(17\gamma+\gamma^2)}{1-\gamma^3}
 =\frac{1-16\gamma+16\gamma^2}{1-\gamma^3}.
\]
The policies agree until the first visit to menu 1. From menus 2, 3, 4,
and 5 this takes two, two, one, and one dates, respectively. In menu
order the five value differences are therefore
\(\Delta_\gamma(1,\gamma^2,\gamma^2,\gamma,\gamma)\).
For \(1/2<\gamma<1\), these differences are all positive exactly when
\(\gamma>(2+\sqrt3)/4\). To compare the Bellman and myopic policies,
follow \(\pi^0\) until menu 1 and then switch permanently to \(\pi^*\).
The switch strictly improves on \(\pi^0\) from menu 1 because its choice
of \(b\) there is strictly Bellman-suboptimal. Every menu reaches 1
under \(\pi^0\) in finite time. Thus \(V_\gamma^{\pi^*}(i)>
V_\gamma^{\pi^0}(i)>V_\gamma^{\pi^C}(i)\) for every \(i\) at the
discount factors \((2+\sqrt3)/4<\gamma<1\).

For each fixed \(\gamma\) in this last interval, the strict ranking
persists at sufficiently large common finite sensitivity, uniformly over
\(\gamma_L\in[0,1/16]\). Indeed, the less patient learner's equilibrium
policy converges to \(\pi^0\) uniformly over that interval by the proof
of Lemma~\ref{welg:lemma}(ii). At the fixed patient discount the other
two equilibrium policies converge to \(\pi^*\) and \(\pi^C\).
The value \(V_\gamma^\pi=(I-\gamma P^\pi)^{-1}r^\pi\) is continuous
in the policy, and there are only five initial menus. Parts (ii) and
(iii) of the lemma give almost-sure selection of the respective coarse
policies from every prior and initial menu.

At \(\gamma=0.95=19/20\), the less patient learner's limiting advantage
is \(\Delta_\gamma=1920/1141\) from menu 1 and at least
\(\gamma^2\Delta_\gamma=8664/5705>0\) from every menu. These values
compare continuing under the selected policies from the same menu.

\paragraph{Value of commitment.}
Starting in menu 1, irrevocably forgoing \(a\) forces the path
\(1\to3\to4\to1\) on every excursion, with rewards \(1,1,17\).
Thus commitment yields an average of \(19/3\) and a discounted payoff
of \((1+\gamma+17\gamma^2)/(1-\gamma^3)\) under either representation.
Without commitment, for \(1/2<\gamma<1\), Lemma~\ref{welg:lemma} gives
averages \(7\) and \(6\) for the Bellman and coarse limiting policies,
respectively. Keeping \(a\) available therefore gains the Bellman
decision-maker \(7-19/3=2/3\) per date, while forgoing \(a\) gains the
coarse learner \(19/3-6=1/3\) per date. For the coarse learner the
discounted gain from commitment under the limiting policy is exactly
\(\Delta_\gamma\), positive for \((2+\sqrt3)/4<\gamma<1\).

\subsection{Patience in the two-state job market}
\label{app:welh-market}

\paragraph{The Bellman and informed coarse benchmarks.}
Let \(V_{\mathrm b}^*,V_{\mathrm n}^*\) denote the Bellman values.
No job pays more than 160. Taking \(C\) forever attains this bound in the
broad market, so \(V_{\mathrm b}^*=160/(1-\gamma)\). In the narrow market
the Bellman equation is
\[
V_{\mathrm n}^*=\max\{159+\gamma V_{\mathrm n}^*,\,60+\gamma V_{\mathrm b}^*\}
=\max\{159/(1-\gamma),\,60+\gamma V_{\mathrm b}^*\}.
\]
The two alternatives tie at \(\gamma=99/100\). Below this discount,
staying in the narrow market on \(A\) is strictly better. Above it,
taking \(B\) or \(D\) to regain access to the broad market next week
is strictly better. Since
\(V_{\mathrm n}^*<V_{\mathrm b}^*\), \(C\) is the unique broad-market
optimum when \(\gamma>0\), and ties with \(A\) at zero. The coarse
ranking \(C\succ B\succ A\succ D\) takes the process to broad-market
\(C\) within one week from either state and thereafter earns 160.
This is the unique stationary state-action frequency vector attaining
160. Positive weight on the narrow market lowers the wage, and any
positive weight on broad-market \(A\) induces positive narrow-market
weight. The other broad jobs pay less than 160.

\begin{proof}[Proof of Theorem~\ref{thm:welh-patience}]
We prove the theorem for centered continuation. With
\(W(\omega;\vvec)=\max_{i\in\omega}v(i)\), keeping logit choice and
harmonic visit counts, we also establish uniqueness, the change in
stability at a single threshold, the supercritical Hopf bifurcation,
and positive probability of approaching the emerging cycle from every
prior.

\emph{1. The equilibrium profile.}
Subtract 60 from every wage. This subtracts \(60/(1-\gamma)\) from
every equilibrium valuation and conjugates the two joint dynamics by
the same translation. Write \(c=100\) for the broad wage of \(C\),
\(r=99\) for the narrow wage of \(A\), and \((m,u,w)=(1,20,-60)\)
for the broad-minus-narrow wage differences on \(A,B,D\).
Put \(k=1-r/c=1/100\) and \(g=1-k\). We write \(W_{\mathrm b},W_{\mathrm n}\)
for the two menu values and \(L=W_{\mathrm b}-W_{\mathrm n}\).

Fix valuations. From the narrow market, the probability of reaching
the broad market next week is \(s=\Pr(B\text{ or }D\mid\mathrm n)\).
From the broad market, the probability of moving to the narrow market
is \(t=\Pr(A\mid\mathrm b)\). Writing \(f_i\) for the stationary
frequency of job \(i\), flow balance gives
\(\mu_{\mathrm b}=s/(s+t)\) and \(\mu_{\mathrm n}=f_A=t/(s+t)\).
Thus \(\Pr(\mathrm n\mid A)=\mu_{\mathrm n}(1-s)/f_A=1-s\).
The within-menu odds of \(B\) or \(D\) relative to \(A\) are independent
of the state. Hence \(\Pr(\mathrm b\mid i)=s\) for each \(i=A,B,D\)
at every valuation vector. The four conditional mean wages are
\(r+ms,us,ws,c\) in the order \(A,B,D,C\).

At an equilibrium \(B,D,C\) have the same continuation. Define
\[
G(s)=\beta^{-1}\log(e^{\beta us}+e^{\beta ws}),\qquad
d(s)=\beta^{-1}\log[(1-s)/s],\qquad a(s)=G(s)+d(s).
\]
After subtracting \(\gamma W_{\mathrm b}\), the four equilibrium
valuations are \((a(s),us,ws,c)\). Indeed, the narrow logit odds
imply the formula for \(a(s)\), and the remaining consistency equation is
\[
H(s):=r+ms-a(s)-\gamma L(s)=0,\qquad 0<s<1.
\]
Here \(L(s)=\beta^{-1}\log[(3/4)(1+s e^{\beta(c-G(s))})]\) for the
centered rule, and \(L(s)=[c-\max\{a(s),us\}]_+\) for max continuation.
Conversely, evaluate the broad menu at \((a(s),us,ws,c)\) and divide
by \(1-\gamma\) to recover \(W_{\mathrm b}\) in translated wages.
Adding \(\gamma W_{\mathrm b}\) gives all four valuations, so each root
determines exactly one SMVE. Put \(y=\beta s\) and
\(q(y)=(1+e^{-(u-w)y})^{-1}\). Narrow choice probabilities are
\((1-s,sq,s(1-q))\). In the broad menu their relative odds are
unchanged and the probability of \(C\) is
\[
p_C^{\mathrm b}=\frac{s e^{\beta(c-G)}}{1+s e^{\beta(c-G)}}.
\]
In particular \(t=(1-p_C^{\mathrm b})(1-s)\). This proves the
finite-sensitivity formulas for choices and stationary frequencies.

\emph{2. Uniqueness for every discount at high sensitivity.}
At a root, \(C\) strictly exceeds \(B,D\). Its lead over \(A\) satisfies
\(c-a=m(1-s)+\gamma L\). If \(a\ge c\), adding the job paying \(c\)
to the narrow menu gives \(L\ge c-a\) under either rule. For the
centered rule this follows because the new menu value is at least
the smaller of the old value and \(c\), while the old value is at most
\(a\). The displayed identity would give \((1-\gamma)(c-a)>0\), a
contradiction. Thus \(C\) strictly wins and \(L>0\). For \(s\le1/2\),
\(c-a\ge m/2\). For \(s\ge1/2\), \(a\le us+(\log2)/\beta\).
Consequently \(p_C^{\mathrm b}\to1\) exponentially fast, uniformly
over the roots and discount factors.

Write \(b=\beta s(1-s)\) and \(N(y)=uq(y)+w(1-q(y))=G'(s)\).
At any root \(G\le us+(\log2)/\beta\) and
\(L\le c-us+(\log3)/\beta\). If \(\gamma\le0.98\), these estimates give
\[
d(s)\ge r-0.98c+[m-0.02u]s-(\log6)/\beta.
\]
It follows that \(s\le e^{-\beta/2}\) for all sufficiently large
\(\beta\) in this discount range. For centered continuation,
\[
H'(s)=m-(1-\gamma p_C^{\mathrm b})N(y)
            +[1-\gamma p_C^{\mathrm b}(1-s)]/b.
\]
When \(\gamma\le0.98\) the last term dominates uniformly. When
\(\gamma\ge0.98\) the first two terms are positive uniformly for
large \(\beta\), since \(N\le u\), \(p_C^{\mathrm b}\to1\), and
\(m-0.02u>0\). For max continuation, when \(A\) wins in the narrow
market the derivative is \(m-(1-\gamma)N+(1-\gamma)/b\). When
\(B\) wins it is \(m-N+\gamma u+1/b\). The same bounds give
positivity, including both one-sided derivatives at a tie.
At fixed \(\beta\), \(H(s)\to-\infty\) as \(s\downarrow0\)
and \(H(s)\to+\infty\) as \(s\uparrow1\). Every root is an upward
crossing, so exactly one exists. Since \(H_\gamma=-L<0\) there, the
root \(s\) increases strictly with patience. This also follows across
a tie by the crossing signs and continuity.

\emph{3. The stability threshold.}
In the joint ODE write \(p_i\) for the historical frequency of job \(i\).
Its valuation gain is \(f_i/p_i\), which equals one at the equilibrium.
Derivatives of this gain multiply a zero payoff residual. In the three
valuation differences relative to \(C\), the equilibrium Jacobian at a
smooth root therefore has the block
\[
J=-I+b(m,u,w)^\top\ell-\gamma e_A\nabla L,\qquad
\ell=(-1,q,1-q),\quad e_A=(1,0,0)^\top .
\]
Here \(\nabla L\) differentiates the difference between the two menu
values in the three gap coordinates. Indeed the derivative of \(s\) is
\(b\ell\). A common valuation shift has eigenvalue \(-(1-\gamma)\),
and the three independent historical shares have diagonal block \(-I\).

The derivative \(H'(s)\) used to prove uniqueness also determines
the product of the two eigenvalues relevant for stability. Along the
candidate gaps \(x(s)=(a(s)-c,us-c,ws-c)^\top\) in step~1, subtracting
the residual \(G_C^\beta(\vvec)-v(C)\) from the residuals for \(A,B,D\)
gives \(H(s)e_A\). Differentiating
at a smooth root with \(\beta,\gamma\) fixed gives
\(Jx'(s)=H'(s)e_A\). The range of \(J+I\) lies in the plane spanned
by \(e_A,x'(s)\), so one gap eigenvalue is \(-1\). Using
\(a'(s)=N(y)-1/b\), the restriction of \(J\) to this plane in the
ordered basis \((e_A,x'(s))\) is
\[
\begin{pmatrix}T_\beta&H'(s)\\-b&0\end{pmatrix},
\qquad T_\beta=b[N(y)-m]-2-\gamma\,\partial_A L .
\]
Here \(\partial_A L=-p_C^{\mathrm b}(1-s)\) for centered continuation.
For max continuation it is \(-1\) when \(A\) wins in the narrow market
and zero when \(B\) wins. Under either rule the two eigenvalues solve
\[
\zeta^2-T_\beta\zeta+K_\beta=0,\qquad K_\beta=bH'(s)>0,
\]
where positivity follows from step~2. Their real parts therefore
have the sign of the trace.

For \(y\) in a compact subinterval of \((0,\infty)\), set \(s=y/\beta\)
and solve \(H=0\) for \(\gamma=(r+ms-a)/L\). Uniformly with one
derivative in \(y\), \(G=O(\beta^{-1})\),
\(d=(\log\beta-\log y+O(\beta^{-1}))/\beta\), and
\(L=c+O((\log\beta)/\beta)\). Thus \(\gamma(y)\to g\) in \(C^1\).
The winning jobs are \(A\) in the narrow market and \(C\) in the broad
one, each with choice probability tending to one in \(C^1\).
Since \(b\to y\) in \(C^1\), the formulas for \(T_\beta\) and
\(bH'(s)\) give the same \(C^1\) limits under both rules,
\[
T(y)=y[N(y)-m]-1-k,\qquad K(y)=k+y[m-kN(y)].
\]
Here \(K(y)>0\) since \(m-ku=0.8\). The factor \(N(y)-m\) increases
strictly from a negative number to 19. Once positive, its product with
\(y\) increases strictly to infinity. The trace consequently has one
zero \(y_*\), with \(T'(y_*)>0\), given by
\[
 y_*\left(19-\frac{80}{1+e^{80y_*}}\right)=1.01.
\]
By \(C^1\) convergence, \(T_\beta\) has a unique transverse zero near
\(y_*\) for all sufficiently large finite \(\beta\). There the critical
eigenvalues are \(\pm i\sqrt{K_\beta}\), every other mode is strictly
stable, and the real part of the pair crosses zero with derivative
\(T_\beta'(y)/2>0\) in \(y\). Since \(ds/d\gamma=L/H'(s)>0\),
the crossing is also transverse in patience, and its discount
\(\gamma_H(\beta)\) tends to \(g\).

We check that the stability conclusion covers the entire patience
interval. Along any sequence of equilibria with \(\beta\to\infty\)
and \(y\to0\), we have \(T_\beta\le19y-2+\gamma<0\) eventually.
On compact positive \(y\)-intervals the trace has the signs just
established on each side of the crossing. Finally suppose
\(y\to\infty\). Then \(b\to\infty\), including along sequences
with \(s\to1\). Indeed, for \(s\ge3/4\) and large \(\beta\), \(B\) wins
the narrow menu. Each menu value is within \((\log4)/\beta\) of its
maximum, so
\[
a-us=(1-\gamma)(c-us)-m(1-s)+O(\beta^{-1})
      \ge -m(1-s)-O(\beta^{-1}).
\]
The narrow logit odds then give
\(\log[s/(1-s)]\le\beta m(1-s)+O(1)\), forcing
\(\beta(1-s)\to\infty\) when \(s\to1\).
Since \(N(y)-m\to19\), we have \(T_\beta\to\infty\) on this tail
at smooth roots. The trace of the full joint Jacobian,
\(T_\beta-5+\gamma\), is therefore also eventually positive.

Under max continuation a narrow tie can occur only on this last tail,
since \(A\) strictly wins for bounded \(y\) at high \(\beta\).
At the tie, both one-sided divergences satisfy the same positive
bound. Fixing such a root, choose a bounded neighborhood where each
of the two smooth fields has divergence at least \(\eta>0\) on its
own side. The joint field is continuous across the tie, so its
distributional divergence has no surface term. If the root were
Lyapunov stable, a closed ball of positive volume around it would
remain in a smaller compact neighborhood for all positive times.
On each fixed time interval \([0,T]\), the flows of smooth
mollifications converge uniformly there to the locally Lipschitz
flow. For a sufficiently fine mollification those trajectories stay
in the divergence neighborhood and Liouville's formula gives final
volume at least \(e^{\eta T}\) times the volume of the ball. Taking
\(T\) large gives a contradiction. This proves instability at the
tie. The three sequence cases, together with the unique local
crossing, prove that all the stability signs hold for every discount
once \(\beta\) is sufficiently large, under both rules.

\emph{4. The direction of bifurcation in the joint dynamics.}
The visit frequencies affect the cubic term even though they drop out
of the valuation block of the linearization. At the crossing, scale
valuation deviations from equilibrium by \(\beta\), writing
\((X,Y,Z,V_C)\) in job order \(A,B,D,C\). For \(i=A,B,D\) write
\(h_i=p_i/f_i^*\), where a star denotes the finite-sensitivity SMVE.
Set \(\rho=q(y_*)\) and
\[
Q=\rho e^Y+(1-\rho)e^Z,\qquad U=e^{-X}Q-1.
\]
The narrow logit odds give \(s/s^*\to e^{-X}Q\), and the broad odds
give \(t/t^*\to e^{X-V_C}\). These limits hold through three derivatives
on bounded sets of the scaled deviations. Since \(s^*\sim y_*/\beta\)
and \(t^*\) is exponentially small, \(f_A=t/(s+t)\) and
\(f_j/f_A=e^{\beta(v_j-v_A)}\) for \(j=B,D\) imply
\[
(f_i/f_i^*)_{i=A,B,D}\ \longrightarrow\ e^{-V_C}(r_A,r_B,r_D),
\qquad (r_A,r_B,r_D)=\big(e^{2X}/Q,\ e^{X+Y}/Q,\ e^{X+Z}/Q\big).
\]
Also \(p_C,f_C\to1\), and the scaled increments in the broad and
narrow menu values tend respectively to \(V_C,X\) in \(C^3\).
For the centered rule these statements follow by differentiating the
logit sums after factoring out the winning term. For max continuation,
the broad winning margin in scaled scores grows linearly in \(\beta\),
and the narrow one grows as \(\log\beta\). Thus on a fixed neighborhood
of the equilibrium the max is smooth for all sufficiently large
\(\beta\). The limiting \(C\) equation is \(\dot V_C=-kV_C\). Its
invariant plane \(V_C=0\) contains a center manifold, with joint field
\[
\begin{gathered}
\dot V_i=r_i E_i/h_i,\qquad \dot h_i=r_i-h_i,\qquad
(V_A,V_B,V_D)=(X,Y,Z),\\
(E_A,E_B,E_D)=(y_*mU-kX,\ y_*uU-Y,\ y_*wU-Z).
\end{gathered}
\]
On a neighborhood with \(h_i\) bounded away from zero the full scaled
fields converge through three derivatives. Hence the first Lyapunov
coefficient at the finite crossing has the sign of the limiting one
if the latter is nonzero.

Here are the details of its sign. Put \(a_*=80y_*\), \(M=a_*/80\),
\(N_*=M N(y_*)=M+1+k\), and \(z=i\omega\), where
\(\omega^2=K(y_*)=M(1-k)-k^2>0\). The trace equation gives
\(\rho=61/80+101/(100a_*)\). Denote the six-dimensional field on
\(V_C=0\), in coordinates \((X,Y,Z,h_A-1,h_B-1,h_D-1)\), by
\(\mathcal F\), and its Jacobian by \(J_0\). Set \(b_B=a_*/4\),
\(b_D=-3a_*/4\), and
\[
\overline V=\rho Y+(1-\rho)Z,\qquad
R(V)=(2X-\overline V,\ X+Y-\overline V,\ X+Z-\overline V).
\]
In the linearized system, \(X\) and \(\overline V\) evolve according to
\[
\begin{pmatrix}\dot X\\ \dot{\overline V}\end{pmatrix}
=\begin{pmatrix}-M-k&M\\-N_*&N_*-1\end{pmatrix}
\begin{pmatrix}X\\ \overline V\end{pmatrix}.
\]
A right eigenvector \(\xi\) for \(z\) and its normalized left row
\(j\) are given by
\[
\begin{gathered}
\xi_A=1,\qquad \xi_i=\frac{b_i(k+z)}{M(1+z)}\ (i=B,D),\qquad
\xi_h=\frac{R(\xi_V)}{1+z},\\
j=\frac{(z-M-k,M\rho,M(1-\rho),0,0,0)}{2z}.
\end{gathered}
\]
In formal variables \(x,\bar x\), let \(Q_1=\xi x+\bar\xi\bar x\).
With brackets denoting coefficient extraction, eliminate the quadratic
terms by setting
\[
\begin{aligned}
H_{20}&=(2zI-J_0)^{-1}[x^2]\mathcal F(Q_1),&
H_{11}&=(-J_0)^{-1}[x\bar x]\mathcal F(Q_1),\\
Q_2&=Q_1+H_{20}x^2+H_{11}x\bar x+\bar H_{20}\bar x^2 .
\end{aligned}
\]
The resonant cubic is \(G_{21}=2j[x^2\bar x]\mathcal F(Q_2)\).
For reproducibility, for either resolvent \((\lambda I-J_0)^{-1}\)
at \(\lambda=0,2z\) on a vector \(d\), put
\(\bar d=\rho d_B+(1-\rho)d_D\). The \(A\) and weighted-mean
valuation components of its output are
\[
 X_0=\frac{(\lambda-M-k)d_A+M\bar d}{\lambda^2+\omega^2},\qquad
 \overline V_0=\frac{-N_*d_A+(\lambda+M+k)\bar d}{\lambda^2+\omega^2}.
\]
Its two separate components are
\([d_i+b_i(\overline V_0-X_0)]/(1+\lambda)\) for \(i=B,D\)
and its history components are \([d_h+R(V_0)]/(1+\lambda)\).
Substitution, expanding the exponentials through degree three and
using \(z^2=-\omega^2\), gives
\[
\Re G_{21}=-\frac{P(a_*)}
 {23760(5a_*+404)^3(165a_*+3332)^2(495a_*-4)} .
\]
The coefficients of \(P(a)=\sum_{j=0}^7 c_j a^j\) are
\begin{center}
\begin{tabular}{r r@{\qquad}r r}
\hline
\(j\)&\(c_j\)&\(j\)&\(c_j\)\\
\hline
0&\(-9843418965139035537408\) &4&\(2918910821612477480000\)\\
1&\(-260990707071503564337152\)&5&\(340646446383637350000\)\\
2&\(-75927091222090305981440\) &6&\(-34205685345813712500\)\\
3&\(13893449030718271328000\)  &7&\(40760042441765625\)\\
\hline
\end{tabular}
\end{center}
The trace equation and \(86<e^{4.46}<e^{4.47}<88\) give
\(4.46<a_*<4.47\). Substituting 4.46 in the positive terms of \(P\)
and 4.47 in its negative terms bounds it below by \(2\cdot10^{22}\).
The denominator is positive, so the first Lyapunov coefficient
\(\Re G_{21}/(2\omega)\) is strictly negative. The Hopf bifurcation
theorem now gives a locally attracting periodic orbit of the full
joint dynamics on the higher-patience side at each sufficiently large
finite sensitivity, for both continuation rules.

\emph{5. Discrete learning.}
Wages are bounded, and jobs \(A\) and \(B\) connect the two markets at
every finite sensitivity. For centered continuation the unique SMVE has an eigenvalue with positive
real part at every discount above the threshold. On any event of
valuation convergence the limit must be an SMVE. Theorem~\ref{thm:smve-selection}(ii)
therefore gives that event probability zero. For each fixed sufficiently
large finite \(\beta\) and each \(\gamma\) close enough to the threshold
from above, Lemma~\ref{lem:positive-attractor-capture} applies to the
attracting orbit. From every initial market and admissible prior the
joint recursion approaches it with positive probability, and on this
event the orbit is almost surely its whole limit set.
The same capture argument applies with max continuation, which is
1-Lipschitz and translation equivariant. Near the max Hopf point the
two menu winners are strict, so the local smooth avoidance argument also
applies there. In the proof of Theorem~\ref{thm:smve-selection}(ii),
the derivative of each menu value is then the unit vector on its winner,
again giving a row-stochastic continuation matrix. At a narrow max tie
away from the bifurcation the divergence argument above establishes
instability.
\end{proof}

\paragraph{The limiting profile and its stationary wage.}
Fix \(\gamma<1\) and take \(\beta\to\infty\) along the unique SMVE.
We first identify the possible limits of \(s\). The tail estimate in
part~3 of the proof rules out \(s\to1\) at fixed \(\gamma\). Indeed,
\(a(s)-us\to(1-\gamma)(c-u)>0\) there, contradicting the narrow
choice odds. At any interior limit \(\bar s\), \(a(s)\to u\bar s\)
and \(L\to c-u\bar s\). The equation \(H=0\) gives
\(\gamma=(99-19\bar s)/(100-20\bar s)\), which increases strictly
from \(0.99\) to one as \(\bar s\) ranges from zero to one. At any
limit \(s\to0\), the narrow odds imply \(\liminf a(s)\ge0\), and
\(c-a(s)\ge m/2\). Along a convergent subsequence of \(a(s)\), the
menu difference tends to \(c-\lim a(s)\). Hence \(H=0\) implies
\(c-\lim a(s)=1/(1-\gamma)\le100\). It follows that
\[
s\longrightarrow s_\gamma=
\begin{cases}
0,&\gamma\le0.99,\\[2pt]
(100\gamma-99)/(20\gamma-19),&0.99<\gamma<1 .
\end{cases}
\]
In original wage units, write \(S=160/(1-\gamma)\) and set
\(\Delta=1/(1-\gamma)\) if \(\gamma\le0.99\), and
\(\Delta=100-20s_\gamma\) otherwise. Recovering the common level as
in part~1 gives
\[
 (v(A),v(B),v(D),v(C))
 \ \longrightarrow\ (S-\Delta,\ S-100+20s_\gamma,\ S-100-60s_\gamma,\ S).
\]
Broad-market choice tends to \(C\). Narrow-market choice tends to
\(A\) when \(\gamma\le0.99\). When \(\gamma>0.99\), its limit assigns
\(1-s_\gamma\) to \(A\) and \(s_\gamma\) to \(B\), since \(q(\beta s)\to1\).
Then \(t\to0\) and \(\mu_{\mathrm b}\to1\). At \(\gamma=0.99\),
\(a(s),G(s)\to0\) imply \(\log s=o(\beta)\), whereas \(t\) vanishes
exponentially. Here too \(\mu_{\mathrm b}\to1\).

For \(\gamma<0.99\), both \(s\) and \(t\) vanish exponentially. To
compare their rates, let \(\Delta_\beta=c-a(s)\). For the centered rule,
the two logit probabilities of the winning jobs give the exact identity
\[
\Delta_\beta=\frac{1-s}{1-\gamma}
  +\frac{\gamma}{\beta(1-\gamma)}
    \log\!\left(\frac{3(1-s)}{4p_C^{\mathrm b}}\right).
\]
Under max continuation only the first term remains once \(A\) and
\(C\) strictly win their respective menus. Put
\(K=(3/4)^{\gamma/(1-\gamma)}\) for centered continuation and \(K=1\)
for max. Since \(0<\Delta<100\), the strict winning gaps imply
\(\beta s\to0\). Substitution into the narrow and broad logit odds gives
\[
s\sim 2K e^{-\beta(100-\Delta)},\qquad
t\sim K^{-1}e^{-\beta\Delta}.
\]
Consequently the limiting narrow-market frequency is one for
\(\gamma<0.98\), zero for \(0.98<\gamma<1\), and \(1/(1+2K^2)\)
at \(\gamma=0.98\). For every fixed discount the limiting stationary
wage is \(160-\lim\mu_{\mathrm n}\), since \(C\) is chosen on broad
weeks and whenever narrow weeks have positive limiting frequency \(A\)
is chosen there. At every finite sensitivity both markets have positive
stationary frequency and the stationary wage is strictly below 160.

\section{Proofs for the applications}
\subsection{Technology adoption}
\label{app:technology-adoption}

\begin{proof}[Proof of Proposition~\ref{prop:technology-adoption}]
Write \(T_L,T_H\) for the two traditional classes and \(M\) for the
modern class. At any finite sensitivity, let \(\sigma_x\) be the
probability of selecting \(M\) in state \(x\), and let \(\mu\) be the
stationary state distribution. Flow balance between \(L\) and \(H\)
gives
\[
 \frac{\mu_H}{\mu_L}
 =\frac{\alpha\sigma_L}{\delta_T(1-\sigma_H)+\delta_M\sigma_H},
 \qquad
 \Pr(H\mid M)
 =\frac{\alpha\sigma_H}{\delta_T(1-\sigma_H)+(\delta_M+\alpha)\sigma_H}.
\]
At a strict non-adoption candidate let \(d_x=v(T_x)-v(M)>0\).
At these valuations the logit probability \(\sigma_x\) has exponential
rate \(d_x\) as \(\beta\to\infty\). The first identity gives state-rarity
costs \(I(L)=0\) and \(I(H)=d_L\), since the exit probability from \(H\)
tends to \(\delta_T>0\). By~\eqref{eq:total-rarity}, observing \(M\) has
total rarity \(d_L\) in \(L\) and \(d_L+d_H\) in \(H\). Thus \(L\)
uniquely minimizes total rarity even when \(d_H<d_L\). The second
identity also gives the convergence of the high-state share of modern
observations to zero directly.

Under non-adoption only \(L\) is recurrent. Each traditional class can
be observed in just one state, so its valuation is the discounted
traditional profit there, including in the transient state \(H\).
The traditional policy equations give
\[
 V_L^T=\frac{t_L}{1-\gamma},\qquad
 \Delta_T:=V_H^T-V_L^T=\frac{t_H-t_L}{1-\gamma(1-\delta_T)}.
\]
Least-rarity consistency pins the modern valuation to its expected
dynamic payoff at \(L\),
\[
 J_L=m_L+\gamma\big(V_L^T+\alpha\Delta_T\big).
\]
These valuations are necessary for a strict LSMVE with traditional use in
both states. Conversely, if \(J_L<\min\{V_L^T,V_H^T\}\), they induce
that policy, satisfy valuation consistency in the recurrent state, and
satisfy least-rarity consistency for \(T_H\) and \(M\). Both classes have
a unique least-rare state, so Theorem~\ref{thm:strict-lsmve} gives (i).

Under full adoption both states are recurrent. The stationary high-state
share and average profit are
\[
 h=\frac{\alpha}{\alpha+\delta_M},\qquad
 \bar m=(1-h)m_L+hm_H.
\]
Since \(M\) is chosen in both states, its continuation value is the same
in both states. Hence \(v(M)=\bar m/(1-\gamma)\). Each unused traditional
class has a single possible state, so least-rarity consistency gives
\(v(T_x)=t_x+\gamma v(M)\). The modern class strictly wins both
comparisons exactly when \(\bar m>\max\{t_L,t_H\}\). In that case
these valuations give a strict LSMVE by the same theorem.

For the Bellman comparison, let \(V_x^M\) be the discounted profit
from sustained modern use starting at \(x\). Subtracting the two policy
equations gives
\[
 \Delta_M:=V_H^M-V_L^M=\frac{m_H-m_L}{1-\gamma(1-\delta_M-\alpha)}.
\]
Under \(\bar m>\max\{t_L,t_H\}\) we have \(m_H>t_L>m_L\), so
\(\Delta_M>0\). In \(H\), adoption gives both higher current profit and
a higher probability of retaining know-how. In \(L\), its Bellman
advantage under continued modern use is
\(m_L-t_L+\gamma\alpha\Delta_M\). By the Bellman optimality equations,
full adoption is uniquely optimal precisely when this advantage is
strictly positive, or equivalently when
\[
 (1-\gamma)(t_L-m_L)<\gamma(\alpha+\delta_M)(\bar m-t_L).
\]
The inequality holds for all sufficiently large \(\gamma<1\), proving (ii).
For each fixed discount factor satisfying both strict equilibrium
conditions, Theorem~\ref{thm:strict-lsmve} gives a locally exponentially
stable SMVE near each limiting valuation at every sufficiently high finite
sensitivity. The objective process communicates because \(\alpha>0\)
and \(\delta_M>0\). Lemma~\ref{lem:positive-attractor-capture} therefore
gives positive probability of convergence to each SMVE from every initial
state and admissible prior.

To complete part~(iii), we show that every
nonempty compact internally chain transitive set of the
\hyperref[adoption:long-run-sets]{joint harmonic dynamics} in the interior
frequency domain consists of a single equilibrium, either one of these two
attracting SMVE or an intermediate saddle. The proof uses the share of
skilled seasons in the modern sample and the relative rates at which the
modern and skilled traditional valuations adjust. The stochastic limit set
almost surely has this form, so saddle avoidance implies that
\hyperref[adoption:discrete-selection]{discrete learning} converges almost surely
to one of the two attracting SMVE.

\paragraph{The skilled farmer's indifference point.}
Fix primitives and a discount factor satisfying both strict conditions.
Write \(z=v(M)\), \(u_x=v(T_x)\), \(t=(t_L,t_H)\), and let
\(W_x=\beta^{-1}\log[(e^{\beta z}+e^{\beta u_x})/2]\). Then
\(\max\{z,u_x\}-\varepsilon_\beta\leq W_x\leq\max\{z,u_x\}\),
where \(\varepsilon_\beta=\log(2)/\beta\). Put
\(s=\sigma_H=\Lambda(\beta(z-u_H))\), where
\(\Lambda(d)=(1+e^{-d})^{-1}\). By flow balance, the share of skilled
harvests in the modern sample is
\[
 q(s)=\frac{\alpha s}{\delta_T(1-s)+(\alpha+\delta_M)s},
 \qquad q(0)=0,\qquad q(1)=h .
\]
This function is strictly increasing. At skilled share \(q\), the
mean modern profit is \(m(q)=m_L+(m_H-m_L)q\), and the probability
of being skilled next season after modern use is \(b(q)=\alpha+kq\),
where \(k=1-\delta_M-\alpha\). Write \(P^T\) for the traditional
transition matrix, with rows \((1,0)\) and \((\delta_T,1-\delta_T)\).
With \(q=q(s)\), the three payoff assessments are
\begin{equation}
 G_T=t+\gamma P^T W,\qquad
 G_M=m(q)+\gamma[(1-b(q))W_L+b(q)W_H].
 \label{eq:adoption-payoff-map}
\end{equation}

To locate a skilled farmer's indifference point, hold \(z\) fixed and
let \(R(z)\) solve \(R=t+\gamma P^T\max\{z\mathbf1,R\}\), with the
maximum taken coordinatewise. The right-hand side is nondecreasing and
\(\gamma\)-contractive in \(R\). The solution is nondecreasing in \(z\)
and satisfies \(\|R(z)-R(z')\|_\infty\leq\gamma|z-z'|\), by taking
differences in its two equations. Hence \(R_H(c)=c\) has a unique
solution. Substitution gives
\[
 \begin{array}{c|cc}
 & c & R_L(c)\\ \hline
 t_H\geq t_L & t_H/(1-\gamma) & t_L+\gamma c\\
 t_H<t_L & V_H^T & V_L^T
 \end{array}\,.
\]
Let \(W^c=(\max\{c,R_L(c)\},c)\). If the traditional valuations
are \(R(c)\) and the modern valuation is \(c\), the limiting modern
prediction error at skilled share \(q\) is
\[
 A(q)=m(q)+\gamma[(1-b(q))W_L^c+b(q)c]-c .
\]
This affine function satisfies \(A(0)<0<A(h)\). When \(t_H\geq t_L\),
its endpoint values are \(m_L-t_H\) and \(\bar m-t_H\).
When \(t_H<t_L\), the first is \(J_L-V_H^T\). For the second,
\(b(h)=h\) and \(W_L^c=V_L^T>c\) imply
\(A(h)\geq\bar m-(1-\gamma)c>\bar m-t_L>0\).
In particular,
\(A'=m_H-m_L+\gamma k(c-W_L^c)>0\).

For a finite sensitivity, prescribe \(d=\beta(z-u_H)\), set
\(z=u_H+d/\beta\), and solve the two traditional equations \(u=G_T\).
They remain a \(\gamma\)-contraction in \(u\), since each continuation
is 1-Lipschitz in its two valuations. On every bounded interval of \(d\),
their solution is \(R(c)+O(1/\beta)\), by comparison with the contraction
at \(z=u_H\) and maximum continuation. Its derivative with respect to
\(d\) is \(O(1/\beta)\) by differentiating the contraction. Consequently
the remaining equation \(G_M-z=0\) has left-hand side converging in
\(C^1\) on that interval to \(A(q(\Lambda(d)))\). The limit has a
unique, simple zero \(d_0\). For every sufficiently large \(\beta\)
there is an equilibrium \(\vvec^*\) with \(d^*=\beta(z^*-u_H^*)\to d_0\).
The \hyperref[adoption:near-indifference]{analysis near indifference} below
bounds \(d\) uniformly in \(\beta\) at every equilibrium outside the two
attracting branches.

The equilibrium \(\vvec^*\) is a saddle. In the frequency-normalized equation
write \(x=z-u_H,\ y=u_L-u_H,\ B=1-\delta_T,\ \Delta W=W_H-W_L\).
Then
\[
 \dot x=m(q)-t_H+\gamma(b(q)-B)\Delta W-x,\qquad
 \dot y=t_L-t_H-\gamma B\Delta W-y .
\]
The gap equations are autonomous. At \(\vvec^*\), the \(x\)-derivative of
the first drift is
\(\beta q'(s)\Lambda'(d^*)[m_H-m_L+\gamma k\Delta W]+O(1)\),
where the bracket tends to \(A'>0\). Both off-diagonal entries stay bounded,
and the \(y\)-derivative of the second drift is
\(-1+\gamma B(1-\sigma_L)\leq-(1-\gamma)\).
The gap Jacobian thus has negative determinant, with its positive
eigenvalue growing linearly in \(\beta\). Translation of all valuations
gives the third eigenvalue \(-(1-\gamma)\), and the joint harmonic
Jacobian~\eqref{eq:equilibrium-jacobian} adds two eigenvalues \(-1\)
on the frequency simplex. In the numerical illustration,
\(A(q)=1+5q-3\). At the saddle \(\sigma_L\to1\) and
\(q(\sigma_H)\to2/5\), so \(\sigma_H\to6/11\).

\phantomsection\label{adoption:long-run-sets}
\paragraph{Long-run sets of the joint harmonic dynamics.}
We show that, for all sufficiently large \(\beta\), each nonempty
compact internally chain transitive set \(K\) in the interior frequency
domain is one of the three equilibria. Write \(F_i=G_i-v_i\) and
\(\lambda_i=D_i/p_i\), so \(\dot v_i=\lambda_i F_i\).
Every point of \(K\) lies on a complete orbit in \(K\). At an extremum
of a valuation coordinate on \(K\), its prediction error is zero.
In particular, valuations on every such set are uniformly bounded
over \(\beta\). Their minimum is at least the smallest primitive profit
divided by \(1-\gamma\), and their maximum is at most
\(z_M=\bar m/(1-\gamma)\), since \(m(q)\leq\bar m\) and
\(t_L,t_H<\bar m\). It follows that \(u_x\leq t_x+\gamma z_M\)
on \(K\). For fixed finite \(\beta\) the gains are bounded above and
away from zero on \(K\).

Let \(a=\min_K z\) and \(Z=\max_K z\). The traditional equations at
their coordinate extrema give
\begin{equation}
 R(a)-\frac{\gamma\varepsilon_\beta}{1-\gamma}\mathbf1
 \ \leq u\leq R(Z)\qquad\text{on }K .
 \label{eq:adoption-traditional-bounds}
\end{equation}
Indeed, the vector of traditional maxima lies below its image under
the increasing contraction defining \(R(Z)\). For the minima, the
reverse inequality holds with \(z=a\) and an error
\(\gamma\varepsilon_\beta\) from centering. Iteration gives the bounds.
Since \(R(a)\geq V^T\) by comparison with always using the traditional
technology, \(u\geq V^T-O(1/\beta)\) as well.

We will also use the frequency equation. Flow balance gives
\begin{equation}
 \frac{D_{T_H}}{D_M}
 =r(s):=\frac{\alpha(1-s)}{\delta_T(1-s)+(\alpha+\delta_M)s}.
 \label{eq:adoption-frequency-ratio}
\end{equation}
On a complete orbit in \(K\),
\(p_i(t)=\int_{-\infty}^t e^{\tau-t}D_i(\vvec(\tau))\,\mathrm d\tau\).
Thus \(p_{T_H}/p_M\) is a weighted average of the past values of
\(r(s)\), which is decreasing. In particular
\(\lambda_{T_H}/\lambda_M\geq r(s)/r(0)\). If \(s\) stays in a
compact subinterval of \((0,1)\) throughout \(K\), the gain ratio is
also bounded above by the ratio of the largest to the smallest value
of \(r\) on that interval.

Two observations turn these bounds into a convergence argument. First,
on either side \(z-u_H\geq g\) or \(u_H-z\geq g\), for any fixed
\(g>0\), the derivative of \(q(\Lambda(\beta(z-u_H)))\) is
\(O(\beta e^{-\beta g})\). On a bounded valuation box intersected
with either half-space, \eqref{eq:adoption-payoff-map} therefore has
sup-norm Lipschitz constant \(\gamma+O(\beta e^{-\beta g})<1\).
If a forward orbit in \(K\) stays on one side at a fixed distance
from indifference, compare it with the strict branch on that side,
reducing \(g\) to include both. At a coordinate of greatest absolute
error the upper derivative of their sup-norm distance is at most
\(-(1-L)\min_i\lambda_i\) times that distance, where \(L<1\) is
the Lipschitz constant. The orbit converges to the strict equilibrium
in valuations and then, by the frequency equation, in frequencies.
Second, a compact internally chain transitive set meeting the basin
of an asymptotically stable equilibrium equals that equilibrium.
Indeed, a small attracting neighborhood prevents arbitrarily accurate
long-time chains from the equilibrium to a point outside the
neighborhood \citep[Corollary~5.4]{Benaim1999}.

Suppose, toward a contradiction, that there are sensitivities
\(\beta\to\infty\) with sets \(K\) other than the three equilibrium
singletons. In the following estimates \(K,a,Z\) may vary along this
sequence. All primitives and \(\gamma\) are fixed, and estimates on
\(K\) are uniform there.

\emph{A high modern valuation.}
If \(\beta(Z-c)\) is unbounded above, pass to a subsequence along which
it tends to \(+\infty\). At a point with \(z=Z\),
\eqref{eq:adoption-traditional-bounds} and the Lipschitz bound on \(R\)
give \(Z-u_H\geq(1-\gamma)(Z-c)\). Hence \(s\to1\) there.
Since \(Z=G_M\geq m(q)+\gamma(Z-\varepsilon_\beta)\),
we obtain \(Z\to z_M\). Choose \(\theta\) strictly between
\(\max_x t_x+\gamma z_M\) and \(z_M\). On the part of \(K\) with
\(z\geq\theta\), both traditional valuations are below \(z\) by a
fixed margin. At \(z=\theta\),
\(F_M\geq\bar m-(1-\gamma)\theta-o(1)>0\).
Thus the forward orbit from a maximum stays in \(z\geq\theta\)
and converges to the full-adoption equilibrium, a contradiction.
We may therefore take \(Z\leq c+O(1/\beta)\), which also gives
\(u\leq R(c)+O(1/\beta)\).

\emph{A low modern valuation.}
If \(\beta(a-c)\to-\infty\) on a subsequence, at a point with \(z=a\)
we have
\[
 u_H-a\geq (1-\gamma)(c-a)
             -\gamma\varepsilon_\beta/(1-\gamma).
\]
It follows that \(s\to0\) at this minimum. Everywhere on \(K\),
\(W\leq W^c+O(1/\beta)\). Hence, wherever \(s=o(1)\),
\(G_M\leq c+A(0)+o(1)\). Set \(\delta=-A(0)/4>0\).
At the minimum \(a=G_M\), so \(a\leq c-2\delta\) for large \(\beta\).

If \(c=V_H^T\), we have \(u_H\geq c-O(1/\beta)\) everywhere on \(K\).
Throughout \(z\leq c-\delta\) this gives \(u_H-z\geq\delta/2\)
and therefore \(s=o(1)\). At \(z=c-\delta\) the bound on \(G_M\)
gives \(F_M<0\). The orbit from the minimum stays in this region and
converges to the non-adoption equilibrium. This case includes
\(t_H\leq t_L\) and also \(\gamma=0\) for either ordering of profits.

It remains to treat \(c>V_H^T\). Then \(t_H>t_L\), \(\gamma>0\),
\((1-\gamma)c=t_H\), and \(-A(0)=t_H-m_L\).
Here the traditional valuation in \(H\) can also fall below \(c\).
We first control the traditional valuation in \(L\). Fix a small
\(\eta>0\) with \(\eta<(t_H-m_L)/8\). For all sufficiently large
\(\beta\),
\[
 u_L\leq \max\{u_H,z-\eta/2\}+\eta\qquad\text{on }K .
\]
Otherwise, at a point of greatest excess, \(u_L\geq u_H+\eta\) and
\(u_L\geq z+\eta/2\). Since \(u_H\geq V_H^T-O(1/\beta)\) and
\(V_H^T>V_L^T\), we have
\(F_{T_L}\leq t_L-(1-\gamma)u_L<0\).
If \(u_H\) attains the maximum on the right, then
\[
 F_{T_H}\geq t_H-(1-\gamma)u_H+\gamma\delta_T\eta
                      -\gamma\varepsilon_\beta>0
\]
because \(u_H\leq c+O(1/\beta)\).
If \(z-\eta/2\) attains the maximum, \(s\to1\) there and
\(F_M\geq\bar m-(1-\gamma)z-o(1)>0\).
Thus \(u_L\) decreases while every coordinate attaining the maximum on
the right increases. Looking back along the complete orbit contradicts
maximality, including when the two coordinates tie.

Choose \(0<g<\min\{\eta,(1-\gamma)\delta/2\}\). The point with \(z=a\)
belongs to
\[
 z\leq c-\delta,\qquad u_H-z\geq g .
\]
Indeed \(c-a\geq2\delta\) and the lower bound on \(u_H-a\) applies.
On this part of \(K\), \(s\leq e^{-\beta g}\), so \(F_M<0\) on the
face \(z=c-\delta\). On the other face \(u_H=z+g\),
\[
 F_{T_H}\geq (1-\gamma)\delta-g-\gamma\varepsilon_\beta>0,\qquad
 -\eta-\varepsilon_\beta\leq W_H-W_L\leq g+\varepsilon_\beta .
\]
The second bound uses the preceding estimate on \(u_L\). Subtracting
the two prediction errors gives
\[
 F_{T_H}-F_M=t_H-m(q)-g
                  +\gamma[1-\delta_T-b(q)](W_H-W_L)
             >(t_H-m_L)/2
\]
for large \(\beta\). Equation~\eqref{eq:adoption-frequency-ratio}
gives \(\lambda_{T_H}/\lambda_M\geq1-o(1)\) here. Since
\(F_{T_H}\) is positive and bounded, the harmonic derivative of
\(u_H-z\), divided by \(\lambda_M\), is also positive on this face.
The region is therefore forward invariant relative to \(K\).
The forward orbit from the minimum converges to the non-adoption
equilibrium. This again contradicts the choice of \(K\).

\phantomsection\label{adoption:near-indifference}
\emph{Behavior near indifference.}
The two preceding arguments leave only sets on which
\(z=c+O(1/\beta)\) throughout. Equation~\eqref{eq:adoption-traditional-bounds}
then gives \(u=R(c)+O(1/\beta)\) throughout \(K\). In particular
\(d=\beta(z-u_H)\) lies in a fixed bounded interval, as does the
saddle's value \(d^*\). Define
\[
 E=\max_K\|\vvec-\vvec^*\|_\infty,\qquad S=\max_K|d-d^*|.
\]
At a maximum or minimum of either traditional valuation on \(K\),
that valuation equals its payoff assessment.
Equation~\eqref{eq:adoption-payoff-map} thus yields
\(\max_K|u_x-u_x^*|\leq\gamma E\) for each \(x\). Since
\(z=u_H+d/\beta\), it follows that \((1-\gamma)E\leq S/\beta\).

If \(S>0\), at a point attaining it the derivative of \(d\) is zero.
Consequently \(F_M=(\lambda_{T_H}/\lambda_M)F_{T_H}=O(E)\) there.
The gain ratio is uniformly bounded by~\eqref{eq:adoption-frequency-ratio}
because \(s=\Lambda(d)\) stays in a compact subinterval of \((0,1)\)
on the complete orbits in \(K\). At the same point, subtracting the
saddle's modern equation gives
\[
 F_M=[q(s)-q(s^*)]\,[m_H-m_L+\gamma k(W_H^*-W_L^*)]+O(E),
 \qquad s^*=\Lambda(d^*).
\]
The bracket multiplying the share difference tends to \(A'>0\), and
\((q\circ\Lambda)'\) has a positive minimum on the bounded interval
containing \(d,d^*\). Hence \(S\leq C E\) for a constant independent
of \(\beta\). Together the two estimates force \(S=E=0\) for large
\(\beta\). The complete-orbit formula for frequencies then gives
\(\mathbf p=D(\vvec^*)\) throughout \(K\). This is the saddle
singleton, the last contradiction. We have proved that for every
sufficiently large finite sensitivity, the two strict branches and
the saddle exhaust all compact internally chain transitive sets.
Every forward orbit from finite valuations and positive frequencies
has compact closure in the interior, by the bounds in
Appendix~\ref{app:approximation}. Its limit set is internally chain
transitive, so the orbit converges to one of the three equilibria.

\phantomsection\label{adoption:discrete-selection}
\paragraph{Selection under discrete learning.}
The classification of the joint limit sets above and
Proposition~\ref{prop:continuous-approximation} give almost-sure
convergence to one of the three SMVE. The intermediate equilibrium has
a positive valuation eigenvalue, so Theorem~\ref{thm:smve-selection}(ii)
rules it out under the maintained second-moment assumption on profits.
Thus learning converges almost surely to one of the two attracting SMVE,
each with positive probability from every prior by part~(i) of the same
proposition. This proves part~(iii) of Proposition~\ref{prop:technology-adoption}.

\paragraph{The primitive conditions and the illustration.}
To express the tests in primitives, write \(c_L=t_L-m_L\). The two
traditional advantages over a trial are
\[
 V_L^T-J_L=c_L-\gamma\alpha\Delta_T,\qquad
 V_H^T-J_L=c_L+(1-\gamma\alpha)\Delta_T.
\]
If \(t_H\geq t_L\), the first is the smaller one. It is positive at
every \(\gamma<1\) when \(\alpha(t_H-t_L)/\delta_T<c_L\), since
\(\gamma/[1-\gamma(1-\delta_T)]<1/\delta_T\). If \(t_H<t_L\), the
second comparison binds, and it holds strictly exactly when
\[
 t_L-t_H<c_L\,\frac{1-\gamma(1-\delta_T)}{1-\gamma\alpha}.
\]
For \(t_*=\max\{t_L,t_H\}\), the expression for \(\bar m\) gives
\(\bar m>t_*\) exactly when
\((m_H-t_*)/\delta_M>(t_*-m_L)/\alpha\). Under modern use the lengths
of low- and high-know-how spells have geometric distributions with means
\(1/\alpha\) and \(1/\delta_M\), respectively, which gives the stated
profit comparison.

In the illustration \(c_L=1\) and \(\alpha(t_H-t_L)/\delta_T=2/3\).
Continued traditional use earns \(t_L=2\) in the long run, whereas full
adoption has \(h=4/5\) and \(\bar m=5\). Both strict learning conditions
hold at every discount factor. The low-state Bellman condition reduces
to \(1-\gamma<3\gamma/2\), giving the cutoff \(2/5\) for strictly
optimal full adoption.
At \(\gamma=1/2\), \(\Delta_T=5/4\) and \(\Delta_M=20/3\), so the
discounted gains \(\gamma\alpha\Delta_T\) and \(\gamma\alpha\Delta_M\)
are \(1/4\) and \(4/3\). Finally, \(\alpha=1-\delta_T\), so when
\(t_H<t_L\) strict non-adoption holds exactly when \(t_H>m_L=1\),
as claimed in the text.

For the original profits, consider the policy that uses the traditional
technology in \(L\) and the modern technology in \(H\). Its discounted
values satisfy \(V_L=2/(1-\gamma)\) and
\(V_H-V_L=4/(1-0.9\gamma)>0\). Modern use strictly wins the Bellman
comparison in \(H\) because it raises both current profit and skill
retention. In \(L\), the advantage of a modern trial followed by this
policy is
\[
 -1+0.4\gamma(V_H-V_L)=\frac{2.5\gamma-1}{1-0.9\gamma}.
\]
Thus the proposed policy is uniquely optimal for \(0\leq\gamma<2/5\),
whereas the full-adoption LSMVE uses the modern technology also in \(L\).
At \(\gamma=2/5\) the two actions tie in \(L\).
\end{proof}

\begin{proof}[Proof of Corollary~\ref{cor:adoption-timing}]
Use the notation of \eqref{eq:adoption-payoff-map}. Write
\((u^-,z^-,\mathbf p^-)\) for the non-adoption steady state at finite
\(\beta\), so \((u^-,z^-)\to(V^T,J_L)\) as \(\beta\to\infty\).
Let \(t_*=\max_x t_x\), \(z_M=\bar m/(1-\gamma)\), and let
\[
 J(q)=m(q)+\gamma\big[V_L^T+b(q)\Delta_T\big]
\]
be the expected dynamic payoff from a modern trial followed by
traditional use when the probability of being skilled at the trial is
\(q\). In particular, \(J(0)=J_L\). With \(k=1-\alpha-\delta_M\),
we prove that it suffices to have
\begin{align*}
 z_M-(z_M-J_L)(1+C)^{-(1-\gamma)}
   &>\frac{t_*}{1-\gamma},\\
 J(q_d)&<\min_x V_x^T,
 \qquad q_d=\frac{\alpha(1-\delta_T)^{d-1}}
 {1-k(1-\delta_T)^{d-1}},\quad d\ge2.
\end{align*}
Both inequalities hold for all sufficiently large \(C,d\), since
\(\bar m>t_*\), \(q_d\to0\) as \(d\to\infty\), and
\(J_L<\min_x V_x^T\).

\paragraph{Learning during and after the program.}
Fix \(C,d\) and a sufficiently large finite \(\beta\).
Condition on any sequence of histories at dates \(n\) with
\((u_n,z_n,\mathbf p_n)\to(u^-,z^-,\mathbf p^-)\).
For each such history, we take the conditional law of future observations
to be the law generated by the model under the specified intervention,
starting from the farmer's current know-how, valuations and visit counts.
For a trial every \(\ell\) seasons, \(\ell=1\) or \(d\), augment
the state at date \(j\ge n\) by the phase \((j-n)\bmod\ell\).
In phase zero modern use is certain. In other
phases the usual logit rule applies. In every phase the update uses
the original profit and the continuation value of the two technologies
in the next state.

At frozen valuations the enlarged chain is irreducible. The modern
transition matrix is irreducible and has no zero column, and the
transition matrix on free dates is strictly positive. Thus for
\(\ell>1\) the transition over a whole period is positive.
Averaging \eqref{eq:exact-moment-recursion} under the chain's
invariant law gives \eqref{eq:joint-mean-field} with the program's
frequencies. In \eqref{eq:adoption-payoff-map}, \(q\) is now the
skilled share of \emph{all} modern harvests, including voluntary ones.
For \(\ell=1\) both traditional classes have zero sampling probability,
so their valuations stay fixed even as their historical shares decline.

The program ends after \(1+\ell(B_n-1)\) seasons. Since
\(K_n/(\chi+n)\to p^-_M>0\), its duration on the learning clock
converges to \(T_\ell=\log(1+\ell C p^-_M)\).
The joint state at that date converges in conditional probability
to the endpoint of the averaged flow from \((u^-,z^-,\mathbf p^-)\) at
\(T_\ell\). Indeed, on a fixed time interval the averaged path stays
in a compact interior set, since \(p_i(t)\ge p_i(0)e^{-t}\) and
the valuation drift then has at most linear growth. Stop on leaving
a slightly larger compact neighborhood. The Poisson decomposition
\eqref{eq:controlled-poisson} applies to the enlarged chain despite
its periodicity, with a bounded Lipschitz solution on this neighborhood.
As in the proof of Lemma~\ref{lem:positive-attractor-capture}, the
conditional maximal inequality bounds the expected squared maximum of
each stopped weighted martingale sum by \(O(\sum_{j\ge n}\eta_j^2)=O(1/n)\).
The boundary terms are \(O(\eta_n)\). The remaining variation term
has conditional expected absolute value \(O(1/n)\), since before exit
the expected step size is \(O(\eta_j)\).
The finite-time estimate in Appendix~\ref{app:approximation}
therefore gives uniform tracking in conditional probability up to
exit, so the exit probability tends to zero. The estimates are uniform
in the initial state and allow correlated profits and transitions.

It suffices to put each endpoint in the desired basin under ordinary
learning. Indeed, the ordinary flow then enters the interior of the
attracting neighborhood in the proof of
Lemma~\ref{lem:positive-attractor-capture} in finite time. By continuous
dependence and the same tracking estimate, entry occurs with conditional
probability tending to one. The lemma's proof bounds the probability
of subsequent failure there by \(O(1/n)\). Below we use large \(\beta\)
to locate the deterministic endpoints, always holding \(\beta\) fixed
when taking \(n\to\infty\).

\paragraph{Consecutive trials.}
Here \(q=h\), \(u=u^-\) and \(p_M(t)=1-(1-p^-_M)e^{-t}\).
The cumulative learning rate for the modern valuation is
\[
 \int_0^{T_1}\frac{\mathrm dt}{p_M(t)}
 =\log\frac{e^{T_1}-1+p^-_M}{p^-_M}=\log(1+C).
\]
Since \(W_x\ge z-\varepsilon_\beta\), we have
\(p_M\dot z\ge\bar m-(1-\gamma)z-\gamma\varepsilon_\beta\).
Integration gives
\[
 z(T_1)\ge z_M-(z_M-z^-)(1+C)^{-(1-\gamma)}
             -\frac{\gamma\varepsilon_\beta}{1-\gamma}.
\]
Choose \(a\) strictly between \(t_* /(1-\gamma)\) and the limiting
lower bound. For large \(\beta\), \(z(T_1)>a\) and
\(\max_x u_x^-<a\), since \(\max_x V_x^T\le t_* /(1-\gamma)\).

We check that the modern ranking persists as all three valuations
adjust. The bounds \(z\le z_M\), \(u_x\le U:=t_*+\gamma z_M<z_M\)
hold at the initial equilibrium by the preceding proof and are
preserved during and after the block, since \(W_x\le z_M\)
within these bounds and \(m(q)\le\bar m\) for \(q\le h\).
Choose \(g>0\) small enough that \(z(T_1)-u_x^-\ge g\) for both
\(x\), \(U+g<z_M\), and \(g<(1-\gamma)a-t_*\), uniformly for
large \(\beta\). Under ordinary choice, while \(z\ge a\) and
\(z-u_x\ge g\) for both states, \(q(\sigma_H)=h+o(1)\) uniformly.
Hence
\[
 G_M-z\ge\bar m-(1-\gamma)z-o(1).
\]
This is positive at \(z=a\) and on either face \(z-u_x=g\),
where \(z\le U+g\). On that face
\(G_{T_x}-u_x\le t_*-(1-\gamma)a+g<0\).
Thus both gaps persist for any positive visit frequencies. As in the
\hyperref[adoption:long-run-sets]{preceding proof}, the ordinary
assessment map is a sup-norm contraction on a bounded valuation box
restricted to \(z-u_H\ge g\), reducing \(g\) if needed to include
the adoption equilibrium. The box can contain the entire path by
the upper bounds above and the lower bound given by the smallest
expected current profit divided by \(1-\gamma\). For fixed \(\beta\), each
gain \(D_i^\beta/p_i\) is bounded below by the positive minimum of
\(D_i^\beta\) there. Hence the valuations converge to the adoption
equilibrium and the visit frequencies follow.

\paragraph{Spaced trials.}
First suppose the farmer uses the traditional technology on every
free date. If the probability of skill at one trial is \(q\), it is
\((1-\delta_T)^{d-1}(\alpha+kq)\) at the next. The unique fixed
point is \(q_d\). Choose \(r>0\) so small that throughout the box
\[
 \|u-V^T\|_\infty\le r,\qquad
 \min\{J_L,J(q_d)\}-r\le z\le\max\{J_L,J(q_d)\}+r
\]
both traditional valuations exceed \(z\) by a fixed positive margin.
The box contains \((u^-,z^-)\) for large \(\beta\). Under logit choice
on free dates the probability of modern use vanishes uniformly on the
box as \(\beta\to\infty\). For fixed \(d\) and frozen valuations, the
map taking the probability of skill at one assigned trial to that at the next
converges uniformly to the affine map above, whose slope has modulus
less than one. Its fixed point therefore converges uniformly to
\(q_d\). Since the expected number of voluntary modern uses per
period of \(d\) dates is \(o(1)\), the skilled share among all
modern harvests is also \(q_d+o(1)\).

Now \(W_x\) differs from \(V_x^T\) by at most \(r+\varepsilon_\beta\).
By \eqref{eq:adoption-payoff-map} the traditional assessments are
within \(\gamma r+o(1)\) of \(V^T\), and the modern assessment is
within \(\gamma r+o(1)\) of \(J(q_d)\) during the program and of
\(J_L\) afterward, since ordinary choice gives \(q(\sigma_H)=o(1)\).
All assessments lie strictly inside the box for large \(\beta\).
It is therefore invariant under both flows, and after the program
the same contraction argument gives convergence to non-adoption.

\paragraph{Trial counts and the illustration.}
If \(B_n\) is fixed, or even \(o(K_n)\) at fixed spacing, the elapsed
learning time tends to zero under either schedule. Tracking then puts
the endpoint arbitrarily close to the initial non-adoption steady
state with probability tending to one, so the same basin argument
applies. Finally, at \(\gamma=1/2\) in the illustration,
\(z_M=10\), \(J_L=13/4\), \(V_L^T=4\), and \(V_H^T=21/4\).
For \(C=2\) the limiting lower bound is \(10-27/(4\sqrt3)>6\).
For \(d=3\), \(q_3=8/115\) and \(J(q_3)=333/92<4\).
\end{proof}

\subsection{When benchmark tuning lowers benchmark scores}
\label{app:benchmark-tuning}

\begin{proof}[Proof of Proposition~\ref{prop:benchmark-tuning}]
Write \(L,H\) for the weak and capable checkpoints, \(B,T\) for the broad
and targeted recipes, and \(\omega=\{B,T\}\) for the common menu. Let
\(r_i(x)\) be the mean public reward and \(P_i\) the transition matrix
under recipe \(i\). Both rows of \(P_B\) put probability \(h\) on \(H\),
and both rows of \(P_T\) put probability \(\ell\) on \(H\).

\emph{The discounted and average-reward benchmarks.}
Let \(V^B\) denote discounted value under sustained broad training.
Its continuation term is identical in both states, so
\(V^B(H)-V^B(L)=1-r\). The advantage of broad training over a one-release
switch to tuning, with broad training thereafter, is
\[
r_B(x)-r_T(x)+\gamma[(P_B-P_T)V^B](x)
=\gamma(h-\ell)(1-r)-(q-r)\mathbf 1_{\{x=L\}}
  +\varepsilon\mathbf 1_{\{x=H\}}.
\]
By discounted Bellman optimality, broad training is uniquely optimal in
both states if and only if both advantages are positive, which is exactly
\eqref{eq:benchmark-bellman}.

For the stationary average, put \(g_B=h+(1-h)r\), \(b(L)=0\), and
\(b(H)=1-r\). Direct substitution gives
\(g_B+b(x)=r_B(x)+(P_Bb)(x)\) for both states. The corresponding slack
for tuning is
\[
g_B+b(x)-r_T(x)-(P_Tb)(x)
=(h-\ell)(1-r)-(q-r)\mathbf 1_{\{x=L\}}
  +\varepsilon\mathbf 1_{\{x=H\}}.
\]
Under~\eqref{eq:benchmark-bellman} this slack is strictly positive in
both states. Take expectations under any stationary state-action law,
including one that conditions recipe choice on the checkpoint. By
invariance, the expected current and next values of \(b\) cancel. Thus
\(g_B\) exceeds the policy's average reward by its expected slack, which
is positive whenever tuning has positive frequency.

\emph{Equilibrium and convergence.}
At fixed valuations let \(\sigma\) be the probability of tuning. The two
rows of the induced transition matrix coincide, with capable-state
probability \(m=(1-\sigma)h+\sigma\ell\). This is its unique stationary
probability. At finite sensitivity both recipes are sampled, and their
choice probabilities are constant across states. Conditional on either
recipe, the stationary probability of \(H\) is therefore also \(m\).
The conditional mean rewards and their difference are
\[
\begin{gathered}
R_B(\sigma)=m+(1-m)r,\qquad R_T(\sigma)=m(1-\varepsilon)+(1-m)q,\\
d(\sigma)=R_T(\sigma)-R_B(\sigma)
=(1-h)(q-r)-h\varepsilon+(h-\ell)(q-r+\varepsilon)\sigma .
\end{gathered}
\]
Both assessments add \(\gamma W_\beta(\omega;\vvec)\). Hence logit
choice requires
\[
\sigma=\Lambda\bigl(\beta d(\sigma)\bigr),
\qquad \Lambda(z)=(1+e^{-z})^{-1}.
\]
Conversely, each solution yields exactly one equilibrium valuation
vector. To see this, set \(\mathbf R=(R_B(\sigma),R_T(\sigma))\). By
translation equivariance of \(W_\beta\), the common continuation value
must be \(w=W_\beta(\omega;\mathbf R)/(1-\gamma)\). The valuations
\(v_i=R_i(\sigma)+\gamma w\) have that continuation value and induce the
specified \(\sigma\). This reasoning includes \(\beta=0\), when \(W_0\)
is the arithmetic mean and \(\sigma=1/2\).

Under the condition in part~(ii), \(d(0)\geq0\). Since \(d\) has strictly
positive slope, \(d(\sigma)>0\) for \(\sigma>0\). For \(\beta>0\),
\(\Lambda\) is concave on the nonnegative half-line, so
\(f(\sigma)=\Lambda(\beta d(\sigma))-\sigma\) is concave on \([0,1]\).
Continuity and \(f(0)>0>f(1)\) give a zero \(s\in(0,1)\). At any such
zero, concavity bounds all secant slopes to its right by
\((f(s)-f(0))/s<0\), proving uniqueness. Since \(d(s)>0\), this root
satisfies \(s>1/2\). Rewards are bounded, the
transition rows have full support, and both classes are available in
both states. Proposition~\ref{prop:two-state-two-class-convergence}(ii) therefore gives
global attraction under the joint harmonic dynamics and almost-sure
convergence of discrete learning from every initial checkpoint and
admissible prior at each fixed finite sensitivity.

At every positive-sensitivity equilibrium \(d(\sigma)\geq d(1/2)>0\),
including when \(d(0)=0\). Thus \(\sigma\geq\Lambda(\beta d(1/2))\to1\)
as \(\beta\to\infty\), and \(m\to\ell\).
The centered continuation differs from the maximum of its two arguments
by at most \((\log 2)/\beta\). Applying this bound to \(\mathbf R\) in
the formula for \(w\) gives the unique limiting valuations
\[
v_T^\infty=\frac{\ell(1-\varepsilon)+(1-\ell)q}{1-\gamma},\qquad
v_B^\infty=\ell+(1-\ell)r+\gamma v_T^\infty .
\]
Their difference is \(d(1)=(1-\ell)(q-r)-\ell\varepsilon>0\).
Thus the LSMVE is strict, and its stationary public pass rate is
\(R_T(1)=\ell(1-\varepsilon)+(1-\ell)q\).

\emph{The numerical illustration.}
Here \((h-\ell)(1-r)=5/12\) and \(q-r=1/6\), giving the discount
cutoff \(2/5\). Substituting the calibrated miss probability gives
\(d(\sigma)=(1+10\sigma)/96\), so the condition of part~(ii) holds
strictly. Per 96 stationary releases, the expected number \(k\) of
capable checkpoints is \(96h=72\) after broad training and \(96\ell=24\)
after tuning. At either mix the two recipes earn \(k+(96-k)r\) and
\(k(1-\varepsilon)+(96-k)q\) expected passes, respectively. These give
\(76,77\) for \(k=72\) and \(36,47\) for \(k=24\). By the average-reward
comparison, the strict ranking \(B\succ T\) lets the coarse oracle attain
the full-information optimum \(76/96\). The learning loss is
\((76-47)/96=29/96\).

\emph{Information about incoming capability.}
Taking a public pass as a positive test, a lab that tunes with probability
\(\sigma\) in both states has false-positive rate \(r+\sigma(q-r)\)
and false-negative rate \(\sigma\varepsilon\). Both exceed their
broad-training levels \(r\) and zero whenever \(\sigma>0\) and
\(\varepsilon>0\). To obtain the tuned experiment from the broad
experiment, report a pass after a broad pass with
probability \(1-\varepsilon\) and after a broad failure with probability
\[
 k_0=\frac{q-r(1-\varepsilon)}{1-r}.
\]
The restriction \(r<q\leq1-\varepsilon\) gives \(0\leq k_0\leq1-\varepsilon\).
This rule reports a pass with probability \(1-\varepsilon\) for a capable
checkpoint and \(r(1-\varepsilon)+(1-r)k_0=q\) for a weak one.
Any further garbling of a binary score multiplies the difference between
the two states' pass probabilities by the difference between its two
reporting probabilities, whose absolute value is at most one. Under tuning
the gap is \(1-\varepsilon-q\geq0\), strictly below the broad gap \(1-r\).
A reverse garbling is therefore impossible, including at the boundary
where capable checkpoints always pass. In the numerical illustration,
keeping the broad score with probability \(3/4\) and otherwise drawing
an independent pass with probability \(5/6\) gives the reporting
probabilities \(23/24\) and \(5/24\).

\emph{Transfer to a fresh problem.}
For \(a\in\{B,T\}\), let \(Y_a,F_a\in\{0,1\}\) denote the public and
fresh outcomes of a release drawn from the stationary distribution under
sustained use of recipe \(a\), with one denoting success. Under the
transfer assumptions in Section~\ref{sec:benchmark-tuning}, every broad
pass transfers. Under sustained tuning, a release passes both problems
exactly when a capable checkpoint passes publicly. Thus the conditional
transfer probability is
\[
 \Pr(F_T=1\mid Y_T=1)
 =\frac{\ell(1-\varepsilon)}{\ell(1-\varepsilon)+(1-\ell)q},
\]
which gives \(23/47\) in the illustration.

If a broad public failure also implies a fresh failure, then \(Y_B=F_B\).
After observing broad score \(f\), report a pass with probability
\(\Pr(Y_T=1\mid F_T=f)\). For each \(f\in\{0,1\}\), the distribution
of this report conditional on \(F_B=f\) equals that of the tuned score
conditional on \(F_T=f\). The two recipes can have different overall
probabilities of fresh success. Under tuning, a public pass occurs
jointly with fresh success with probability \(\ell(1-\varepsilon)>0\)
and with fresh failure with probability \((1-\ell)q>0\). A rule that
observes only the tuned score must treat these passes alike. This rules
out a reverse garbling and makes the Blackwell ranking strict.
\end{proof}

\subsection{The prevention paradox in diagnostic targeting}
\label{hp:app:healthcare}

\begin{proof}[Proof of Proposition~\ref{hp:prop:targeting}]
\emph{The Bellman benchmark.}
Order patient conditions as amber, red, and green. A visit gives the
same transition row \(q\) in all three conditions. Routine care gives
rows \(a,b,q\), respectively, where
\[
 q=(0.72,0.18,0.10),\qquad
 a=(0.18,0.72,0.10),\qquad b=(0.09,0.81,0.10).
\]
Given the action taken, realized cost identifies the patient's condition.
Thus the prior \(p\in\{q,a,b\}\) for this week and the current report
\(j\in\{A,R,G\}\) form a nine-state observed MDP. Under either diagnostic
the clinic can reach prior \(q\) with any report by sending a doctor.
From \((q,A)\) and \((q,R)\), routine care can reach priors \(a\) and
\(b\), respectively, with any next report. Each of these transitions has
positive probability, so the nine-state MDP on prior–report pairs communicates.

Under an uninformative report, consider always visiting. Relative to an
amber patient, a red patient then costs three more units in discounted
terms because both visits have the same next row \(q\). At any of the
three priors, routine care costs \(7p_R-1\) more today and gives flare
probability \(0.666+0.09p_R\) next week. The green probability is the
same under both actions. The discounted saving from visiting today and
then following the proposed rule is therefore
\[
 7p_R-1+3\gamma(0.486+0.09p_R)>0,
\]
since \(p_R\geq0.18\). With perfect reports, consider visiting in \(A,R\)
and providing routine care in \(G\). All chosen rows are again \(q\),
so a red patient costs three more units than an amber patient. The visit
saves \(-1+3\gamma(0.54)=0.458\) in amber and \(6+3\gamma(0.63)>0\)
in red. In green, routine care saves one today and gives the same
transition. These strict Bellman comparisons establish both optimal
policies. Their common stationary distribution is \(q\). Their visit
rates are \(1\) and \(0.9\), and their mean costs are \(31/20\) and
\(29/20\), respectively.

\emph{Harmonic adjustment.}
Fix a finite \(\beta\geq40\) and put \(h=\log(2)/\beta\).
Write \(z\) for the valuation of a visit and \(w_j\) for that of routine
care after report \(j\), in reward units (reward equals minus cost).
Set \(\Lambda(t)=(1+e^{-t})^{-1}\). The visit probability at report
\(j\) and its centered continuation valuation are
\[
 \sigma_j=\Lambda\big(\beta(z-w_j)\big),\qquad
 V_j=w_j+\ell_\beta(z-w_j),\qquad
 \ell_\beta(t)=\beta^{-1}\log[(1+e^{\beta t})/2].
\]
Thus \(\max\{z,w_j\}-h\leq V_j\leq\max\{z,w_j\}\).
For either diagnostic, the harmonic adjustment rate of class \(s\) is
\(\lambda_s=D_s^\beta(\vvec)/p_s\) in~\eqref{eq:joint-mean-field}.
Every solution from finite valuations and positive frequencies remains
in a compact subset of \(\mathbb R^4\times\Delta^\circ(\mathcal S)\). Indeed, rewards
lie in \([-10,0]\), so a valuation cube \([-B,B]^4\) containing the
initial valuations with \(B\geq100\) is forward invariant. On this
cube each \(D_s^\beta\) has a positive minimum by communication and
finite logit choice. The equation \(\dot p_s=D_s^\beta-p_s\) then
bounds \(p_s\) away from zero, and the adjustment rates are bounded
above and away from zero.

Let \(K\) be the omega-limit set of any such joint trajectory. It is
compact and contains a complete trajectory through each of its points.
When a valuation coordinate attains its maximum or minimum on \(K\),
its derivative is zero, so its valuation equals its expected dynamic
payoff. Suppose the valuations along a forward orbit and a fixed point
\(\vvec^*\) of \(G^\beta\) lie in a region where \(G^\beta\) has
sup-norm Lipschitz constant \(L<1\).
Taking the upper right derivative at a coordinate of greatest absolute
error gives
\[
 D^+\|\vvec-\vvec^*\|_\infty
 \leq -(1-L)\min_s\lambda_s\,\|\vvec-\vvec^*\|_\infty .
\]
Thus the valuations converge, and the linear frequency equation gives
\(\mathbf p(t)\to D^\beta(\vvec^*)\). If \(\vvec^*\) is interior to
the region, small valuation balls about it are forward invariant.
Continuity of \(D^\beta\) and the frequency equation then also give
Lyapunov stability of the joint equilibrium. To prove global attraction
it suffices to find one forward orbit in each \(K\) converging to this
equilibrium. The equilibrium then belongs to \(K\), so the original
trajectory enters its local basin.

\emph{Uninformative reports.}
At fixed valuations, an uninformative report gives every physical
condition the same visit probability \(m=(\sigma_A+\sigma_R+\sigma_G)/3\).
The stationary green share is \(0.10\). The stationary flare share
\(p(m)\) solves
\[
 p=0.018+(0.9-p)(0.72-0.54m)+p(0.81-0.63m),
 \qquad p(m)=\frac{333-243m}{455+45m}.
\]
All routine-care classes have expected current cost \(0.01+10p(m)\).
A visit has expected current cost \(1.01+3p(m)\). The next report is
independent of this week's experience, so the continuation is the same
for all four classes. Writing \(\bar V=(V_A+V_R+V_G)/3\), we obtain
\[
 G_M^\beta=-1.01-3p(m)+\gamma\bar V,\qquad
 G_{W_j}^\beta=-0.01-10p(m)+\gamma\bar V.
\]
At equilibrium the routine valuations must coincide
at some \(w\). Their common level and the gap \(d=z-w\) then satisfy
\[
 d=7p(m)-1,\qquad m=\Lambda(\beta d),\qquad
 (1-\gamma)w=-0.01-10p(m)+\gamma\ell_\beta(d).
\]
Since \(p\) is strictly decreasing, \(7p(\Lambda(\beta d))-1-d\) is
strictly decreasing and takes both signs. Its unique zero determines
\(w,z\) and satisfies \(d\geq7p(1)-1=13/50\). Thus the equilibrium
probability of routine care is at most \(U:=e^{-13\beta/50}\).

To compare visits and routine care along a harmonic trajectory, let
\(z^+=\max_K z\), \(w^+=\max_{K,j}w_j\), and
\(s=\Lambda(\beta(z^+-w^+))\). At a point where \(z=z^+\), all three
visit probabilities are at least \(s\) and every \(V_j\geq z^+-h\).
At a routine-care maximum, at least one visit probability is at most
\(s\), so \(m\leq(2+s)/3\). Using the zero derivative at each maximum
and the fact that \(p\) decreases gives
\[
 \begin{aligned}
 (1-\gamma)z^+&\geq-1.01-3p(s)-\gamma h,\\
 w^+&\leq-0.01-10p((2+s)/3)+\gamma\max\{z^+,w^+\}.
 \end{aligned}
\]
For \(0\leq s\leq1\), the formula for \(p\) gives
\[
 10p((2+s)/3)-3p(s)-1
 =0.26+\frac{251.1(1-s)(185+315s)}
 {3(485+15s)(455+45s)}\geq0.26 .
\]
If \(w^+\geq z^+\), the two inequalities imply
\((1-\gamma)(w^+-z^+)\leq-0.26+\gamma h<0\).
Consequently \(w^+<z^+\), and substitution gives
\(z^+-w^+\geq0.26-\gamma h>0.24\).

Start a forward orbit in \(K\) at a point with \(z=z^+\). We show
that \(z\geq z^+-0.02\) along this orbit. Throughout this part of \(K\),
each \(z-w_j>0.22\). Writing \(e_\beta=e^{-0.22\beta}\), we have
\[
 1-e_\beta\leq m\leq1,\qquad
 0\leq V_j-z+h
 =\beta^{-1}\log(1+e^{-\beta(z-w_j)})\leq e_\beta/\beta .
\]
At a point of \(K\) with \(z=z^+-0.02\), compare \(G_M^\beta-z\)
with its value of zero at the initial maximum. Since
\(|p'(m)|=125550/(455+45m)^2<0.61\), the visit error satisfies
\[
 G_M^\beta-z\geq(1-\gamma)0.02
       -(3\cdot0.61+\gamma/\beta)e_\beta>0 .
\]
The harmonic visit valuation therefore increases at the lower boundary,
so the orbit stays above it. On the convex region
\(z-w_j\geq0.22\) for every \(j\), the logit derivative gives
\(\lvert\mathrm dm\rvert\leq2\beta e_\beta
\|\mathrm d\vvec\|_\infty\), and \(\bar V\) is 1-Lipschitz in the
sup norm. Both payoff formulas then give a Lipschitz constant for
\(G^\beta\) of at most \(\gamma+20\cdot0.61\beta e_\beta<1\)
for all \(\beta\geq40\), since \(\beta e_\beta\) decreases on this
range. The equilibrium has all three gaps at least \(0.26\).
The harmonic distance bound therefore gives local stability and
convergence of the orbit from \(z^+\), proving global attraction.

\emph{Perfect reports.}
Let \(\mu\) be the stationary law of the physical condition under the
visit probabilities \(\sigma_A,\sigma_R,\sigma_G\). Then
\(\mu_G=0.10\), \(\mu_A=0.9-\mu_R\), and flow balance gives
\[
 \mu_R=\frac{0.666-0.486\sigma_A}{0.91-0.54\sigma_A+0.63\sigma_R}.
\]
Write \(F=\sum_j\mu_j\sigma_j\) for the visit frequency. With
\(c^M=(1,4,1.10)\), the observed mean cost of a visit is
\(C=\sum_j\mu_j\sigma_j c^M_j/F\in[1,4]\). The four expected
dynamic payoff assessments \(G^\beta\) are
\[
 G_M^\beta=-C+\gamma q\cdot V,\qquad
 (G_{W_A}^\beta,G_{W_R}^\beta,G_{W_G}^\beta)
 =(\gamma a\cdot V,-10+\gamma b\cdot V,-0.10+\gamma q\cdot V).
\]
The map is continuous and sends \([-100,0]^4\) into itself, since
rewards are in \([-10,0]\) and centered continuation lies between the
lowest and highest valuations. It therefore has a fixed point.

We establish the three rankings in turn. First we show that a visit is
valued above routine care in red on every joint omega-limit set \(K\).
In the order \((z,w_A,w_R,w_G)\), we claim that \(\ell\leq\vvec\leq u\)
throughout \(K\), where
\[
 \ell=(-19.4,-16.7,-27,-15.5),\qquad u=(-12,-10,-20,-9.25).
\]
To check an upper bound \(u\), it suffices to show that
\(G_i^\beta(y)\leq u_i\) whenever \(y\leq u\) and \(y_i=u_i\).
Indeed, suppose the greatest excess \(t=\max_{K,i}(v_i-u_i)\) is
positive. At a maximizing point \(v_i=G_i^\beta(\vvec)\). Subtracting
\(t\) from all valuations preserves the policy and lowers each expected
dynamic payoff by \(\gamma t\). Applying the face inequality at
\(y=\vvec-t\mathbf1\) gives \(v_i\leq u_i+\gamma t<u_i+t\), a
contradiction. Reversing the inequalities gives the lower-bound test.

To bound the four payoffs, let \(T_c\) denote their values when the visit
cost is fixed at \(c\) and each \(V_j\) is replaced by \(\max\{z,w_j\}\).
This map is coordinatewise increasing and
\(T_c(\vvec+t\mathbf1)=T_c(\vvec)+\gamma t\mathbf1\).
The bounds on \(V_j\) and on \(C\) give
\(T_4(\vvec)-\gamma h\mathbf1\leq G^\beta(\vvec)
 \leq T_{C(\vvec)}(\vvec)\) at every valuation vector.
Direct substitution gives
\[
 T_4(\ell)-\ell=(0.0406,0.0284,0.1097,0.0406).
\]
Every entry exceeds \(\gamma h\), which proves the lower bound.
At \(u\) the three routine-care entries of \(T_c(u)-u\) are
\((-0.2285,-0.3905,-0.1065)\), which proves their upper face
inequalities. On the visit face, \(z=-12\) and \(w_R\leq-20\), so
\(\sigma_R>0.999\). Every transition row puts at least \(0.18\) on red.
Thus \(\mu_R\sigma_R>0.1798\), and \(C\geq1+3\mu_R\sigma_R/F>1.53\).
If \(w_A\leq-11.9\), then \(\gamma q\cdot V\leq-10.4877\), giving
\(G_M^\beta<-12\). If \(w_A>-11.9\), then
\(\sigma_A<e^{-4}<0.019\) and the combined frequency of amber and
green visits is below \(0.119\). Hence
\[
 C\geq1+\frac{3(0.1798)}{0.1798+0.119}>2.8.
\]
Now \(\gamma q\cdot V\leq-9.2565\), again giving \(G_M^\beta<-12\).
This proves the claimed bounds on \(K\), in particular \(z-w_R\geq0.6\).

Next put \(g=w_A-z\). Where \(g\leq0.5\) on \(K\), the expected
dynamic payoff of routine care in amber exceeds its valuation by at least
\[
 \gamma(z-h)-w_A
 \geq1.2-0.5-\gamma h>0.68 .
\]
At \(g=0.5\), we also have \(\sigma_A\leq e^{-20}\),
\(\sigma_R>0.999\), and hence
\(C\geq1+3(0.1798)/(0.1798+0.10+e^{-20})>2.9\).
The lower bound on \(w_A\) gives \(z\geq-17.2\) on that face, and
\(w_G-z\leq7.95\). Since \(V_R\leq z\), the visit error satisfies
\[
 G_M^\beta-z\leq -2.9+1.72
             +0.9\big(0.72\cdot0.5+0.10\cdot7.95\big)<-0.14 .
\]
Thus \(\dot g>0\) at \(g=0.5\) under the actual harmonic rates.
A complete orbit in \(K\) with \(g<0.5\) at some date must have had
\(g<0.5\) at every earlier date. Its amber routine-care valuation would
have increased at a rate bounded away from zero throughout that past,
contradicting boundedness. It follows that \(g\geq0.5\) everywhere on \(K\).

These first two rankings imply the third. From the flow equation,
\(\mu_R\geq(0.666-0.486e^{-20})/1.54>0.432\).
Red visits thus have frequency above \(0.431\), and amber and green
visits together have frequency at most \(0.10+e^{-20}\). Consequently
\(C\geq1+3(0.431)/(0.431+0.10+e^{-20})>3.4\) throughout \(K\).
We can now use \(G^\beta(\vvec)\leq T_{3.4}(\vvec)\) on \(K\).
For \(u'=(-16.1,-13.8,-24,-12.8)\),
\[
 T_{3.4}(u')-u'=(-0.0026,-0.0204,-0.0067,-0.0026).
\]
If a coordinate attained a positive maximum excess \(t\) above \(u'\)
on \(K\), monotonicity would give
\(v_i=G_i^\beta(\vvec)\leq T_{3.4,i}(u'+t\mathbf1)
\leq u'_i+\gamma t<v_i\). Thus \(z\leq-16.1\). Together with
\(w_G\geq-15.5\), this gives \(w_G-z\geq0.6\).

Every such \(K\) therefore lies, in its valuation coordinates, in the
convex region \(w_A-z,\ z-w_R,\ w_G-z\geq0.5\). This includes every
fixed valuation by taking its constant joint trajectory. On the region
\(\sigma_A,\sigma_G,1-\sigma_R\leq E:=e^{-\beta/2}\).
For any valuation perturbation,
\(\|\mathrm d\sigma\|_\infty\leq2\beta E\|\mathrm d\vvec\|_\infty\).
Differentiating flow balance gives
\[
 (0.91-0.54\sigma_A+0.63\sigma_R)\,\mathrm d\mu_R
 =-0.54\mu_A\,\mathrm d\sigma_A-0.63\mu_R\,\mathrm d\sigma_R .
\]
The multiplier on the left is at least \(0.37\) on the entire policy
cube. Since \(\mathrm d\mu_A=-\mathrm d\mu_R\) and \(\mathrm d\mu_G=0\),
we have \(\|\mathrm d\mu\|_1\leq(126/37)\|\mathrm d\sigma\|_\infty\).
On the stated valuation region \(F\geq\mu_R\sigma_R\geq0.18/2=0.09\),
because every transition row puts at least \(0.18\) on red. Now
\[
 F\,\mathrm d C
 =\sum_j(c_j^M-C)\big(\sigma_j\,\mathrm d\mu_j+\mu_j\,\mathrm d\sigma_j\big).
\]
Using \(|c_j^M-C|\leq3\) yields
\(|\mathrm d C|\leq300\beta E\|\mathrm d\vvec\|_\infty\).
Each continuation \(V_j\) has a nonnegative gradient summing to one.
Consequently \(G^\beta\) has sup-norm Lipschitz constant at most
\(\gamma+300\beta e^{-\beta/2}<1\) on the region for every \(\beta\geq40\).
This proves uniqueness. At the fixed point \(w_A-z>0.5\) because
the amber routine-care valuation is increasing at equality. The other two gaps are
at least \(0.6\). Thus the fixed valuation is interior to the region.
The harmonic distance bound applies to each forward orbit in \(K\)
and proves global asymptotic stability.

\emph{Discrete learning.}
Under either diagnostic, rewards are bounded and the observed MDP
communicates. Proposition~\ref{prop:continuous-approximation} and
Lemma~\ref{lem:harmonic-stability} thus give an almost surely precompact
interpolation satisfying~\eqref{eq:apt-property}. Global attraction and
Lyapunov stability give uniform attraction on the compact closure of
each such path, by a finite-cover argument. Applying~\eqref{eq:apt-property}
at a common time of attraction gives almost-sure convergence of valuations
and historical frequencies to \((\vvec^*,D^\beta(\vvec^*))\) from every
initial state, finite valuation vector, and vector of positive initial
class weights. The logit policy and its induced invariant state
distribution converge by continuity.

\emph{Visits, illness, and welfare.}
With uninformative reports \(U\to0\), so the limiting rule visits in
all three conditions and has the Bellman outcomes already computed.
With perfect reports \(E\to0\), so the limiting rule visits only in
red. Substituting \((\sigma_A,\sigma_R,\sigma_G)=(0,1,0)\) gives
\(\mu_R=333/770\), also the visit rate. Mean cost is
\(0.01+4\mu_R=13397/7700\). This gives Table~\ref{hp:tab:welfare}.

For the finite-sensitivity comparisons, consider the visit probabilities
conditional on the physical condition. They are all \(m\) under the
uninformative diagnostic. Under either diagnostic, if they differ from
their limit by at most \(\varepsilon\) in sup norm, the flow bound above
gives \(\|\mu-\mu^\infty\|_1\leq(126/37)\varepsilon\). The expected
current cost in each condition changes by at most \(6\varepsilon\),
and the limiting statewise costs are at most four. Hence mean cost
differs from its limit by less than \(20\varepsilon\), and visit
frequency by less than \(5\varepsilon\) for \(\varepsilon>0\).
Both \(U,E<10^{-3}\) for every \(\beta\geq40\). These errors preserve
the strict cost and utilization comparisons in the table.

Finally, let \(J_0,J_1\) be the discounted cost vectors under the two
limiting coarse policies, conditional on the initial physical condition
before drawing a report. Under the uninformative diagnostic all three
transition rows are \(q\) and costs are \((1,4,1.10)\). Under perfect
diagnosis the rows are \(a,q,q\) and costs are \((0,4,0.10)\).
Solving \(J=c+\gamma PJ\) gives
\[
 J_0=(299,359,301)/20,\qquad
 J_1-J_0=(52211,40761,3611)/37150.
\]
Each coordinate of the difference is positive, giving the comparison
at every common initial distribution.

To evaluate a single preventive visit, put \(B=J_{1,R}-J_{1,A}\).
The two policy equations give \(B=4-0.486B\), so \(B=2000/743\).
Visiting in amber reduces discounted cost by \(0.486B-1=229/743\)
if the clinic resumes the red-only rule the next week. Its limiting
valuations give the opposite assessment. Since \(C\to4\) and the
limiting choices are strict, the continuation valuations of the chosen
classes satisfy the red-only policy equations in reward units.
Thus \(w_A\to-J_{1,A}\) and \(z\to-J_{1,R}\). The assessed extra
cost \(w_A-z\) tends to \(B=2000/743\), overstating the incremental
cost of an amber visit by three units.
\end{proof}

\subsection{Overtime and backlogs}
\label{app:overtime-backlogs}

\begin{proof}[Proof of Proposition~\ref{prop:overtime-backlogs} and the staffing comparisons]
Let \(x=0\) denote a Monday with a backlog and \(x=1\) a clear Monday.
Write \(O\) for overtime and \(R\) for regular hours. Friday's clearance
indicator is next Monday's state \(y\), and weekly profit is
\(y-c\mathbf{1}\{a=O\}\).

\emph{The Bellman benchmark.}
Consider the policy that uses \(O\) in state \(0\) and \(R\) in state
\(1\). Its discounted values satisfy
\[
 V_0=h+\gamma V_1,\qquad
 V_1=q_1+\gamma[(1-q_1)V_0+q_1V_1].
\]
It follows that \(\Delta=V_1-V_0=(q_1-h)/[1+\gamma(1-q_1)]>0\).
The advantage of using overtime in state \(0\) and then following this
policy is \(h-q_0+\gamma(1-q_0)\Delta>0\). In state \(1\), authorizing
overtime gives \(h+\gamma V_1=V_0<V_1\). The proposed actions therefore
strictly maximize the Bellman right-hand side in both states. Since the
Bellman operator is a contraction for every \(\gamma\in[0,1)\), this is
the unique optimal policy.

The same policy maximizes stationary average profit. To verify this
directly, set
\[
 d:=\frac{q_1-h}{2-q_1}>0,\qquad
 g:=h+d,\qquad u_0:=0,\quad u_1:=d.
\]
The average-reward Bellman equations hold with strict choices, since
\[
 g+u_0=h+u_1>q_0+q_0u_1,\qquad
 g+u_1=q_1+q_1u_1>h+u_1.
\]
The first inequality uses \(h>q_0\), and the second uses \(d>0\).
Summing the Bellman inequalities under any stationary state-action law
cancels the relative values and bounds its average profit by \(g\).
The proposed policy attains equality. Thus full-information optimal
average profit is
\[
 \Pi^{\mathrm{FI}}=g
 =\frac{q_1+h(1-q_1)}{2-q_1}.
\]

\emph{Stationary experience and convergence of learning.}
Suppose the firm schedules overtime with probability \(\sigma\) each
week, independently of the opening backlog and of past choices. Write
\(m(\sigma)\) for the stationary probability of a clear Monday and
\(b=q_1-q_0\). From state \(x\), next Monday is clear with probability
\(\sigma+(1-\sigma)q_x\). Thus
\[
 m=\sigma+(1-\sigma)(q_0+bm),\qquad
 m(\sigma)=\frac{\sigma+(1-\sigma)q_0}{1-(1-\sigma)b},
 \qquad
 m'(\sigma)=\frac{1-q_1}{[1-(1-\sigma)b]^2}>0 .
\]
The same \(m(\sigma)\) is the fraction of Fridays on which the queue
is clear. Since the choice is independent of the opening state, the
mean profit of a regular week is
\(\ell(\sigma)=q_0+b\,m(\sigma)\). In particular
\(\ell'(\sigma)>0\), \(\ell(0)=q_0/(1-b)\), and the continuous
extension to \(\sigma=1\) gives \(\ell(1)=q_1\).

At any fixed finite sensitivity and valuation vector, the logit
probability \(\sigma\) of overtime is the same in both states. Both
states offer the menu \(\{O,R\}\), so the continuation assessment
\(W=W_\beta(\{O,R\};\vvec)\) is also common. Consequently
\[
 G_O=h+\gamma W,\qquad G_R=\ell(\sigma)+\gamma W .
\]
To verify self-correcting feedback, differentiate \(G_R\) with respect
to \(v(O)\). The direct continuation term in
\eqref{eq:dynamic-payoff-covariance} is \(\gamma\sigma\), and
\(\partial\sigma/\partial v(O)=\beta\sigma(1-\sigma)\). The covariance
for class \(R\) with competitor \(O\) is therefore
\(-\beta\sigma(1-\sigma)\ell'(\sigma)\leq0\). For class \(O\), the
expected dynamic payoff is constant across opening states, so the
reverse covariance is zero. These statements include \(\beta=0\).
Weekly rewards are bounded, and regular hours permit transitions in
both directions. Theorem~\ref{thm:self-correcting-convergence} now
gives a unique SMVE, global asymptotic stability for the joint harmonic
dynamics, and almost-sure convergence of the recursion from either
state, finite initial valuations, and positive prior weights.

\emph{Limiting schedule and the return to additional overtime.}
Write \(\sigma_\beta\) for the equilibrium overtime probability.
Both plans have positive limiting visit frequencies at finite \(\beta\).
Along the learning path the common continuation assessment converges
almost surely, so its average over visits to either plan has the same
limit. Subtracting this discounted continuation from the historical
averages in~\eqref{eq:historical-target-average} shows that realized
profit per overtime week tends to \(h\) and realized profit per regular
week to \(\ell(\sigma_\beta)\).
At the SMVE the valuation difference is \(h-\ell(\sigma_\beta)\).
For \(\beta>0\), logit choice therefore gives
\[
 \ell(\sigma_\beta)+\frac{1}{\beta}
          \log\frac{\sigma_\beta}{1-\sigma_\beta}=h .
\]
Since \(\ell(0)<h<\ell(1)\), there is a unique
\(\sigma^\ast\in(0,1)\) with \(\ell(\sigma^\ast)=h\). At any two
interior probabilities strictly bracketing \(\sigma^\ast\), the
left-hand side of the display is eventually below \(h\) at the lower
one and above \(h\) at the upper one. It is strictly increasing, so
\(\sigma_\beta\to\sigma^\ast\). Both plans then earn \(h\) per week
conditional on being scheduled. Stationary average profit at any
independent scheduling probability is
\[
 \Pi(\sigma)=\sigma h+(1-\sigma)\ell(\sigma)=m(\sigma)-c\sigma .
\]
It follows that
\(\Pi(\sigma)-\Pi(\sigma^\ast)=(1-\sigma)[\ell(\sigma)-h]>0\)
whenever \(\sigma^\ast<\sigma<1\). The gain comes entirely from the
remaining regular weeks.

\emph{The informed coarse oracle.}
Both states present the same class menu, so every policy available to
the coarse oracle uses a common overtime probability \(\sigma\).
Conversely, at sensitivity one, every \(\sigma\in(0,1)\) is
implemented by a valuation difference
\(v(O)-v(R)=\log[\sigma/(1-\sigma)]\). The benchmark also admits
the endpoints as limits. The oracle therefore maximizes
\(\Pi(\sigma)\) over \([0,1]\). Differentiating gives
\[
 \Pi'(\sigma)=\frac{1-q_1}{[1-b+b\sigma]^2}-c,
 \qquad
 \Pi''(\sigma)=-\frac{2b(1-q_1)}{[1-b+b\sigma]^3}<0.
\]
Thus profit is strictly concave. Moreover,
\(\Pi'(\sigma^\ast)=(1-\sigma^\ast)\ell'(\sigma^\ast)>0\)
and \(\Pi'(1)=h-q_1<0\). There is a unique maximizing policy,
whose overtime probability lies in \((\sigma^\ast,1)\) and is
\[
 \sigma^{\mathrm{or}}
 =\frac{\sqrt{(1-q_1)/c}-(1-q_1+q_0)}{q_1-q_0}.
\]
In particular, \(\Pi(\sigma^{\mathrm{or}})>h\), so the limiting
learning policy earns strictly less than the best policy its coarse
representation permits.

\emph{The calibration and welfare decomposition.}
With \(q_0=1/10\), \(q_1=17/20\), and \(c=3/10\), we have
\(\ell(0)=2/5<7/10<17/20=\ell(1)\).
At indifference \(q_0+b\,m(\sigma^\ast)=h\), giving
\(m(\sigma^\ast)=4/5\). Flow balance gives
\(m(\sigma^\ast)=\sigma^\ast+(1-\sigma^\ast)h\), hence
\(\sigma^\ast=1/3\) and \(\Pi(\sigma^\ast)=7/10\).
The coarse-oracle optimum is
\[
 \sigma^{\mathrm{or}}=\frac{2\sqrt2-1}{3}\approx0.609476,
 \qquad
 m(\sigma^{\mathrm{or}})=\frac{6-\sqrt2}{5}.
\]
It earns
\[
 \Pi(\sigma^{\mathrm{or}})
 =\frac{13-4\sqrt2}{10}\approx0.734315.
\]
Under the Bellman policy every backlogged Monday is followed by a clear
one, and a clear Monday is followed by a backlogged one with probability
\(1-q_1\). Flow balance gives a backlog, and hence overtime, in
\((1-q_1)/(2-q_1)=3/23\) of weeks. The queue is clear on \(20/23\)
of Fridays, and net profit per week is
\[
 \Pi^{\mathrm{FI}}=\frac{20}{23}-\frac3{10}\frac3{23}
 =\frac{191}{230}\approx0.830435.
\]
The representation loss and learning loss are therefore, respectively,
\begin{align*}
 \Pi^{\mathrm{FI}}-\Pi(\sigma^{\mathrm{or}})
 &=\frac{46\sqrt2-54}{115}\approx0.096120>0,\\
 \Pi(\sigma^{\mathrm{or}})-\Pi(\sigma^\ast)
 &=\frac{3-2\sqrt2}{5}\approx0.034315>0.
\end{align*}
They sum to the total loss
\(\Pi^{\mathrm{FI}}-\Pi(\sigma^\ast)=3/23\).

The learning loss is also strictly positive at every finite sensitivity
in this calibration. At \(\beta=0\), choice is uniform, so
\(\sigma_0=1/2\). For \(\beta>0\), the strictly increasing
left side of the equilibrium equation for \(\sigma_\beta\) is below
\(h\) at \(1/3\) and above it at \(1/2\), because
\(\ell(1/3)=h\) and \(\ell(1/2)=19/25>h\). Hence
\[
 \frac13<\sigma_\beta<\frac12<\sigma^{\mathrm{or}}.
\]
Strict concavity and uniqueness of the oracle optimum imply
\(\Pi(\sigma_\beta)<\Pi(\sigma^{\mathrm{or}})\) for every finite
\(\beta\ge0\), while learning converges almost surely to this unique
SMVE from every admissible prior.
\end{proof}

\subsection{Monopolist pricing and the composition of demand}
\label{app:monopolist-pricing}

\begin{proof}[Proof of Proposition~\ref{prop:monopolist-pricing} and the pricing comparisons]
\emph{The Bellman benchmark.}
Let \(V_E,V_I\) be the optimal discounted values when the retailer
observes the market, and let \(\Delta=V_E-V_I\). Subtracting the high-price
return from the low-price return on the Bellman right-hand side gives
\[
 g_E+\gamma(a_L-a_H)\Delta \quad\text{in }E,\qquad
 -g_I+\gamma(b_L-b_H)\Delta \quad\text{in }I .
\]
Each expression is the current profit difference plus the change in the
probability of an elastic market times its discounted continuation
value relative to an inelastic one. At \(\gamma=0\), the unique optimal
policy charges \(L\) in \(E\) and \(H\) in \(I\). More generally, if
\(\Delta\geq0\), then \(L\) is strictly optimal in \(E\), and if
\(\Delta\leq0\), then \(H\) is strictly optimal in \(I\). Thus charging
\(H\) in \(E\) and \(L\) in \(I\) can never be optimal. To check the
state-contingent policy \((L,H)\) directly from the primitives, its
values have difference
\[
 \Delta_{LH}
 =\frac{\Pi_L(E)-\Pi_H(I)}{1-\gamma(a_L-b_H)} .
\]
This follows by subtracting the two policy evaluation equations. The
policy is optimal exactly when the first Bellman difference above is
nonnegative and the second is nonpositive at \(\Delta_{LH}\). Indeed,
these inequalities make its value vector a fixed point of the discounted
Bellman operator, which is a contraction. Strict inequalities give a
unique optimal action in each state.

\emph{Stationary observations and strict limiting equilibria.}
Let \(\sigma\) be the probability of charging \(H\) under a fixed
coarse policy. This probability is the same in both states. Set
\(a(\sigma)=(1-\sigma)a_L+\sigma a_H\) and
\(b(\sigma)=(1-\sigma)b_L+\sigma b_H\). The invariant share of elastic
weeks solves \(m=ma(\sigma)+(1-m)b(\sigma)\), giving
\[
 m(\sigma)=\frac{b(\sigma)}{1-a(\sigma)+b(\sigma)},\qquad
 m_L=m(0),\quad m_H=m(1).
\]
The denominator is bounded away from zero on \([0,1]\). Since
\(b/(1-a+b)\) is strictly increasing in each of \(a,b\) on the unit
square's interior, \(m_H\leq m_L\), strictly if either transition
inequality is strict. Price selection is independent of the state. At
every interior policy the conditional current profit of price \(s\) is
therefore \(R_s(\sigma)=m(\sigma)\Pi_s(E)+(1-m(\sigma))\Pi_s(I)\).
Write the high-price profit advantage as
\[
 B(\sigma)=R_H(\sigma)-R_L(\sigma)=g_I-(g_E+g_I)m(\sigma).
\]

Consider a strict candidate with greedy price \(j\in\{L,H\}\), and put
\(e=0\) for \(j=L\) and \(e=1\) for \(j=H\). Both states are recurrent
since all transition probabilities are interior. The unused price has the same
valuation loss in both states, so both minimize its total rarity and
have the same greedy price \(j\). This is the common-winner alternative in
Assumption~\ref{ass:least-rare-observations}(ii).
Theorem~\ref{thm:strict-lsmve} assesses the unused
price with the stationary weights \(m(e),1-m(e)\), the same weights
that ordinary MVE consistency assigns to the chosen price. The next
menu is the same in both states, so both prices have continuation
\(\gamma v(j)\). The consistency equations have the unique solution
\[
 v(j)=\frac{R_j(e)}{1-\gamma},\qquad
 v(s)=R_s(e)+\gamma v(j)\quad(s\ne j).
\]
Its gap \(v(H)-v(L)=B(e)\) makes \(j\) strictly greedy exactly when
\(B(0)<0\) for \(j=L\) or \(B(1)>0\) for \(j=H\). Thus the theorem
gives a strict LSMVE at both prices exactly under the stated cutoff
inequalities. For every sufficiently large finite \(\beta\), the theorem
gives a unique, locally exponentially stable SMVE near each qualifying
valuation. Its valuations converge to the displayed levels and its
policy approaches sustained pricing at \(j\) as \(\beta\to\infty\).

\emph{Which prices learning selects.}
Suppose \(B(0)<0<B(1)\). Put \(z_j=1-a_j+b_j>0\) for \(j=L,H\).
The formula for \(m(\sigma)\) makes \(B(\sigma)\) a weighted average
of \(B(0)\) and \(B(1)\), with weights proportional to
\((1-\sigma)z_L\) and \(\sigma z_H\). Let \(d=v(H)-v(L)\) and
\(\Lambda(t)=(1+e^{-t})^{-1}\). Since both prices have the same
continuation, the equilibrium gaps solve
\begin{equation}
 d=B(\Lambda(\beta d))
   =B(0)+[B(1)-B(0)]\Lambda\bigl(\beta d+\log(z_H/z_L)\bigr).
 \label{eq:two-class-reinforcing-gap}
\end{equation}
For sufficiently large \(\beta\), the two locally exponentially stable
branches identified above give two downward crossings of the right-hand
side of \eqref{eq:two-class-reinforcing-gap} minus \(d\)
(Appendix~\ref{app:market-minimality}). A third root lies between them.
The derivative of the right-hand side first increases and then decreases,
so the derivative of the difference has at most two zeros. By Rolle's
theorem there are exactly three roots and all are simple. The middle
crossing is upward and has one unstable direction.
Proposition~\ref{prop:two-state-two-class-convergence}(ii)
therefore gives almost-sure convergence to one of the two outer SMVE
from every initial state and admissible prior, with positive probability
for each.

\emph{The return-after-purchase example.}
Here \(\Pi_L(E)=3\), \(\Pi_L(I)=1\), and \(\Pi_H(E)=\Pi_H(I)=2\).
The only transition probability to \(E\) different from \(1/5\) is
\(a_L=19/20\), which applies when bargain shoppers visit and buy.
Thus \(g_E=g_I=1\), \(m_H=1/5\), and
\(m_L=(1/5)/(1-19/20+1/5)=4/5\). These shares straddle the cutoff
\(1/2\). A one-week cut starting from the stationary high-price
clientele earns \(3(1/5)+1(4/5)=7/5\) that week, compared with \(2\)
at the high price. Sustained low pricing earns \(3(4/5)+1(1/5)=13/5\)
per week in stationarity. A one-week markup earns \(2\) with either clientele.

For the policy \((L,H)\), the value difference is
\(\Delta_{LH}=1/(1-3\gamma/4)>0\). In \(E\) the Bellman gain from
charging \(L\) is \(1+(3\gamma/4)\Delta_{LH}>0\), and in \(I\) it is
\(-1\). Hence the policy is uniquely Bellman-optimal for every
\(\gamma\in[0,1)\). It induces the same transitions as sustained low
pricing because \(b_H=b_L\). Its stationary profit is consequently
\(3(4/5)+2(1/5)=14/5\).
\end{proof}

\subsection{Job search after a layoff}
\label{app:job-search}

\begin{proof}[Proof of Proposition~\ref{prop:job-search}]
Write \(U\) for ordinary unemployment, \(D\) for the first week after
a layoff, and \(w\) for a regular opportunity. Let \(V_U,V_D,V_w\)
be the centered continuation values at the respective menus and let
\(E_f\) denote expectation over a fresh wage draw. At a coarse SMVE the
expected dynamic payoff of search is
\[
 B=\gamma[V_U+\theta(E_f V_w-V_U)],\qquad
 \theta=\lambda_V-(\lambda_V-\lambda_I)\Pr(D\mid\text{search}).
\]
The probability conditions on search in the stationary distribution
of observations. The formula follows from the same wage draw upon
success and the same next state \(U\) upon failure in every search
week. Both unemployment menus have the same search score \(B\) and
the same casual-shift score \(b+\gamma V_U\), hence \(V_D=V_U\).
With the finest partition, taking the casual shift has the same value
in both states as before. The search score in \(U\) and at each wage
is \(B\) with \(\lambda_V\) in place of \(\theta\); the search score in
\(D\) uses \(\lambda_I\). The finest-partition scores are the unique
fixed point of the centered Bellman contraction.

\emph{The reservation wage at finite sensitivity.}
Use \(\lambda=\theta\) for a coarse SMVE and \(\lambda=\lambda_V\)
for the fine benchmark. Quantities below are evaluated within the
corresponding representation. Set \(a=\gamma(1-g)\),
\(z=\gamma\lambda(E_f V_w-V_U)\), and
\[
 L_\beta(t)=\frac1\beta\log\frac{1+e^{\beta t}}2,\qquad
 H_\beta(t)=t-aL_\beta(t).
\]
Then \(B=\gamma V_U+z\) and \(V_U=B+L_\beta(b-z)\).
Let \(e_w\) be the work score minus \(B\) at wage \(w\).
Since \(V_w=B+L_\beta(e_w)\) and work pays
\(w+aV_w+\gamma g V_D\), we have
\[
 H_\beta(e_w)=w-r,\qquad
 r=(1-a)B-\gamma g V_D
   =z+aL_\beta(b-z)+\gamma g(V_U-V_D).
\]
The map \(H_\beta\) is onto and strictly increasing, with derivative
at least \(1-a>0\) and \(H_\beta(0)=0\). Thus \(r\) is the wage at
which acceptance has probability \(1/2\), allowing the cutoff to lie
between available wages. At each \(w\), acceptance has probability
\((1+\exp[-\beta H_\beta^{-1}(w-r)])^{-1}\). Taking the expectation
of \(V_w-V_U\) gives the second identity needed for the comparison:
\[
 \frac{z}{\lambda}+\gamma L_\beta(b-z)
   =\gamma E_f L_\beta\bigl(H_\beta^{-1}(w-r)\bigr).
\]
The left side is strictly increasing in \(z\) since
\(1/\lambda-\gamma>0\). The right side decreases in \(r\).

We first establish \(E_f V_w>V_U\) in the fine benchmark.
If the reverse weak inequality held, searching in \(D\) would have
at least the search score in \(U\), giving \(V_D\geq V_U\). For each
wage \(w>b\), evaluate its menu Bellman equation with the incumbent
continuation \(V_w\) set to \(V_U\). Its search score is \(B\),
while its work score \(w+aV_U+\gamma gV_D\) strictly exceeds the
casual-shift score \(b+\gamma V_U\). Strict monotonicity of centered
LogSumExp gives a menu value above \(V_U\). This scalar Bellman map
is increasing and \(a\)-Lipschitz, so its fixed point \(V_w\) also
exceeds \(V_U\), a contradiction. Consequently \(z_F>0\), where
subscripts \(F,C\) indicate the fine and coarse representations.
The lower arrival rate in \(D\) now gives \(V_D^F<V_U^F\).

Suppose \(r_C\geq r_F\). The function \(z\mapsto z+aL_\beta(b-z)\)
is strictly increasing. The formula for \(r\), together with
\(V_D^C=V_U^C\) and \(V_D^F<V_U^F\), therefore gives \(z_C>z_F>0\).
Since \(\theta\leq\lambda_V\), the left side of the second identity
is strictly larger for the coarse worker, while its right side is
weakly smaller. This contradiction proves \(r_C<r_F\), hence strictly
higher coarse acceptance probability at every regular wage.

\emph{The high-sensitivity limit.}
Along an SMVE sequence defining an LSMVE, pass if necessary to a
subsequence on which \(\theta\) converges in
\([\lambda_I,\lambda_V]\). The fine scores converge to the Bellman
scores by contraction and the uniform \(\log(2)/\beta\) error of centered
LogSumExp relative to the maximum. All the displayed identities pass
to the limit with \(L_\infty(t)=\max\{0,t\}\). In particular the
limiting \(r\) is the greedy cutoff, with indifference at equality,
and \(r_C\leq r_F\). If search is strictly optimal in \(U\) for the
Bellman worker, then \(z_F>b\geq0\). In \(D\) both the search score and
the casual-shift score are strictly below \(B_F=V_U^F\), so
\(V_D^F<V_U^F\). The same comparison rules out \(r_C=r_F\):
\(z+aL_\infty(b-z)\) and \(z/\lambda+\gamma L_\infty(b-z)\)
are still strictly increasing in \(z\), and the right side of the
second identity is nonincreasing in \(r\).

The two effects of pooling can be read directly from the cutoff
equations when search is chosen in both unemployment states in both
representations. Put \(S(r)=E_f[(w-r)_+]\). Then \(V_U=B\), and
the hard-limit wage equation gives \(E_f V_w-V_U=S(r)/(1-a)\).
For the Bellman worker,
\(V_U-V_D=\gamma(\lambda_V-\lambda_I)S(r_F)/(1-a)\).
Substitution in the formula for \(r\) gives
\[
 (1-a)r_F=\gamma[\lambda_V+\gamma g(\lambda_V-\lambda_I)]S(r_F),
 \qquad (1-a)r_C=\gamma\theta S(r_C).
\]
The pooled rate \(\theta\) governs the assessment of voluntary search,
and pooling also removes the continuation loss associated with a layoff.

Finally, if only search in \(D\) has a separate valuation, every pair
still pooled under ordinary search has the same reward and the same
next-state law. Thus its Bellman score is common across those pairs,
and the conditional payoff map uses that same transition row for any
sampling weights. The reduced Bellman map is a \(\gamma\)-contraction
and reproduces the fine scores, including in the greedy limit.
\end{proof}

\begin{proof}[The two cutoffs and convergence in the \(4,9\) example]
\emph{The Bellman policy.}\par
Consider searching in \(U,D\) and at \(4\), and working at \(9\).
Its discounted values in state order \((U,D,4,9)\) are
\((675,585,675,1125)/37\). Indeed, if
\(\bar V=(V_4+V_9)/2\), policy evaluation gives
\[
 V_U=V_4=\gamma[(1-\lambda_V)V_U+\lambda_V\bar V],\quad
 V_D=\gamma[(1-\lambda_I)V_U+\lambda_I\bar V],\quad
 V_9=9+aV_9+\gamma gV_D .
\]
The casual-shift score \(1/2+\gamma V_U\) is below both \(V_U\) and
\(V_D\). With \(B=V_U\), the cutoff \((1-a)B-\gamma gV_D=153/37\)
lies strictly between \(4\) and \(9\). These strict inequalities
verify both unemployment decisions and both wage decisions in the
Bellman equations, so the proposed policy is uniquely optimal.

\emph{The stationary offer rate.}
At any finite valuation vector and finite sensitivity let \(d\) be the
probability of searching in \(D\), and let \(s_w\) be the probability
of searching at wage \(w\). The stationary search frequency is positive;
denote it by \(T\). Fresh wage offers arrive at rate \(\theta T\). A
fresh offer of \(w\) eventually ends in a layoff with probability
\[
 h_w=\frac{g(1-s_w)}{g+(1-g)s_w}.
\]
Indeed, an offer can lead to immediate rejection, to work followed by
layoff, or to a surviving job at the same wage. Equivalently, the
stationary mass at \(w\) is \(\theta T f(w)/[g+(1-g)s_w]\). The stationary
flow into \(D\) is therefore \(\theta T E_f h_w\), and the fraction
of all search weeks spent in \(D\) is \(d\theta E_f h_w\). Substitution
in the conditional offer rate gives
\[
 \theta=\frac{\lambda_V}{1+(\lambda_V-\lambda_I)d E_f h_w}.
\]
In the illustration, \(1/2\leq\theta\leq3/4\) at \emph{every}
valuation vector. Under the policy that searches in both unemployment
states and works at both wages, \(d=h_4=h_9=1\) and \(\theta=1/2\).

\emph{Bounding the valuations on every possible limit set.}
List the five class valuations in order as search, work at \(4\), work
at \(9\), shift in \(U\), and shift in \(D\). Consider an auxiliary
Bellman map that uses a fixed offer rate \(t\) in its search row and
the objective transitions in its other four rows. With maximum
continuation its fixed point for \(1/2\leq t\leq3/4\) is
\[
 y(t)=\bigl(Z(t),\,10+Z(t)/2,\,45/2+Z(t)/2,\,
           1/2+4Z(t)/5,\,1/2+4Z(t)/5\bigr),\qquad
 Z(t)=\frac{65t}{1+2t}.
\]
To verify this formula, prescribe search in \(U,D\) and work at both
wages. Each work score solves \(A_w=w+(3/5)A_w+Z/5\); the search
score solves \(Z=(4/5)[(1-t)Z+t(A_4+A_9)/2]\). Throughout the
stated interval \(65/4\leq Z(t)\leq39/2\), so search strictly beats
the casual shift, and work strictly beats search at both wages. These
are thus the maximizing choices for the auxiliary map. At each of
these fixed points \((A_4+A_9)/2>Z(t)\).

Let \(K\) be any nonempty compact invariant set of the joint harmonic
dynamics in the interior frequency domain. For each coordinate, the
prediction error is zero at its minimum and maximum on \(K\): there
is a complete orbit through the extremum and its harmonic gain is
positive. To bound these extrema, suppose \(\theta\in[t_-,t_+]\)
on \(K\), with both endpoints in \([1/2,3/4]\). Define two maps
using maximum continuation, minimizing or maximizing over \(t\) in
this interval in the auxiliary search row. Both maps are componentwise
nondecreasing, translation covariant with factor \(\gamma\), and
\(\gamma\)-Lipschitz in sup norm. Their respective fixed points are
\(y(t_-)\) and \(y(t_+)\), since at each of these points the search
row is increasing in \(t\). The vector of coordinate maxima on \(K\)
is bounded above by its image under the upper map. The vector of
minima is bounded below by its image under the lower map less
\(\gamma\log(2)/\beta\) in each coordinate, by the centering bound
at the binary menus. Iterating these monotone contractions gives,
componentwise on \(K\),
\[
 y(t_-)-\frac{\gamma\log 2}{(1-\gamma)\beta}\mathbf1
 \ \leq\ \vvec\ \leq\ y(t_+).
\]

First take \(t_-=1/2,\ t_+=3/4\). The lower search bound tends to
\(65/4=16.25\), while both upper casual-shift bounds equal \(16.1\).
The lower work bound at \(9\) tends to \(245/8\), above the upper
search bound \(39/2\). Thus \(d\to1\) and \(s_9\to0\) uniformly
over all such sets as \(\beta\to\infty\). In the stationary-flow
formula \(h_9\to1\) and \(h_4\geq0\), so
\(\theta\leq(3/4)/(1+1/4)+o(1)=3/5+o(1)\) uniformly.
Applying the same upper bound again gives a search score at most
\(Z(3/5)+o(1)=195/11+o(1)\). The lower work bound at \(4\) tends to
\(145/8\), which exceeds \(195/11\) by \(35/88\).
All four menus therefore have a uniform positive valuation gap in
the stated direction on every \(K\), for all sufficiently large
finite \(\beta\).

\emph{Contraction and discrete learning.}
Choose a fixed \(\varepsilon>0\) smaller than these eventual margins.
All the valuation projections just considered belong to a bounded
convex box intersected with the four half-spaces where search beats
each shift and each work score beats search by at least \(\varepsilon\).
On this convex region the logit derivatives of \(d,s_4,s_9\) with
respect to valuations are \(O(\beta e^{-\beta\varepsilon})\).
The stationary-flow formula has bounded derivatives in those three
probabilities on the closed unit cube, since \(g>0\). Thus the same
derivative bound holds for \(\theta\). With \(\theta\) held fixed the
payoff map \(G^\beta\) is \(\gamma\)-Lipschitz, since centered continuation
is 1-Lipschitz. Varying \(\theta\) adds only its Lipschitz constant
times \(\gamma\) times a uniform bound on \(|E_fV_w-V_U|\).
Consequently \(G^\beta\) has sup-norm Lipschitz constant strictly below
one on the region for all sufficiently large \(\beta\).

An SMVE exists by Theorem~\ref{thm:equilibrium-structure}; its joint
steady state is itself such a compact invariant set. Denote its
valuation by \(\vvec^*\). On any \(K\), maximize
\(\|\vvec-\vvec^*\|_\infty\) and choose a coordinate realizing that
maximum. Its drift vanishes there. The difference from its equilibrium
valuation is consequently bounded by the Lipschitz constant of
\(G^\beta\) times the same maximum. The maximum must be zero.
With valuations fixed, the frequency equation has just one bounded
complete solution, \(\mathbf p=D^\beta(\vvec^*)\). This proves
uniqueness and identifies every nonempty compact interior invariant set
with this equilibrium. Rewards are bounded. Search can reach either
wage or \(U\) from any state, and a layoff leads from either wage to
\(D\), so the model communicates. Proposition~\ref{prop:continuous-approximation}
and Lemma~\ref{lem:harmonic-stability} now give almost-sure convergence
of harmonic learning from every initial state, finite initial
valuations, and positive prior counts.
Finally the strict gaps imply \(d,h_4,h_9\to1\), so \(\theta\to1/2\).
Every subsequential limit of the bounded equilibrium scores is the
unique fixed point \(y(1/2)\) of the corresponding maximum-continuation
map. In particular \(B=V_U=V_D=65/4\) in the limit, giving
\(r_C=(1-\gamma)65/4=13/4\).
\end{proof}

\end{document}